\documentclass[aps,prd,twocolumn,nofootinbib,floatfix]{revtex4-2}
\ifdefined\pdfsuppressptexinfo\pdfsuppressptexinfo=-1\relax\fi
\ifdefined\pdftrailerid\pdftrailerid{\pdfmdfivesum file {\jobname.tex}}\fi
\usepackage[T1]{fontenc}
\usepackage{lmodern,microtype}
\usepackage{amsmath,amssymb,graphicx,placeins}
\usepackage[hidelinks,pdfusetitle]{hyperref}
\makeatletter
\g@addto@macro\@arrayparboxrestore{\rightskip\z@\@plus 2em\relax}
\makeatother
\newcommand{\tE}{\mathcal{E}}
\newcommand{\tB}{\mathcal{B}}
\newcommand{\TT}{\mathrm{TT}}
\newcommand{\dd}{\mathrm{d}}
\newcommand{\kB}{k_B}
\newcommand{\SNR}{\mathrm{SNR}}
 
\begin{document}

\title{Gravitational Camera: A Thought Experiment}
\author{Mostafa ‘Neo’ Mohsenvand}
\email{mmv@mit.edu}
\affiliation{MIT Media Lab, Massachusetts Institute of Technology, Cambridge, Massachusetts 02139, USA}
\date{14 December 2026}

\begin{abstract}
What can an array of ideal tidal sensors learn about a body from outside it?
For slow matter in weak gravity, an instantaneous exterior field fixes only
the harmonic moments of the mass density. At second order in the mass of a
passing probe, its energy loss on paths that miss the body determines the
whole density. At leading order, applied tides through degree $m$ probe
exactly the polynomials $P$ satisfying $\nabla^{2m}P=0$. We also derive
limits on angular resolution and study thermal gravitational radiation
and the information in a single local reading.

An impulsive gravitational wave measures a projection of null energy in
test matter. Three fronts suffice to exclude a common non-negative image
for a Schwarzschild hole and for an absorbing surface in flat space.
For conserved sources confined in space and tempered in time, even
integrals along every null line leave a scalar ambiguity. Two hollow
bodies can agree on all these readings and on the tides on both sides
of the wall while their central clocks run at different rates.

For static planar black holes in four-dimensional anti-de Sitter gravity,
the least work needed for a boundary shear of given duration measures
integrated inverse area density to a finite optical depth. Under null
convergence and a minimally coupled shear law, two such optima give a
sharp area ceiling at fixed mass parameter and a lower bound on the cost
of every intermediate pulse of the same net strain. Three thermal shear
coefficients test the area law jointly with the shear and pressure laws.
A free Dirac field passes the mass bound but fails this shear test.
We give conditions for deciding when the area is known to a prescribed
precision. In one fixed scalar theory no algorithm can do this uniformly
from finite-precision shear readings. The examples admit a growing radial mode.
\end{abstract}

\maketitle

\section{Introduction}\label{sec:introduction}

Gravitational waves were first detected in 2015 by LIGO \cite{LIGO2016}, an instrument four
kilometres long that reports a single number at each instant. In the language
of photography it is a camera with one pixel. This paper takes that language
seriously. We suppose that such detectors could be made as small and as
sensitive as we please, place one at every pixel of a sensor, and ask what
picture results when the sensor is pointed at an ordinary scene: a room, a
street, the ground beneath our feet.

The question has an answer because gravity is simple where it is weak. Every
form of matter and energy produces it, in proportion to its energy (and, for
fast motion and for light, its momentum and stress too), whatever it is made
of, and nothing shields it. The weakness that makes gravity so hard to detect makes a
gravitational camera easy to reason about: we need only the linear theory, and
the stress and motion of the matter in view.

Our results are these.
\begin{itemize}
\item A pixel measures the \emph{tidal field}, ten numbers at each point
(Section~\ref{sec:pixel}). One component of it, which is what an interferometer reads, cannot tell a
passing wave from the pull of a nearby object, and for everyday scenes the pull
dominates.
\item What the camera sees falls into three regimes, set by how far the source
is compared with the wavelength it would radiate (Section~\ref{sec:regimes}).
\item In the near field the camera sees mass itself, moving or still, through
any obstacle. Its blur is a fixed fraction of the distance, and improves only
with the logarithm of the sensitivity, for clocks and accelerometers as much as
for tidal pixels; but mass is never negative, and a scene of a few bodies is
measured far more sharply than it can be drawn. A body's steady pull hides its
interior; its thermal tremor, at a known temperature, reveals it, and a tide
applied from outside does the same at any temperature (Section~\ref{sec:near-field}).
\item In the waves radiated by moving bodies, a compact body moving slowly is
smaller than its own wavelength and appears as a point
(Section~\ref{sec:waves}).
\item In thermal radiation the camera can be as sharp as an infrared camera.
Matter is transparent, and glows in proportion to its internal friction and a
power of its temperature, up to a limit that a sum rule sets for every material
(Section~\ref{sec:thermal}).
\item Matter cannot act as a useful lens, a mirror or a screen for gravitational
waves, so the image must be computed from what the pixels record
(Section~\ref{sec:no-lens}).
\item One pixel measures far more than a sensor of light at a point, and a few
pixels more still (Section~\ref{sec:one-pixel}). A pixel's ten numbers are four
invariants, the orientation of the field and the velocity of its rest frame, so
it reads its own velocity through an unknown scene and detects motion within it
whatever its own. It tells whether its field could come from a single round
body or a single wave, reads a moving body's position, velocity and mass exactly at any
speed, separates up to four waves crossing it (a count that one theorem gives
for a field of any spin), ranges a wave source, sees moving
bodies where they are now rather than where they were, and reads the speed and
all six polarizations of a wave in one reading. Its magnetic part separates a
wave from the pull of nearby objects at a fixed cost in noise, and supplies the
one scale the electric part lacks, so a single pixel ranges a moving mass; a
few pixels side by side measure distance from how the field varies.
\item The expected number of gravitons that arrive sets what there is to be
seen: a first image, with its budget, and the reason why nothing made of
matter could catch it (Section~\ref{sec:first-image}).
Section~\ref{sec:affordances} lists what the camera can do that light cannot.
\item On the scale of the sky (Section~\ref{sec:vistas}): the field of two
black holes in orbit changes, at about a third of their wavelength, from the pull of
two bodies to the waves of one; a spherical explosion sends out no waves,
and a lopsided one leaves space permanently stretched;
the Galaxy's centre, hidden from light by dust, is the brightest part of the
millihertz sky; and if the Big Bang was ever hot enough to make gravitons in
equilibrium, the whole sky glows at $0.905\,\mathrm{K}$, shares the large
spots of the microwave background, and has nothing dark on it but black
holes.
\item What the field outside a body determines of its interior is one
subject, gravitational hair (Sections~\ref{sec:hair} to~\ref{sec:holography}). The field at one time
gives the harmonic part of the body's mass and no more; the field at two times,
under a known push, gives all of it, through the same logarithm; and the response of a Schwarzschild hole, read as a sequence of
tidal inertias, fails a positivity test obeyed by the mass moments of an
ordinary body. The test depends on which weights the camera uses. The ambiguity is that of Newton's shell
theorem, and it holds only to first order in the mass of whatever feels the
field. The second measurement can be a tide applied from outside, followed by
a weighing, or a single mass that flies past the body: the energy it leaves
behind is taken from its own motion, and the amounts lost on the paths that
miss the body give all of the body's density. The operation of acting from outside and measuring the energy also
occurs in proposals for quantum holography. Here its output is classical.
How much is reached depends on the tide. Tides of degree up to $m$ give $m$
radial moments of the density in every angular sector and no more, so that
there are bodies which no quadrupolar tide tells apart to leading order and an octupolar tide
does; two tides applied in either order give the flow within the body; and
an impulsive gravitational wave reads, at any speed, the energy that crosses
each point of its front.
\item The last experiments change the probe
(Sections~\ref{sec:front-camera} to~\ref{sec:camera-stability}).
A plane impulse and a single spherical wave weigh different sums.
Even complete images of the energy crossing the fronts can miss a change
in the running of a clock. In a different geometry, a planar black hole
in anti-de Sitter space, two measurements of the least work needed for a boundary
shear bound the horizon area at fixed mass parameter. They also
bound the work in further trials. We can use the same comparison in thermal equilibrium.
A free gas of fermions comes very close to the predicted entropy
of a black hole. Its shear fluctuations let us tell the two apart
(Section~\ref{sec:camera-thermal}). The directions in which waves
travel can determine part of the law of the probe itself.
Even if the whole record fixes the answer, can the camera always
tell when to stop? This last experiment leads to a test of whether
the object would be stable enough to watch.
\end{itemize}

\begin{figure*}
\centering
\includegraphics[width=\textwidth]{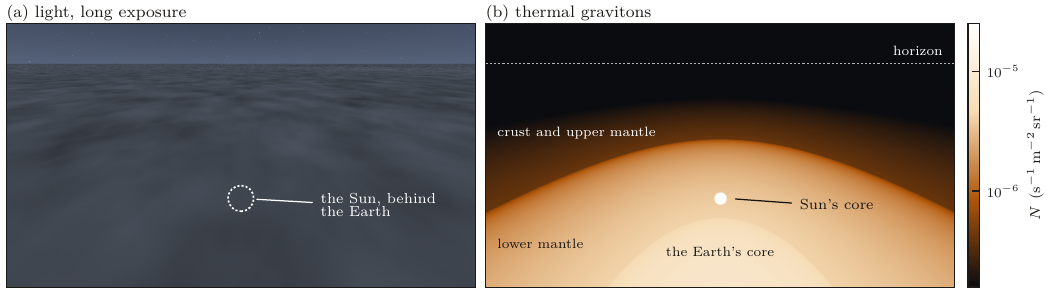}
\caption{The Sun at midnight, computed. An observer at latitude
$40^\circ$ north looks north and down, $33^\circ$ below the horizon, at local
midnight, with the same camera, $86^\circ$ from top to bottom, in both panels. (a) Ordinary light, exposed long enough to show the ground; the dotted
circle marks where the Sun lies, behind the planet. (b) Thermal gravitational
radiation: the expected number radiance $N(\hat n)$ of Eq.~\eqref{eq:column},
on a logarithmic scale. The ground is transparent. Lines of sight just below
the horizon cross only the crust and upper mantle and are faint; steeper ones
cross the hotter lower mantle, and those within $33^\circ$ of straight down,
at the foot of the picture, the core (Fig.~\ref{fig:earth-glow}). The Sun's core, $50^\circ$ below the horizon, is
smaller than a pixel; its flux, under one graviton per square metre per second,
is spread over a spot a few pixels across, far brighter than the top of the
scale. Section~\ref{sec:first-image} gives the model and its
assumptions.}\label{fig:sun-at-midnight}
\end{figure*}

Figure~\ref{fig:sun-at-midnight} shows where this leads. An observer stands on
the night side of the Earth and looks down. In light there is only dark ground.
In thermal gravitational radiation the planet is a set of glowing shells, and
beyond it, shining straight through, is the core of the Sun.

\paragraph{What is already known.} The ingredients exist separately. Gravity
sensors already map buried structures by their pull \cite{Stray2022}; small
gravimeters are being made cheap enough to be set out as the pixels of an
imager \cite{Middlemiss2016,Prasad2021}, and a patent calls an array of them a
gravity camera \cite{JordanHowell2021}. The designers of LIGO worked out how strongly a walking
person disturbs it \cite{ThorneWinstein1999}, and seismologists have recorded
the gravitational signal of an earthquake arriving before the shaking
\cite{Vallee2017}. Gravity gradiometry has been proposed for imaging the contents
of cargo containers \cite{Kirkendall2007} and for locating objects under water
\cite{WuTian2010}. Networks of pulsars are analyzed as imaging telescopes for
gravitational waves from the distant universe \cite{BoylePen2012}, the
gravitational radiation of the Sun has been calculated
\cite{GarciaCelyRingwald2025,Steane2024}, and the tidal field has been
visualized around black holes and simple sources \cite{Nichols2011}. Much of
the algebra of a single reading is known in other forms: the frame in which the
electric and magnetic parts share their axes, the principal observer, has been
built from the curvature's invariants
\cite{CostaWyllemanNatario2021,WyllemanCostaNatario2021}; the
cross product of the two parts is the curvature's super-Poynting vector
\cite{MaartensBassett1998}; curvature can be measured operationally with test
bodies and clocks \cite{ObukhovPuetzfeld2019}; and the
polarization of a harmonic wave, as a detector of both parts would record it at
one place, has been drawn as four points on the sky \cite{Bruno2019}. What we
add is a single account of what an ideal observer of the tidal field would
record of ordinary surroundings, followed from the near field to the radiation
field and the thermal glow, with the limits of each regime stated.
 \section{What a pixel measures}\label{sec:pixel}

\begin{figure}
\centering
\includegraphics[width=\columnwidth]{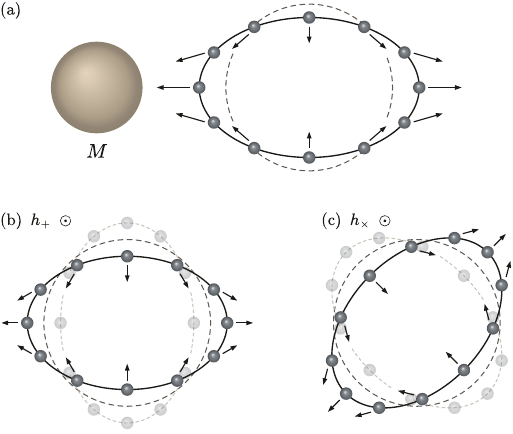}
\caption{What a pixel measures: a ring of twelve free test masses, distorted by the
tidal field, Eq.~\eqref{eq:deviation}, with each arrow the displacement of
its mass and the dashed circle the ring undisturbed; the distortions are
exaggerated. (a) Beside a mass $M$, the ring is stretched along the line to the
mass and squeezed across it, exactly twice as strongly along as across. The
size and distance of the mass are schematic.
(b), (c) In a gravitational wave travelling toward the reader ($\odot$), of
polarization $h_+$ and $h_\times$: the ring is stretched and squeezed equally
along two perpendicular directions, which change places every half cycle (the
pale ring), and the two polarizations differ by a turn of $45^\circ$. A pixel records the size and
orientation of this distortion.}\label{fig:tidal}
\end{figure}

\begin{figure*}
\centering
\includegraphics[width=\textwidth]{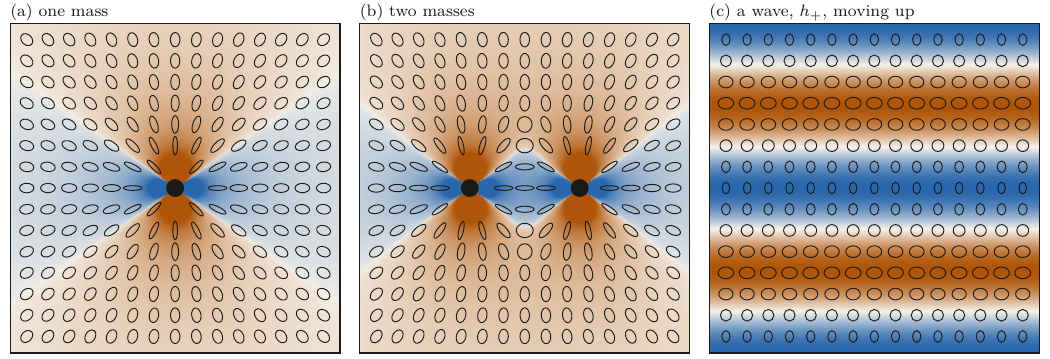}
\caption{The tidal field itself. At points of a plane, a small ring of free
particles is drawn as the field distorts it (exaggerated, with the strength
compressed so that weak regions remain visible), over a map of one component:
$\tE_{zz}$ (up the page) in (a) and (b), $\tE_{xx}$ (across) in (c). Orange
marks a stretch along that axis (the component negative, by
Eq.~\eqref{eq:deviation}), blue a squeeze (positive). (a) One mass: every ring is
stretched toward it. (b) Two masses: midway between them the ring is stretched
along the line joining them and squeezed across it. (c) A plane wave of
polarization $h_+$ travelling up the page: bands of stretch and squeeze across
the direction of travel alternate every half wavelength, and nothing happens
along it. A pixel records one such ring, in three dimensions.}\label{fig:tidal-field}
\end{figure*}

A freely falling observer feels no gravitational field at their own position.
What remains measurable is how the field differs between nearby points: the
tidal field. For an observer at rest relative to the masses, with proper time $t$ and
its own local orthonormal coordinates $x^0 = ct$, $x^i$, it is the symmetric tensor
\begin{equation}\label{eq:tidal}
\tE_{ij} = c^2 R_{0i0j},
\end{equation}
where $R$ is the Riemann curvature tensor, with signature $-{+}{+}{+}$ and
$R^\alpha{}_{\beta\gamma\delta} = \partial_\gamma\Gamma^\alpha_{\beta\delta} - \dots$. The
factor $c^2$ gives $\tE_{ij}$ the units $\mathrm{s^{-2}}$. Two free particles separated by a
small vector $\xi^i$ accelerate relative to one another by
\begin{equation}\label{eq:deviation}
\frac{\dd^2 \xi^i}{\dd t^2} = -\tE_{ij}\,\xi^j .
\end{equation}
Figure~\ref{fig:tidal} shows what this does to a ring of free particles, and
Fig.~\ref{fig:tidal-field} the field around masses and in a wave.

Two limits of Eq.~\eqref{eq:tidal} matter here. Close to slowly moving matter,
the tidal field is the second derivative of the Newtonian potential $\Phi$:
\begin{equation}\label{eq:newton}
\tE_{ij} = \partial_i \partial_j \Phi .
\end{equation}
For a body of mass $M$ at distance $r$ its size is $2GM/r^3$ along the line to
the body. Far from its source, in a gravitational wave of strain
$h_{ij}^{\TT}$ (in the transverse traceless gauge),
\begin{equation}\label{eq:wave}
\tE_{ij} = -\tfrac{1}{2}\,\partial_t^2 h_{ij}^{\TT} .
\end{equation}
An interferometer such as LIGO reads one component of $\tE_{ij}$, integrated
twice in time, as the difference $h$ of the fractional changes in the lengths
of its two arms.

Such a detector therefore responds to the ordinary pull of a passing lorry and
to a wave from a distant collision, and nothing in its one reading tells them
apart. The pull is not small. A person of $70\,\mathrm{kg}$ standing one metre
away, taken as a point mass, produces $\tE \approx 9\times10^{-9}\,\mathrm{s^{-2}}$. If they sway by
five centimetres once a second, the field changes by $3\,\delta r/r$ of
itself, about $1.4\times10^{-9}\,\mathrm{s^{-2}}$, which a detector small compared
with that distance reads as a
strain $h = 2\,\delta\tE/\omega^2 \approx 7\times10^{-11}$, where
$\omega = 2\pi f$ is the angular frequency, here $2\pi\,\mathrm{s^{-1}}$.
Beside one of LIGO's mirrors, which alone feels the sway, the strain over its
four-kilometre arm is about $3\times10^{-15}$. The
waves LIGO detects have strains near $10^{-21}$. This is why people and
vehicles must be kept away from its mirrors \cite{ThorneWinstein1999}. The
signal that the observatory removes as contamination is the one that a
near-field camera records.

An ideal pixel records all of $\tE_{ij}$, and also its magnetic counterpart
\begin{equation}\label{eq:magnetic}
\tB_{ij} = \tfrac{1}{2}\,c^2\,\epsilon_{ipq}\,R_{pqj0},
\end{equation}
with $\epsilon_{123} = +1$, which describes how the field twists the axes of
nearby gyroscopes relative to one another \cite{Nichols2011}. In vacuum both
are symmetric and trace-free, so
a pixel yields ten numbers at each instant; with this normalization the two are
equal in size in a plane wave, and $\tB_{ij}$ is $\tE_{ij}$ turned by
$45^\circ$ about the direction of travel. Inside matter the Ricci part of the
curvature adds local information that a pixel in vacuum does not see: the
trace $\mathrm{tr}\,\tE = c^2R_{00} = 4\pi G\rho$ in the Newtonian limit, and an
antisymmetric part of the magnetic tensor, $\tB_{[ij]} = -(4\pi
G/c)\,\epsilon_{ijk}\,\rho v_k$ for matter of density $\rho$ flowing at
velocity $\mathbf v$, which lies along the flow. The pixel is also assumed
not to rotate: a frame turning at angular velocity $\Omega$ feels a
centrifugal pseudo-tide of order $\Omega^2$, and the Earth's own turning gives
$5\times10^{-9}\,\mathrm{s^{-2}}$, some thirty thousand times the tide of the
Moon, so gyroscopes must hold the frame still. We call an array of such pixels a
gravitational camera.

\paragraph{What the premise asks.} A pixel of this kind is an old idea. The
gravitational compass, a cluster of free masses read against one another, was
proposed to measure the curvature piece by piece
\cite{Pirani1956,Szekeres1965}; a sphere with several transducers reads the five
numbers of $\tE$ at one place
\cite{Forward1971,WagonerPaik1977,MerkowitzJohnson1995}; and a detector
that reads all of $\tE$ has been designed \cite{Paik2016}. In the near field
the premise asks little more than exists. Tides are measured in eotvos,
$1\,\mathrm{E} = 10^{-9}\,\mathrm{s^{-2}}$, and the person a metre away is nine
of them. An atom gradiometer carried over a buried tunnel reaches
$20\,\mathrm{E}$ in ten minutes \cite{Stray2022}; a superconducting one in the
laboratory, $0.02\,\mathrm{E\,Hz^{-1/2}}$ \cite{MoodyPaikCanavan2002},
taken here as $0.02\,\mathrm{E}$ for one second of averaging, a
signal-to-noise ratio of five hundred on that person; and a satellite has
carried one as sensitive around the Earth \cite{RummelYiStummer2011}. Two free
masses of a gram, a centimetre apart and read for a second at the standard
quantum limit, would resolve $9\times10^{-14}\,\mathrm{s^{-2}}$, a hundred
thousand times less than the person's tide. The magnetic part asks more. It
can be read by gyroscopes \cite{Nichols2011}, by a gradiometer in motion
\cite{BraginskyCavesThorne1977,MashhoonPaikWill1989} or by light sent both ways
around a loop \cite{Frauendiener2020}; but near slow matter it is smaller
than the electric part by $v/c$. The waves of moving bodies and the thermal
glow ask far more again, and the glow asks for something that no matter can
supply (Section~\ref{sec:first-image}).

\paragraph{The Earth's own tide.} On the ground the largest tide is the
planet's own, $2GM/R^3 = 3.1\times10^{-6}\,\mathrm{s^{-2}}$ along the vertical,
three hundred times that of the person a metre away. It is steady and known,
and it is subtracted, as the empty room is in Section~\ref{sec:near-field}: the
rooms of this paper are what remains, or rooms in free fall far from any
planet. The planet's turning is in the reading too. A pixel at rest on the
equator moves with the ground at $\Omega R = 465\,\mathrm{m\,s^{-1}}$ through
the field of a planet that is itself spinning, and the two together
(Eq.~\eqref{eq:magnetic-point} and the spin dipole of
Section~\ref{sec:near-field}) give it a magnetic part
$(3GM\Omega/cR^2)(1 - C/MR^2) = 4.8\times10^{-12}\,\mathrm{s^{-2}}$, with $C$
the planet's moment of inertia: seventy thousand times the magnetic part of a
person walking past a metre away at $1.4\,\mathrm{m\,s^{-1}}$. This too is steady, and it is a measurement:
one pixel on the ground reads $C/MR^2$, the number that tells a planet with a
core from one without.

The two parts are best written as one complex matrix, $\mathcal W = \tE +
i\tB$, and Section~\ref{sec:one-pixel} shows how much a single pixel can read
from it. The sections in between follow an array of pixels through the regimes
in which a camera forms images.
 \section{Three regimes}\label{sec:regimes}

\begin{figure}
\centering
\includegraphics[width=\columnwidth]{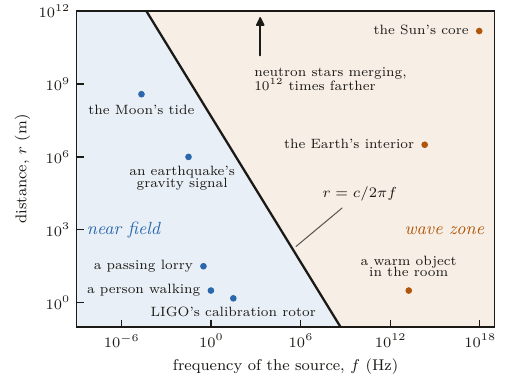}
\caption{Where sources lie. The diagonal is the edge of the near zone,
Eq.~\eqref{eq:nearzone}, $r = c/2\pi f$. Everything that moves mechanically,
from the tides to a calibration rotor beside a LIGO mirror, sits below it and
is seen through its changing Newtonian pull. Only radiation at thermal
frequencies, far to the right, reaches a nearby camera as waves short enough to
form sharp images; thermal sources are placed at the peak of their spectrum,
$f = 2.82\,k_BT/2\pi\hbar$. The Moon is placed by the 12.4-hour rise and fall of its
tide at one place, an upper bound, since that rate comes from the Earth's turning;
the Moon's field itself changes over 13.7 days.}\label{fig:regimes}
\end{figure}

What reaches a pixel depends on how the distance $r$ to the source compares
with the wavelength $\lambda = c/f$ of the radiation it would emit at frequency
$f$. Inside the \emph{near zone},
\begin{equation}\label{eq:nearzone}
r \ll \frac{\lambda}{2\pi} = \frac{c}{2\pi f},
\end{equation}
the field is the Newtonian one of Eq.~\eqref{eq:newton}, following the source
almost instantaneously. Outside it the field is radiation, Eq.~\eqref{eq:wave},
falling off as $1/r$. At $1\,\mathrm{Hz}$ the near zone reaches to
$48{,}000\,\mathrm{km}$; at $1\,\mathrm{kHz}$, to $48\,\mathrm{km}$.
Figure~\ref{fig:regimes} places familiar sources on this map.

Sources of radiation divide again. Bodies in bulk motion radiate at the
frequencies at which they move, which are low; hot matter radiates at the
frequencies of its molecular motion, which are very high. This gives the three
regimes of Table~\ref{tab:regimes}, taken in turn in the next three sections.

\paragraph{Spin, speed and compactness.} Almost everything the camera can and
cannot do follows from one property of gravity and two small numbers that
describe matter. \emph{Gravity has spin two}: curvature at a point is
a symmetric trace-free tensor, and in a wave it is the square
$\mathbf m\mathbf m^T$ of a complex null vector $\mathbf m$, where the field of
light is the vector itself. This gives the ten numbers of a pixel, the four
principal null directions of a reading, the separation of two, three and four
waves, the sixty-eight numbers of the sky that one pixel can measure and the
spin-two envelope of a sparse array (Section~\ref{sec:one-pixel}). \emph{Matter is slow},
$v/c \ll 1$: this puts the edge of the near zone, $\lambda/2\pi \sim L/(v/c)$,
far beyond any room, makes every compact moving body a point in its own
radiation (Section~\ref{sec:waves}), and makes the magnetic part of a near field
small, so that it is at once a clean channel for waves and a range-finder for
moving mass; only thermal motion reaches the frequencies at which the
wavelength is shorter than the body. \emph{Matter is tenuous}, its compactness
$GM/Rc^2 \ll 1$: this makes it transparent, so that hot matter glows
throughout (Section~\ref{sec:thermal}), and rules out lenses, mirrors,
absorbers and shadows short of a black hole (Section~\ref{sec:no-lens}), so
that images must be computed.

\begin{table}
\centering
\begin{tabular}{p{0.26\linewidth}p{0.4\linewidth}p{0.22\linewidth}}
Regime & What the pixel receives & What limits the image \\ \hline
Near field & the changing Newtonian pull of nearby mass & blur grows with distance \\
Waves from bulk motion & radiation from accelerating bodies & a compact source is an unresolved point \\
Thermal glow & radiation from molecular motion & almost no gravitons arrive \\
\end{tabular}
\caption{The three regimes of a gravitational camera.}\label{tab:regimes}
\end{table}
 \section{The near field}\label{sec:near-field}

In the near zone the camera measures the Newtonian tidal field of the scene as
it changes. The field passes through all
matter, so no wall can screen a mass from the camera. Its strength is set by mass,
so the camera weighs what it sees. And it is present whether or not anything
moves, so a perfectly still scene is visible too.

\paragraph{How bright.} A body of mean density $\bar\rho$ and radius $R$ at
distance $r$ produces a tidal field whose stretch along the line to it is
\begin{equation}\label{eq:tidal-brightness}
\frac{2GM}{r^{3}} = \frac{8\pi G}{3}\,\bar\rho\,\theta^{3},
\qquad \theta = \frac{R}{r} .
\end{equation}
Tidal brightness is density times the cube of angular size. The Sun and the
Moon span the same angle in the sky, and the Moon, being denser, raises the
larger tide. A person one metre away spans a far larger angle than either,
and outweighs the Moon in the camera's view some fifty thousand times.

\begin{figure}
\centering
\includegraphics[width=\columnwidth]{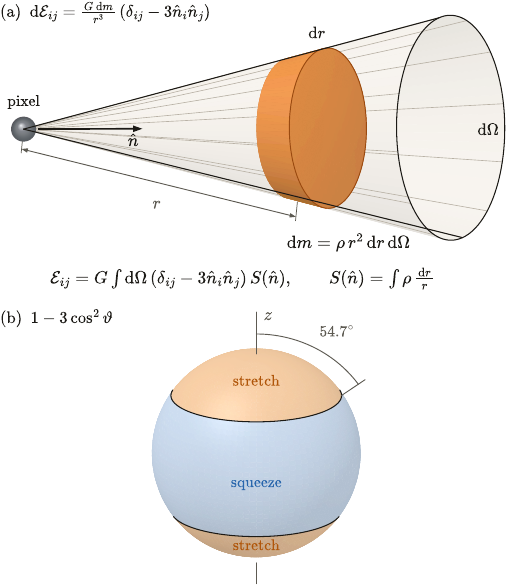}
\caption{The sky integral, Eq.~\eqref{eq:tidal-column}. (a) A pixel at the apex
of a cone of directions $\dd\Omega$ about $\hat n$. The matter in the cone
between $r$ and $r + \dd r$, a piece of the cone bounded by two spherical caps
(orange), has mass $\dd m = \rho\,r^2\,\dd r\,\dd\Omega$ and adds
$G\,\dd m\,(\delta_{ij} - 3\hat n_i\hat n_j)/r^3$ to the tidal field. The $r^2$
of the volume cancels two of the three powers of $1/r$, so each line of sight
contributes its mass weighted by $\dd r/r$: the tidal column $S(\hat n)$. The
cone's width and $\dd r$ are exaggerated. (b) The sky around the pixel,
coloured by the sign of the weight $1 - 3\cos^2\vartheta$ with which one
component, $\tE_{zz}$, takes matter in each direction: matter in the orange caps,
within $54.7^\circ$ of the $z$ axis ($\cos^2\vartheta > 1/3$), stretches the
pixel along $z$; matter in the blue band squeezes it. The weight averages to
zero over the sky, which is why a uniform shell of matter around the camera is
invisible to it.}\label{fig:sky-integral}
\end{figure}

\paragraph{What the image is.} Summing Eq.~\eqref{eq:newton} over all the matter
in view, and grouping it by direction, gives the tidal field at the camera as
an integral over the sky,
\begin{equation}\label{eq:tidal-column}
\begin{gathered}
\tE_{ij} = G \int \dd\Omega\,\bigl(\delta_{ij} - 3\,\hat n_i \hat n_j\bigr)\,S(\hat n),\\
S(\hat n) = \int \rho(r\hat n)\,\frac{\dd r}{r} .
\end{gathered}
\end{equation}
The quantity $S$, which we call the \emph{tidal column}, is the mass along a
line of sight with each part weighted by the inverse of its distance;
Fig.~\ref{fig:sky-integral} shows where the weighting comes from. The
integral starts a short distance $r_{\min}$ from the camera (a quarter of a
metre in the scenes of this paper), since matter at the camera itself would make $S$
diverge logarithmically, although, for a smooth density, not $\tE_{ij}$. A single pixel measures only
five numbers, the quadrupole of $S$ over the whole sky; an array, by comparing
the field from pixel to pixel, measures more.

\paragraph{The magnetic picture.} Small as it is, the near-field
magnetic tensor carries its own picture. To first order in $v/c$, a mass $M$ in
direction $\hat n$ at distance $r$, moving with velocity $\mathbf{v}$, gives
\begin{equation}\label{eq:magnetic-point}
\tB_{ij} = \frac{3GM}{c\,r^{3}}\,\bigl[\hat n_i(\hat n\times\mathbf{v})_j
+ \hat n_j(\hat n\times\mathbf{v})_i\bigr],
\end{equation}
and grouping matter by direction
as in Eq.~\eqref{eq:tidal-column} gives the magnetic counterpart of the sky
integral,
\begin{equation}\label{eq:current-column}
\begin{gathered}
\tB_{ij} = \frac{3G}{c}\int\dd\Omega\,\bigl[\hat n_i(\hat n\times\mathbf{J})_j
+ \hat n_j(\hat n\times\mathbf{J})_i\bigr],\\
\mathbf{J}(\hat n) = \int \rho\,\mathbf{v}(r\hat n)\,\frac{\dd r}{r} ,
\end{gathered}
\end{equation}
so the magnetic half of the camera images the \emph{current column}
$\mathbf{J}$, with the blur law of Eq.~\eqref{eq:resolution} below at a
signal-to-noise ratio smaller by about $v/c$. Only motion across the line of sight counts:
$\hat n\times\mathbf{J}$ removes the radial part, so the magnetic channel is
the opposite of a Doppler radar, blind to approach and sensitive to sideways
motion. For a single moving mass $|\tB|/|\tE| = \sqrt3\,v_\perp/c$ (Frobenius norms) to first order
in $v/c$, so one reading of one pixel gives the line on which a body lies (the
eigenvector of $\tE$'s negative eigenvalue, up to its sign) and, from $\tB$, its
sideways speed; at any speed, the principal null directions of the field give
the sideways velocity exactly, Eq.~\eqref{eq:star-velocity} of
Section~\ref{sec:one-pixel}. And outside a spherical body spinning with angular momentum
$\mathbf{L}$ the field is exactly that of a spin dipole,
$\tB_{ij} = -(3G/cr^{4})[L_i\hat n_j + \hat n_iL_j
+ (\mathbf{L}\cdot\hat n)(\delta_{ij} - 5\hat n_i\hat n_j)]$: a hollow shell and
a solid ball of equal mass and size spinning at the same rate, whose electric
fields are identical everywhere outside them, differ in $\tB$ by their moments
of inertia, a factor $5/3$. At equal angular momentum they are identical
outside, and so motion too can hide. A uniform ball of radius $2^{-1/5}R$
turning one way inside a shell of the same density that fills the rest of the
sphere out to $R$ and turns the other way at the same rate has no angular momentum, and outside it no magnetic field at all,
though all of it moves.
For a ball turning at angular velocity $\boldsymbol\Omega$ about a point
$\mathbf{s}$, entered and left by the line of sight at distances $0 < a \le b$,
the current column is
$\mathbf{J} = \rho\,[(\boldsymbol\Omega\times\hat n)(b-a)
- (\boldsymbol\Omega\times\mathbf{s})\ln(b/a)]$. A smooth flywheel looks the
same spinning or still, and pulls the same; its current column is a vortex
that turns as the wheel turns.

\paragraph{What the image cannot show.} An array outside the matter it views
does not measure $S$ itself, because the field outside a body does not fix the
arrangement of mass inside it. A hollow shell and a solid ball of equal mass
produce the same field at every point outside both, however close. More
generally, adding to a body the density $\delta\rho = \nabla^2\psi/4\pi G$,
with $\psi$ any smooth function that vanishes outside it, changes the
potential by $\psi$ and so changes nothing outside \cite{YurtseverMarzbanMeila2011};
ordinary positive densities $\rho_0 \pm \epsilon\,\delta\rho$, for small $\epsilon$, make such pairs
out of real matter. The tidal column is therefore a rendering of a known
scene, the natural picture of what the camera responds to, and not a quantity
the camera could reconstruct uniquely. The near-field images of this paper show $S$
computed from the scene and blurred by Eq.~\eqref{eq:resolution} below. Other channels break
the ambiguity: the thermal glow shows a shell as a ring; a body's spin shows its moment of
inertia (\emph{The magnetic picture}, above); and heat, or a tide applied from
outside, reveals the rest (\emph{What heat reveals} and \emph{What an applied tide reveals}, below). The camera's position matters too: inside a closed
spherical shell it feels no tide from the shell at all, whatever its mass.

\paragraph{What the image does show.} The ambiguity has an exact shape. In any
bounded body every density splits in one way only into two
parts,
\begin{equation}\label{eq:split}
\rho = \rho_h + \frac{\nabla^2\psi}{4\pi G} ,
\end{equation}
where $\rho_h$ is harmonic inside the body, $\nabla^2\rho_h = 0$, and $\psi$
vanishes on the surface together with its gradient. For a body whose outside is connected, the field outside fixes
$\rho_h$ completely and is blind to the rest \cite{Isakov1990}. The potential
outside is built from the moments $\int\rho\,h\,\dd V$ of the density against
functions $h$ harmonic in the body (the solid harmonics $r^\ell Y_{\ell m}$
about a point inside), and the second part has none of them, since
$\int h\,\nabla^2\psi\,\dd V = \int \psi\,\nabla^2 h\,\dd V = 0$. It follows that
any estimate of the interior that is linear in the data and treats every point
inside alike and independently, a white prior as in Eq.~\eqref{eq:wiener}, is
itself harmonic: it is built from the data's own kernels, which are. By the
maximum principle, the least assuming picture of an interior that a camera
outside can draw, taking the body's outline from light, has its densest and
its lightest points on the surface. It can never show a core. Every round body appears as a
uniform ball of its mean density, and the layered Earth, seen from outside in
this way, as $5513\,\mathrm{kg\,m^{-3}}$ throughout.

\begin{figure}
\centering
\includegraphics[width=\columnwidth]{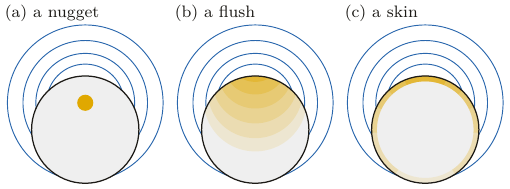}
\caption{Same outside, different inside: three steel balls whose fields are
identical everywhere outside them. (a) A gold nugget halfway from the centre to
the wall. (b) Its harmonic projection, Eq.~\eqref{eq:harmonic-point}, the least
assuming interior that a camera outside could draw, shaded in bands that double
in density up to $46\,m/4\pi R^3$ at the near wall. (c) Its balayage: the
nugget's mass spread over the surface as a skin, drawn just inside the surface as a band of constant
width shaded in the same way, in steps that double in surface density up to
$6\,m/4\pi R^2$ over the nugget. Blue: equipotentials of the gold's share
of the field, drawn outside each ball (the steel's share, common to the
three, is left out). They are the same in all three, and in (b) and (c) they
centre on a nugget that is not there.}\label{fig:same-outside}
\end{figure}

Figure~\ref{fig:same-outside} shows three bodies with the same field outside. A
steel ball of radius $R$ holds a gold nugget of mass $m$ at the distance $s$
from its centre. The nugget's harmonic projection, the density harmonic in the
ball that has the same field outside, is
\begin{equation}\label{eq:harmonic-point}
\rho_h = \frac{m}{4\pi R^3}\sum_{\ell=0}^{\infty}(2\ell+1)(2\ell+3)\,
\Bigl(\frac{s r}{R^2}\Bigr)^{\ell} P_\ell(\cos\vartheta) ,
\end{equation}
with $\vartheta$ the angle from the nugget's direction; the sum is
$(3 - 10t^2 + 8t^3\cos\vartheta - t^4)/(1 - 2t\cos\vartheta + t^2)^{5/2}$, with
$t = sr/R^2$. For $s = R/2$ it is a flush on
the wall nearest the nugget, $46\,m/4\pi R^3$ there, fifteen times the nugget's
mass spread evenly, fading toward the far wall, where it dips just below zero,
so that only the steel keeps it a real density. Poincar\'e's balayage sweeps the
same mass onto the surface as a skin of surface density
$m(R^2 - s^2)/4\pi R\,|\mathbf{x} - \mathbf{s}|^3$, thickest over the nugget. At
any sensitivity, a camera outside cannot tell the three apart by their steady pull.

\paragraph{What breaks the tie.} The three differ first in a number that the
electric part cannot see, $\int\rho\,r^2\,\dd V$, the trace of the second
moment of the mass: $m s^2$, $\tfrac35\,m R^2$ and $m R^2$ for the nugget, the
flush and the skin ($r^2$ is not harmonic, so by Eq.~\eqref{eq:split} the
field outside carries no trace of it). The moment of inertia contains it,
$I_x = \tfrac23\int\rho\,r^2\,\dd V + \int\rho\,(r^2/3 - x^2)\,\dd V$, where the
second integral is harmonic and shared. Spun at the same rate about an axis
across the line to the nugget, the three therefore differ in angular momentum,
and so in the spin dipole of their magnetic fields
(\emph{The magnetic picture}, above), by the gold's shares of the moment of inertia,
$0.25$, $0.48$ and $0.75\,mR^2$. The ball and the shell above, with
$\int\rho\,r^2\,\dd V = \tfrac35 MR^2$ and $MR^2$, are the simplest case. Spin
breaks this tie and others of its kind: the magnetic field of a body turning at
a known rate holds $\int\rho\,r^2 h\,\dd V$ for every harmonic $h$, of which the
moment of inertia is the first, and for a round body the only one. Heat breaks
them all, as shown below. The
thermal glow, which sums along lines instead of reaching out as a potential,
would show the nugget as a spot, the flush as a gradient and the skin as a ring,
but the glow measures friction and temperature, not mass
(Section~\ref{sec:first-image}). A pixel inside the matter escapes the
ambiguity altogether, because there $\mathrm{tr}\,\tE = 4\pi G\rho$ reads the
density where the pixel is (Section~\ref{sec:pixel}).

\begin{figure}
\centering
\includegraphics[width=\columnwidth]{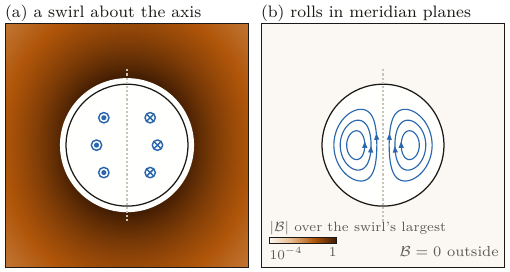}
\caption{Silent flows. Inside a ball, (a) a swirl about its axis (in this
meridian plane the flow comes out of the page on one side and goes in on the
other) and (b) rolls in meridian planes, drawn as stream lines, with the same
smooth profile.
Outside, the size of the magnetic part of the field of each, computed by the
same integration over the ball and shaded over four decades below the swirl's
largest value; nothing is computed in the white margin of (a). The swirl shows; the
rolls are silent, to the accuracy of the integration, below $10^{-4}$ of the
swirl's field.}\label{fig:silent-flows}
\end{figure}

The magnetic part has a blind spot of the same kind for flows. Outside a body,
$\tB$ comes from the potential $\int\rho\mathbf{v}\,\dd V'/|\mathbf{x} -
\mathbf{x}'|$ of its steady flow of mass. If the flow is
$\rho\mathbf{v} = \nabla\times\nabla\times\mathbf{V}$, with $\mathbf{V}$ vanishing
together with its derivatives at the surface, that potential is a pure gradient
outside, and $\tB = 0$ there. Every confined flow that is the same all round an axis and turns in its
meridian planes, such as the simplest convection rolls inside a star or a
planet's core, is of this form in a body without a hole through it: it is silent outside, however fast it runs. Of
such a flow only the swirl about the axis shows, and only through its harmonic
part, of which the spin dipole is the first term.
Figure~\ref{fig:silent-flows} shows both kinds of flow inside a ball and the
field of each outside it.

Together the channels go further than any one. For the Earth the glow gives the
radius of the core, $3480\,\mathrm{km}$, from the kinks in its brightness
(Figs.~\ref{fig:earth-glow} and~\ref{fig:earth-inverted}); the electric part gives the mass; and the
magnetic part, with the rate of turning known, gives the moment of inertia,
$0.331\,MR^2$, the value the Preliminary Reference Earth Model is built to
match \cite{DziewonskiAnderson1981}. A two-layer Earth with that core, mass and
moment of inertia has a core of $12{,}500\,\mathrm{kg\,m^{-3}}$ and a mantle of
$4150\,\mathrm{kg\,m^{-3}}$. The reference model's core averages $11{,}000$; the
difference is the compression of the mantle under its own weight, which two
numbers cannot resolve.

\paragraph{What heat reveals.} Every warm body trembles, and its trembling has a
near field. In classical thermal equilibrium the velocities of the particles
of a body are independent of their positions and of one another, with
$\langle v_a^2\rangle = 3k_BT/m_a$, whatever forces hold the body together. Any
moment of its mass, $Q_h = \sum_a m_a\,h(\mathbf{x}_a)$, therefore changes at a
rate whose mean square follows at once:
\begin{equation}\label{eq:thermal-moment}
\langle \dot Q_h\,\dot Q_g\rangle = k_BT\int\rho\,\nabla h\cdot\nabla g\,\dd V .
\end{equation}
For $h$ harmonic, $Q_h$ is one of the moments from which the field outside is
built, and the camera reads it; but $\nabla h\cdot\nabla g = \tfrac12\nabla^2(hg)$
is not harmonic beyond the lowest orders, so the right-hand side holds what the
static field cannot see. For the multipoles $h = r^\ell Y_{\ell m}$, summed over $m$,
\begin{equation}\label{eq:thermal-multipole}
\sum_m\langle|\dot Q_{\ell m}|^2\rangle = \frac{\ell(2\ell+1)^2}{4\pi}\,k_BT
\int\rho\,r^{2\ell-2}\,\dd V .
\end{equation}
The dipole gives the mass: its tremor is the Brownian motion of the body as a
whole. The quadrupole gives $\int\rho\,r^2\,\dd V$, the number that told the
nugget from its flush and its skin, and the shell from the ball, whose
tremors differ by $5/3$ whatever their elastic constants and their friction;
these set only at which frequencies the tremor lies, not how much of it there
is. The octupole gives $\int\rho\,r^4\,\dd V$, and so on. For a round body the
whole sequence fixes the density at every radius, since a
distribution on a finite interval is fixed by its moments; for any body, the
products $\nabla h\cdot\nabla g$ of harmonic functions reach every Fourier
component of the density, as Calder\'on showed for an inverse problem of the
same form \cite{Calderon1980}. At a known temperature a warm body cannot hide
its interior from a camera outside it, though, as in Eq.~\eqref{eq:resolution},
fine detail is reached only through exponentially small signals. That noise can
show what a mean field hides is known for waves: the correlations of the field
outside an incoherent source fix its intensity, though a steady source of the
same shape could hide \cite{Devaney1979}, and the echoes inside a block of metal
have been read from its thermal noise alone \cite{WeaverLobkis2001}.

\begin{figure}
\centering
\includegraphics[width=\columnwidth]{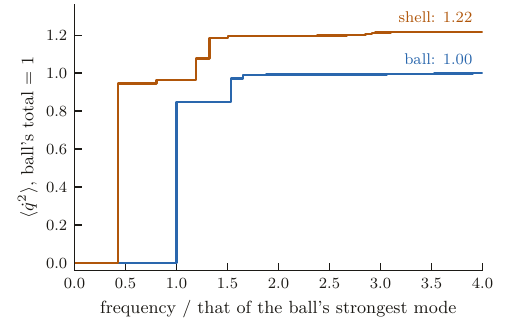}
\caption{The thermal tremor of a ball and a shell whose fields outside are
identical: lattices of equal masses joined by springs, with the same total mass
and radius, the shell's thickness a third of its radius. Each curve adds up, mode
by mode in order of frequency, the mean square rate of change of the
quadrupole moment along a lattice axis, $h = z^2 - \tfrac12(x^2 + y^2)$, the $m = 0$ term of Eq.~\eqref{eq:thermal-multipole}; frequency is in units of
the ball's strongest quadrupole mode. The totals are in the ratio of the
bodies' second moments, $\int\rho\,r^2\,\dd V$, whatever the springs; the shell
is softer, and its tremor lies at lower frequencies.}\label{fig:tremor}
\end{figure}

Three conditions apply: the modes that carry the tremor must be classical,
$\hbar\omega \ll k_BT$; slow enough to be seen as near field, $\omega r \ll c$;
and measured in full. All three hold for a solid, whose smooth moments fall on
its lowest modes of vibration. In a lattice ball of 924 masses joined by
springs, $85\%$ of the tremor of the quadrupole along a lattice axis lies at one frequency and $99\%$
below twice it; a shell of the same mass and radius, whose thickness is a third of its
radius, trembles $1.22$ times as much, the ratio of their second moments, with
its strongest mode more than twice as low (Fig.~\ref{fig:tremor}). A steel ball ten
centimetres in radius rings in its lowest spheroidal quadrupole mode, at an estimated $15\,\mathrm{kHz}$,
with $4\times10^8$ quanta in it at room temperature, and its tremor makes a
tide of $3\times10^{-25}\,\mathrm{s^{-2}}$ a metre away, where $\omega r/c =
3\times10^{-4}$. That mode emits one graviton in a time of order $10^{18}$ years. The
camera detects the ball's ringing without receiving any of its radiation: the graviton
counts that limit the thermal glow (Section~\ref{sec:thermal}) say nothing
about the near field. The cost is distance. A quadrupole's tide falls as
$r^{-5}$, so when the tremor is far below the noise, the information gathered
about it grows only as the observing time over $r^{20}$: from $20\,\mathrm{cm}$
to a metre costs $10^{14}$ times as long.

\paragraph{What an applied tide reveals.} A tide applied from outside reads the same
numbers at any temperature. By the fluctuation--dissipation theorem
\cite{CallenWelton1951} the tremor is the dissipative part of the body's
response, and Eq.~\eqref{eq:thermal-moment} becomes the energy-weighted sum rule
familiar from nuclear physics \cite{LippariniStringari1989}:
\begin{equation}\label{eq:sum-rule}
\frac{2}{\pi}\int_0^\infty\omega\,\mathrm{Im}\,\chi_h(\omega)\,\dd\omega
= \int\rho\,|\nabla h|^2\,\dd V ,
\end{equation}
where $\chi_h$ is the response of $Q_h$ to a tide whose potential is $-F h$.
The friction and the stiffness of the body spread the response over frequency
but cannot change its total. The static part of the response is the body's
tidal Love number \cite{Love1909}: a ball of rigidity $\mu$, density $\rho$ and
surface gravity $g$ acquires a trace-free second moment $\int\rho\,(x_ix_j - \tfrac13r^2\delta_{ij})\,\dd V$ of $-\tfrac13 k_2R^5/G$ times the applied
tide, with $k_2 = \tfrac32/(1 + 19\mu/2\rho g R)$ for a uniform incompressible ball; for the
steel ball, $k_2 = 4\times10^{-16}$. The same compliance sets the static
jitter, $\langle\delta Q_h^2\rangle = k_BT\,\chi_h(0)$. Quantum mechanics
bounds the jitter between the classical value and that of a single mode at the
root-mean-square frequency, $\sqrt{A/\chi_h(0)}$ with $A$ the sum of
Eq.~\eqref{eq:sum-rule} (Appendix~\ref{app:benchmarks}).

\paragraph{A model-independent thermometer.} The ratio of tremor to response
is the temperature, but only if the push couples to the same quantity that the
pixel reads \cite{Levin1998}. Surround the pixel with a thin spherical shell
of radius $a$ and shift mass around it, changing its surface density by
$\delta\sigma = -15f\,\hat n\cdot D\cdot\hat n/4\pi a^4$, for a fixed
trace-free tensor $D$ and an amplitude $f$. Its interaction with any matter
outside the shell is exactly $-f\,D\!:\!\tE$, with $\tE$ the field of that
matter at the pixel and $D\!:\!\tE = D_{ij}\tE_{ij}$, so it pushes
on precisely the combination $y = D\!:\!\tE$ that the pixel reads. Then
\begin{equation}\label{eq:thermometer}
T = \frac{\omega\,S_{yy}(\omega)}{2k_B\,\mathrm{Im}\,\chi_{yy}(\omega)} ,
\end{equation}
where $S_{yy}$ is the spectrum of the reading and $\chi_{yy}$ its response to
$f$, and every unknown about the body, its modes, their shapes and how each
shows at the pixel, cancels. The shell's own field at the pixel,
$6Gf D/a^5$, is in phase with $f$ and adds nothing to $\mathrm{Im}\,\chi_{yy}$.
A body not in equilibrium reads as an average of its temperatures, weighted by
where it dissipates.

\begin{figure}
\centering
\includegraphics[width=\columnwidth]{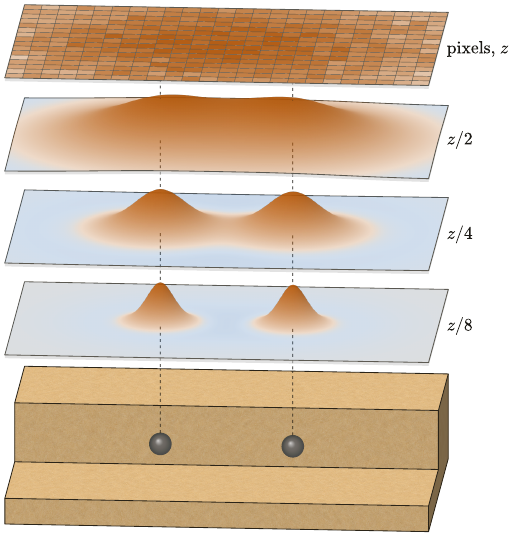}
\caption{The near-field blur, height by height. Two equal masses a distance
$z/2$ apart lie at depth $z$ below a flat array of pixels, the geometry of
Fig.~\ref{fig:nearfield}. The three sheets, at heights $z/8$, $z/4$ and $z/2$
above the masses, carry the field $-\tE_{zz}$ that an array there would
record, as relief and as colour: orange where it is positive, a stretch, and
blue where it is negative, a squeeze. The two peaks merge into one at a height
of $0.64\,z$, and the pixels at $z$ record a single bump, drawn here with noise
of a tenth of its peak. Each sheet has its own scale; the spacing of the
sheets and the masses' depth and size are not to scale, and the ground is a
picture made with an image model.}\label{fig:blur}
\end{figure}

\paragraph{How sharp.} The space between scene and camera is empty, so the
potential there obeys Laplace's equation. Consider a pattern in the scene that
repeats across the line of sight with wavenumber $k$, at depth $z$ from the
sensor. Laplace's equation forces it to fade with height as
\begin{equation}\label{eq:evanescent}
\Phi \propto \cos(kx)\,e^{-kz} :
\end{equation}
fine detail dies away before it reaches the camera, and coarse detail
survives (Fig.~\ref{fig:blur}). To reconstruct the scene the camera must multiply each pattern by
$e^{kz}$, and its noise with it. If the largest features are recorded with
signal-to-noise ratio $\SNR$, patterns with $e^{kz} > \SNR$ are lost in the
noise, and detail finer than about $\pi z/\ln\SNR$ cannot be recovered.

\begin{figure*}
\centering
\includegraphics[width=\textwidth]{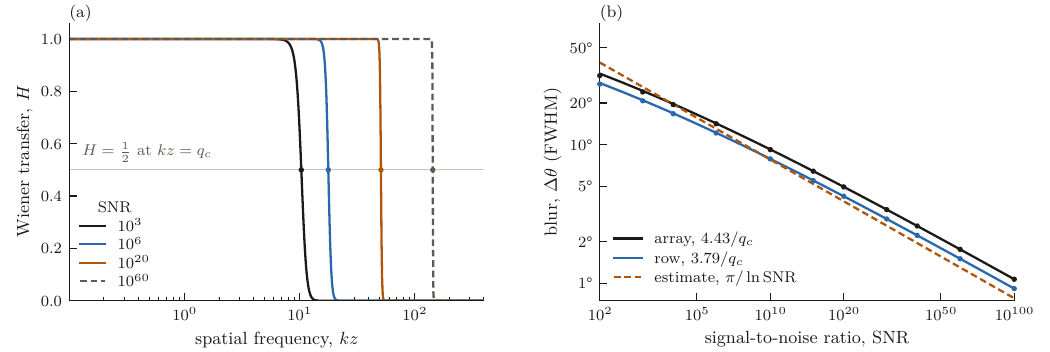}
\caption{The exact near-field resolution law. (a) The Wiener filter $H$ of
Eq.~\eqref{eq:wiener} against spatial frequency, for four signal-to-noise
ratios: patterns coarser than $kz = q_c$ are kept almost whole, finer ones are
lost. Dots mark $H = \tfrac12$ at $q_c$, Eq.~\eqref{eq:cutoff}. Raising the
sensitivity from $10^{6}$ to $10^{60}$ moves the cut-off only from 18 to 144.
(b) The resulting blur, the full width at half maximum of the image of a
point, for a flat array ($4.43/q_c$) and a single row ($3.79/q_c$), with
values computed directly (dots) and the first
estimate $\pi/\ln\SNR$ (dashed).}\label{fig:resolution-law}
\end{figure*}

The estimate can be made exact. Let a flat array at distance $z$ from a sheet
of sources with surface density $\sigma$ record the tidal field along its
normal with white noise of spectral density $N_0$. With $\Phi = -GM/r$ the
normal component above a mass is negative, a stretch, so we record
$d = -\tE_{zz}$. In Fourier space across the array the data are
\begin{equation}\label{eq:array-data}
\tilde d(\mathbf k) = 2\pi G\,k\,e^{-kz}\,\tilde\sigma(\mathbf k) + \tilde n(\mathbf k),
\end{equation}
and the factor $k$ says that a uniform sheet is invisible: its pull is the
same at every pixel and at every height, so it has no tidal field at all.
Define the signal-to-noise ratio as the peak field of a
point mass $m$, $2Gm/z^3$, over the noise of the field averaged across a patch
of side $z$, $\sqrt{N_0}/z$, so that $\SNR = 2Gm/(z^2\sqrt{N_0})$. Each Fourier
component of a point mass then stands above its own noise by
$s = \pi\,\SNR\,kz\,e^{-kz}$, and the best linear reconstruction (the Wiener
filter, with a sheet of independent point masses $m$ as its prior, one per area
$z^2$, whose spectrum is $S_\sigma = m^2/z^2$) keeps it with weight
\begin{equation}\label{eq:wiener}
H(k) = \frac{s^2}{1 + s^2}.
\end{equation}
$H$ vanishes for a uniform scene, $k \to 0$, and is close to one from
$kz \approx 1/\pi\SNR$ to a little below $kz = q_c$, where it falls through
one half:
\begin{equation}\label{eq:cutoff}
\begin{gathered}
q_c\,e^{-q_c} = \frac{1}{\pi\,\SNR},\\
q_c \approx \ln(\pi\,\SNR) + \ln\ln(\pi\,\SNR)
\end{gathered}
\end{equation}
(10.1 against the exact 10.4 at $\SNR = 10^3$).
The image of a point is therefore close to the diffraction pattern of a round
pupil of radius $q_c/z$, $2J_1(x)/x$ with $x = q_c r/z$. The full width at half
maximum of this image, an amplitude and not its square, as an angle seen from
the array, is
\begin{equation}\label{eq:resolution}
\Delta\theta = \frac{4.43}{q_c}
\end{equation}
to within four per cent for every $\SNR \ge 100$ (for a single row of
sensors over a two-dimensional scene, $3.79/q_c$; the scene is then made of
line masses perpendicular to the row, and the potential obeys Laplace's
equation in two dimensions). Table~\ref{tab:resolution}
gives values computed without approximation, and
Fig.~\ref{fig:resolution-law} shows the law.

\begin{table}
\centering
\begin{tabular}{rrrrrr}
$\SNR$ & $q_c$ & Array & Row & Two points & $\pi/\ln\SNR$ \\ \hline
$10^{3}$ & 10.4 & $24.0^\circ$ & $20.7^\circ$ & $24.5^\circ$ & $26.1^\circ$ \\
$10^{6}$ & 17.8 & $14.1^\circ$ & $12.1^\circ$ & $14.6^\circ$ & $13.0^\circ$ \\
$10^{10}$ & 27.5 & $9.2^\circ$ & $7.9^\circ$ & $9.5^\circ$ & $7.8^\circ$ \\
$10^{20}$ & 51.1 & $5.0^\circ$ & $4.2^\circ$ & $5.1^\circ$ & $3.9^\circ$ \\
$10^{30}$ & 74.5 & $3.4^\circ$ & $2.9^\circ$ & $3.5^\circ$ & $2.6^\circ$ \\
$10^{60}$ & 144.3 & $1.8^\circ$ & $1.5^\circ$ & $1.8^\circ$ & $1.3^\circ$ \\
\end{tabular}
\caption{Blur of the near-field image. ``Array'': full width at half maximum
of the reconstructed image of a point, for a flat array, Eq.~\eqref{eq:resolution}.
``Row'': the same for a single row of sensors over a two-dimensional scene.
``Two points'': the smallest separation at which two equal point masses show
a dip between them in the array's image (Sparrow's criterion); as for
the Airy amplitude, this slightly exceeds the full width. The last
column is the first estimate.}\label{tab:resolution}
\end{table}

\begin{figure}
\centering
\includegraphics[width=\columnwidth]{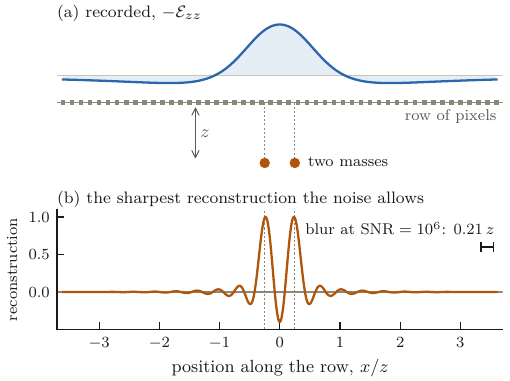}
\caption{The near-field blur, for a row of pixels over a
two-dimensional scene: two line masses a distance $z/2$ apart at depth $z$, recorded
with signal-to-noise ratio $10^6$. (a) The geometry, to scale, and what the
pixels record: $-\tE_{zz}$ along the row, a single smooth bump. (b) The best linear
reconstruction of the masses that the noise allows, the Wiener filter of
Eq.~\eqref{eq:wiener}; its ripples
are the price of discarding the detail that noise has swamped. The bar is the
blur, $0.21\,z$.}\label{fig:nearfield}
\end{figure}

For an array at least as wide as the scene is deep, the angular blur does
not depend on distance or on the size of the array, only, through $q_c$, on the
logarithm of its sensitivity. A signal-to-noise ratio of a thousand gives
$24^\circ$; a million, $14^\circ$; $10^{30}$, still $3.4^\circ$. To match the
sharpness of the human eye, one arcminute, would take a signal-to-noise ratio
near $10^{6600}$. The first estimate $\pi/\ln\SNR$ is of the right size
everywhere, but it runs sharp at high sensitivity, because the image of a point
is wider than $\pi/q_c$. Figure~\ref{fig:nearfield} shows the reconstruction of
two masses. The same logarithmic limit is long familiar wherever
fields that obey Laplace's equation are continued back toward their sources: in
geophysics, as the downward continuation of gravity and magnetic surveys
\cite{Clarke1969,Parker1973}, and in near-field acoustic holography
\cite{MaynardWilliamsLee1985}.

\paragraph{A flown gradiometer.} The law can be read off an instrument that
exists. The satellite GOCE carried a gradiometer around the Earth for four
years, three of them at a height of $z = 254\,\mathrm{km}$, reading the tide with a noise of between
$0.01$ and $0.02\,\mathrm{E\,Hz^{-1/2}}$ \cite{RummelYiStummer2011}. Its final
map of the Earth's field runs out of signal between spherical harmonic degrees
$\ell = 280$ and $300$ \cite{BrockmannSchubertSchuh2021,Kvas2021}, where the
pattern on the ground has wavenumber $k = \ell/R$, so that $kz$ is between $11$
and $12$. Equation~\eqref{eq:cutoff} reads that cut-off as a signal-to-noise
ratio of two to four thousand, and Eq.~\eqref{eq:resolution} gives the blur:
$21^\circ$ to $23^\circ$, a hundred kilometres on the ground seen from two and
a half times as high, which is about what the mission was designed to resolve.
Four years of the most sensitive gradiometer yet flown correspond to the first
row of Table~\ref{tab:resolution}.

\paragraph{Other gravitational sensors.} Nothing here depends on reading
curvature. Pixels linked into one array could compare clocks, reading the
potential itself, or accelerometers, reading its gradient. Over a sheet, with
$q = kz$, their kernels go as $q^{-1}e^{-q}$ and $e^{-q}$, where the tidal camera's goes as
$q\,e^{-q}$, and Eq.~\eqref{eq:cutoff} becomes $q^p e^{-q} = 1/\pi\SNR$ with
$p = -1$, $0$ and $1$. At $\SNR = 10^3$ the cut-offs are $6.2$, $8.1$ and
$10.4$; at $10^{20}$, $43.4$, $47.2$ and $51.1$. They differ by about the
logarithm of $q_c$, and the definition of $\SNR$ shifts each by a similar
amount. The blur belongs to Laplace's equation, which every static
gravitational field obeys in empty space, not to the detector.

\paragraph{A small camera.} A camera much smaller than its distance from
the scene does worse. Inside a camera of width $D$, the part of the field that
varies over the sky with angular degree $\ell$ changes across the camera by a
factor $(D/2r)^{\ell-2}$ relative to the quadrupole, for a source at distance
$r$. Detail of degree $\ell$ therefore needs $\SNR \gtrsim (2r/D)^{\ell-2}$, and
\begin{equation}\label{eq:handheld}
\ell_{\max} \approx 2 + \frac{\ln\SNR}{\ln(2r/D)}, \qquad
\Delta\theta \approx \frac{\pi}{\ell_{\max}} .
\end{equation}
A camera ten centimetres across, looking at a lorry fifteen metres away with
$\SNR = 10^6$, sees detail of about $40^\circ$, not $14^\circ$. A single pixel,
$D \to 0$, sees the quadrupole alone. Widening the camera helps logarithmically
until it is about as wide as the scene is deep; beyond that,
Eq.~\eqref{eq:resolution} applies.

\paragraph{The precision of a simple scene.} The blur limits what
can be drawn of an arbitrary scene, not how precisely a simple one can be
measured. If the scene is known to hold a single point mass at depth $z$, an
infinite plane recording $\tE_{zz}$ with the noise above determines its
position to within $\sqrt{2/5}\,z/\mathcal{R}$ across and $z/\mathcal{R}$ in
depth, and its mass to within $\sqrt5/\mathcal{R}$ of itself, where
$\mathcal{R} = (\sqrt{3\pi}/4)\,\SNR$ is the signal-to-noise ratio of the whole
field pattern (the Cram\'er--Rao bounds with position and mass estimated
jointly). At one metre and $\SNR = 10^3$ the mass is placed to within a
millimetre, while its image is $24^\circ$ wide. Two equal masses, by contrast,
can be told from one only when they are farther apart than about
$z/\sqrt{\mathcal{R}}$, because the difference they make grows as the square
of their separation.

\begin{figure*}
\centering
\includegraphics[width=\textwidth]{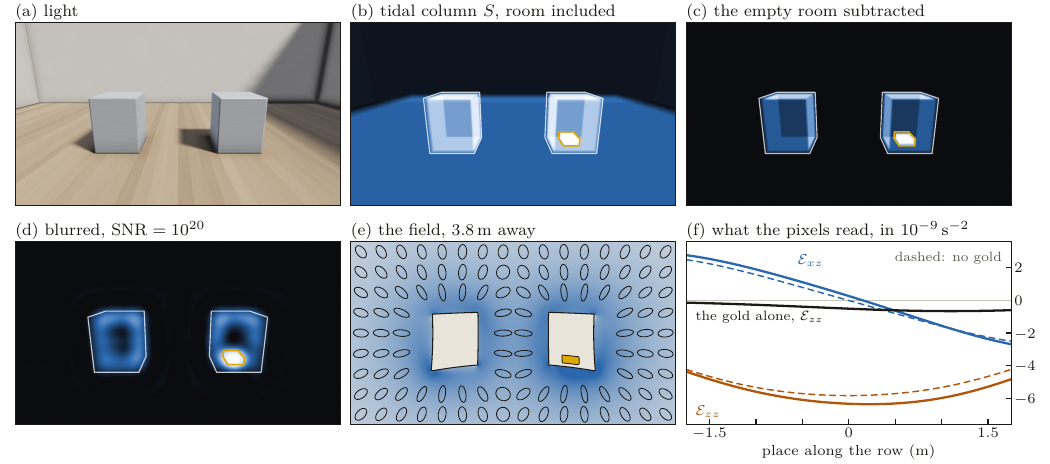}
\caption{The locked safe, computed. Two identical steel safes
$3.5\,\mathrm{m}$ away; the right-hand one holds $324\,\mathrm{kg}$ of gold.
(a) Ordinary light, from the same camera. (b) The tidal column $S(\hat n)$ of
Eq.~\eqref{eq:tidal-column}, exact, with the floor and walls of the room
included; white lines mark the outlines that light shows, and the yellow line
the gold, which it does not. (c) The same with
the empty room, which is known, subtracted. (d) Panel (c) blurred by the point
spread of the Wiener reconstruction at a signal-to-noise ratio of $10^{20}$,
Eq.~\eqref{eq:resolution}: the gold still stands out through the steel.
Blurring $S$ in this way treats the scene as if it lay at a single depth; it
shows what an array as wide as the scene is deep could resolve, not a
reconstruction from simulated data (\emph{A worked case}, in the text).
Panels (b)--(d) share one scale. (e) The tidal field of the two safes on a
sphere of radius $3.8\,\mathrm{m}$ about the camera, which passes through the middle of
each, seen from the same camera, drawn as in Fig.~\ref{fig:tidal-field}: rings
of free particles across the line of sight as the field distorts them
(exaggerated, the strength compressed), over a map of the component along the
line of sight, blue for squeeze. Where the sphere cuts
the safes it is drawn cream, and where it cuts the gold, yellow. (f) What the pixels read: two components of the tensor along a
row of pixels $3.5\,\mathrm{m}$ long at the camera, with the gold (solid) and
without it (dashed), and the gold's own part (black), at most
$6.5\times10^{-10}\,\mathrm{s^{-2}}$. These curves, with noise, are all that an
image of the scene is computed from.}\label{fig:locked-safe}
\end{figure*}

\paragraph{A worked case.} The locked safe (Fig.~\ref{fig:locked-safe}) shows
both sides of this. Panels (e) and (f) of that figure show the field of the two
safes and what a row of pixels at the camera records of it, before any
image is computed: readings of a few times $10^{-9}\,\mathrm{s^{-2}}$, of which
the gold is a tenth. The empty room and the two safes are known and subtracted;
what remains is a bar of gold of $324\,\mathrm{kg}$, in one safe or the other,
$3.5\,\mathrm{m}$ in front of the camera. A square array a metre across, of
$11\times11$ pixels, reads the five components of $\tE$ with white noise set by
the $\SNR$ above for this mass at this depth. Asked only which safe holds the
gold, the data answer quickly: the two possibilities give readings $1.8$
standard deviations apart at $\SNR = 10$, so the camera is wrong $18\%$ of the
time, and $\SNR = 34$ makes it wrong once in a thousand. Some questions it
cannot answer at any sensitivity: a sphere of gold and a point of the same mass
give identical readings, as Newton showed. Others need more than it has: the
bar's shape departs from a point's by only $0.6$ standard deviations at
$\SNR = 10^3$. Asked instead for an image that assumes little beyond mass lying
in the plane of the safes, the
same data weigh the contents of a safe only to within $\pm 730\,\mathrm{kg}$ at
$\SNR = 10^3$: the image cannot say where the gold is. The array is a small
camera in the sense of Eq.~\eqref{eq:handheld}, whose blur of about $32^\circ$,
two metres at that distance, is as wide as the gap between the safes, and most of the uncertainty lies in
fine patterns of mass that the data do not reach. Appendix~\ref{app:benchmarks} gives the details, and
the effect of tilting the array, which matters only through where its pixels
are.

\paragraph{The positivity of mass.} One fact is missing from that image: mass is
never negative. A Gaussian image allows a cell to hold plus five hundred
kilograms of gold with minus five hundred spread round it, and the near field
cannot see the difference; that is where its large errors hide. Requiring every
cell's mass to be positive, and assuming nothing else, the same data at
$\SNR = 10^3$ put $315 \pm 20\,\mathrm{kg}$ in the right-hand safe (the mean
and spread over noise) and almost nothing in the left; at $\SNR = 10^4$,
$328 \pm 1\,\mathrm{kg}$, the
small excess being the cost of modelling a bar as a grid of points. This is the
mathematics of super-resolution of positive sources
\cite{MorgenshternCandes2016}, and of sparse ones \cite{Donoho1992}: a scene made of a few compact
masses is resolved down to separations that shrink as a power of the
sensitivity, as for the two masses above, not as its
logarithm. The logarithmic law of Eq.~\eqref{eq:resolution} is the limit for a
scene crowded with mass; for an empty room holding a few objects, which is most
of the scenes of this paper, positivity is the camera's most powerful prior,
and it is one that the electrostatic analogue, whose charges have two signs,
does not have.

\begin{figure}
\centering
\includegraphics[width=\columnwidth]{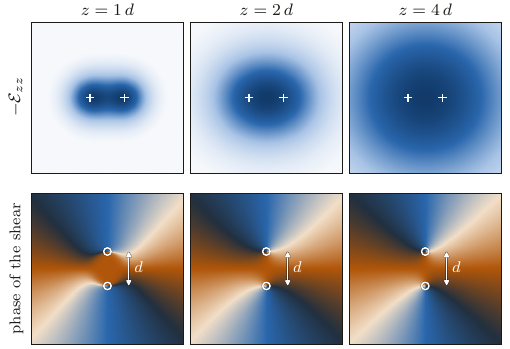}
\caption{The zeros of the shear above two buried masses. Two equal masses $d$ apart (crosses) lie at
depth $z$ below the plane of a camera; each panel spans $4.4\,d$ of that plane.
Top: the ordinary near-field picture, $-\tE_{zz}$, in which the two merge as $z$
grows. Bottom: the phase of the shear in the plane,
$(\tE_{xx} - \tE_{yy}) + 2i\,\tE_{xy}$, which turns once around each of two
zeros (circles). The zeros lie on the perpendicular bisector of the pair,
exactly $d$ apart at every depth, and the only zeros
at every depth greater than $\tfrac{\sqrt3}{2}d$.}\label{fig:buried-ruler}
\end{figure}

\paragraph{The zeros of the shear.} One exact feature survives the blur. Above
two equal masses $d$ apart, buried at any depth $z$ greater than
$\tfrac{\sqrt3}{2}d$, the shear of the tidal field in the plane of the array,
$(\tE_{xx} - \tE_{yy}) + 2i\,\tE_{xy}$, vanishes at exactly two points, on the
perpendicular bisector of the pair and exactly $d$ apart, whatever the depth: with the masses at
$x = \pm d/2$, on the bisector $x = 0$ the term $\tE_{xy}$ vanishes by symmetry
and $\tE_{xx} - \tE_{yy}$ is proportional to $y^2 - d^2/4$. Shallower than
$\tfrac{\sqrt3}{2}d$, four more zeros appear off the bisector. The separation of the two zeros gives $d$ directly, with no
reconstruction (Fig.~\ref{fig:buried-ruler}). Noise places each to within about $z^2/2\mathcal{R}d$, so they
separate two masses once $d$ exceeds about $z/\sqrt{2\mathcal{R}}$: the scale of
\emph{The precision of a simple scene}, above, now reached by inspection. For unequal masses the zeros
move with depth, and their separation gives $d$ only approximately. The rule
for any thin layer of matter, seen from a height $z$ much greater than its
width $R$, is that the two zeros stand at
\begin{equation}\label{eq:shear-zeros}
\begin{gathered}
w = w_{\mathrm{cm}} \pm i\sqrt{Q_c/M},\\
Q_c = \int\sigma\,(w' - w_{\mathrm{cm}})^2\,\dd^2w' ,
\end{gathered}
\end{equation}
where $w = x + iy$ is a place on the camera's plane, $\sigma$ the surface
density of the layer, $M$ its mass and $w_{\mathrm{cm}}$ its centre of mass.
The zeros thus give the centre and the complex quadrupole of the layer at their
true scale, with an error of order $(R/z)^2$. For two equal masses the rule is exact, and its
quadratic is the one that places the secondary caustics of a double lens
\cite{Bozza2000}; the zeros of a shear, as defects about which its axes make
half a turn, are known from maps of gravitational lensing
\cite{VitelliJainKamien2009}.

\paragraph{Limits on sensitivity.} The premise of arbitrary sensitivity
eventually meets the rest of physics. A camera that fits within the distance $z$ to the scene, without
becoming a black hole, has a mass below $zc^2/2G$, so its energy of interaction
with a source of mass $M_s$ is below about $M_s c^2$. If quantum mechanics then
limits how quickly the camera's state can become distinguishable to a rate set
by that energy, as it does for a fixed coupling and a single measurement
task, over a time $\tau$ we would have $\SNR \lesssim M_s c^2\tau/\hbar$, with
$G$ and $z$ cancelling. For a person watched for the age of the universe this
is about $10^{70}$, a blur of $1.5^\circ$. On this estimate no near-field camera
could draw a face.
The estimate is generous: a camera of mass $zc^2/2G$ three
metres away would pull on the person with $10^{15}$ times the Earth's gravity.
Asking it to pull no harder than the Earth does lowers its mass, and the
ceiling, by fifteen orders of magnitude, to about $10^{55}$, and widens the
blur only from $1.5^\circ$ to $1.9^\circ$.

Quantum mechanics sets a sharper limit when the scene is itself quantum. Hold a
mass $m$ behind a wall in a superposition of two places a distance $d$ apart.
The centre of mass of an isolated system cannot move, so the two branches
differ in their quadrupole, by about $md^2$ when the body that recoils is centred on the mass, and a camera that read it before
light from the place where the superposition is undone could arrive would learn
which way the mass went faster than causality allows. The resolution of
exactly this thought experiment \cite{Belenchia2018,DanielsonSatishchandranWald2022}
is that the vacuum fluctuations of the field forbid localizing any probe to
better than about a Planck length, which limits what a camera can learn in a
given time, and that whenever it could learn enough, undoing the superposition
radiates gravitons that carry the information away. A perfect camera is
therefore a perfect source of decoherence: its picture of a quantum object
through a wall ends the object's superposition.

\paragraph{The information in a near-field image.} The resolution law says how fine the
detail of a near-field image can be. A different question, the one Shannon
asked of a noisy channel \cite{Shannon1948}, is how much the image can say:
how many bits the data carry about the scene. Equation~\eqref{eq:array-data}
answers it with no further assumption. Each Fourier component of the scene
reaches the array as a signal in additive Gaussian noise, standing above it by
the ratio $s$ of Eq.~\eqref{eq:wiener}, and components with different
$\mathbf k$ are independent. A real signal in Gaussian noise with power ratio
$s^2$ carries at most $\tfrac12\log_2(1+s^2)$ bits, a bound reached when the
signal is itself Gaussian, and a scene of area $A$ has $A\,\dd^2k/(2\pi)^2$
real components in each $\dd^2k$. Per area $z^2$ of the scene the data
therefore hold
\begin{equation}\label{eq:capacity-integral}
C = \frac{1}{4\pi}\int_0^\infty q\,\log_2\!\left(1 + \pi^2\SNR^2 q^2 e^{-2q}\right)\dd q
\end{equation}
bits about any scene with the spectrum of the prior of Eq.~\eqref{eq:wiener},
and a scene made of point masses carries somewhat less. Where $s > 1$, which
is for $q$ between about $1/\pi\SNR$ and $q_c$, the logarithm is close to
$2\log_2 s$; elsewhere it is small. Integrating $2q\log_2 s$ over that range,
with $\ln(\pi\SNR) = q_c - \ln q_c$ from Eq.~\eqref{eq:cutoff}, gives
\begin{equation}\label{eq:capacity}
C \approx \frac{q_c^3/3 - q_c^2/2}{4\pi\ln 2}
\end{equation}
to within three per cent for $\SNR \ge 10^3$ and half a per cent beyond
$10^{10}$.

\begin{figure}
\centering
\includegraphics[width=\columnwidth]{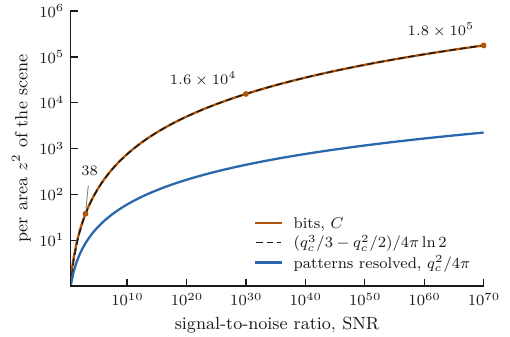}
\caption{The information in a near-field picture, per area $z^2$ of the scene,
against the signal-to-noise ratio. Orange: the bits the data carry about the
scene, Eq.~\eqref{eq:capacity-integral}. Dashed: the closed form of Eq.~\eqref{eq:capacity}, which lies
on it. Blue: the number of independent patterns resolved, $q_c^2/4\pi$. Raising
the sensitivity by sixty-seven orders of magnitude, from $10^3$ to $10^{70}$,
raises the information only from 38 bits to $1.8\times10^5$, about 22
kilobytes.}\label{fig:capacity}
\end{figure}

The two terms have a plain reading. The patterns that survive the noise are
the components with $q < q_c$, and there are $q_c^2/4\pi$ of them per area
$z^2$; the rest of Eq.~\eqref{eq:capacity} is the number of bits each carries
on average, $(q_c/3 - \tfrac12)/\ln 2$, the mean of $\log_2 s$ over them.
Greater sensitivity gives both more patterns and more bits in each, so with
$q_c \approx \ln\SNR$ the information grows, eventually, as
$(\ln\SNR)^3/12\pi\ln 2$. At
$\SNR = 10^3$ a near-field picture holds 38 bits per area $z^2$, about nine
patterns of four bits each. At $10^6$ it holds 200 bits; at $10^{30}$,
$1.6\times10^4$. At the ceiling of \emph{Limits on sensitivity}, a person
watched for the age of the universe, it holds $1.8\times10^5$ bits, some 22
kilobytes, spread over 2200 patterns of 80 bits each: about the size of a
thumbnail photograph, after sixty-seven orders of magnitude more sensitivity
(Fig.~\ref{fig:capacity}). This is also why a blurred image and a precise
measurement are compatible. The data hold few bits, and a scene known to be
simple spends them all on a few numbers.

The camera's other channels scale differently. A wave camera of width $D$ at wavelength
$\lambda$ resolves about $(D/\lambda)^2$ directions in each steradian, and each
carries about $\log_2\SNR$ bits: the aperture fixes the number of patterns, and
sensitivity adds bits only in proportion to its logarithm. In the near field
there is no aperture to fix the number of patterns; sensitivity sets it
through $e^{-kz}$, and that is why the power is three rather than one. The
cube of the logarithm is the law of Kolmogorov and Tikhomirov for the number of
bits that fix an analytic function to a given accuracy
\cite{KolmogorovTikhomirov1959}. A single
pixel, at the other extreme, is limited by geometry rather than noise: from a
sky of many overlapping sources it learns twenty-five numbers of its
brightness, sixty-eight with polarization, however sensitive it is
(Section~\ref{sec:one-pixel}). And the thermal glow, recorded by
counting gravitons, is limited by their number: $N$ gravitons over $M$
resolution cells carry at most about $N\log_2 M$ bits. A camera a metre square
looking down at the Earth for a year counts at most about 450 of them in the model
of Section~\ref{sec:first-image}, so its picture of the planet's interior holds
less than a kilobyte at any reasonable resolution.

\begin{figure}
\centering
\includegraphics[width=\columnwidth]{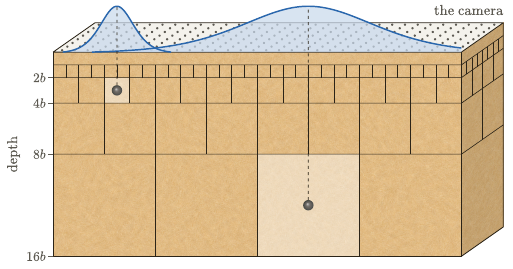}
\caption{The geometry of the near field. A block of ground cut open beneath a
flat camera whose pixels are $b$ apart. Its face is divided into cells of one
size in the line element $(\dd x^2 + \dd y^2 + \dd z^2)/z^2$: squares as wide
as their tops are deep. Two equal masses lie at the middles of two cells (the
paler squares), at the depths $3b$ and $12b$. Blue: what the front row of
pixels records of each, $-\tE_{zz}$, drawn to its own greatest value and
between the places where it changes sign, or to the camera's edge. Each pattern is as wide, at half its
height, as its mass is deep, so that a change of depth is a change of scale
across the camera, and the cells of every level hold the same number of
resolved patterns. The stone is a picture made with an image model.}\label{fig:near-field-geometry}
\end{figure}

\paragraph{The geometry of the near field.} The blur law and the precision of
a simple scene share one geometry. With $z$ the depth below a flat camera and
$u = z^{1/2}\Phi$, Laplace's equation for the potential is
\begin{equation}\label{eq:hyperbolic}
\bigl(\nabla_H^2 + \tfrac34\bigr)\,u = 0 ,
\end{equation}
where $\nabla_H^2$ is the Laplacian of the line element
$(\dd x^2 + \dd y^2 + \dd z^2)/z^2$. This is hyperbolic space, and the camera
lies on its boundary at infinity; the substitution is the first step of a
known method for Calder\'on's problem \cite{Isozaki2004}. In that space a
change of scale across the camera is a displacement in depth, which is why
the blur is a fixed angle and why the number of patterns resolved is counted
per area $z^2$ (Fig.~\ref{fig:near-field-geometry}). The precision with which a source can be placed is a metric
on the scene, and it is of the same kind. Take sensors on a sphere of radius
$R$ and a mass at radius $r$ inside it, its amount unknown. For sensors that
read the pull, the squared distance between neighbouring places, per unit
squared signal-to-noise ratio of the mass, is
$[2\,\dd r^2 + (2 + r^2/R^2)\,r^2\dd\Omega^2]\,R^2/(R^2 - r^2)^2$; for
tidal sensors it tends, as the mass nears the sensors, to
$(4\,\dd r^2 + 10\,r^2\dd\Omega^2)\,R^2/(R^2 - r^2)^2$. Near the sensors each is the metric of
hyperbolic space in Poincar\'e's ball,
$R^2(\dd r^2 + r^2\dd\Omega^2)/(R^2 - r^2)^2$, with unequal scales in depth
and across; for tidal sensors their ratio is the $5/2$ of the variances of a
point beneath a flat array (\emph{The precision of a simple scene}, above). The
harmonic measure of the sphere, taken as a family of probabilities, has a
metric of the same kind; the Poisson
kernel of hyperbolic space, which coincides with it only in two
dimensions, has the hyperbolic metric exactly \cite{ItohShishido2008}.

The logarithmic limit is the central result for the whole subject. The near field
is where everyday things are visible, and it can never be sharp. Sharp images
need waves.

 \section{Waves from moving bodies}\label{sec:waves}

In the wave zone, $r \gg \lambda/2\pi$, a source of mass quadrupole moment
$I_{ij}(t)$ produces the strain
\begin{equation}\label{eq:quadrupole}
h_{ij}^{\TT}(t, r) = \frac{2G}{c^{4} r}\,
\ddot I_{ij}^{\TT}\!\left(t - \frac{r}{c}\right),
\end{equation}
and radiates the power $P = (G/5c^{5})\,\langle \dddot I_{ij}\,\dddot I_{ij}
\rangle$, with the trace of $I_{ij}$ removed. For two masses $m$ a distance $d$ apart, turning about their centre
at angular velocity $\Omega$,
\begin{equation}\label{eq:dumbbell}
P = \frac{8}{5}\,\frac{G m^{2} d^{4}\,\Omega^{6}}{c^{5}} .
\end{equation}
Two one-kilogram masses a metre apart, spun sixteen times a second, radiate
$4.6\times10^{-41}\,\mathrm{W}$: one graviton every fifteen years.

\paragraph{A compact body is a point.} The waves of Eq.~\eqref{eq:dumbbell} have
twice the rotation frequency, so their wavelength is $\lambda = \pi c/\Omega$,
while the masses move at $v = \Omega d/2$. Hence
\begin{equation}\label{eq:unresolved}
\frac{\lambda}{d} = \frac{\pi}{2}\,\frac{c}{v} ,
\end{equation}
and the same holds, up to a factor of order one, for any body whose parts move
at speed $v$ through distances comparable with its size. No aperture can
resolve an object much smaller than the wavelength it is seen by, so a compact,
slowly moving body is a point in its own radiation. The exceptions are sources whose motion is
small compared with their size: a large body vibrating with small amplitude,
or many small sources driven in step, can be larger than its wavelength and
show a form (Eq.~\eqref{eq:wave-zone} below).

\paragraph{A source larger than its wave.} Far from any source, of whatever
size and speed, the wave is
\begin{equation}\label{eq:wave-zone}
h_{ij}^{\TT}(\omega, r\hat n) = \frac{4G}{c^4 r}\,e^{i\omega r/c}\,
\Lambda_{ij,kl}(\hat n)\,\tilde T_{kl}\!\left(\omega, \frac{\omega\hat n}{c}\right),
\end{equation}
with $\hat n$ here pointing from the source, $\Lambda$ the transverse
trace-free projection and $\tilde T_{kl}(\omega,
\mathbf k) = \int T_{kl}\,e^{i\omega t - i\mathbf k\cdot\mathbf x}\,\dd t\,
\dd^3x$: each direction carries one Fourier component of the stress, on the
sphere $|\mathbf k| = \omega/c$. A camera at distance $r$ whose aperture $D$
spans the directions within $D/r$ of the source reads a cap of that sphere,
and so sees the source with detail $\lambda r/D$, as any aperture does. A
compact source is the point $\mathbf k \to 0$, Eq.~\eqref{eq:quadrupole}. The
simplest source larger than its wave is many compact ones driven in step,
such as the generators of a continental power grid that turn fifty times a
second: they turn together over distances greater than the
$3000\,\mathrm{km}$ wavelength of their waves, which only the small asymmetries
of their nearly round rotors send out. Its
wave is that of one rotor times the sum $\sum_s e^{-i\phi_s - i\omega\hat
n\cdot\mathbf x_s/c}$ over their positions and phases. Close together they
add their amplitudes, and $N$ rotors radiate $N^2$ times the power of one; far
apart they add their powers, $N$ times. Such a source does show its form, but
the camera must undo, for each point of the source, the delays from that
point, not those of a plane wave, because an aperture wide enough to resolve
it lies in its Fresnel zone, $D^2 \gg \lambda r$; and two sources in step are
separated only once
$D \gtrsim 1.4\,\lambda r/s$ for a separation $s$, against
about $\lambda r/s$ for sources that are not, the familiar penalty of imaging
in coherent light.

\begin{figure*}
\centering
\includegraphics[width=\textwidth]{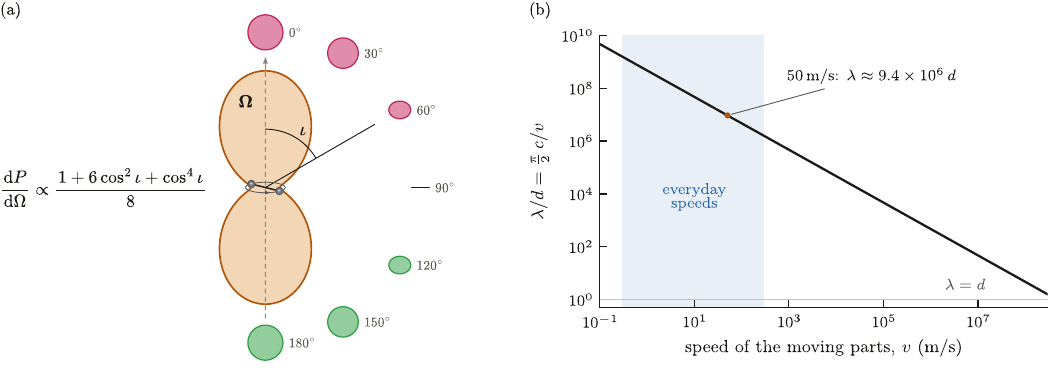}
\caption{Radiation from a spinning pair of masses. (a) The power sent in each
direction, $(1 + 6\cos^2\iota + \cos^4\iota)/8$, against the angle $\iota$ from
the spin $\boldsymbol\Omega$, drawn as a curve in a plane containing the spin:
strongest along the axis and eight times less in the plane of the orbit.
Around it, at every $30^\circ$, the polarization an observer there sees, face
on: an ellipse with semi-axes in proportion to $(1 + \cos^2\iota)/2$ and
$|\cos\iota|$, filled magenta where the pattern of stretching turns
anticlockwise as that observer sees it ($V/I > 0$) and green where it turns
clockwise, as in Fig.~\ref{fig:which-way}, the depth of colour in proportion
to $|V/I|$ (Eq.~\eqref{eq:circular}); in the plane
of the orbit the wave is linearly polarized (a line). The pair at the centre is
schematic. (b) The wavelength over the size of the source,
Eq.~\eqref{eq:unresolved}, against the speed of its moving parts: for anything
moving at everyday speeds the wavelength is millions of times the size of the
body.}\label{fig:quadrupole}
\end{figure*}

\paragraph{The polarization of an unresolved source.} The radiation is not the same in all
directions, and it is polarized (Fig.~\ref{fig:quadrupole}). Along the axis
of rotation it is strongest and circularly polarized, with the handedness of
the rotation; in the plane of rotation it carries eight times less power and is linearly
polarized.

\begin{figure}
\centering
\includegraphics[width=\columnwidth]{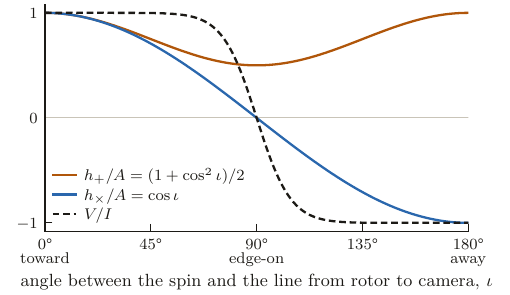}
\caption{The wave of a rotor seen from different directions: the amplitudes of
its two polarizations, Eq.~\eqref{eq:rotor-amplitudes}, and its degree of
circular polarization $V/I$, Eq.~\eqref{eq:circular}, against the angle $\iota$ between the spin and
the direction of the camera. $V/I$ is $\pm1$ along the axis and changes sign
edge-on, where the wave is linearly polarized: its sign gives the sense of
rotation, its size the tilt.}\label{fig:polarization}
\end{figure}

\begin{figure}
\centering
\includegraphics[width=\columnwidth]{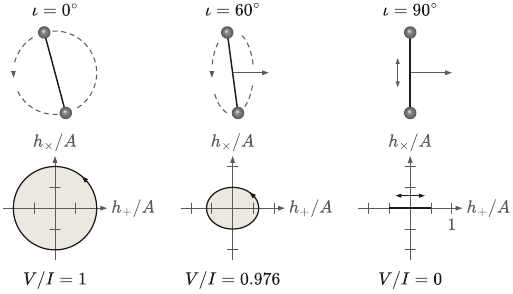}
\caption{The rotor of Fig.~\ref{fig:quadrupole} as the camera sees it at
$\iota = 0^\circ$, $60^\circ$ and $90^\circ$. Above: the rotor at one instant,
its orbit (dashed) with the sense in which it turns, and the projection of the
spin (grey arrow), along which the first axis lies. Below: the point
$(h_+(t), h_\times(t))$ through one cycle, Eq.~\eqref{eq:rotor-amplitudes}: a
circle when the spin points at the camera, an ellipse with semi-axes
$(1 + \cos^2\iota)/2$ and $\cos\iota$ at an angle, and a line edge-on. It
turns in the sense in which the rotor appears to turn, and $V/I$,
Eq.~\eqref{eq:circular}, is given under each. The size of the masses is
schematic, and the orbit is drawn as large as one unit of
$A$.}\label{fig:rotor-views}
\end{figure}

\paragraph{The sense of turning.} Let the rotor's angular velocity make the
angle $\iota$ with the direction from the rotor to the camera. At twice the rotation
frequency the two polarizations of its wave have amplitudes
\begin{equation}\label{eq:rotor-amplitudes}
\begin{gathered}
h_+ = A\,\frac{1 + \cos^2\iota}{2}, \qquad h_\times = A\cos\iota,\\
A = \frac{4G\,\Delta I\,\Omega^2}{c^4 r},
\end{gathered}
\end{equation}
a quarter of a cycle apart: $h_+(t) = h_+\cos 2\Omega u$ and
$h_\times(t) = h_\times\sin 2\Omega u$, with $u = t - r/c$. Here $\Delta I$ is
the difference between the two principal moments of inertia in the plane of
rotation ($md^2/2$ for the pair of Eq.~\eqref{eq:dumbbell}), and the axes lie
across the line of sight, the first along the projection of the spin and the
second a quarter turn from it anticlockwise as the camera sees it; on
axes turned through any angle the two amplitudes mix as a spin-two pair, while
the Stokes parameters $I$ and $V$ below, the sum and the difference of the
squared amplitudes of the parts of the wave that turn anticlockwise and
clockwise as the camera sees them, do not change. The pattern of stretching that passes over the camera
therefore turns, and the share of the signal that is circularly polarized,
the ratio of the Stokes parameters $V$ and $I$,
\begin{equation}\label{eq:circular}
\frac{V}{I} = \frac{2\,h_+ h_\times}{h_+^2 + h_\times^2},
\end{equation}
is positive when that pattern turns anticlockwise as the camera sees it, which
is the sense in which the rotor itself appears to turn. It is $+1$ when the
spin points at the camera ($\iota = 0$, the rotor turning anticlockwise as
seen), $-1$ when it points away, and zero edge-on. The camera reads the sense of rotation
from the sign of $V$ and the tilt of the axis from its size, without resolving
the rotor at all (Figs.~\ref{fig:polarization} and~\ref{fig:rotor-views}).

\paragraph{What does not radiate.} The source of the wave field is the part of
the stress that is transverse to the line of sight and has no trace. Steady
motion in a straight line radiates nothing: it is a body at rest seen by a
moving observer. Nor does
anything that keeps spherical symmetry, however violently it pulsates, or a
wheel turning steadily about its axis of symmetry, whose arrangement of mass
does not change.
And a pressure that is the same in all directions is pure trace: it is removed
exactly by the projection in Eq.~\eqref{eq:wave-zone}, a statement we have
verified numerically. The camera sees shear and lopsided motion, not pressure.

\begin{figure*}
\centering
\includegraphics[width=\textwidth]{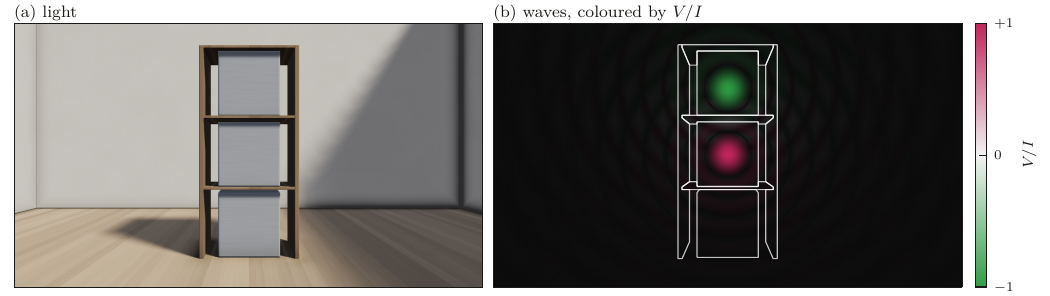}
\caption{Which way it turns, computed with the speed of light
set to $20\,\mathrm{cm\,s^{-1}}$, so that the waves are $10\,\mathrm{cm}$ long and
an array $1.5\,\mathrm{m}$ wide can resolve the boxes. Three sealed steel boxes on a shelf;
in the top and middle ones a pair of balls turns once a second, in opposite
senses, and the bottom pair is still. (a) Ordinary light, from the same
camera: the boxes are sealed and look the same. (b) The waves: each turning
pair is an Airy spot, Eq.~\eqref{eq:diffraction}, of an array focused at the
shelf's distance, and the still pair is dark;
the colour is the degree of circular polarization $V/I$ of Eq.~\eqref{eq:circular}, that of a compact rotor, magenta
where the pattern of stretching turns anticlockwise as the camera sees it and
green where it turns clockwise. At the true speed of light the waves are
$1.5\times10^{8}\,\mathrm{m}$ long and nothing is resolved; a camera in the
room, deep inside their near zone, reads the Newtonian tide, whose stretch
turns with each pair and still gives the sense of turning.}\label{fig:which-way}
\end{figure*}

Because everyday speeds are so far below that of light, these effects cannot
be shown at human scale: a pair of balls turning once a second radiates waves
$150{,}000\,\mathrm{km}$ long, and a room is deep inside their near zone.
Figure~\ref{fig:which-way} is therefore drawn with the speed of light, and of
gravity with it, set to twenty centimetres a second, so that the waves are ten
centimetres long and an array a metre and a half across shows each rotor as a
spot. The change rescales the wavelength and everything that depends on it: the
balls move at $1.4\,\mathrm{m\,s^{-1}}$, seven times faster than the slowed
light, where Eq.~\eqref{eq:dumbbell} would not hold, and each pair is
$4.4$ wavelengths across. The polarization of a compact source,
Eq.~\eqref{eq:circular}, does not depend on the speed of light, and the figure
gives each pair that polarization.

 \section{The thermal glow}\label{sec:thermal}

Sharp images need wavelengths shorter than the scene, and the only motion in
ordinary matter fast enough is thermal. At room temperature it radiates at
wavelengths of tens of micrometres, the same as thermal infrared light, so a
gravitational camera working there could be as sharp as an infrared one.

\paragraph{Absorption.} A gravitational wave crossing a medium shears it at
the rate $\tfrac{1}{2}\dot h_{ij}$. A medium of shear viscosity $\eta$ resists
with a stress $-\eta\,\dot h_{ij}$, which acts back on the wave as a source.
The wave equation becomes
\begin{equation}\label{eq:damped}
\ddot h_{ij} + \frac{16\pi G\,\eta}{c^{2}}\,\dot h_{ij} - c^{2}\nabla^{2} h_{ij} = 0 ,
\end{equation}
so the wave's energy decays at the rate $16\pi G\eta/c^{2}$, the result found
by Hawking \cite{Hawking1966}. Per unit length this is an absorption
coefficient
\begin{equation}\label{eq:alpha}
\alpha = \frac{16\pi G\,\eta}{c^{3}} .
\end{equation}
Here $\eta$ is the friction at the frequency of the wave; a viscosity measured
by stirring says little about a material's response at the $10^{13}$ cycles a
second of heat, as we discuss below. For water's everyday viscosity,
$\alpha \approx 10^{-37}\,\mathrm{m^{-1}}$: a wave would cross nearly
$10^{21}$ light-years of water before losing much of its energy.

\paragraph{Emission.} A medium that absorbs must also emit. With the Planck
radiance $B_\omega(T) = \hbar\omega^3/[4\pi^3c^2(e^{\hbar\omega/k_BT} - 1)]$,
summed over the two polarizations, Kirchhoff's law gives the power radiated per
unit volume, solid angle and frequency,
\begin{equation}\label{eq:kirchhoff}
j_\omega = \alpha(\omega)\, B_\omega(T) ,
\end{equation}
where $\alpha$ is the net absorption coefficient, absorption less stimulated
emission, and $j_\omega$ the spontaneous emission. The same expression
follows directly from the thermal fluctuations of shear stress in a viscous
fluid, with the stress correlator taken in the unsymmetrized (Wightman) order
that the fluctuation--dissipation theorem relates to $\mathrm{Re}\,\eta$. For
long wavelengths it is the known result
that a thermal plasma radiates gravitational waves in proportion to its shear
viscosity \cite{GhiglieriLaine2015}, and the same law has been applied to the
non-relativistic plasma inside the Sun, as one part of its gravitational
spectrum \cite{GarciaCelyRingwald2025}. What we add is its application to the
solids and liquids around us, whose friction at the frequencies of heat is
not that of a plasma.

\begin{figure}
\centering
\includegraphics[width=\columnwidth]{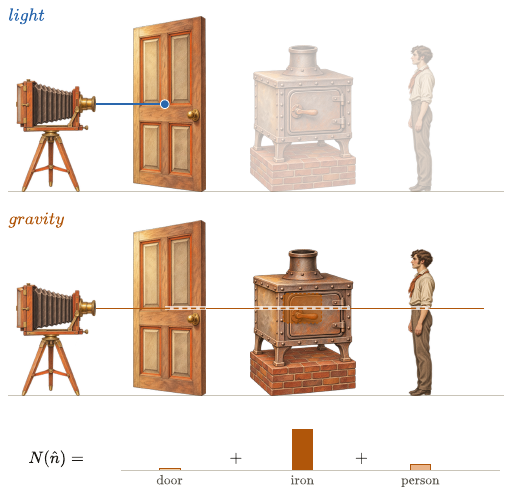}
\caption{Two ways of forming a picture. A camera's line of sight passes
through a closed door, a closed steel furnace with a hot iron block inside, and
a person. In light it ends where it meets the door's face (the dot): a pixel
reports one point. Gravitational radiation passes through everything, so the
line runs on, dashed where a body hides it, and the hot block shows through the
furnace's walls. The pixel reports the sum along the whole line,
Eq.~\eqref{eq:column} (Section~\ref{sec:first-image}): each body $k$ adds its
number emissivity $j_{N,k}$ times the length $\ell_k$ of the line inside it,
shown below for illustrative values in which the hot iron is by far the
brightest and the door, crossed only through its thickness, adds little. The
objects are illustrations made with an image model.}\label{fig:line-integral}
\end{figure}

For the image this means the following.
\begin{itemize}
\item \emph{Matter is transparent.} With $\alpha$ so small, nothing absorbs or
scatters. A pixel receives the sum of the glow of everything along its line of
sight (Fig.~\ref{fig:line-integral}), and there are no shadows. Against a
background of radiance $I_{\mathrm{bg}}$, a body of optical depth $\tau$
changes what a pixel receives by $(B_\omega - I_{\mathrm{bg}})(1 -
e^{-\tau})$, which for ordinary matter is its own glow, $\tau B_\omega$, less a
negligible dimming of what lies behind.
\item \emph{Brightness is set by temperature and high-frequency friction.} What
sets a material's glow is how strongly it resists being sheared at the
frequencies of heat, which can be very different from its everyday viscosity
(\emph{Friction at the frequencies of heat}, below).
\item \emph{The glow is faint.} A person, seventy litres of water at
$310\,\mathrm{K}$ with the friction of Table~\ref{tab:materials}, radiates about
$9\times10^{-37}\,\mathrm{W}$ this way: one graviton in $2.4\times10^{8}$ years.
\end{itemize}

\begin{figure*}
\centering
\includegraphics[width=\textwidth]{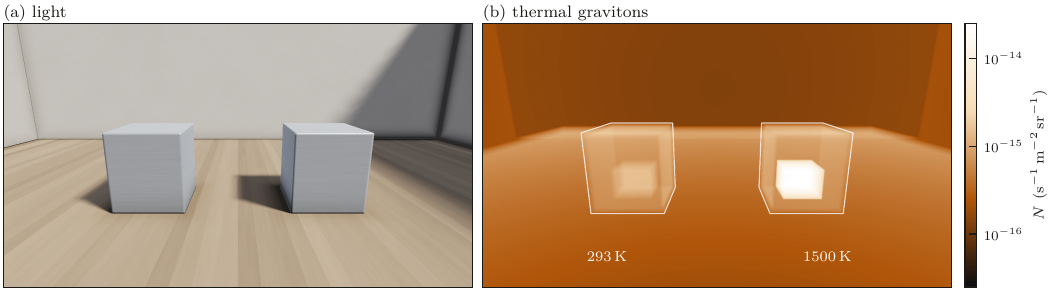}
\caption{The closed furnace, computed. Two closed steel furnaces
hold the same block of iron, one at $293\,\mathrm{K}$ and one at
$1500\,\mathrm{K}$. (a) Ordinary light: the two are identical. (b) The expected
thermal number radiance, Eq.~\eqref{eq:column}, from the same camera, on a
logarithmic scale, with the outlines that light shows. Both blocks show
through their steel, since the air about them does not glow, and the hot one is
sixteen times as bright through its middle (twenty-two without the glow of
the floor behind them). The
room itself glows faintly, brightest where a line of sight crosses the floor
at a slant. Iron and steel have the friction of iron in
Table~\ref{tab:materials}, falling as $1/T$ in the hot block; silica glass
stands for the concrete and the plaster.}\label{fig:closed-furnace}
\end{figure*}

Figure~\ref{fig:closed-furnace} shows the transparency at work. Two
closed steel furnaces hold the same block of iron, one at room temperature and
one at $1500\,\mathrm{K}$. They look the same and, to within the mass of their
heat ($\Delta U/c^2$, about $10^{-11}\,\mathrm{kg}$ per megajoule
\cite{Tolman1930}), weigh the same, so neither light nor the near field can
tell them apart at any ordinary sensitivity; the hot iron glows through the
steel. If the friction depended neither on frequency nor on temperature, the
number of gravitons emitted would grow as $T^3$ and the hot block would outshine
the cold one more than a hundredfold; for a metal whose collision rate grows
with temperature the ratio is nearer 26 (\emph{Friction at the frequencies of
heat}, below).

\begin{figure*}
\centering
\includegraphics[width=\textwidth]{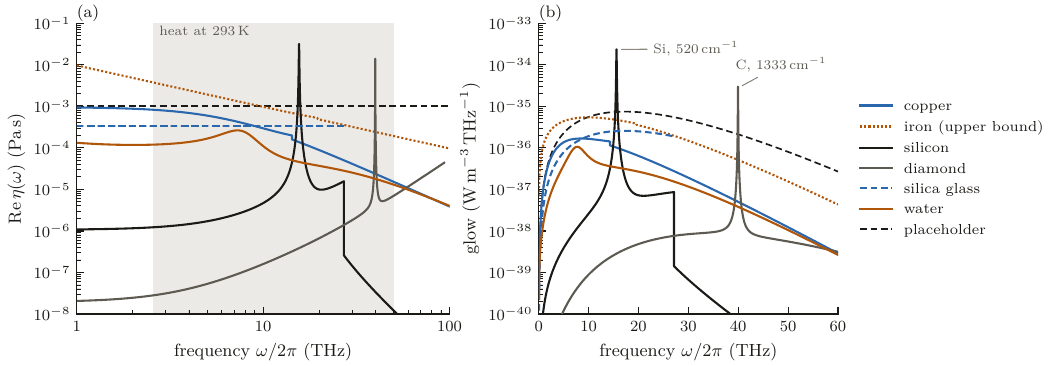}
\caption{The friction and the glow of real materials. (a) The friction against a uniform shear,
$\mathrm{Re}\,\eta(\omega)$, of the materials of Table~\ref{tab:materials} at
$293\,\mathrm{K}$; the shaded band is where the Planck radiance exceeds a tenth
of its peak. In copper and iron (dotted: the upper bound for free electrons)
the electrons relax; silicon and diamond have lines at their Raman frequencies, drawn as
damped oscillators of the measured widths whose far wings are not modelled; the
steps are where pair bands end; silica glass is spread evenly over its band;
water's friction rises where its hydrogen bonds stretch. (b) The glow they
send, $4\pi j_\omega$ per unit of frequency, Eq.~\eqref{eq:kirchhoff}, with the
placeholder's for comparison.}\label{fig:materials}
\end{figure*}

\paragraph{Friction at the frequencies of heat.} Equation~\eqref{eq:alpha} holds when the wave
is slower than the processes that produce viscosity. At the frequencies of heat
that is rarely so, and $\eta$ must be replaced by the dissipative part of the
material's shear response at the frequency of the wave, the real part of its
dynamic viscosity, $\mathrm{Re}\,\eta(\omega)$ \cite{BaymPatilPethick2017}. A
simple model shows how much this matters. A liquid whose stresses relax in a
time $\tau$ (Maxwell's model) has
\begin{equation}\label{eq:maxwell}
\mathrm{Re}\,\eta(\omega) = \frac{\eta_0}{1 + \omega^2\tau^2} ,
\end{equation}
so its everyday viscosity $\eta_0$ survives only below $\omega \approx 1/\tau$.
Above it the friction falls as $\eta_0/(\omega\tau)^2 = \mu_\infty^2/\eta_0\omega^2$,
where $\mu_\infty = \eta_0/\tau$ is the liquid's stiffness against sudden shear:
at a given stiffness, the more viscous liquid glows the less. Honey is viscous
because its molecules rearrange slowly; at the frequencies of heat that
rearrangement is frozen, and honey need not outshine water at all. In dense matter the friction at those frequencies comes from much faster
processes. A wave's wavenumber is about $10^{-5}$ of that of a sound wave of the
same frequency, so it shears a material uniformly and cannot make a single
sound quantum inside it, which is why a lossless solid absorbs only at its
surface. By the
fluctuation--dissipation theorem $\mathrm{Re}\,\eta(\omega)$ is the spectrum of
the material's stress at zero wavenumber, and causality fixes its integral
\cite{SrivastavaWidomPizzella2003}:
\begin{equation}\label{eq:friction-sum}
\frac{2}{\pi}\int_0^\infty \mathrm{Re}\,\eta(\omega)\,\dd\omega = \mu_\infty - \mu_0 ,
\end{equation}
the part of the stiffness against shear that relaxes. Here $\mu_\infty$ resists a
shear too fast for the atoms and the free electrons to follow, and $\mu_0$ a slow
one; for Maxwell's model the integral is $\mu_\infty$. At the frequencies of heat
the friction is roughly the stiffness that relaxes there divided by the band
over which it does so (Table~\ref{tab:materials}, Fig.~\ref{fig:materials}).

\emph{Free electrons.} In a metal a shear deforms the electrons' Fermi sphere,
and collisions relax it in a time $\tau$:
$\mathrm{Re}\,\eta = \tfrac15 n m v_F^2\,\tau/(1 + \omega^2\tau^2)$, with $n$ the
density of conduction electrons, $m$ their mass and $v_F$ their Fermi speed. Its
integral in Eq.~\eqref{eq:friction-sum}, the weight of the channel, is
$\tfrac25 nE_F$ with $E_F$ the Fermi energy, $38\,\mathrm{GPa}$ in copper. With
copper's collision time, $2.5\times10^{-14}\,\mathrm{s}$ \cite{Hirayama2011},
$\omega\tau$ is about one at the frequencies of heat, where the electrons
dissipate most. Whatever $\tau$, the friction cannot exceed $\tfrac1{10}\,nmv_F^2/\omega$. For iron, whose
electrons are not free, we give that bound: an envelope over every collision
time, not the spectrum of any one metal.

\emph{Driven vibrations.} In a crystal with two atoms in its cell a uniform
shear pushes one set of atoms against the other \cite{Tanner2021}, and so drives
the optical vibration seen in Raman scattering; single-phonon absorption of
high-frequency waves has been computed for crystal detectors
\cite{KahnSchutteEngelTrickle2024}. Silicon glows in a line at
$520\,\mathrm{cm^{-1}}$ ($15.6\,\mathrm{THz}$), where its friction,
$0.03\,\mathrm{Pa\,s}$, is thirty times the placeholder, a constant friction
of $10^{-3}\,\mathrm{Pa\,s}$ used here for comparison. The line's weight is the
stiffness the shear loses when the atoms relax, $M\omega_0^2\zeta_K^2/8a =
30\,\mathrm{GPa}$, with $M$ the atomic mass, $\omega_0$ the line, $a$ the cubic
lattice constant and $\zeta_K = 0.54$ Kleinman's parameter. Only three of a
wave's five shears drive the line, so averaged over directions its weight is
$18\,\mathrm{GPa}$. The line's glow is therefore polarized, and its brightness
depends on the direction of view in the crystal: seen along a cube edge it is
fully linearly polarized; along a face diagonal, $5/4$ as bright and $60\%$
polarized; along a body diagonal, $4/3$ as bright and unpolarized. A thermal
image of a crystal shows how it is oriented. In a glass, disorder lets a
uniform shear drive every vibration \cite{LemaitreMaloney2006,Damart2017}; in
silica the weight is about the shear modulus \cite{Leonforte2006}, spread over
the band below $27\,\mathrm{THz}$. In water the stretching of hydrogen bonds near
$8\,\mathrm{THz}$ and the rocking of the molecules carry it \cite{Schulz2020}:
the friction there, $2.4\times10^{-4}\,\mathrm{Pa\,s}$, is a third of the steady
viscosity of the same model of water, $7\times10^{-4}\,\mathrm{Pa\,s}$.

\emph{Pairs of phonons.} Even in a harmonic crystal the uniform part of the
stress is quadratic in the atoms' displacements $\mathbf u$: integrated over the
volume it is $\tfrac12\,\dd^2/\dd t^2 \sum m u_x u_y$, summed over the atoms,
which oscillates at sums of two phonon frequencies. A wave thus makes and
unmakes pairs of phonons of opposite momentum, up to twice the highest phonon
frequency. This weak channel, of classical weight $2nk_BT$ with $n$ the number of
atoms per volume, about a gigapascal at room temperature, is the only one in an
insulating crystal with one atom in its cell; anharmonicity changes it by a
factor of order one, and it makes an eighth of diamond's glow. The values of
Table~\ref{tab:materials} keep the quantum occupations, which matter for
diamond, whose Debye temperature is $2200\,\mathrm{K}$. Akhiezer's
damping of sound, the relaxation of the thermal phonons in a time $\tau$, puts a
similar weight near zero frequency; at a frequency $\omega$ its tail is
smaller than the pair band by about $\omega_D\tau\,(\omega/\omega_D)^4$, with
$\omega_D\tau$ a thermal phonon's quality factor.

At room temperature these materials glow at one to sixty per cent of the
placeholder's power (Table~\ref{tab:materials}): $10^{-3}\,\mathrm{Pa\,s}$ is an
upper estimate, and $10^{-4}\,\mathrm{Pa\,s}$ is typical. In each of these
solids larger than $170\,\mathrm{nm}$, the size at which even diamond's volume
wins, the volume outshines the glow of a lossless surface,
Eq.~\eqref{eq:surface-glow} below. Metals and water glow redder than a constant friction would; silicon glows in its line, and
diamond, whose line lies in the Wien tail, glows bluer. The spectrum of the glow
therefore records a material's mechanical losses. With a frequency-dependent
friction the number emissivity must be computed as $j_N = \int \alpha(\omega)\,B_\omega\,\dd\omega/\hbar\omega$ rather
than by dividing the power by $2.70\,k_BT$. When a metal's collision rate is proportional to temperature, as it is above the
Debye temperature \cite{Duthil2014}, $\omega\tau$ at the peak of the glow stays
fixed and the friction falls as $1/T$, so the power grows as $T^3$ and the
number of gravitons as $T^2$: by this estimate the hot iron of
Fig.~\ref{fig:closed-furnace} sends about 26 times as many gravitons as the
cold, not more than a hundred.

These estimates hold to about a factor of two: the Drude form ignores that the
collision rate depends on frequency once $\hbar\omega$ exceeds the phonon
energies, Debye's spectrum smooths the peaks of the real one, the glass's weight
assumes that shear relaxes as uniaxial strain does in simulation
\cite{Leonforte2006}, and the water spectrum comes from a classical simulation of
rigid molecules \cite{Schulz2020}. Quartz, with many atoms in its cell, should be
driven like the glass \cite{Damart2017}, and with it most rock; soft tissue
should glow like water.

\begin{table}
\centering
\begin{tabular}{llccc}
Material & Source of friction & $\eta_{\mathrm{eff}}$ & $P/V$ & $\bar E/k_BT$ \\ \hline
Copper & electrons & 1.3 & 2.8 & 1.4 \\
Iron & electrons (upper bound) & $\le 6$ & $\le 12$ & 1.5 \\
Silicon & Raman line & 1.6 & 3.4 & 2.6 \\
Diamond & Raman line, pairs & 0.12 & 0.25 & 6.4 \\
Silica glass & all vibrations & 2.3 & 4.8 & 2.1 \\
Water & hydrogen bonds & 0.54 & 1.1 & 1.7 \\
Placeholder & & 10 & 21 & 2.70 \\
\end{tabular}
\caption{The thermal glow of real materials at $293\,\mathrm{K}$: what
dissipates a uniform shear at the frequencies of
heat; $\eta_{\mathrm{eff}}$, the constant friction that would give the same
power, in $10^{-4}\,\mathrm{Pa\,s}$; the power per volume,
$4\pi\int j_\omega\,\dd\omega$, in $10^{-35}\,\mathrm{W\,m^{-3}}$; and the
mean energy of the gravitons. Copper: one conduction electron per atom at its lattice
constant \cite{Lim2026}, with the collision time of its conductivity
\cite{Hirayama2011}. Iron: its volume per atom \cite{ShaCohen2011} and two
conduction electrons per atom. Silicon and diamond: lattice constants, elastic
constants and Kleinman's parameters as compiled in Ref.~\cite{Tanner2021}, Raman
lines and widths from Refs.~\cite{Tanner2021,Camassel2000,StoikosGranados2022}, each
line counted for three of the five shears, its share averaged over directions.
Silica: the simulated glass of Refs.~\cite{Damart2017,Leonforte2006}. Water: the
simulated spectrum of Ref.~\cite{Schulz2020}. The pair bands use the Debye
temperatures of copper and of steel \cite{Duthil2014}, and those of silicon and
diamond that follow from their elastic constants.}\label{tab:materials}
\end{table}

\paragraph{A bound on the glow.} The sum rule caps the glow of every
material. Its friction is positive and its integral fixed by
Eq.~\eqref{eq:friction-sum}, so a relaxing stiffness $\Delta\mu = \mu_\infty - \mu_0$
emits the most when all of it sits where the Planck spectrum peaks:
\begin{equation}\label{eq:glow-bound}
\begin{gathered}
\frac{P}{V} \le 11.37\,\frac{G\,\Delta\mu\,(k_BT)^3}{\hbar^2c^5},\\
\frac{\dot N}{V} \le 5.18\,\frac{G\,\Delta\mu\,(k_BT)^2}{\hbar^2c^5},
\end{gathered}
\end{equation}
the constants being eight times the largest values of $x^3/(e^x - 1)$, at
$x = \hbar\omega/k_BT = 2.82$, and of $x^2/(e^x - 1)$, at $x = 1.59$, and
$\dot N$ the number of gravitons a second. At room
temperature $30\,\mathrm{GPa}$ radiates at most
$5.6\times10^{-35}\,\mathrm{W\,m^{-3}}$. Silicon, whose line lies close to the
best frequency, reaches $98\%$ of the power its own weight allows; silica
$69\%$, water $39\%$, copper $38\%$, and diamond, whose line is in the Wien
tail, $16\%$. The same weight limits absorption: the optical depth of a path of
length $L$, integrated over frequency, is $8\pi^2GL\,\Delta\mu/c^3$, which for a
metre of $30\,\mathrm{GPa}$ is $6\times10^{-24}\,\mathrm{s^{-1}}$, so no material
is opaque over any band of useful width (Section~\ref{sec:no-lens}). The same sum
rule makes the cross-section of a resonant bar, integrated over frequency,
depend only on its mass and the speed of sound in it
\cite{MisnerThorneWheeler1973}. And no material has the placeholder's friction
at high temperature: to emit as much power
as $10^{-3}\,\mathrm{Pa\,s}$, a material needs $110\,\mathrm{GPa}$ of relaxing
stiffness at room temperature and $2.1\,\mathrm{TPa}$ at $5500\,\mathrm{K}$,
several times the shear stiffness of diamond (to emit as many gravitons, $1.7\,\mathrm{TPa}$; Section~\ref{sec:first-image}).

Temperature
cannot be read from the glow alone: a different temperature with a different
friction spectrum gives the same $j_\omega$, so a thermal gravitational image
measures temperature only when the material's response is known from elsewhere.

\paragraph{Volume and surface emission.} Thermal radiation from the
vibrations of a solid has been calculated before
\cite{SchaeferDehnen1981,DehnenRomeroSchaefer1984};
for an elastic sphere without internal damping its strength was found to grow
with the sphere's surface, not its volume. Which channel wins depends on how
far a sound wave travels before it is damped. In an elastic body without
loss a wave is absorbed only where the stiffness changes, at the surface, where
it launches sound \cite{Dyson1969}. On a surface with normal $\mathbf n$ the
wave acts as the traction $\mu h_{ij}n_j$, with $\mu = \rho c_T^2$, and a
traction of amplitude $t$ sends the power $t^2/2\rho c_s$ through each unit of
area as sound of speed $c_s$: shear sound, at $c_T$, for the part along the
surface and compressional sound, at $c_L$, for the part along the normal.
Averaged over the directions and polarizations of the wave, each element of
the surface then has a cross-section of
$(32\pi/5)(1 + 2c_T/3c_L)\,G\rho c_T^3/c^3\omega^2$ times its area, whichever
way it faces, and by Kirchhoff's law a sphere below its Debye temperature glows
\begin{equation}\label{eq:surface-glow}
P_S = 4\pi R^2\,\frac{16\pi}{15}\Bigl(1 + \frac{2c_T}{3c_L}\Bigr)
\frac{G\rho\,c_T^3\,(k_BT)^2}{\hbar c^5} .
\end{equation}
The same rule gives the cross-section of a resonant bar
\cite{MisnerThorneWheeler1973}, and the sum over the quadrupole modes of a
free sphere, taken numerically among the checks of
Appendix~\ref{app:checks}, gives this coefficient. Dehnen, Romero
and Schäfer's sum over the modes has the same form with the coefficient
$(\pi^2/24)(1 + 3c_T/2c_L)$, six times smaller for steel
\cite{DehnenRomeroSchaefer1984}. Friction inside, $\mathrm{Re}\,\eta = \rho c_T^2/\omega Q$ for
sound of quality factor $Q$, makes the volume glow by Eq.~\eqref{eq:kirchhoff};
since this friction falls as $1/\omega$, the power grows as $T^3$ rather than
$T^4$, with $P_V = V\,32\zeta(3)\,G\rho c_T^2 (k_BT)^3/\pi c^5 Q\hbar^2$, and
\begin{equation}\label{eq:volume-surface}
\frac{P_V}{P_S} =\frac{10\,\zeta(3)}{\pi^2\,(1 + 2c_T/3c_L)}\,
\frac{R}{\ell_s} ,
\end{equation}
where $\ell_s = Q\hbar c_T/k_BT$ is the distance a thermal phonon travels
before it is damped; the prefactor is $0.89$ for steel. Thermal phonons in
solids at room temperature travel nanometres, so ordinary bodies glow through
their volume: a steel ball of radius $10\,\mathrm{cm}$ at room temperature
glows $6\times10^{-46}\,\mathrm{W}$ from its surface and, with $Q\approx10$ for its
thermal phonons, $10^{8}$ times more from its volume. A pure crystal cooled until
its phonons cross it glows at its surface, in proportion to $T^2$ rather than
$T^3$, as Dehnen, Romero and Schäfer found.
 \section{A camera without a lens}\label{sec:no-lens}

\paragraph{The optical constants of matter.} The gravitational field of matter of
density $\rho$ changes the speed of a gravitational wave of angular frequency
$\omega$ by the fraction \cite{Peters1974}
\begin{equation}\label{eq:index}
n - 1 = \frac{2\pi G \rho}{\omega^{2}} ,
\end{equation}
where $n$ is the refractive index; for steel at $1\,\mathrm{kHz}$ this is
$8\times10^{-14}$, and it falls as the square of
the frequency. The matter's own response adds less still: stiffness changes the
square of the wavenumber by the fraction $16\pi G\mu/c^2\omega^2$, for a shear
modulus $\mu$ \cite{Press1979}, and matter without
stiffness, free to move with the wave, responds only through the spread of its
velocities, a fraction of order $(v/c)^2$ as large \cite{FlaugerWeinberg2018}. A steel lens a metre thick and a metre in radius would bring such a wave to a
focus only some $6\times10^{12}$ metres away, at the distance of Pluto; and since the wave
is three hundred kilometres long, a lens able to act on it at all would have
to be far larger. Reflection needs stiffness: a steel wall, however thick, reflects the amplitude
$4\pi G\mu/c^2\omega^2 = 1.7\times10^{-23}$ of a kilohertz wave, and
$3\times10^{-46}$ of its energy. Absorption is negligible too
(Section~\ref{sec:thermal}).

A mass does bend passing waves by its gravity, exactly as it bends light, by
the angle $4GM/bc^{2}$ for a ray passing at distance $b$. Used as a lens, the
Earth has a focal length of fifteen thousand times the distance to the Sun,
and a focal ratio near $2\times10^{8}$. In each case the strength of the effect is
set by the same number, the compactness $\mathcal{C} = GM/Rc^{2}$ of the body,
which is $7\times10^{-10}$ for the Earth and of order one only for a black hole.
For a uniform body of radius $R$, whose shear sound travels at $c_T$ with
quality factor $Q$, crossed by a wave of reduced wavelength
$\bar\lambda = c/\omega$,
\begin{equation}\label{eq:optics-bound}
\begin{gathered}
\Delta\phi = 3\,\mathcal{C}\,\frac{\bar\lambda}{R} , \qquad
|r| = 3\,\mathcal{C}\Bigl(\frac{c_T}{c}\Bigr)^{2}
\Bigl(\frac{\bar\lambda}{R}\Bigr)^{2} , \\
\tau = \frac{24\,\mathcal{C}}{Q}\Bigl(\frac{c_T}{c}\Bigr)^{2}
\frac{\bar\lambda}{R} , \qquad
N = \frac{1}{8\,\mathcal{C}} :
\end{gathered}
\end{equation}
the phase by which the body's field delays the wave along a diameter,
Eq.~\eqref{eq:index}, good to a factor of order one for a body of finite size; the
amplitude its stiffness reflects; its optical depth from internal friction,
Eq.~\eqref{eq:alpha} with $\mathrm{Re}\,\eta = \rho c_T^2/\omega Q$; and its
focal ratio as a gravitational lens, Eq.~\eqref{eq:lens-compactness} below.
After $\mathcal{C}$, every factor is below one for ordinary matter at the
wavelengths a body of its size could act on: sound is slower than light, and a
body smaller than the wavelength diffracts the wave instead of bending,
reflecting or shadowing it. So no body much less compact than a black hole
provides useful broadband optics. Parts of this are known. Press found that a
gravitational mirror larger than its own Schwarzschild radius needs
$\mu$ or $\eta\omega$ of order $\rho c^2$, which for stiffness means shear
sound about as fast as light \cite{Press1979}; Smolin wrote the absorption of an
elastic body of length $L$ \cite{Dyson1969} as
$(GM/Lc^2)(\lambda/L)^2(c_T/c)^3$, every factor again below one, and concluded that no stable matter absorbs
or confines gravitational radiation over a broad band
\cite{Smolin1984,Smolin1985}; and Loeb bounded the dissipation in bound
systems \cite{Loeb2020}. Equation~\eqref{eq:optics-bound} puts refraction and
focusing beside reflection and absorption, and absorption inside a body beside
that at its surface. The qualifications ``useful'' and ``broadband'' are
necessary. A weak lens still focuses if one stands far enough behind it: the
transparent Sun brings gravitational waves passing through its interior to a
focus beyond $23.5\,\mathrm{AU}$ \cite{PatlaNemiroff2008}. And a narrow resonance can absorb
strongly in a narrow band: stars may absorb at their oscillation frequencies
\cite{McKernan2014}. Across a broad band, and for anything we could build,
the optical depth of ordinary matter is negligible, and only black holes cast
shadows; a rapidly spinning one even reflects some waves with gain
\cite{TeukolskyPress1974}.

\paragraph{A black hole as the lens.} For focusing, the argument comes
down to one condition. A lens of radius $R$ that brings rays to a focus at the
distance $f$ must bend its edge ray by $R/f$, and gravity bends it by $2r_s/R$,
where $r_s = 2GM/c^2$ for the mass $M$ inside that ray. So
\begin{equation}\label{eq:lens-compactness}
\frac{r_s}{R} = \frac{1}{4N}
\end{equation}
for a lens of focal ratio $N = f/2R$. A pocket lens at $f/10$, five centimetres
in radius, would need eleven times the mass of the Moon inside it, seven billion
times the density of an atomic nucleus. Nothing short of a black hole is
compact enough, so to see what a lens would do for the camera, we put a black
hole in front of it.

The natural choice is the hole of Section~\ref{sec:vistas} that is as warm as
the sky, $1.356\times10^{23}\,\mathrm{kg}$ at $0.905\,\mathrm{K}$: lighter holes are
hotter and evaporate, and this one is in balance with the graviton sky. (It is
colder than the microwave sky and gains from it, though by less than a part in
$10^{51}$ of its mass each second; and like every such balance, this one is
unstable.) Its
Schwarzschild radius is $0.2\,\mathrm{mm}$. Diffraction limits it, as it limits
the Sun (Section~\ref{sec:vistas}): it focuses only waves shorter than about $4\pi r_s = 2.5\,\mathrm{mm}$,
frequencies above $120\,\mathrm{GHz}$. That excludes every wave from moving
bodies (focusing a kilohertz wave would take a lens of eight solar masses) but
admits the whole thermal glow, whose wavelengths are micrometres. A point mass has
no single focus: rays passing at the distance $b$ cross the axis at
$b^2/2r_s$, so a camera on the axis at the distance $d$ collects the rays near
the Einstein radius $b_E = \sqrt{2 r_s d}$, from a patch of sky
$\sqrt{2r_s/d}$ in angular radius.

\begin{figure}
\centering
\includegraphics[width=\columnwidth]{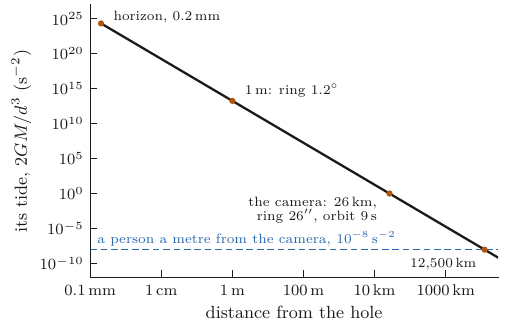}
\caption{A black hole as the camera's lens. The tide of the hole that is as warm
as the sky ($1.356\times10^{23}\,\mathrm{kg}$, Schwarzschild radius
$0.2\,\mathrm{mm}$), the one lens compact enough to focus the thermal glow,
against the distance from it. The camera has to sit where the tide is
bearable, $1\,\mathrm{s^{-2}}$ at $26\,\mathrm{km}$, where the Einstein ring is
$26''$ in radius and the camera must orbit the hole every nine seconds. Even
there the hole's tide is $10^{8}$ times that of a person a metre from the
camera (dashed), and it stays larger until the camera is
$12{,}500\,\mathrm{km}$ away.}\label{fig:black-hole-camera}
\end{figure}

The camera cannot sit close. At a metre the ring is $1.2^\circ$ in radius, but the
tide is $2\times10^{13}\,\mathrm{s^{-2}}$, enough to tear the camera apart. It
falls to a bearable $1\,\mathrm{s^{-2}}$ only $26\,\mathrm{km}$ away
(Fig.~\ref{fig:black-hole-camera}). There the ring is $26''$ in radius, the
rays that reach the camera pass $3.25\,\mathrm{m}$ from the hole, and the hole
pulls with $1340$ times the Earth's gravity. The camera cannot stand still. It
must orbit, at $19\,\mathrm{km\,s^{-1}}$, once every nine seconds, while its axis
sweeps a circle on the sky, so that any patch of sky is in focus for a third of
a millisecond per turn. A detector of radius $a = 5\,\mathrm{cm}$ on the axis gathers,
from a source behind the hole, the rays through an annulus of area
$\pi a\sqrt{a^2 + 4b_E^2}$, about one square metre: $130$ times its
own area. That is an average over fringes a few centimetres apart, well within
the peak gain on the axis that diffraction allows at a wavelength of
ten micrometres, $4\pi^2 r_s/\lambda = 800$
(Section~\ref{sec:vistas}). A hole of two lunar masses does the work of a dish a
little over a metre across. Meanwhile it blinds the near field: its tide exceeds
that of a person standing a metre from the camera until the camera is
$12{,}500\,\mathrm{km}$ away.

\paragraph{What a lens would add.} Classically a lens adds nothing that an ideal
array lacks. The array of Eq.~\eqref{eq:beam} below records the field and does by
computation what any lens does, and a converter of gravitons into photons a
metre across, placed before ordinary optics (Section~\ref{sec:first-image}),
would gather as much as the hole. What a lens does add, like any device that
combines the field before detecting it, is quantum: for radiation that holds
$10^{-30}$ gravitons or fewer in each mode, combining before detection is what lets a
camera form an image from counted gravitons instead of recording noise
(Section~\ref{sec:first-image}). And no lens of any kind could sharpen the
near field, whose blur comes from Laplace's equation, Eq.~\eqref{eq:evanescent}. In
electromagnetism a slab of negative permittivity restores the fading detail
\cite{Pendry2000}, because matter holds charges of both signs and polarizes
strongly. Matter answers a tide only by deforming, which adds to the field a
fraction of order $G\rho/\omega_0^2$, with $\omega_0$ the frequency at which the
material rings: the same small number as Eq.~\eqref{eq:index}. A response of
order one would take a material so soft against its own weight that it is
unstable to collapse, which for steel means a slab some ten thousand kilometres
thick, whose own pull would then fill the image.

\begin{figure}
\centering
\includegraphics[width=\columnwidth]{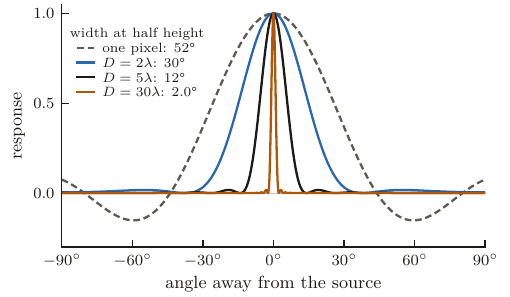}
\caption{How sharply a camera can tell directions apart: the
response to a single distant source as the computed image is steered away from
it, with the width of each curve at half height. For arrays $2$, $5$ and $30$
wavelengths wide the curve is the scalar pattern of a round aperture, which the
power of Eq.~\eqref{eq:beam} follows to within five per cent in width. For a single pixel it is instead the best linear estimate of
the sky from the pixel's data, its projection onto the spherical harmonics of
degree four and below; being an estimate rather than a power, it can be
negative, as it is sixty degrees off. A single pixel's view of the
sky is blurred over some fifty degrees, and an array sharpens in proportion to
its width in wavelengths, Eq.~\eqref{eq:diffraction}.}\label{fig:array}
\end{figure}

\paragraph{The computed image.} The camera does not need optics, because its
pixels record more than a light sensor does. A light sensor registers only
the energy that arrives. A gravitational pixel registers the field itself,
with its phase. Waves from a direction $\hat n$ (pointing toward their source)
reach different pixels at different times, a pixel at $\mathbf{x}_p$ earlier
by $\hat n\cdot\mathbf{x}_p/c$, and the
image is made by undoing those delays and adding:
\begin{equation}\label{eq:beam}
I(\hat n) = \Bigl\langle\, \sum_{ij}\Bigl|\, \sum_{p} \Lambda_{ij,kl}(\hat n)\,
\tE_{kl}\bigl(\mathbf{x}_p,\, t -\hat n\cdot\mathbf{x}_p/c\bigr) \Bigr|^{2}
\Bigr\rangle ,
\end{equation}
where $\Lambda(\hat n)$ keeps
the part of the tensor transverse to $\hat n$ and free of trace, the part a
wave from that direction can carry. Waves from the chosen
direction add in step; waves from elsewhere cancel. This is how arrays of
radio telescopes form images, and it is what a lens does with glass. The
magnetic records add something a scalar antenna lacks: for a wave from $\hat
n$, $\epsilon_{ipq}\hat n_p\tB_{qj} = \tE_{ij}$, while for a wave from $-\hat
n$ the same combination is $-\tE_{ij}$, so summing $\tfrac12(\tE_{ij} +
\epsilon_{ipq}\hat n_p\tB_{qj})$ in place of $\tE_{ij}$ keeps the first and
cancels the second. A flat array confuses $\hat n$ with its mirror image in the
array's plane; the sum weakens a wave from there by the eighth power of the sine
of its angle from the array's normal, so front is told from back near the normal
and less well toward the plane. The
sharpness is that of any aperture of width $D$,
\begin{equation}\label{eq:diffraction}
\Delta\theta \approx \frac{\lambda}{D} ,
\end{equation}
shown in Fig.~\ref{fig:array}. The pixels need not all exist at once if the
source is steady: one pixel carried across the aperture synthesizes it, as
a radar synthesizes an aperture with one moving antenna, for the near field and
for pairs of stars that orbit for millions of years. Thermal radiation, whose
phase wanders within $\hbar/k_BT$, about $3\times10^{-14}\,\mathrm{s}$ at room
temperature, needs pixels recording together, at least in pairs. In the near field there are
no delays to undo, and the image is instead obtained by the inversion of
Section~\ref{sec:near-field}.

 \section{One pixel, sparse arrays and depth}\label{sec:one-pixel}

A wave of light or of gravity reaching a point is described by four numbers: two
for its direction and two for the strengths of its two polarizations. A sensor
of light at a point records six, the electric and magnetic fields; a
gravitational pixel records ten, Eqs.~\eqref{eq:tidal} and~\eqref{eq:magnetic}.
A detector that reads one
component cannot tell a wave from the pull of a passing lorry
(Section~\ref{sec:pixel}), and even the
whole electric part cannot find a wave beneath an unknown pull. With
all ten numbers a pixel can, by the shape of the field and by its magnetic
part, and a handful of pixels can do more. This section shows what the six extra numbers
give, then what a few pixels add. Most of it follows from writing the ten
numbers as one object.

\paragraph{One complex matrix.} In vacuum $\tE$ and $\tB$ are real, symmetric and
trace-free. Together they form the complex symmetric trace-free matrix
\begin{equation}\label{eq:W}
\mathcal{W} = \tE + i\,\tB ,
\end{equation}
five complex numbers. Two facts make this the natural form.

First, observers transform $\mathcal{W}$ by rotations of three-dimensional space with
complex angles. A pixel turned by a rotation $R$ reads $R^{T}\mathcal{W} R$. A pixel moving
with rapidity $\eta$ along a unit vector $\hat u$ (speed $c\tanh\eta$) reads
$\Lambda\,\mathcal{W}\Lambda^{T}$ with $\Lambda = \exp(-i\eta\,\hat u\cdot\mathbf{L})$ (a scene moving
along $\hat u$ is seen through $\Lambda^{-1}$), where
$(L_k)_{ij} = -\epsilon_{kij}$ generates rotations: a change of velocity is a
rotation by an imaginary angle. (The restricted Lorentz group is isomorphic to the group of
complex rotations, $SO(3,\mathbb{C})$; for the curvature this is the content of
Petrov's and Penrose's classifications \cite{Petrov2000,Penrose1960}.) The
eigenvalues of $\mathcal{W}$, and with them
\begin{equation}\label{eq:invariants}
I = \mathrm{tr}\,\mathcal{W}^2, \qquad J = \mathrm{tr}\,\mathcal{W}^3,
\end{equation}
are therefore the same for every observer at that point, however turned and
however moving.

Second, the $\mathcal{W}$ of a plane wave is the square of a vector. For a wave travelling along $\hat k$,
let $\mathbf{e}_1, \mathbf{e}_2$ span the plane across it with
$\mathbf{e}_1\times\mathbf{e}_2 = \hat k$, and let
$\mathbf{m} = (\mathbf{e}_1 + i\mathbf{e}_2)/\sqrt2$, a complex vector with
$\mathbf{m}\cdot\mathbf{m} = 0$. Since $\tB_{ij} = \epsilon_{ipq}\hat k_p\tE_{qj}$ in
the wave, and $\hat k\times\mathbf{m} = -i\mathbf{m}$,
\begin{equation}\label{eq:square}
\mathcal{W} = 2(\tE_+ - i\tE_\times)\,\mathbf{m}\mathbf{m}^{T},
\end{equation}
where $\tE_+$ and $\tE_\times$ are the wave's two polarizations, so that a wave's
$\mathcal{W}$ has rank one. Conversely the direction of travel is read from $\mathbf{m}$
as $\hat k = \mathrm{Re}(i\,\mathbf{m}\times\mathbf{m}^*)/|\mathbf{m}|^2$, which for
one wave of any polarization is the gravitational counterpart of the Poynting
vector, the normalized super-Poynting vector of the curvature
\cite{MaartensBassett1998}:
\begin{equation}\label{eq:one-wave}
\hat n_i = -\,\frac{\epsilon_{ijk}\,\tE_{jl}\,\tB_{kl}}{\tE_{ab}\,\tE_{ab}} ,
\end{equation}
with $\hat n = -\hat k$ pointing from the pixel back to the source. The same
construction for light gives $\mathbf{E} + ic\mathbf{B} = a\,\mathbf{m}$, a vector
rather than a square; the difference between the two, a square against a single
power, is the difference between spin two and spin one. Matter neither reflects nor absorbs gravitational waves
(Section~\ref{sec:no-lens}), so none of what follows is spoiled by echoes, as
direction finding with radio or sound is indoors.

\begin{figure*}
\centering
\includegraphics[width=\textwidth]{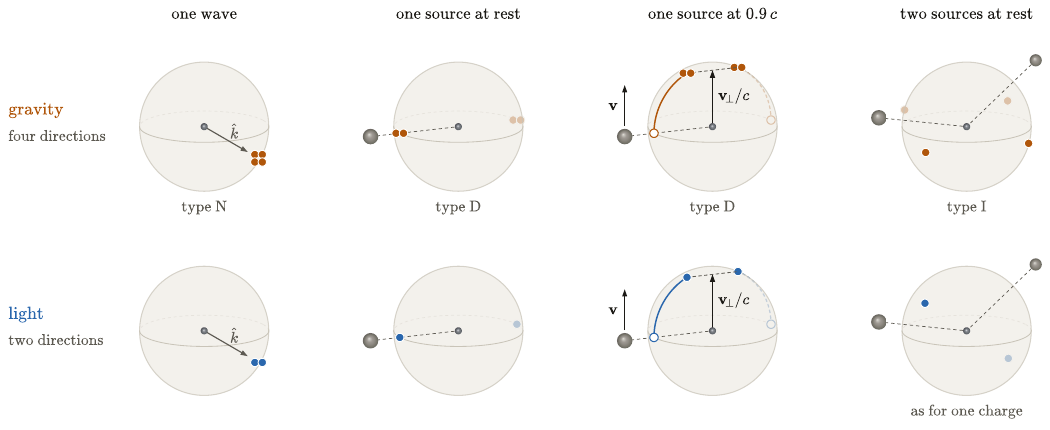}
\caption{The principal null directions of a field, the solutions of
Eq.~\eqref{eq:stars}, on the
sky around one pixel (each disc), for gravity (top) and light (bottom).
Coincident directions are drawn as touching
dots, so that every sky of gravity holds four and every sky of light two; faint
dots and dashed lines lie on the far side. One wave puts all of them on its
direction of travel $\hat k$. One source at rest, a mass or a charge, puts them
in two groups on the line through it. Moving across that line at $0.9\,c$, the
source folds both groups toward its velocity, along the paths drawn from their
places at rest (open circles), and the midpoint of the two, as a vector, is its
velocity across the line to where it is now, $\mathbf{v}_\perp/c$,
Eq.~\eqref{eq:star-velocity}. Two masses at rest give four separate directions
(Petrov type I), so they could not be one body; two charges give light's two
directions again, at the ends of the line of force, as one charge would.}\label{fig:stars}
\end{figure*}

\begin{figure}
\centering
\includegraphics[width=\columnwidth]{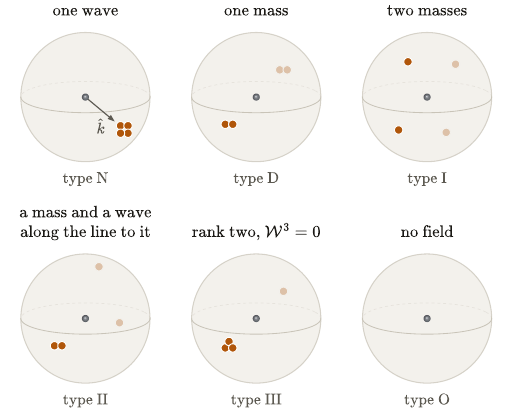}
\caption{The six Petrov types as skies, drawn as in Fig.~\ref{fig:stars}: the
principal null directions of a reading, with coincident directions as touching
dots and faint dots on the far side. One wave puts all four on its direction
of travel $\hat k$ (type N); one mass puts them in two pairs (D); two masses
give four separate directions (I); a mass with a wave running along the line
to it joins two of them (II); the reading with rows $(0,0,1)$, $(0,0,i)$,
$(1,i,0)$ puts three together and one apart (III); and with no field
Eq.~\eqref{eq:stars} holds in every direction and singles out none (O). Each
reading is turned so that its directions are seen
clearly.}\label{fig:petrov-types}
\end{figure}

\paragraph{Principal null directions.} Every reading has four directions of its own. Writing a
complex null vector by its stereographic coordinate $z$ on the sky,
$\mathbf{m}(z) = (1 - z^2,\, i(1 + z^2),\, -2z)$, the quartic equation
\begin{equation}\label{eq:stars}
\mathbf{m}(z)^{T}\,\mathcal{W}\,\mathbf{m}(z) = 0
\end{equation}
has four roots, four points on the sphere of directions around the pixel: the
principal null directions of the field \cite{Penrose1960}, which for a state
of spin two are its Majorana stars \cite{Bruno2019} (Fig.~\ref{fig:stars}). For one plane wave all four coincide on its
direction of travel. For one body at rest they fall in two pairs, on the line to
the body and opposite it. Where two or more bodies pull, they are generally four
distinct points. The same
distinctions can be read without solving anything, from the invariants: a
repeated eigenvalue, the mark of a single body, makes
$1 - 6J^2/I^3$ vanish, and a single wave, whose $\mathcal W$ is the square of a
null vector, has $\mathcal W^2 = 0$ and so $I = J = 0$ (Petrov's types D and N).
The invariants alone are not quite enough: $I^3 = 6J^2$ also allows type II, a
body with a wave running along the line to it, which is told from type D by
$(\mathcal W - w)(\mathcal W + 2w) = 0$ with $w = -J/I$ the repeated
eigenvalue, positive for a single body; and $I = J = 0$ also allows type III,
which $\mathcal W^2 = 0$ excludes (Fig.~\ref{fig:petrov-types}). One reading therefore tells whether the field could be that of one
round body, whether it is a pure wave, or whether it needs more. The type
describes the field, not the objects, and one instant cannot tell every pull
from every wave (see \emph{What no reading can tell}, below). The quantity
$1 - 6J^2/I^3$ is $0.55$ for the two masses of Fig.~\ref{fig:stars}.
Light at a point has two principal null directions, not four: its $\mathbf{E} + ic\mathbf{B}$ has
only one complex invariant. Any field of light whose invariant is not zero has two
separate null directions, as a single charge has, so one point of light cannot tell one
source from several.

A state of spin two is also a state of four spins one half that is unchanged
when they are exchanged, and the Petrov types are then its families of
entanglement \cite{BengtssonZyczkowski2017,Kam2026}. What one of the four
holds, the other three being ignored, is the state
\begin{equation}\label{eq:one-spin}
\begin{gathered}
\varrho_1 = \tfrac12\Bigl(1 + \frac{\mathbf P\cdot\boldsymbol\sigma}{u}\Bigr),\\
u = \tfrac12\bigl(|\tE|^2 + |\tB|^2\bigr), \qquad
P_k = \epsilon_{kij}\,(\tE\tB)_{ij} ,
\end{gathered}
\end{equation}
with $\mathcal W$ itself the state, on which a turn acts as
$S_k\mathcal W = [iL_k, \mathcal W]$, $\boldsymbol\sigma$ the Pauli matrices and $|\tE|^2 = \tE_{ij}\tE_{ij}$ (the
Frobenius norm), and likewise for $\tB$: its polarization is the
super-Poynting vector of the field over its super-energy
\cite{MaartensBassett1998}. It is pure for one plane wave, where the four are
not entangled, and it is unpolarized in the field's own rest frame, defined
below.

\paragraph{Shape.} A plane wave stretches and squeezes only across its
direction of travel, so its tidal tensor has one vanishing eigenvalue and
$\det\tE = 0$. The field of a single mass has eigenvalues in the ratio
$-2 : 1 : 1$, and its determinant is never zero. One reading of one pixel
therefore distinguishes a single wave from a single mass. The test is for an
isolated source: the fields of several masses, or of several waves, add, and
their sum can have either form.

\paragraph{The magnetic part.} In a wave the magnetic tidal tensor is as large
as the electric one; it is the same pattern turned by $45^\circ$ about the
direction of travel. Near slowly moving matter it is smaller by the ratio of
the matter's speed to that of light,
\begin{equation}\label{eq:magnetic-ratio}
\frac{|\tB|}{|\tE|} = 1 \quad\text{(wave)},
\qquad
\frac{|\tB|}{|\tE|} \sim \frac{v}{c} \quad\text{(near field)} ,
\end{equation}
where $v$ is the speed of the matter. At a distance $r$ from a compact source,
the magnetic part of the field that changes is smaller than its
electric part by about $kr$ at the frequency $\omega$ of the change ($k = \omega/c$): more
than $v/c$, but still far below one in the near zone.
Averaged over time, in mean square, the first of Eqs.~\eqref{eq:magnetic-ratio} holds for any mixture of waves from independent
sources, so the magnetic part is a detector of radiation that the pull of
nearby objects hardly touches. Coherent waves are an exception: in a standing
wave the magnetic part vanishes where the electric part is largest.

\paragraph{Ten numbers: four invariants, an orientation, a velocity.} A
reading whose eigenvalues are distinct can be written
\begin{equation}\label{eq:polar}
\mathcal{W} = P\,\mathrm{diag}(w_1, w_2, w_3)\,P^{T}, \qquad
P = R_0\,e^{iK_0},
\end{equation}
with $P$ a complex rotation ($P^TP = 1$), split into a real rotation $R_0$ and an
imaginary one, $e^{iK_0}$ with $K_0$ real and antisymmetric. The three complex eigenvalues, which sum to zero, are four
numbers no observer can change. The rotation $R_0$ gives three angles, the
orientation of the field's own axes. The imaginary part,
$e^{2iK_0} = P^{\dagger}P$, gives three more: the velocity of the one frame in
which $\tE$ and $\tB$ share their axes, the field's own rest frame (the
principal observer of Refs.~\cite{CostaWyllemanNatario2021,WyllemanCostaNatario2021}; for a field of type I
it is unique, and it is the rest frame of matter only for a stationary
source). It is also the frame in which the reading is least,
$|\tE|^2 + |\tB|^2 = \sum_a|w_a|^2$ \cite{FerrandoSaez2012}.

\begin{figure}
\centering
\includegraphics[width=\columnwidth]{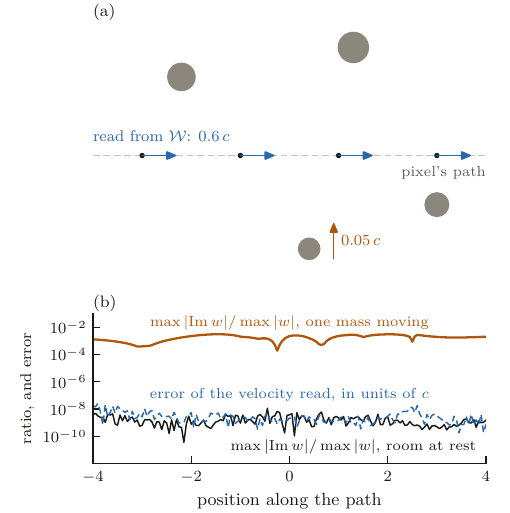}
\caption{A pixel's own velocity, and a test for motion in the scene. (a) A pixel crosses a room of four
masses unknown to it at $0.6\,c$ (seen from above, in the room's frame), and at
every point reads its own velocity from $\mathcal{W}$ alone, Eq.~\eqref{eq:polar}
(arrows). (b) Along the path: the error of the velocity read (dashed), and the
ratio $\max|\mathrm{Im}\,w|/\max|w|$ over the eigenvalues $w$ of $\mathcal{W}$,
which is zero for the room at rest, however fast the pixel moves, to the
accuracy of the computation, $10^{-8}$ here, and is not when one mass crosses
the room at $0.05\,c$. Computed from the exact
field of uniformly moving masses.}\label{fig:speedometer}
\end{figure}

For a scene of masses at rest, $\tB = 0$ in the
scene's frame, so its eigenvalues are real; a pixel moving through it at any
speed still finds real eigenvalues, and finds in $P$ the velocity of the scene
relative to itself. The pixel therefore determines its own velocity through
an unknown room, at any speed, with no map of the room
(Fig.~\ref{fig:speedometer}). To first order in the pixel's velocity $\mathbf v$
through the room, in the principal axes of $\tE$ with eigenvalues $\lambda_a$,
\begin{equation}\label{eq:speedometer}
\tB_{bc} = \frac{v_a}{c}\,(\lambda_c - \lambda_b) \quad ((a,b,c)\,\text{cyclic}),
\end{equation}
and the diagonal of $\tB$ vanishes,
so a pixel whose readings carry white noise $\sigma$ on each component (the
coefficients in an orthonormal basis of symmetric trace-free tensors) reads
each component of its velocity to within
$c\,\sigma/(\sqrt2\,|\lambda_b - \lambda_c|)$. A pixel that reads the tide of a
room, $10^{-8}\,\mathrm{s^{-2}}$ near a person, to one part in $10^{8}$, reads its
speed across the line to the person to about two metres per second.

The converse is a test for relative motion within the scene: if the eigenvalues
are complex, something in the scene moves relative to the rest of it, or turns;
the pixel's own motion cannot make them so (Fig.~\ref{fig:speedometer}). The phase of the eigenvalues measures turning. Outside a spinning
body of mass $M$ and angular momentum $Mca$, the eigenvalues are, to first
order in $a$, proportional to $(r - ia\cos\vartheta)^{-3}$, as in Kerr's solution
\cite{Kerr1963}, so their phase, $3a\cos\vartheta/r$ for $a \ll r$, reads the
spin along the line of sight; for the Earth, at the surface at a pole, it is
$1.5\times10^{-6}$. A pixel resting on the Earth shows both effects. At a
pole it does not move, and its eigenvalues have that phase. On the equator the
planet turns across the pixel's line to its centre, and to first order in the
speeds the eigenvalues stay real, while the velocity read from $\mathcal{W}$ is
$(1 - C/MR^2)\,\Omega R = 311\,\mathrm{m\,s^{-1}}$ ($C$ its moment of inertia), the speed of the ground less
the share that the planet's own turning takes back (Section~\ref{sec:pixel}).

Light cannot do this. Its field at a point has only two invariants,
$\mathbf{E}^2 - c^2\mathbf{B}^2$ and $\mathbf{E}\cdot\mathbf{B}$, and in the frame
where $\mathbf{E}$ is parallel to $\mathbf{B}$ a boost along their common axis
and a turn about it change nothing. A sensor of light reads at most two
components of its own velocity. A single body does the same to gravity's field
(type D): coming straight at the pixel, even at $0.3\,c$, it shows no $\tB$ at
all, and its radial speed is unreadable. Two bodies seen off the line through
them, or one that is not round seen off its axis, generally remove the blind spot.

\paragraph{The state of a moving body.} The four principal null directions of a single body moving at any
speed are its two pairs, displaced by aberration toward its direction of motion.
Their midpoint, as a vector, is exactly its velocity across the line of sight
(Fig.~\ref{fig:stars}):
\begin{equation}\label{eq:star-velocity}
\tfrac12\,(\hat p_+ + \hat p_-) = \frac{\mathbf{v}_\perp}{c} ,
\end{equation}
with $\hat p_\pm$ the directions of the two pairs and $\mathbf{v}_\perp$ the
velocity across the line from the body to the pixel
(Appendix~\ref{app:proofs}). To first order the
ratio $|\tB|/|\tE| = \sqrt3\,v_\perp/c$ of Section~\ref{sec:near-field} gives
the size of $\mathbf v_\perp$, but not its direction. Half their difference points along the line to where the body is now,
$\tfrac12(\hat p_+ - \hat p_-) = \pm(1 - v_\perp^2/c^2)^{1/2}\,\hat n$. With the
rate of change of the reading, one pixel then has the whole state of the body.
The line turns toward the sideways velocity at the rate $v_\perp/r$, which gives
the distance and the sign of $\hat n$; the repeated eigenvalue of $\mathcal W$ is
$w = GM/R_*^3$, with $R_*$ the distance in the body's rest frame,
$R_*^2 = \gamma^2(r^2 - |\mathbf v\times\mathbf r|^2/c^2)$ and
$\gamma = (1 - v^2/c^2)^{-1/2}$, where
$\mathbf v\times\mathbf r$ is constant along the path. So
\begin{equation}\label{eq:moving-state}
\begin{gathered}
r = \frac{v_\perp}{|\dot{\hat n}|}, \qquad
\dot r = -\frac{r}{3}\Bigl(1 - \frac{v_\perp^2}{c^2}\Bigr)\frac{\dot w}{w},\\
M = \frac{w\,\gamma^3 r^3}{G}\Bigl(1 - \frac{v_\perp^2}{c^2}\Bigr)^{3/2}:
\end{gathered}
\end{equation}
position, velocity and rest mass, seven numbers, exactly at any speed (and, as
everywhere in this paper, to first order in $GM/rc^2$).
Equation~\eqref{eq:one-pixel-range}
below is the first-order form of the distance. A body coming straight on shows no sideways velocity and
cannot be ranged (below), but because its tide $\tE_\parallel$ along the line
to it grows as
$r^{-3}$ (while $\gamma^2 r|\ddot r| \ll c^2$), the pixel reads when it will arrive,
\begin{equation}\label{eq:contact}
-\frac{r}{\dot r} = \frac{3\,\tE_\parallel}{\dot{\tE}_\parallel},
\qquad
\frac{\tE_\parallel\,\ddot{\tE}_\parallel}{\dot{\tE}_\parallel^2} = \frac43 - \frac{r\ddot r}{3\dot r^2},
\end{equation}
and from the second ratio whether it is coasting ($4/3$), braking or driven.

\paragraph{Separating waves at one point.} Several waves crossing a pixel at
once add their matrices, and the algebra of squares lets one pixel separate
them.

At one instant, two waves give $\mathcal{W} = c_1\mathbf{m}_1\mathbf{m}_1^{T} +
c_2\mathbf{m}_2\mathbf{m}_2^{T}$, of rank two, so $\det\mathcal{W} = 0$: two real
conditions that tell two crossing waves from the pull of a mass, whose
$\det\mathcal{W} = -2(GM/r^3)^3$. The vector $\mathbf{v}$ with $\mathcal{W}\mathbf{v} = 0$ is
$\mathbf{m}_1\times\mathbf{m}_2$; the null vectors orthogonal to it are the
roots of one quadratic, and they are $\mathbf{m}_1$ and $\mathbf{m}_2$, which give
both directions and then both amplitudes. This is Sylvester's theorem on sums of
two fourth powers \cite{Sylvester1851}. Light cannot
do it at all: a single wave already uses four of its six numbers.

At one frequency, three waves can be separated. Writing the reading as
$\mathcal{W}(t) = \mathcal{W}_+e^{-i\omega t} + \mathcal{W}_-e^{i\omega t}$ (since $\mathcal W$ is
complex, $\mathcal W_-$ is not the conjugate of $\mathcal W_+$), both parts are sums
over the same three squares, $\mathcal{W}_\pm = \sum_a \alpha_a^\pm\,
\mathbf{m}_a\mathbf{m}_a^{T}$, and
\begin{equation}\label{eq:pencil}
\begin{aligned}
\det(\mathcal{W}_+ - \lambda\,\mathcal{W}_-) ={}& \det[\mathbf{m}_1,\mathbf{m}_2,\mathbf{m}_3]^2\\
&\times\prod_{a=1}^{3}(\alpha^+_a - \lambda\,\alpha^-_a) .
\end{aligned}
\end{equation}
Its three roots give the ratios $\lambda_a = \alpha_a^+/\alpha_a^-$, which must be
distinct (two face-on binaries turning the same way share one; any three distinct
directions give $\det[\mathbf m_1,\mathbf m_2,\mathbf m_3] \neq 0$); at each, one
wave drops out, the null vector of what remains is the cross product of the other
two $\mathbf{m}$, and cross products of those give all three directions. For a
circular binary seen at inclination $\iota$, $|\lambda| = \tan^{\pm4}(\iota/2)$,
so the roots also give the three inclinations. Three binaries in one frequency
bin, which a single interferometer cannot tell apart, are three separate
directions to one pixel.

\begin{figure*}
\centering
\includegraphics[width=\textwidth]{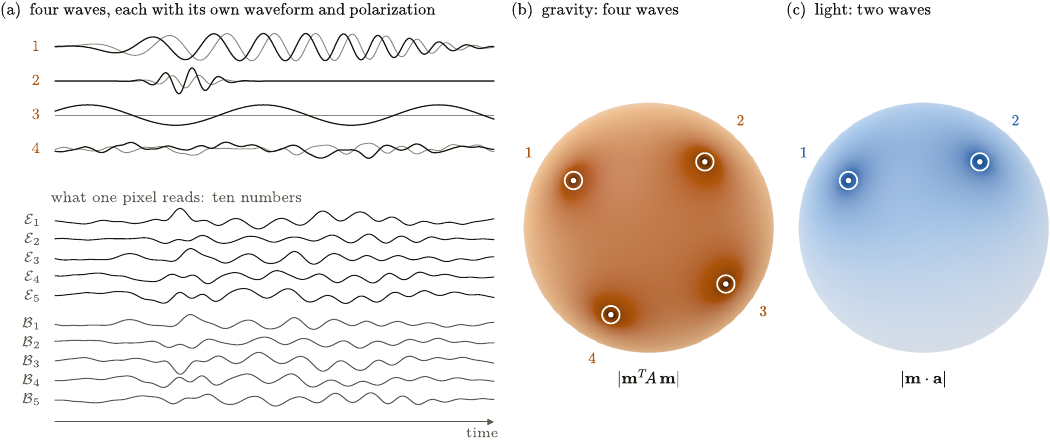}
\caption{One pixel, four waves. (a) Four plane waves arrive from four fixed
directions, each with its own waveform and polarization (strong and faint lines;
the third is linearly polarized, and its faint line is flat),
and one pixel reads the ten numbers of $\tE$ and $\tB$ while all four pass.
(b) From the readings alone: the matrix $A$ with $\mathrm{tr}(A\mathcal{W}) = 0$
for every reading, and, on the sky toward the sources, the size of
$\mathbf{m}^{T}\!A\,\mathbf{m}$, shaded over two and a half decades. It vanishes
at exactly four points, Eq.~\eqref{eq:four-waves}: the zeros found from the
readings (dots) fall on the four sources (rings). (c) Light from
the first two sources, the same way: its readings $\mathbf{E} + ic\mathbf{B}$
span a plane, the vector $\mathbf{a}$ orthogonal to it gives
$\mathbf{m}\cdot\mathbf{a}$, and that vanishes at the two sources; a third wave of
light would fill all six of its numbers and leave nothing to find.}\label{fig:voices}
\end{figure*}

Over time, four waves can be separated. If the waves come from fixed directions but carry any
waveforms at all, the readings span a subspace of the five-dimensional space of
matrices; for four waves whose waveforms are linearly independent it is
four-dimensional, and there is one matrix $A$ with
$\mathrm{tr}(A\mathcal{W}) = 0$ for every reading. Each wave's $\mathbf{m}$ then lies on
two conics,
\begin{equation}\label{eq:four-waves}
\mathbf{m}^{T}\!A\,\mathbf{m} = 0, \qquad \mathbf{m}\cdot\mathbf{m} = 0 ,
\end{equation}
and two conics meet in four points: the four directions (Fig.~\ref{fig:voices}).
For light the same argument gives two.

All three cases are one theorem. In the coordinates of Eq.~\eqref{eq:stars},
the five numbers of a reading are, up to a fixed linear map, the moments $y_j = \sum_a c_a z_a^j$,
$j = 0,\dots,4$, of the waves' amplitudes $c_a$ over their directions $z_a$,
so separating waves is Prony's problem of finding the nodes of a sum of
powers \cite{KunisPeterRomerOhe2016}: the matrix $y_{j+k}$, stacked over the
snapshots, has the polynomial with roots $z_a$ as its null vector, and when its
rank equals the number of waves that polynomial is unique. For a point sensor
of a field of spin $s$, with $2s + 1$ moments in each of $L$ independent
snapshots, this gives generically
\begin{equation}\label{eq:wave-count}
N_{\max} = \Bigl\lfloor\frac{L(2s+1)}{L+1}\Bigr\rfloor
\end{equation}
waves, and no more: $s$ at one instant, $\lfloor 2(2s+1)/3\rfloor$ at one
frequency (whose two parts $\mathcal W_\pm$ are two snapshots) and $2s$ from a
long enough history. For light that is $1$, $2$ and $2$; for
gravity, $2$, $3$ and $4$; a field of spin four would separate six waves at one
frequency. Bounds of this kind are established for electromagnetic and acoustic vector
sensors, where they depend on what is assumed of the sources' polarization
\cite{NehoraiPaldi1994,HochwaldNehorai1996}. Generic is a real condition: snapshots whose amplitudes
are all proportional, or related through the directions themselves, add
nothing, and the rank of the moment matrix tells when that has happened. With
noise of $10^{-4}$ of the signal on every component, four waves with random
waveforms are typically located to $10^{-4}$ radian from three hundred readings.

Uncorrelated sources can be separated from second moments alone. In the
frequency domain the two helicities occupy separate halves of the ten numbers,
and the brightness and the circular polarization of the sources give two
five-by-five matrices built from the same five steering vectors; when the
sources' circular fractions differ, diagonalizing one in the frame that whitens
the other separates five sources by linear algebra alone, with their directions,
brightnesses and circular fractions.

\paragraph{Lensed images at one point.} The count assumes the waves overlap in
time and frequency. The images of a chirping binary seen through a lens do
not. A galaxy splits it into two or four images about an arcsecond apart,
whose arrival times differ by hours to months; at any moment each image is at
a different stage of the same chirp, and so at a different frequency. In each
cell of time and frequency the pixel then reads a single wave, and places it to
within $1/\rho$ radian at the signal-to-noise ratio $\rho$ of that image. An
arcsecond needs $\rho \approx 2\times10^5$ at one point, where resolving the
images by the width of an aperture would need, at $100\,\mathrm{Hz}$, an array
four astronomical units across. The cells stay separate even for images only
half a second out of step; with noise each is placed to $1/\rho$. Images that overlap in frequency, as a lens of a steady
source makes them, are instead a Prony problem whose conditioning falls as a
power of their separation.

\begin{figure*}
\centering
\includegraphics[width=\textwidth]{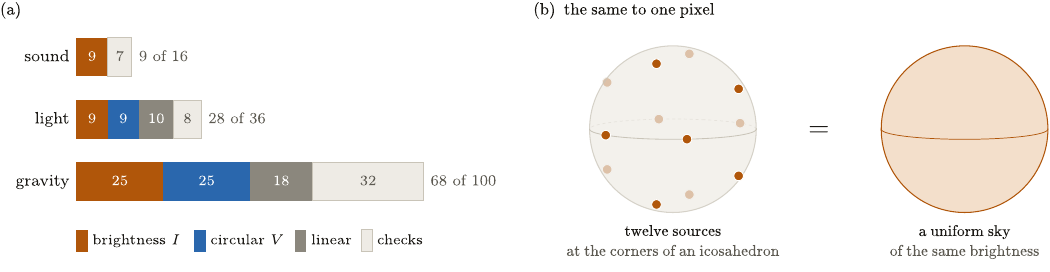}
\caption{What one pixel sees of the sky at one frequency. (a) Of the real
numbers in the spectral matrix of a point sensor, those that carry the sky's
brightness $I$, its circular polarization $V$ and its linear polarization, and
those that vanish for any sky of waves and serve as checks,
Eq.~\eqref{eq:sky-count}, for sound (a pressure and a velocity), light and
gravity. (b) What a pixel cannot see: twelve equal, unpolarized, independent
sources at the corners of a regular icosahedron give it exactly the second
moments of a uniform sky of the same total brightness, because those corners
average every polynomial of degree five or less as the whole sphere
does.}\label{fig:sky-count}
\end{figure*}

\paragraph{What one pixel sees of the sky.} For a sky full of independent
sources overlapping in frequency, what a pixel can learn at each frequency is
its ten-by-ten spectral matrix, one hundred real numbers. Split by helicity, it
holds three blocks: the brightness $I$ and the circular polarization $V$ of the
sky in two five-by-five Hermitian blocks, and the linear polarization in a
complex symmetric one. The brightness enters through the kernel
\begin{equation}\label{eq:pixel-kernel}
\begin{gathered}
\sum_{A=+,\times} e^{A}_{ij}\, e^{A}_{kl}
= P_{ik}P_{jl} + P_{il}P_{jk} - P_{ij}P_{kl},\\
P_{ij} = \delta_{ij} - \hat n_i \hat n_j ,
\end{gathered}
\end{equation}
(for polarization tensors with $e^A_{ij}e^A_{ij} = 2$),
a polynomial of degree four in the components of $\hat n$ and even, which
reaches the spherical harmonics of $I$ of degrees $0$, $2$ and $4$; the cross terms
$\langle\tE\!:\!\tB^*\rangle$, odd in $\hat n$, reach degrees $1$ and $3$, so the
pixel sees all those of degree four and below, twenty-five numbers; it
sees as many of $V$, and eighteen of the linear polarization, which carries spin
weight four and enters only at degree four. That is
\begin{equation}\label{eq:sky-count}
25 + 25 + 18 = 68
\end{equation}
numbers of the sky, all independent; the other thirty-two of the hundred vanish
for any sky of gravitational waves and are checks against sensor noise or
anything else. The brightness and the circular polarization never mix at one
pixel: one lies in the real part of the spectral matrix, the other in its
imaginary part. (They mix in the cross-correlation of two separated detectors
\cite{Seto2006,SetoTaruya2007}, through the phase between them.) The
same count for a point sensor of a transverse field of spin $s \ge 1$, with two
helicities, gives $2(2s+1)^2 + 2(4s+1)$: $28$ of $36$ for light. Sound, a
pressure and a velocity, has one longitudinal polarization and is counted
separately: $9$ of $16$ (Fig.~\ref{fig:sky-count}).

One of the sixty-eight numbers is the handedness of the whole sky. Any
sky of independent waves, of brightness $I$ and circular polarization $V$, puts exactly
$(\int V\,\dd\Omega/\int I\,\dd\Omega)\langle\tE\!:\!\tE^*\rangle$ into the imaginary part of
$\langle\tE\!:\!\tB^*\rangle$, so one pixel measures
whether the sky is chiral, which a single interferometer small against the
wavelength cannot \cite{Seto2006}.

Not every spectral matrix is a sky. Within one helicity, a sky of independent
waves gives $C = \int p(\hat n)\,\mathbf v(\hat n)\mathbf v(\hat n)^\dagger\,\dd\Omega$
with $p \ge 0$ and $\mathbf v$ the unit five-vector of a wave from $\hat n$,
and such matrices fill only part of the positive ones. For
$\mathbf u$ the five-vector of $\mathrm{diag}(1,-1,0)/\sqrt2$, every wave has
$|\mathbf u^\dagger\mathbf v|^2 \le \tfrac12$, so every sky obeys
\begin{equation}\label{eq:sky-witness}
\mathbf u^\dagger C\,\mathbf u \le \tfrac12\,\mathrm{tr}\,C ,
\end{equation}
while $C = \mathbf u\mathbf u^\dagger$, positive and of unit trace, reaches
one. It is made by two waves along $+\hat z$ and $-\hat z$ locked in phase, a
standing wave. Violating a bound of this kind rejects the picture of
independent waves (the cause may be coherence, a near field or a
miscalibration); the convex geometry is that which tells classical mixtures of
spin states from others \cite{GiraudBraunBraun2008}.

The rest of the sky is invisible to second moments. The twelve corners of a
regular icosahedron form a spherical design of degree five: they average every
polynomial of degree five or less exactly as the whole sphere does
\cite{Delsarte1977}. Twelve equal, unpolarized, independent sources at those
corners therefore give a pixel exactly the second moments of a uniform sky,
while six at the corners of an octahedron, a design of degree three only, do
not. Sources that are not Gaussian say more: the fourth moments of the
pixel are kernels of degree up to eight, whose part of degree six no
icosahedron averages. Two pixels a
wavelength apart tell the two skies apart as well, because their
cross-correlation carries the phase $e^{i\omega\hat n\cdot\Delta\mathbf x/c}$,
which no finite design averages exactly.

\begin{figure*}
\centering
\includegraphics[width=\textwidth]{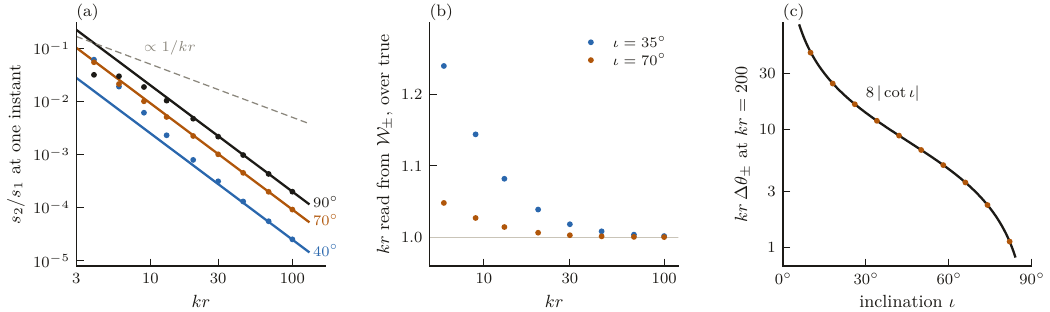}
\caption{Ranging a wave source from one pixel: the exact field of two equal
masses turning in a circle, read at reduced distance $kr$ and inclination
$\iota$ (points), against the formulas (lines). (a) At one instant, at wave
phase $\theta = 0$, the oscillating part of $\mathcal{W}$ departs from rank one
by $C(\iota, 0)/(kr)^2$, Eqs.~\eqref{eq:ranging-instant}
and~\eqref{eq:ranging-C}, not by $1/kr$ (dashed); the points approach the lines
as the next order dies away. (b) Over a cycle, the distance read from the two
frequency parts $\mathcal{W}_\pm$ alone, with no knowledge of the inclination,
over the true distance. (c) The directions read from the two frequency parts
differ by $8|\cot\iota|/kr$, Eq.~\eqref{eq:helicity-split}, here at
$kr = 200$.}\label{fig:ranging}
\end{figure*}

\paragraph{Ranging a wave source.} A single plane wave has no distance.
The field of a real source at distance $r$ is not quite a plane wave: it carries
terms falling as $1/r^2$, $1/r^3$ and beyond, organized by how they turn about
the line of sight \cite{Sachs1962}, and a pixel sees them. At one instant the
departure of the oscillating part of $\mathcal{W}$ from rank one, the ratio of its
second singular value to its first (the singular values $s_1 \ge s_2 \ge s_3$
being the square roots of the eigenvalues of $\mathcal W^\dagger\mathcal W$, not
the eigenvalues of $\mathcal W$, which all vanish for a wave), is
\begin{equation}\label{eq:ranging-instant}
\frac{s_2}{s_1} = \frac{C(\iota, \theta)}{(kr)^2} + O\bigl((kr)^{-3}\bigr),
\end{equation}
not $1/kr$: the first correction, $\mathbf m\,\delta\mathbf m^T + \delta\mathbf m\,\mathbf m^T$
with $\delta\mathbf m \propto \hat k$, equals $(\mathbf m + \delta\mathbf m)(\mathbf m +
\delta\mathbf m)^T$ to that order, and only tilts the apparent $\mathbf{m}$, which at one
instant cannot be told from a tilt of the source. The oscillating part is read
at one instant from $\dot{\mathcal W}$, which holds none of the static tide of the
pair's mass, $(c/v)^2$ times larger than the departure. For two masses turning in a
circle, seen at inclination $\iota$ and wave phase $\theta$,
\begin{equation}\label{eq:ranging-C}
\begin{gathered}
C = \frac{2\sin^2\!\iota\,\sqrt{A^2 + B^2}}{Z}, \qquad
B = 2\cos\iota\,\sin\theta\cos\theta,\\
A = (1 - 3\cos^2\!\iota)\cos^2\!\theta - 4\cos^2\!\iota\,\sin^2\!\theta,\\
Z = (1 + \cos^2\!\iota)^2\cos^2\!\theta + 4\cos^2\!\iota\,\sin^2\!\theta,
\end{gathered}
\end{equation}
which is $2$ seen edge-on (except at the phases where the wave itself passes
through zero) and, at the phases $\theta = 0$ and $\pi$, vanishes at the angle
$\cos^2\iota = 1/3$. Over a cycle more can be done. The two frequency parts
$\mathcal{W}_\pm$ (the parts at $e^{\mp i\omega t}$, whose amplitudes go as
$\cos^4(\iota/2)$ and $\sin^4(\iota/2)$) depart from rank one by
$2\tan^{\pm2}(\iota/2)/(kr)^2$, both with the same $s_2$, so that
$kr = [2\sqrt{s_1(\mathcal{W}_+)s_1(\mathcal{W}_-)}/s_2(\mathcal{W}_+)]^{1/2}$ needs no knowledge of the
inclination. And the first-order tilt, invisible at one instant, differs between
the two helicities: the directions read from the two parts differ by
\begin{equation}\label{eq:helicity-split}
\Delta\theta_\pm = \frac{8\,|\cot\iota|}{kr} .
\end{equation}
Equation~\eqref{eq:helicity-split} holds while $\tan^2(\iota/2)$ and
$\cot^2(\iota/2)$ both exceed $1/kr$; near face-on the weaker helicity's
amplitude falls as $\tan^4(\iota/2)$, so its direction, not the formula, limits
the range. A difference of directions measured at signal-to-noise ratio $\rho$ ranges the
source out to $kr$ of order $\rho$, where the rank departure reaches only $kr$
of order $\sqrt\rho$. A source seen at $\rho = 10^{3}$ can be ranged out to
several hundred reduced wavelengths: at $100\,\mathrm{Hz}$, a few hundred
thousand kilometres. Equations~\eqref{eq:ranging-C}
and~\eqref{eq:helicity-split} agree with the exact field of a turning pair, the
first at the phase $\theta = 0$ of Fig.~\ref{fig:ranging}(a), to
within a few per cent at $kr = 80$, except near $\cos^2\iota = 1/3$ where $C$
itself vanishes, and under one per cent at $kr = 200$ for $\iota \gtrsim 15^\circ$
(Fig.~\ref{fig:ranging}).

\begin{figure}
\centering
\includegraphics[width=\columnwidth]{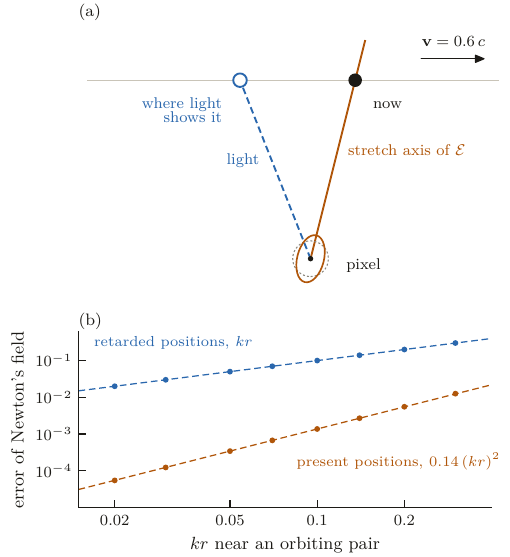}
\caption{The field of a moving mass points to its present position. (a) A mass passing a pixel at $0.6\,c$:
the stretch axis of its exact field at the pixel (a ring of free masses,
exaggerated) points at where the mass is now, while its light arrives from where
it was a light-travel time ago. (b) Near two masses in orbit, at reduced
distance $kr$, the changing part of the exact field against Newton's field of
the masses at their present positions, which it matches to order $(kr)^2$, and
at their retarded positions, which miss by $kr$.}\label{fig:present}
\end{figure}

\paragraph{The absence of gravitational aberration.} The field of a body moving uniformly is
its static field carried along, so it depends on where the body is now. The
stretch axis of $\tE$ points at the body's present position, at any speed, while its light
shows its position a light-travel time ago, displaced by the aberration angle,
about $v_\perp/c$ (Fig.~\ref{fig:present}). Near two masses in orbit the changing part of the field is
Newton's field of their present positions to order $(kr)^2$, while their
retarded positions would be off by $kr$ itself: at $kr = 0.1$, a tenth to half
of a per cent, depending on direction, against ten per cent. The first-order retardation cancels because mass is
conserved, and a term of the next order because momentum is. The gravitational Sun is therefore $20.5''$ ahead of the
optical Sun along its yearly path across the sky. Laplace took the absence of
gravitational aberration to mean that gravity travels far faster than light.
General relativity, in which gravity travels at the speed of light, predicts
the same absence at this order, through this cancellation \cite{Carlip2000}. A camera that sees mass sees
it on its own slice of simultaneity. When a body changes its motion, the field
goes on pointing at where it would have been until the news, travelling at the
speed of light as a wave, arrives.

\begin{figure*}
\centering
\includegraphics[width=\textwidth]{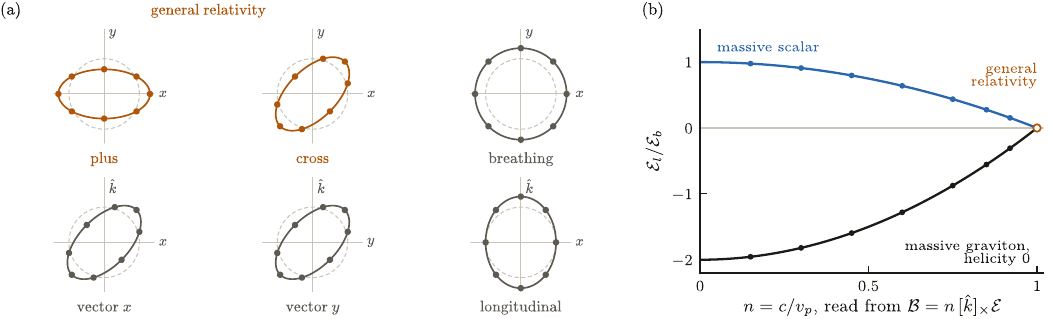}
\caption{Beyond general relativity in one reading. (a) The six polarizations a
metric theory of gravity allows \cite{EardleyLeeLightman1973}, each drawn as the
distortion it makes of a ring of free particles in the plane where it acts
(dashed: at rest; exaggerated), for a wave travelling along $\hat k$, with $x$
and $y$ across it; general relativity has only the first two. One reading gives all six, with the
direction and the phase speed, Eq.~\eqref{eq:bianchi-wave}. (b) The ratio of the
longitudinal to the breathing amplitude, and $n = c/v_p$, both from one
reading, for the helicity-zero wave of a massive graviton (black) and for a
massive scalar (blue) (points: curvature computed from the metric), against
$-2(1 - n^2)$ and $+(1 - n^2)$ (lines); general relativity is the open circle. The two differ in sign at every speed, and both ratios
vanish as the speed approaches $c$.}\label{fig:beyond}
\end{figure*}

\paragraph{Tests of general relativity from one reading.} Other theories of gravity
allow up to six polarizations, and waves that travel at other speeds
\cite{EardleyLeeLightman1973}. For any plane wave of the metric, of any
polarization and phase speed $v_p$, the second Bianchi identity gives, with no
field equations assumed,
\begin{equation}\label{eq:bianchi-wave}
\tB_{ij} = \frac{c}{v_p}\,\epsilon_{ipq}\hat k_p\,\tE_{qj} .
\end{equation}
So one reading of $\tE$ (now with a trace, six numbers) and $\tB$ (with an
antisymmetric part, eight) gives the direction, the phase speed, all six
polarizations, and five checks that they belong to one wave. Summing
$\mathbf e_j \times \mathbf b_j$ over the columns of $\tE$ and $\tB$ turns
Eq.~\eqref{eq:bianchi-wave} into a linear equation for
$\mathbf p = (c/v_p)\hat k$,
\begin{equation}\label{eq:wave-vector}
\bigl(|\tE|^2 - \tE^2\bigr)\,\mathbf p = \textstyle\sum_j \mathbf e_j\times\mathbf b_j ,
\end{equation}
whose matrix is invertible whenever $\tE$ has rank two or more; the residual
$\tB - [\mathbf p]_\times\tE$, with $[\mathbf p]_\times$ the matrix of the cross
product with $\mathbf p$, then tests that the reading is one wave. A purely longitudinal wave, $\tE \propto \hat k\hat k^{T}$,
has $\tB = 0$, and its speed cannot be read at one point. In general relativity $v_p = c$ and only the two tensor
polarizations appear. A massive graviton and a massive scalar differ even in
sign: with $n = c/v_p$, the helicity-zero wave of a Fierz--Pauli graviton
\cite{FierzPauli1939} has longitudinal and breathing amplitudes in the ratio
$-2(1 - n^2)$, a scalar wave $+(1 - n^2)$ (Fig.~\ref{fig:beyond}). Testing general
relativity this way at the level of present bounds would need extraordinary
signal-to-noise ratios, but it needs only one point.

\paragraph{Matter at the pixel.} Inside matter the pixel reads the density
locally, whatever the matter is: in full,
$\mathrm{tr}\,\tE = 4\pi G[\rho + (p_1 + p_2 + p_3)/c^2]$, with $p_a$ the
principal stresses (so $3p$ for a fluid), less $2\Omega^2$ if the pixel's frame
turns at $\Omega$. The dark matter around the Sun, $0.4\,\mathrm{GeV\,cm^{-3}}$,
gives $6\times10^{-31}\,\mathrm{s^{-2}}$, by its mass alone and with no other
interaction. Between two plates a micrometre apart the Casimir energy density $u$ is
negative; the stress across the plates is $3u$ and the two along them $-u$
each, since the field has no trace, so the sum of stresses is $u$ and the trace,
$8\pi Gu/c^2$, is $-8\times10^{-30}\,\mathrm{s^{-2}}$. The cosmological constant gives
$-\Lambda c^2 = -1\times10^{-35}\,\mathrm{s^{-2}}$. Where radiation streams
through with energy flux $\mathbf F$, as neutrinos from a supernova do, the trace
is $8\pi G|\mathbf F|/c^3$ and the antisymmetric part of $\tB$,
$-(4\pi G/c^3)\,\epsilon_{ijk}F_k$, gives the flux as a vector
(Section~\ref{sec:pixel}), so that
one reading inside the passing shell points back to the star, even when the
collapse is perfectly spherical and sends out no waves at all.

\paragraph{What no reading can tell.} All of this assumes what kind of scene
is in view. Without that assumption no finite amount of data at one event
decides. Two masses, one with the tidal weight $a$ along $\hat y$ and one with
$2a$ along $\hat z$, give $\tE = a\,\mathrm{diag}(3,0,-3)$ and $\tB = 0$; so do
two equal waves crossing in opposite directions along $\hat y$, whose magnetic
parts cancel. More is true. For every order $N$ there is a positive shell of
mass, whose field inside is exactly a constant $\tE_0$, and a pair of
counter-propagating pulses with the profile
$f(u) = [1 - 2m(u/\tau)^{2m}]\,e^{-(u/\tau)^{2m}}$, $2m > N$, whose field and
all its derivatives through order $N$ agree with the shell's at one event; the
pulses leave no lasting strain, since $f$ and $uf$ integrate to zero. What tells such scenes apart is a time
record (the pulses pass), an aperture, or knowledge that the sources are
compact and their waves outgoing. Nor does the algebraic type count bodies:
two masses on a line make the same type D as one, and the reading with rows
$(0,0,1)$, $(0,0,i)$, $(1,i,0)$ has both invariants zero, like a single wave,
but rank two and $\mathcal W^3 = 0$: type III.

\begin{figure}
\centering
\includegraphics[width=\columnwidth]{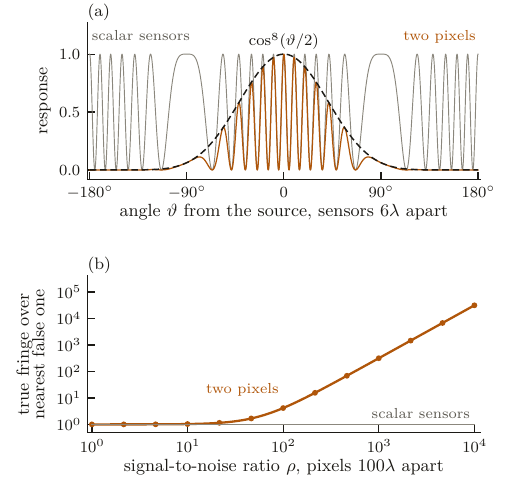}
\caption{Two pixels far apart. (a) The response of two sensors six wavelengths
apart to one source, against the angle from it in the plane of their baseline:
scalar sensors respond equally at every fringe, while for two pixels each fringe
is weighted by $\cos^8(\vartheta/2)$, the overlap of their tensor responses to
the two directions. (b) With a minimum-variance (Capon) estimator and two pixels
a hundred wavelengths apart, the true fringe over the next false one,
$1 + \rho^2[1 - \cos^8(\vartheta_1/2)]$ (line; points computed), against the
signal-to-noise ratio, for a source $55^\circ$ from broadside, where
$\vartheta_1 = 1.8\,\lambda/D$; for scalar sensors the two are equal at any
$\rho$.}\label{fig:two-pixels}
\end{figure}

\paragraph{One pixel and many.} A single pixel already does part of a camera's
work: it places one wave by Eq.~\eqref{eq:one-wave},
separates up to four from their time history, and sees the sky's brightness in
its patterns of degree four and below. An array sharpens the image by its size,
Eq.~\eqref{eq:diffraction}, and multiplies the number of sources that can be told apart: an array of $N$ pixels, wherever they
are placed and even along one line, has $5N$ independent steering vectors at
each frequency and helicity, so subspace methods separate up to $5N - 1$
uncorrelated sources (one more, as above, if their circular polarizations
differ), against $N - 1$ for scalar sensors and $3N - 1$ for sensors
of light. The tensor nature of each pixel also removes the false images of a
sparse array. Two scalar sensors far apart see a source equally well at any of
the fringes of their pattern; two pixels $D$ apart see the fringe at the
source's true direction more strongly than its neighbours, because their
response to two directions an angle $\vartheta$ apart is multiplied by
$\cos^8(\vartheta/2)$. With a minimum-variance (Capon) estimator and a source
at signal-to-noise ratio $\rho$, the true fringe stands above the next false
one by the factor $1 + \rho^2[1 - \cos^8(\vartheta_1/2)]$, where
$\vartheta_1$ is the fringe spacing, $\lambda/D$ for a source broadside to the
pair and wider away from it, so that two pixels a
hundred wavelengths apart form a telescope without ambiguity once $\rho$ exceeds
about a hundred (Fig.~\ref{fig:two-pixels}).

\paragraph{Variation across the array.} A wave of wavelength $\lambda$ changes
across an array of width $D$ by a fraction of order $2\pi D/\lambda$. The field
of a mass at distance $r$, which falls as $1/r^{3}$, changes by a fraction of
order $3D/r$. For a one-metre array, a wave at $100\,\mathrm{Hz}$ and a person
three metres away, these are $2\times10^{-6}$ and $1$. Subtracting the
average over the array therefore removes the wave and keeps the variation of
the neighbourhood. The reverse is harder: the average itself contains the pull
of everything nearby, and the person alone adds $3\times10^{-10}\,\mathrm{s^{-2}}$
to it, a million times the tidal field of the waves LIGO detects. To isolate
the wave the camera must model the nearby masses from their variation and
subtract them, which is how observatories plan to remove the changing pull of
their surroundings \cite{Harms2019,Chaibi2016}, or use the magnetic part, or
compare two arrays far apart: a wave appears in both, with a delay that gives its direction, while a nearby mass
appears in one.

\paragraph{Depth.} The same variation measures distance. For an isolated mass
the tidal field goes as $M/r^{3}$ and its gradient as $M/r^{4}$, so their
ratio gives $r$, and then $M$: a pixel and its neighbours locate and weigh a
body with no need to move the camera. This is the principle by which a
calibration rotor's distance from a detector's mirror is found from the ratio
of two of its multipoles \cite{Inoue2018}. A single pixel can range a moving
mass without neighbours, but only with its magnetic part. The electric record
alone cannot do it: the record of a mass $M$ moving along $\mathbf{x}(t)$ is
unchanged if the path is doubled in size and the mass made eight times larger,
while $\tB$ only doubles, because the speed of light supplies the scale. From Eq.~\eqref{eq:magnetic-point}, $\tB\hat n =
(3GM/cr^3)\,\hat n\times\mathbf v$ and $P\dot{\tE}\hat n = -(3GM/r^4)\,\mathbf
v_\perp$, with $P = 1 - \hat n\hat n^{T}$, so that
\begin{equation}\label{eq:one-pixel-range}
\hat n\times(\tB\hat n) = \frac{r}{c}\,P\dot{\tE}\hat n ,
\qquad r = c\,\frac{|\tB\hat n|}{|P\dot{\tE}\hat n|} ,
\end{equation}
and then $M$ from $\tE$. The stretch axis of $\tE$ gives $\hat n$ only up to
sign; reversing it leaves the left side of the vector relation unchanged and
reverses the right, so the sign that makes $r$ positive fixes $\hat n$. Motion straight
toward or away from the pixel gives no range, though it gives the time of
arrival, Eq.~\eqref{eq:contact}; and the magnetic signal, smaller by $v/c$, sets
the precision. For waves, range comes from the curvature of the wavefront, which
across an array of width $D$ amounts to a phase of order one at the distance
$D^{2}/\lambda$; beyond it range is still measured, with a fractional error of
order $\lambda r/\rho D^{2}$ at signal-to-noise ratio $\rho$. A
single pixel also ranges a wave source, from how its field departs from that of
a plane wave, Eq.~\eqref{eq:helicity-split}.

\paragraph{Front and back.} A flat array that records only the normal
component $\tE_{zz}$ cannot tell a mass in front of it from the mirror image of
that mass behind it, because the two give the same $\tE_{zz}$ on the plane. The
shear components $\tE_{xz}$ and $\tE_{yz}$ change sign between the two, so the
full tensor separates the half-spaces: a camera with no housing to block
gravity can still ignore the photographer standing behind it.

\paragraph{Three dimensions.} The pixels need not lie in a plane. A closed
shell of pixels sees the whole sky at once and has no blind side; pixels
filling a volume sample the field itself, although, as long as they stay
outside the matter, the ambiguity of Section~\ref{sec:near-field} remains. In
the thermal regime each image is a set of line integrals, the data of a medical
tomograph, and images from several positions combine into a three-dimensional
map of emissivity, with nothing hidden behind anything else.

\paragraph{Precision.} With white noise $\sigma$ on each of the ten numbers,
taken as the coefficients of $\tE$ and $\tB$ in an orthonormal basis of
symmetric trace-free tensors ($b^A_{ij}b^B_{ij} = \delta^{AB}$, so that an
off-diagonal entry carries $\sigma/\sqrt2$), and $\rho = |\mathcal{W}|/\sigma$, one pixel places one wave to within $1/\rho$ radian in
each direction, against $\sqrt2/\rho$ for a sensor of light at the same
signal-to-noise ratio; it reads its own velocity as given after
Eq.~\eqref{eq:speedometer}; and it ranges a moving mass with the precision of
Eq.~\eqref{eq:magnetic-range} below. Table~\ref{tab:one-pixel} sets the
counts and precisions of this section beside those of sensors of sound and of
light.

The Cram\'er--Rao bounds behind the next two paragraphs are in
Appendix~\ref{app:benchmarks} (Fig.~\ref{fig:separation-noise}).

\paragraph{Separation with noise.} Take a wave at $100\,\mathrm{Hz}$ of strain
$10^{-21}$ and, $3\,\mathrm{m}$ from the camera, a rotor of two
$1\,\mathrm{kg}$ masses $12\,\mathrm{cm}$ apart turning fifty times a second,
about the quadrupole of the rotor that calibrates LIGO by its pull
\cite{Ross2021}. At a camera in the rotor's plane its changing tide has the wave's frequency and a hundred times
its size. Shape alone tells an isolated wave from an isolated mass: the nearest
wave to the field of a mass, and the nearest mass to a wave, lie at half the
reading's size, so one reading of $\tE$ puts the two $\rho/2$ standard
deviations apart, with $\rho$ here the size of $\tE$ over its noise, and at $\rho = 12$ fewer than one reading in a hundred is
taken for the other. A wave and a near field together are separated by the
magnetic part, at a fixed price. Let the near field's $\tE$ at the wave's
frequency be anything at all, and its $\tB$ below the noise. Fitting both then
enlarges the error of the wave's amplitude by exactly $\sqrt2$, however strong
the near field: the near field takes the wave's $\tE$, and the wave is read from
its $\tB$, which carries half its signal. Ignored, the rotor would be read as a
wave thirty-five times the true one, for a wave arriving $35^\circ$ from the
rotor's axis on the side away from it; its own magnetic part, smaller than its $\tE$ by
about $kr$ (after Eq.~\eqref{eq:magnetic-ratio}), leaks less than $10^{-4}$ of the
wave. An array that reads only $\tE$ must instead model the rotor from its
variation, and pays more: the factor on the wave's error grows as $r/b$ for
neighbours at distance $b$, because a quadrupole's tide falls as $r^{-5}$, and
is $2.2$ for the rotor and an array a metre across, or $1.26$ with $\tB$ as well.

\paragraph{Precision of depth.} For one mass the field and its gradient
give the range exactly, $r = \sqrt{15}\,|\tE|/|\nabla\tE|$ with norms over all
components, and the Cram\'er--Rao bounds on range and mass are
\begin{equation}\label{eq:depth-bound}
\Bigl(\frac{\sigma_r}{r}\Bigr)^2 = \frac{1}{\rho_E^2} + \frac{1}{\rho_G^2},
\qquad
\Bigl(\frac{\sigma_M}{M}\Bigr)^2 = \frac{16}{\rho_E^2} + \frac{9}{\rho_G^2},
\end{equation}
where $\rho_E$ and $\rho_G$ are the signal-to-noise ratios of the field and of
its gradient, whatever the direction. A pixel with six neighbours at distance
$b \ll r$ has $\rho_E = \sqrt7\,\rho$ and $\rho_G = \sqrt{30}\,\rho\,b/r$, so
$\sigma_r/r \approx r/(\sqrt{30}\,\rho b)$. This rests on Euler's relation for a
field homogeneous of degree $-N$ about its source, $(\mathbf{x}_s -
\mathbf{x})\cdot\nabla f = N f$, with $N = 3$ for the tide of a mass, by which
geophysicists find the depth of buried sources from measured gradients
\cite{Thompson1982,Reid1990}. The magnetic part of one pixel,
Eq.~\eqref{eq:one-pixel-range}, ranges a moving mass with no neighbours to
\begin{equation}\label{eq:magnetic-range}
\frac{\sigma_r}{r} = \frac{1}{\rho_B} ,
\end{equation}
$\rho_B$ the signal-to-noise ratio of $\tB$ alone, $\sqrt3\,v_\perp/c$ times
that of $\tE$ in each reading: for a person walking at
$1.4\,\mathrm{m\,s^{-1}}$, a hundred million times worse than with neighbours
at $b = r/6$.
Bodies on one line through the pixel are the hardest case. Every derivative of
$\tE$ there has the pattern of a single mass, so field and
gradient see one body at $r_{\mathrm{eff}} = \sum_i M_i r_i^{-3} / \sum_i M_i
r_i^{-4}$, weighted toward the nearer: two equal masses $\Delta$ apart appear
as one at $r - \Delta^2/r$, and a rod pointing at the camera as a point nearer
than its centre. The spread of the depths shows first in the second
derivatives, so two equal masses on one line are told from one only when
$\Delta$ exceeds about $0.7\,(r^2/b)/\rho^{1/2}$: the square-root law that
Section~\ref{sec:near-field} found for masses side by side. A round body of any
size is a point, and its size is not measured at all.

\begin{figure*}
\centering
\includegraphics[width=\textwidth]{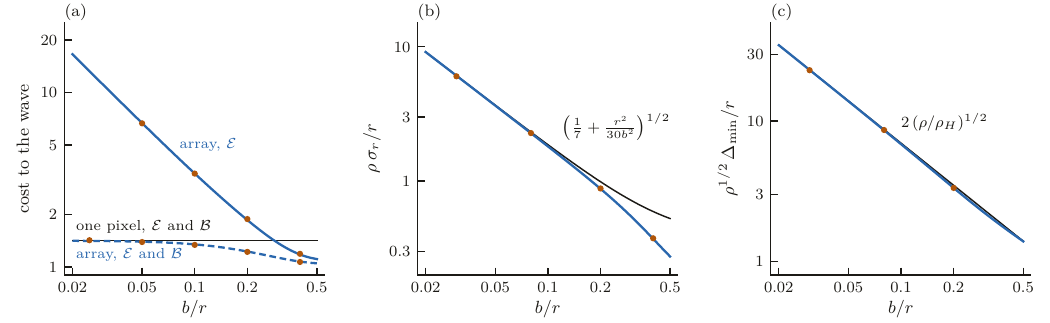}
\caption{Separation and depth with noise, against the distance $b$ of a pixel's
six neighbours over the distance $r$ of the source. Blue: Cram\'er--Rao bounds
of the full models; black: closed forms; dots: the spread of
maximum-likelihood fits to simulated noisy readings (2000 readings for each
point of (a), $10^4$ in (b) and (c)). (a) The factor by
which fitting the rotor of the text enlarges the error of a wave's amplitude:
at one pixel from $\tE$ and $\tB$, with any near field, $\sqrt2$ (the dot at
left is a simulation with the rotor present); for the array, which fits the
rotor as a point quadrupole of unknown moment and position, from $\tE$ alone
(solid) and from both (dashed). (b) The range of one mass, with $\rho$ the
signal-to-noise ratio of one pixel's reading, against
Eq.~\eqref{eq:depth-bound}. (c) The separation $\Delta_{\min}$ in depth at which
two equal masses on one line are told from one at one standard deviation.}\label{fig:separation-noise}
\end{figure*}

\begin{table}
\centering
\begin{tabular}{p{0.46\linewidth}p{0.12\linewidth}p{0.13\linewidth}p{0.14\linewidth}}
At one point & Sound & Light & Gravity \\ \hline
Numbers recorded & 4 & 6 & 10 \\
Numbers no observer can change & -- & 2 & 4 \\
Own velocity readable, components & -- & 2 & 3 \\
Waves separated at one instant & 1 & 1 & 2 \\
Waves separated at one frequency & 2 & 2 & 3 \\
Waves separated over time & 2 & 2 & 4 \\
Sky numbers per frequency (of) & 9 (16) & 28 (36) & 68 (100) \\
Direction of one wave, standard deviation & -- & $\sqrt2/\rho$ & $1/\rho$ \\
\end{tabular}
\caption{What a sensor at one point can measure, for sound (pressure and velocity),
light (electric and magnetic fields) and gravity (the ten numbers of a pixel).
Separation counts are for plane waves from distinct directions; over time the
waveforms are arbitrary. A dash marks an entry that does not
apply or is not considered here.}\label{tab:one-pixel}
\end{table} \section{A first image}\label{sec:first-image}

Because nothing absorbs or scatters, a thermal gravitational image is a line
integral. Integrating Eq.~\eqref{eq:kirchhoff} over frequency for constant
$\eta$ gives the power emitted per unit volume and solid angle,
$j_E = \alpha\sigma T^4/\pi$, where $\sigma$ is the Stefan--Boltzmann constant.
Dividing by the mean energy of a thermal quantum, $2.70\,\kB T$, gives a
number emissivity $j_N$, and the brightness of the pixel that looks along the
unit vector $\hat n$ is
\begin{equation}\label{eq:column}
N(\hat n) = \int_0^\infty j_N\bigl(s\,\hat n\bigr)\,\dd s ,
\end{equation}
in gravitons per second, per square metre of aperture, per steradian.

\begin{figure*}
\centering
\includegraphics[width=\textwidth]{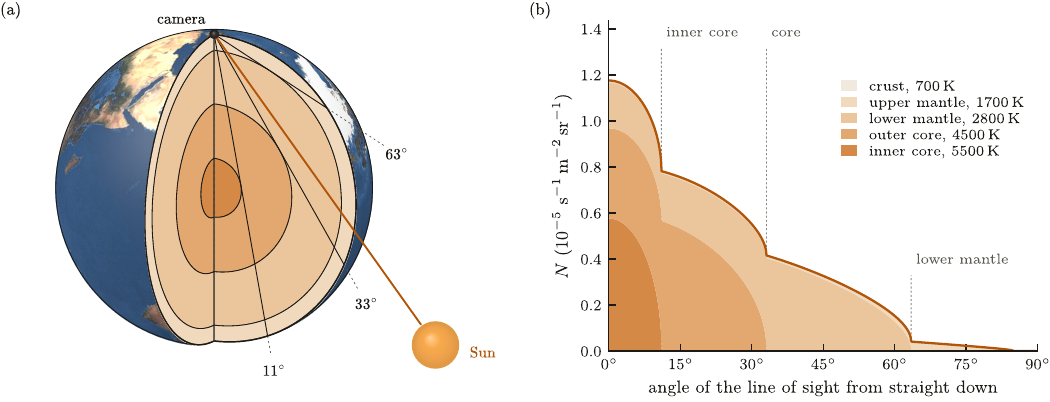}
\caption{The thermal glow of the Earth's interior seen from its surface.
(a) The model's five shells, to scale, in a globe with a quarter cut away. Every
line of sight starts at the camera on the surface; the three drawn graze the
boundaries of the inner core, the core and the lower mantle, which they meet
at $\arcsin(r/R)$ from straight down: $11^\circ$, $33^\circ$ and $63^\circ$. At an equinox the
line to the Sun's core leaves $40^\circ$ from straight down, as in
Fig.~\ref{fig:sun-at-midnight}, and misses the core. The Sun's size and
distance are schematic; the surface is NASA's Blue Marble. (b) The brightness,
Eq.~\eqref{eq:column}, against the angle of the line of sight, with each
shell's share shaded in its colour in (a). Its kinks fall exactly at the
grazing angles, so their places are a measurement of the radii that does not
depend on the friction, here the most that each shell's stiffness allows, which
sets only their heights.}\label{fig:earth-glow}
\end{figure*}

Figure~\ref{fig:sun-at-midnight} evaluates Eq.~\eqref{eq:column} for an
observer on the night side of the Earth, at latitude $40^\circ$ at local
midnight at an equinox. The Earth is modelled as five uniform shells with rounded textbook
radii and temperatures, from a crust at $700\,\mathrm{K}$ to an inner core at
$5500\,\mathrm{K}$. Looking straight down, the line of sight runs through
$12{,}700\,\mathrm{km}$ of rock and iron, and the expected brightness is at
most $1.2\times10^{-5}$ gravitons per second per square metre per steradian,
each shell being given the most that its stiffness allows (below).
Lines of sight that miss the core are fainter (Fig.~\ref{fig:earth-glow}). The
Sun radiates of order $10^{8}\,\mathrm{W}$ in gravitational waves
\cite{GarciaCelyRingwald2025,Steane2024,Weinberg1965}, about
$4\times10^{-16}\,\mathrm{W\,m^{-2}}$ at the Earth: roughly one graviton per
square metre per second, arriving from a patch of sky a tenth of a degree
across. Its surface brightness, about $4\times10^{5}$ gravitons per second per
square metre per steradian at the centre of the core in our model, is more
than $10^{10}$ times that of the Earth's interior, so the Sun dominates the thermal
gravitational sky by day and by night.

The Moon, in light the brightest thing in the night sky, is faint in thermal
gravitational radiation: its centre is about eighty
times fainter than the ground underfoot, because its interior is cooler,
$1200$--$1700\,\mathrm{K}$ in our model, and a line of sight through it is a
quarter as long.

The shells' radii and densities are rounded from the Preliminary Reference
Earth Model \cite{DziewonskiAnderson1981}. Two assumptions carry most of the
uncertainty. The Earth's internal friction
at thermal frequencies is not known. Each shell is therefore given the
most that its stiffness allows, Eq.~\eqref{eq:glow-bound}, between $1.6$ and
$3.4\times10^{-4}\,\mathrm{Pa\,s}$ (see \emph{What the Earth's materials
allow}, below), so that every brightness of the Earth in this section is an
upper bound. The Sun's
emission is spread uniformly over the inner fifth of its radius, where the
true profile is peaked toward the centre.

\begin{figure}
\centering
\includegraphics[width=\columnwidth]{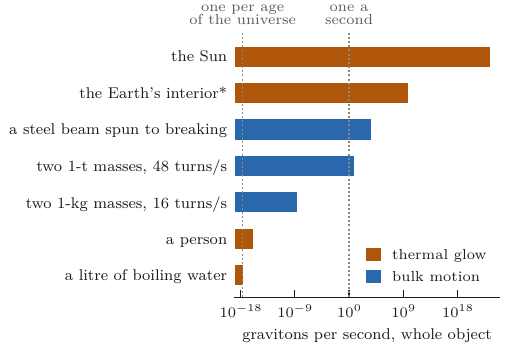}
\caption{Gravitons emitted per second by whole objects, on a logarithmic
scale spanning forty powers of ten. The spinning masses radiate by bulk
motion, Eq.~\eqref{eq:dumbbell}; the others thermally,
Eq.~\eqref{eq:kirchhoff}. The person, taken as seventy litres of water, and
the litre of water have the friction of water (Section~\ref{sec:thermal}).
The Earth's value (marked with an asterisk) depends on its assumed friction
and is an upper bound. The beam weighs 490 tonnes; the pairs of masses are
of one tonne, two metres apart, and of one kilogram, a metre
apart.}\label{fig:budget}
\end{figure}

\paragraph{The graviton budget.} The image is an expectation value. Figure~\ref{fig:budget}
sets the numbers of gravitons emitted side by side, and Table~\ref{tab:budget}
the numbers a camera would receive in each of the scenes of this paper.
The Sun delivers about one graviton per square metre per second. The whole
Earth below delivers at most one every twenty hours,
$3.6\times10^{4}$ per square metre in eighty years. That is a coarse picture: picking out features of
ten per cent contrast at five standard deviations against a known level takes
about $2500$ counts each, so a lifetime's exposure resolves about fourteen picture
elements. Everyday objects in a room take millions of years
for a single graviton. These counts assume no other background. If the
primordial glow of Section~\ref{sec:vistas} exists, its
$3.6\times10^{14}$ gravitons per second per square metre per steradian dwarf
every one of them; but it is cold, and an ideal filter passing only frequencies
above two terahertz leaves $4\times10^{-43}$ of it, fainter than anything in
this paper, while keeping $98\%$ of the gravitons from a body at room
temperature, and more from hotter ones (with the
friction taken as constant across the band). Its fluctuations, not its known
mean, are what such a filter must remove.

\begin{table}
\centering
\begin{tabular}{p{0.42\linewidth}p{0.22\linewidth}p{0.26\linewidth}}
Scene, and what is counted & Regime & One graviton per square metre every \\ \hline
The Sun at midnight: the Sun's core & thermal & second \\
The Sun at midnight: the whole Earth below & thermal & 20 hours, or more \\
The closed furnace: the hot iron, at $3.9\,\mathrm{m}$ & thermal & $1.1\times10^{8}$ years \\
Which way it turns: one turning pair, at $4.5\,\mathrm{m}$ & waves & $4\times10^{7}$ years \\
The other scenes & near field & none needed \\
\end{tabular}
\caption{The graviton budget of the scenes of this paper, for a detector of one
square metre that collects from every direction. The thermal rates take for the
Earth's shells the most their stiffness allows, and for the
hot iron the estimate of Section~\ref{sec:thermal}. The turning pair is two steel balls of
$33\,\mathrm{kg}$, $0.44\,\mathrm{m}$ apart, turning once a second and seen along
their axis; the rate is that of their far field, although at this distance the
camera is deep inside their near zone. A flat detector facing the ground would collect each direction in
proportion to the cosine of its angle from straight down, and would wait about
$1.3$ times as long for the Earth. The near field is a static field, not
radiation: what limits it is noise, Eq.~\eqref{eq:resolution}, not the number
of gravitons.}\label{tab:budget}
\end{table}

\paragraph{Recovering the layers.} A camera on the surface of a round planet
needs no other viewpoint to see inside it. The line of sight at angle $\theta$
from straight down passes the centre at the distance $b = R\sin\theta$ and
crosses the planet along the whole chord at that distance, so for an emissivity
that depends only on the radius, Eq.~\eqref{eq:column} becomes
\begin{equation}\label{eq:abel}
N(b) = 2\int_b^R \frac{j_N(r)\,r\,\dd r}{\sqrt{r^2 - b^2}} ,
\end{equation}
the Abel transform of the profile $j_N(r)$, which can be inverted:
\begin{equation}\label{eq:abel-inverse}
j_N(r) = -\frac{1}{\pi}\int_r^R \frac{\dd N}{\dd b}\,\frac{\dd b}{\sqrt{b^2 - r^2}} .
\end{equation}
The planet's symmetry supplies the other viewpoints that tomography would need.
For shells of uniform emissivity the inversion is a peeling. The line of sight
that grazes the bottom of a shell crosses only that shell and those above it, so
the crust's emissivity is read first and each deeper one in turn, as in the
onion-peeling reconstructions of flames and plasmas \cite{Dasch1992}. Where the
emissivity jumps, at a boundary of radius $r$, $\dd N/\dd b$ diverges as
$(r - b)^{-1/2}$: the brightness has a kink at $\sin\theta = r/R$, and these
kinks are those of Fig.~\ref{fig:earth-glow}. Their places are geometry,
the radii of the boundaries; the friction, the temperatures and the exposure set
only their heights.

The heights measure a product. From the definitions above,
\begin{equation}\label{eq:jN-friction}
j_N = \frac{16\,G\,\eta\,\sigma T^3}{2.70\,\kB\,c^3} ,
\end{equation}
so counted gravitons give $\eta T^3$ in each shell, and their energies give
$\eta T^4$. If the friction is flat across the thermal band, the two together
give each shell's temperature, from the mean energy $2.70\,\kB T$ of the
gravitons it sends, and then its friction. The camera is then a thermometer for
the deep Earth and a viscometer for its friction at terahertz frequencies, which
no seismometer reaches. If the friction varies across the band, each shell's
spectrum is $\alpha(\omega)$ times a Planck spectrum, Eq.~\eqref{eq:kirchhoff},
and the temperature trades off against the shape of $\alpha$.

\begin{figure}
\centering
\includegraphics[width=\columnwidth]{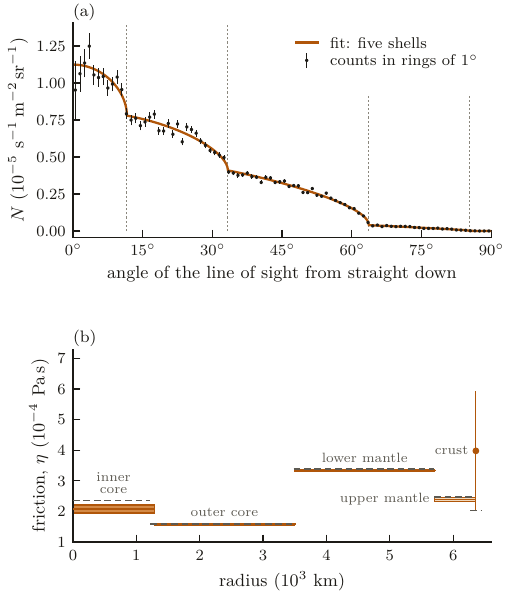}
\caption{The thermal Earth, inverted, in a simulation. (a) Eighty years of
gravitons on a detector of one square metre that collects from every
direction, pooled in rings of one degree about straight down (dots, with
Poisson errors; $35{,}619$ in all), and the maximum-likelihood fit of five
uniform shells, radii and emissivities together (line), Eq.~\eqref{eq:abel}.
Dotted: the fitted boundaries, at $\arcsin(r/R)$. (b) Each shell's friction,
read from its fitted emissivity at the model's temperature,
Eq.~\eqref{eq:jN-friction}, against radius. The boxes span the fitted radii and
one standard deviation; the dashed grey lines are the frictions given to the
model, each shell's bound (for the crust, too thin to draw, a short dash across
its bar). The radii fitted to this simulated sample are $1281 \pm 41$, $3499 \pm 28$,
$5709 \pm 5$ and $6350 \pm 3\,\mathrm{km}$, against the model's $1222$, $3480$,
$5701$ and $6346$. The crust, $25\,\mathrm{km}$ thick, sends only about twelve of
the gravitons.}\label{fig:earth-inverted}
\end{figure}

Figure~\ref{fig:earth-inverted} shows what a lifetime gives: eighty years of
counts on a square metre that collects from every direction (about
$3.6\times10^4$ gravitons with the shells at their bounds, the Sun's path
across the ground masked), fitted by maximum likelihood with five shells, radii
and emissivities together. In rings of one degree such a fit is
expected, from the Fisher information of the model, to place the boundary of
the core to within $29\,\mathrm{km}$ and the top of the lower mantle to within
$5\,\mathrm{km}$ (one standard deviation), and to measure the
emissivity of the lower mantle to $0.9\%$, of the outer core to $1.8$,
of the upper mantle to $3$, of the inner core, seen only within $11^\circ$ of straight
down, to $6$, and of the thin crust hardly at all, to $56\%$; with the
temperatures known, these are also the errors of the friction. The errors scale
as $1/\sqrt{\eta\tau}$ with the friction and the exposure time. The fourteen
picture elements counted above are what a lifetime gives for a scene that is not known in advance. A planet known to be layered
spends the same gravitons on nine numbers, as a simple scene does in the near
field (Section~\ref{sec:near-field}). Departures from spherical symmetry, from
the planet's flattening to the slabs and plumes of the mantle, would need
cameras at several places, and are tomography proper.

\paragraph{What the Earth's materials allow.} The placeholder of
Section~\ref{sec:thermal}, $10^{-3}\,\mathrm{Pa\,s}$, would overstate the
deep Earth. By Eq.~\eqref{eq:glow-bound}, matching its count of gravitons needs
$0.9\,\mathrm{TPa}$ of relaxing stiffness at $2800\,\mathrm{K}$ and
$1.7\,\mathrm{TPa}$ at $5500\,\mathrm{K}$, several times the shear stiffness of
any shell. The figures of this section grant each shell all of the shear
stiffness at its base, and the core the weight of two free electrons per atom,
$0.2\,\mathrm{TPa}$, placed at the best frequency: $16$ to $34\%$ of the
placeholder's count, shell by shell. That is the most the Earth can send, not
an estimate of what it does; with the placeholder a lifetime would have brought
$1.4\times10^5$ gravitons and found the boundary of the core to within
$6\,\mathrm{km}$. Real spectra fall further below. The mantle is an insulator whose vibrations end
near $33\,\mathrm{THz}$, twice that for pairs, while at $2800\,\mathrm{K}$ its
glow would peak in number near $90\,\mathrm{THz}$; and the electrons of the
liquid iron core, with a resistivity of order a micro-ohm metre
\cite{Pozzo2012}, collide every fraction of a femtosecond and spread their
weight far beyond the band of heat, to about $3\%$ of the placeholder's
friction, a fifth of what the figures grant it. In counts the core may then
hardly stand out from the mantle. In
colour it does. The core's gravitons, from electrons whose friction is flat
across the band, carry about $2.70\,k_BT \approx 1\,\mathrm{eV}$ at the outer
core's $4500\,\mathrm{K}$; the mantle's,
confined below its highest vibrations, $0.09$ to $0.17\,\mathrm{eV}$. The
boundary of the core, $33^\circ$ from straight down, is a step in the colour of
the glow by a factor of five to twelve, for any resistivity between half a
micro-ohm metre and three.

\paragraph{Arrival and absorption.} The counts of this section are of gravitons
that arrive, and here the premise of an ideal pixel asks the most. A detector
made of matter absorbs through the same friction by which matter glows, and the
sum rule that bounds the glow bounds the absorption (Section~\ref{sec:thermal}). Across
the band of room-temperature heat, $k_BT/\hbar = 4\times10^{13}\,\mathrm{s^{-1}}$
wide, a metre of a solid with $30\,\mathrm{GPa}$ of relaxing stiffness stops no
more than about $1.5\times10^{-37}$ of what crosses it, and a metre of diamond
not twenty times more. A cubic metre of such a detector, crossed by one graviton
a second, would wait $2\times10^{29}$ years for its first count. Dyson, and
Rothman and Boughn, reached the same verdict for detectors of other kinds
\cite{Dyson2013,RothmanBoughn2006}. The thermal pictures of this paper are
pictures of what is there to be seen, not of what a detector made of matter
could record.

\paragraph{Counting or recording.} These budgets count gravitons, while the
array of Section~\ref{sec:no-lens} records the field at each pixel and
combines the records afterwards. In the thermal regime the two are in
tension. The radiation is so weak that each of its modes holds
$10^{-30}$ gravitons or fewer on average, and any device that records both quadratures
of a field at a pixel must add at least half a quantum of noise per mode
\cite{Caves1982}; recorded pixel by pixel, a thermal gravitational image would
be buried in that noise. Counting avoids the noise but loses the phase that
Eq.~\eqref{eq:beam} needs. For weak thermal light the same tension is known:
combining the pixels coherently before detection, as a lens does, extracts
information in proportion to the occupation, whereas recording each pixel
separately extracts it only in proportion to its square
\cite{Tsang2011,CarneyDomckeRodd2024}. A thermal gravitational camera
therefore needs either pixels joined coherently into one quantum receiver, as
quantum repeaters would join the stations of an optical interferometer
\cite{Gottesman2012}, or a
converter that turns each graviton into a photon travelling the same way, as a
strong magnetic field does, so that ordinary optics can focus it
\cite{Dyson2013}. The near field, a static field rather than radiation, is not
affected.

A counting pixel still learns where each graviton came from. One graviton of
helicity two from $\hat n$ excites the five local modes of its helicity in the
state of Eq.~\eqref{eq:square}, a coherent state of spin two
\cite{Arecchi1972}, and the measurement made of all such states, equally
weighted over the sky, is complete. Labelling each click by the direction
opposite to that of its coherent state, it clicks at the angle $\vartheta$ from
$\hat n$ with probability density $(5/4\pi)\cos^8(\vartheta/2)$, and adds no
noise: an empty mode never clicks. Each graviton then carries $1.17$ bits about
its direction, against $0.62$ for a photon at a point sensor of light and none
for a scalar, $\log_2(2s+1) - 2s/[(2s+1)\ln 2]$ for spin $s$, and Fisher
information $s$ about each angle, half the quantum limit $2s$ for one angle
alone. A square metre of such independent pixels finds the Sun's core through
the Earth at midnight, at one graviton a second, to a degree in half an hour,
with no coherent combination at all; it sees the sky only up to degree four,
the twenty-five numbers of Section~\ref{sec:one-pixel}, which is enough for a
single bright source but not for an image.

 \section{What the camera can do that light cannot}\label{sec:affordances}

Table~\ref{tab:affordances} collects what follows from the preceding sections
for someone holding the camera.

\begin{table}
\centering
\begin{tabular}{p{0.26\linewidth}p{0.4\linewidth}p{0.22\linewidth}}
The camera can & Because & Regime \\ \hline
See through anything & almost nothing absorbs or scatters gravity & near field, thermal \\
Find what is hidden & mass has one sign and no wall screens its pull, though its arrangement can be disguised & near field \\
Weigh by looking & the signal is set by mass, not by surface & near field \\
Ignore images & a reflection has no mass, and a screen's picture next to none & all \\
Read temperature inside & hot bodies are transparent to their own glow, given the material & thermal \\
Tell materials by their friction & emission follows the friction at the frequencies of heat & thermal \\
Read spin and its sense & polarization follows the motion of the source & waves \\
See flow inside a sealed body & the magnetic part of the field is made by moving mass, though opposite flows can cancel outside & near field \\
See what emits no light & all energy gravitates & near field \\
Read interiors by their tremor & the thermal motion of a body's mass, at a known temperature, gives its moments & near field \\
\end{tabular}
\caption{What a gravitational camera affords, and why.}\label{tab:affordances}
\end{table}

The line of the table on what emits no light includes light itself. A beam of power $P$ carries
energy and an equal pressure along its length, and to a static observer beside
it, far nearer to it than to the bench that holds its ends apart, both gravitate: it pulls like a line of matter of $2P/c^{3}$ per metre,
twice what its energy alone would suggest \cite{TolmanEhrenfestPodolsky1931}.
An infrared beam that no camera can see from the side is, for this one, a
faint line; for a $100\,\mathrm{kW}$ beam a metre away, a tide of
$10^{-30}\,\mathrm{s^{-2}}$, a part in $10^{22}$ of the room's, visible only by
subtracting the reading with the beam off. Its field has the form of a plane wave's rather than a
mass's: beside the beam the tidal tensor has eigenvalues
$(-1, 1, 0)\times 4GP/c^{3}b^{2}$ at distance $b$, a stretch along the line to
the beam, a squeeze across both it and the beam, and nothing along the beam,
and the magnetic part is just as large. Reversing the beam reverses the magnetic part and leaves the electric
part alone, so the camera tells from the side which way an invisible beam is
travelling; in a standing wave between two mirrors, as in an interferometer's
arms, the magnetic part cancels.

The same reasoning tells what the camera cannot do. It cannot read a page,
recognize a face by its colouring, or see a picture on a screen: the strokes
of ink are far finer than the blur, the light carries mass-energy but far too
little against the screen, and everything that light carries by reflection
from surfaces is absent.

Within each channel there are also scenes that the camera cannot tell apart at
any sensitivity. Table~\ref{tab:null} collects them, with what each channel does fix and what breaks each tie. The blind
spots of one channel are covered by another: what the near field cannot place
inside a body the glow can, what the glow cannot weigh the near field can, and
what does not radiate is still felt as a pull.

\begin{table*}
\centering
\begin{tabular}{p{0.17\linewidth}p{0.25\linewidth}p{0.27\linewidth}p{0.23\linewidth}}
Channel & Fixes & Cannot tell apart & Broken by \\ \hline
Near field, electric part, outside the matter & the harmonic part of the density & a nugget, a flush and a skin; a shell and a ball; every round body and a uniform ball & spin, through the moment of inertia and the moments like it; heat, through the tremor's moments; the glow; a tide applied from outside, or a mass that passes (Section~\ref{sec:second-order}); a pixel inside, $\mathrm{tr}\,\tE = 4\pi G\rho$ \\
Near field, magnetic part, outside the matter & at most the corresponding part of the flow of mass & a ball and a shell turning in opposite senses with no total angular momentum; spherical bodies of equal angular momentum; any confined flow that is the same all round an axis and turns in its meridian planes & two tides applied in either order (Section~\ref{sec:second-order}); a pixel inside, $\tB_{[ij]} \propto \epsilon_{ijk}\rho v_k$ \\
Waves & the stress transverse to the line of sight, on the light cone & steady motion in a straight line; spherical pulsation; pressure; a body turning steadily about an axis of symmetry & the near field of the same motion, except for a spherical pulsation, which changes nothing outside the body \\
Thermal glow & line integrals of $\eta T^3$ (counts) and $\eta T^4$ (energy) & friction from temperature, without the spectrum; mass, which does not glow; dark matter without collisions, which has no friction & the spectrum; the near field \\
Every local channel & curvature & a straight cosmic string and empty space & what lies behind it: double images, a step in a background's temperature \\
One pixel & the sky's harmonics of degree four and below & twelve sources at the corners of an icosahedron and a uniform sky & an array \\
\end{tabular}
\caption{What each channel of the camera fixes, what it cannot tell apart at
any sensitivity, and what breaks the tie, collected from
Sections~\ref{sec:near-field} to~\ref{sec:first-image}, from
Section~\ref{sec:second-order} and, for the string, from Section~\ref{sec:vistas}. The harmonic part of
the density is that of Eq.~\eqref{eq:split}; the nugget, the flush and the skin
are those of Fig.~\ref{fig:same-outside}.}\label{tab:null}
\end{table*}
 \section{Astrophysical and cosmological scenes}\label{sec:vistas}

The scenes so far are rooms and planets. This section follows the same
equations to astrophysical scales, in problems that
have exact or closed-form solutions.

\begin{figure*}
\centering
\includegraphics[width=\textwidth]{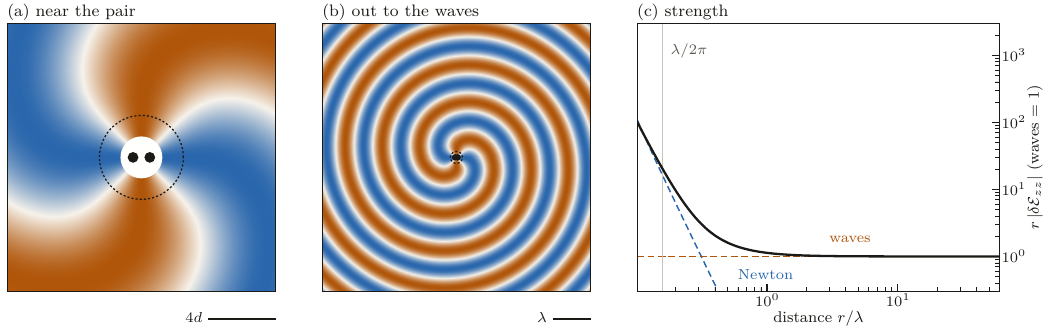}
\caption{Two black holes of thirty solar masses, ten seconds before they
merge, in the plane of their orbit: the changing part of the tidal field
$\tE_{zz}$ (across the plane), from the linearized solution of
Eq.~\eqref{eq:multipole}. Colour gives the phase, orange for stretch and blue
for squeeze, scaled at each place by the local strength. (a) Near the pair,
whose separation is $d$, the pattern turns rigidly with it; beyond the dotted
circle, $r = \lambda/2\pi$, it begins to wind. (b) Farther out it is the spiral
of the waves. (c) The strength along a line in the plane, times $r$: Newton's
$r^{-5}$ near the pair and the waves' $r^{-1}$ far from it, the two laws
crossing at $0.3\,\lambda$, twice the radius of the dotted circle. The field is an
exact solution of linearized gravity truncated at the mass quadrupole, which
this close to a merger is a guide to the full solution, not a substitute for
it.}\label{fig:binary-field}
\end{figure*}

\paragraph{A pair of black holes, from the near zone to the wave zone.} Outside any compact
source, linearized gravity has an exact solution organized by multipoles
\cite{Thorne1980}. Kept to the order of the mass quadrupole $I_{ij}$, with
$u = t - r/c$ and $\hat n$ the direction from the source, the trace-reversed
perturbation in harmonic gauge is
\begin{equation}\label{eq:multipole}
\begin{aligned}
\bar h^{00} &= \frac{4G}{c^2}\Bigl[\frac{M}{r} + \frac{1}{2}\,\partial_i\partial_j\frac{I_{ij}(u)}{r}\Bigr],\\
\bar h^{0i} &= \frac{2G}{c^3}\Bigl[\frac{\dot I_{ij}(u)\,\hat n_j}{r^2} + \frac{\ddot I_{ij}(u)\,\hat n_j}{c\,r}
+ \frac{(\mathbf L\times\mathbf x)_i}{r^3}\Bigr],\\
\bar h^{ij} &= \frac{2G}{c^4}\,\frac{\ddot I_{ij}(u)}{r},
\end{aligned}
\end{equation}
with $M$ the mass, $\mathbf L$ the angular momentum and $I_{ij} = \int\rho\,
x_ix_j\,\dd V$ the second moment of the mass. For a circular orbit its trace
is constant, and then it changes only the gauge outside the source, not the
curvature; for a source whose trace
varies, $I_{ij}$ should be its trace-free part. The solution satisfies the gauge
condition exactly, and its curvature gives the tidal field in every zone at once
\cite{Teukolsky1982}, within linearized gravity and this truncation of the
multipoles. Figure~\ref{fig:binary-field} shows it in the plane
of an orbit, for two black holes of thirty solar masses each about ten seconds
before they merge, when they are $d = 2200\,\mathrm{km}$ apart and move at a tenth
of the speed of light; their waves are $35{,}000\,\mathrm{km}$ long. Within a
reduced wavelength, $\lambda/2\pi$, the changing part of the field is Newton's
tide of two masses, turning rigidly with them and falling as $r^{-5}$. Beyond
it the pattern winds into a two-armed spiral whose strength falls only as
$r^{-1}$: the waves. The two laws are equal where
$G\,\Delta I/r^5 \sim G\,\Delta I\,\omega^4/c^4 r$, with $\Delta I$ the difference of the principal values of $I_{ij}$, that is at $r \sim c/\omega = \lambda/2\pi$; with the
numerical factors they cross at $0.3\,\lambda$ in the plane of the orbit
(Fig.~\ref{fig:binary-field}(c)).

This marks a crossover between the two ways the camera sees, not a sharp
edge. Well inside it the near-field imaging of Section~\ref{sec:near-field}
applies, and an array could resolve the pair as two bodies, if its
signal-to-noise ratio and width meet the blur law there; well outside it,
Eq.~\eqref{eq:unresolved} holds and the pair is a point whose polarization
tells the axis and sense of its orbit. Being within about a sixth of a
wavelength is needed to see two black holes as two, but it is not enough by
itself. In the near zone the field of Eq.~\eqref{eq:multipole} is Newton's
field of the two masses, with errors of order $(d/r)^2$ and $(\omega r/c)^2$, and far away it is
the quadrupole wave, with an error of order $\lambda/r$ and with
$|\tB| = |\tE|$.

One pixel on the axis of the orbit follows the crossover in its four
principal null directions.
There the reading is the pair's static tide plus the wave,
$\mathcal W = (GM/r^3)\,\mathrm{diag}(1,1,-2) + h\,\mathbf m_0\mathbf m_0^T$ with
$\mathbf m_0 = (1, i, 0)$, and Eq.~\eqref{eq:stars} factors:
$\mathbf m^T\mathcal W\mathbf m = 4z^2(hz^2 - 3GM/r^3)$. Two of the four
directions lie on the direction of the wave from the start; the other two, at
$z = \pm(3GM/r^3h)^{1/2}$, turn about the line of sight in step with the orbit
and move round the sky to join them as the wave outgrows the pull, so the type goes from
D through II toward N. They cross the sky's equator where $|h| = 3GM/r^3$, the
wave's stretch one and a half times the static stretch along the line of sight,
which is not at $\lambda/2\pi$: the static tide of the whole
mass exceeds the changing quadrupole there by $(c/v)^2$, and the wave overtakes
it only near $(\lambda/2\pi)(c/v)$, ten times farther for the pair of
Fig.~\ref{fig:binary-field}. The magnetic part has no tide of the mass, only
that of the spin, $G|\mathbf L|/cr^4$, and its crossover from that to the wave falls near
$\lambda/2\pi$ whatever the speed.

\begin{figure}
\centering
\includegraphics[width=\columnwidth]{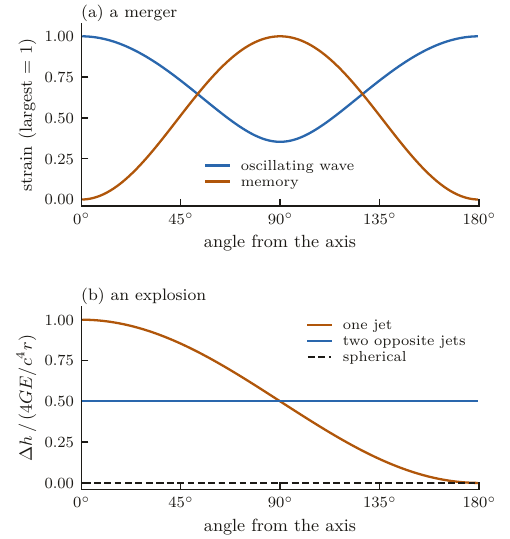}
\caption{The memory, Eq.~\eqref{eq:memory}, against the direction of the
camera. (a) A merger: the oscillating wave is strongest along the orbit's
axis, the memory, Eq.~\eqref{eq:merger-memory}, in its plane. (b) An
explosion whose energy leaves in one jet, in two opposite jets, or evenly in
all directions, in units of $4GE/c^4 r$.}\label{fig:memory}
\end{figure}

\paragraph{Memory.} Radiation that escapes to infinity
carries away mass, and a camera it passes is left permanently deformed: the
memory \cite{ZeldovichPolnarev1974,Christodoulou1991,Thorne1992}. For energy radiated with angular
distribution $\dd E/\dd\Omega'$, at nearly the speed of light, the change in
strain seen from direction $\hat N$ at distance $r$ is
\cite{Thorne1992,Epstein1978}
\begin{equation}\label{eq:memory}
\Delta h_{ij}^{\TT} = \frac{4G}{c^4 r}\int \frac{\dd E}{\dd\Omega'}
\left[\frac{\hat n'_i \hat n'_j}{1 - \hat n'\cdot\hat N}\right]^{\TT}\dd\Omega' .
\end{equation}
Applied to the waves of a merger themselves, taken to have the inspiral's pattern of power,
$(1+\cos^2\iota)^2/4 + \cos^2\iota$, it gives
\begin{equation}\label{eq:merger-memory}
\Delta h_+ = \frac{G\,\Delta E}{24\,c^4 r}\,\sin^2\iota\,\bigl(17 + \cos^2\iota\bigr),
\end{equation}
with $\Delta E$ the energy radiated, the shape found by Wiseman and Will \cite{WisemanWill1991,Favata2009}; here and below the first axis of $\Delta h_+$ is the source's axis as seen on the sky, and $\Delta h_\times = 0$. It is largest
seen edge-on, where the oscillating wave is weakest (Fig.~\ref{fig:memory}).
A camera that records the field, not the strain, sees the memory as a burst of
$\tE$ whose second time integral does not return to zero. The memory has a partner
of the other parity, the spin memory \cite{PasterskiStromingerZhiboedov2016,Nichols2017}:
a lasting offset not in the strain but in its time integral, the third
integral of the field. For a pair that does not precess its pattern goes as
$\sin^2\iota\cos\iota$: it vanishes seen face-on and edge-on, peaks at
$\cos\iota = \pm1/\sqrt3$, and changes sign between the two sides of the
orbit. The displacement memory, even under $\iota \to \pi - \iota$, cannot tell
which way the pair turned; the spin memory records it.

\paragraph{An exploding star.} A spherical collapse or explosion radiates
nothing: by Birkhoff's theorem the field outside a spherical body is that of a
point mass, whatever happens within. It does change once. A core collapse
sends out some $3\times10^{46}\,\mathrm{J}$ in neutrinos, a sixth of a solar
mass, as a thin shell moving at nearly the speed of light, and outside the
shell the field is that of the original mass, inside it that of the remnant
\cite{Vaidya1951}. A near-field camera sees the star lose the neutrinos'
mass at the moment the shell passes the camera, not before: it weighs the
burst as it arrives. While the shell passes, the camera also feels the
neutrinos themselves. Their flux of energy, $F = L/4\pi r^2$ at luminosity
$L$, enters the Ricci part of the curvature and squeezes the camera evenly
across their direction of travel, $\tE_{ij} = (GL/c^3r^2)(\delta_{ij} - \hat
n_i\hat n_j)$, while the antisymmetric part of $\tB$ points to the star
(Section~\ref{sec:one-pixel}). From ten kiloparsecs this squeeze,
over a burst of ten seconds, is some $10^{11}$ times the change of pull it leaves behind. If the neutrinos leave unevenly the explosion also leaves
memory \cite{Epstein1978,Turner1978}. A narrow jet of energy $E$ leaves
$\Delta h_+ = (2GE/c^4 r)(1 + \cos\theta)$ at angle $\theta$ from it, largest
just off the line it travels along (exactly on that line symmetry allows
none, and a jet of finite width turns the memory off within its own width
of the axis); two opposite jets that share it leave the same $2GE/c^4 r$ in every
direction off their axis; a sphere leaves nothing (Fig.~\ref{fig:memory}).
Only the quadrupole and higher parts of the pattern count: the radiation of a
burst that is merely brighter on one side, a pure dipole, leaves no memory at
all. It does push the star the other way, and the recoiling remnant leaves a
memory of its own \cite{Favata2009recoil}, second order in the small recoil. A burst
stronger along an axis than across it, in proportion to
$1 + q\,P_2(\cos\theta')$ with $\theta'$ the angle of emission from the axis, leaves
\begin{equation}\label{eq:burst-memory}
\Delta h_+ = \frac{q\,G E}{2\,c^4 r}\,\sin^2\theta .
\end{equation}
For a supernova ten kiloparsecs away and $q = 0.01$ this is
$4\times10^{-21}$ seen from the side.

\begin{figure}
\centering
\includegraphics[width=\columnwidth]{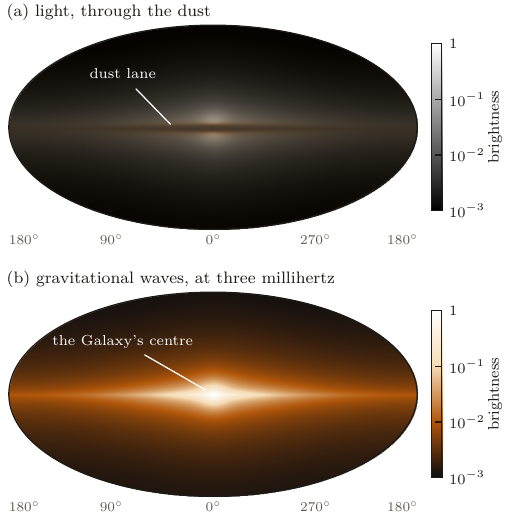}
\caption{The Milky Way from the Sun in two maps of the whole sky on one
logarithmic scale of brightness, centred on the Galactic centre, with Galactic
longitude (marked beneath each map) increasing to the left. (a) Light from the model's stars, dimmed and reddened by
its dust. (b) Gravitational waves from white-dwarf pairs that trace the same
stars, as an ideal camera about $50\,\mathrm{AU}$ across would see them at
three millihertz. Without its dust, (a) would be identical to (b) in
brightness.}\label{fig:milky-way}
\end{figure}

\paragraph{The Milky Way.} Tens of millions of close pairs of white dwarfs
radiate at millihertz frequencies; together they make a foreground that will
dominate the sky of the planned space detectors below a few millihertz
\cite{Nelemans2001}. They trace the Galaxy's stars, and averaged over time
and over orientations, which we take to be random, each radiates the same in
every direction; so their brightness on the sky is the column integral of
Eq.~\eqref{eq:column} over a model of the stellar mass, here two exponential discs and a central bulge with masses and
sizes from Bland-Hawthorn and Gerhard \cite{BlandHawthornGerhard2016}. Light
from the same stars passes through a thin disc of dust, which in this model
dims the light of the Galactic centre by about thirty magnitudes, at the low
end of the thirty to fifty inferred from the infrared \cite{Fritz2011}. Figure~\ref{fig:milky-way}
shows both on one scale. In light the centre is hardly brighter than the opposite
side of the sky; in gravitational waves it is a hundred times brighter, and
the map is a map of where the Galaxy's stars are. Seeing it this sharply as
a smooth glow would take a camera some $50\,\mathrm{AU}$ across, since at three
millihertz the waves are two-thirds of an astronomical unit long. The pairs are
not a glow, though: after years of observation thousands of the brightest,
above a few millihertz, would each sit alone in its own frequency bin, and a
single pixel could place each of them by Eq.~\eqref{eq:one-wave}, breaking the
smooth map into points.

\begin{figure}
\centering
\includegraphics[width=\columnwidth]{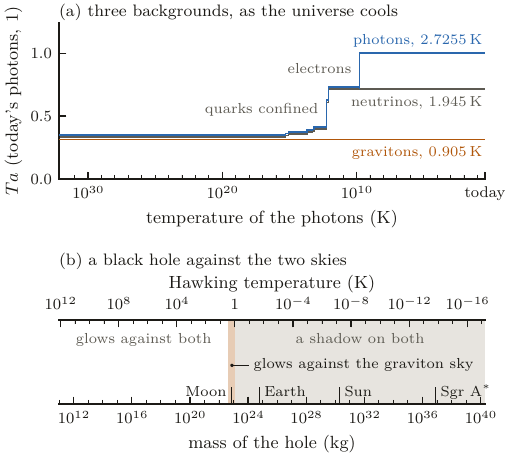}
\caption{The graviton sky and the black holes that show against it. (a) The
temperatures of the photons, the neutrinos and the gravitons, each multiplied
by the scale factor $a$ and in units of today's photons', as the universe
cools from the Planck temperature. Each species that annihilates heats
whatever still shares the photons' bath: the neutrinos, which left it before
the electrons annihilated, end at $(4/11)^{1/3}$, and the gravitons, which
left it at the start, at $(3.91/106.75)^{1/3}$,
Eq.~\eqref{eq:graviton-temperature}. The heights of the steps are exact; each
is drawn sharp, where $k_BT$ is the rest energy of the species, though an
annihilation is gradual, and lines that share a value are drawn side by side.
(b) The Hawking temperature of a black hole against its mass. A hole lighter
than $4.50\times10^{22}\,\mathrm{kg}$ is hotter than the microwave sky and
glows against both skies; one up to $1.356\times10^{23}\,\mathrm{kg}$ glows
against the graviton sky alone; a heavier one is a shadow on both. The marks
are holes with the masses of the Moon, the Earth, the Sun and
Sagittarius~A$^*$.}\label{fig:graviton-sky}
\end{figure}

\paragraph{A primordial graviton background.} Gravitons stop interacting near the Planck
temperature. If the early universe was ever that hot, they were then in
equilibrium and have kept a black-body spectrum ever since. Every species that
later annihilated heated the photons but not them, so by conservation of
entropy their temperature today is \cite{KolbTurner1990}
\begin{equation}\label{eq:graviton-temperature}
T_g = \left(\frac{3.91}{106.75}\right)^{1/3} T_{\gamma} = 0.905\,\mathrm{K},
\end{equation}
with $T_\gamma = 2.7255\,\mathrm{K}$ \cite{Fixsen2009}, the particles of the
Standard Model and neutrinos that decoupled at once (Fig.~\ref{fig:graviton-sky}(a)); more particles would make it colder. Whether this background
exists is a test of inflation, which would have diluted it away
\cite{VagnozziLoeb2022}. Its energy density counts as $0.05$ of an extra
species of neutrino, within present bounds.

\begin{figure*}
\centering
\includegraphics[width=\textwidth]{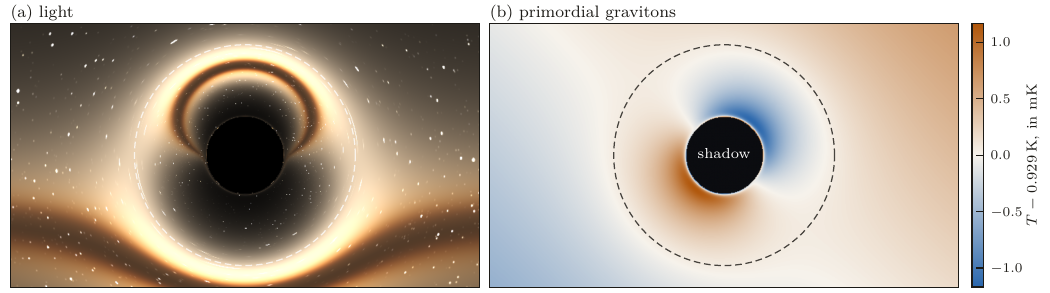}
\caption{A black hole seen from rest $40\,GM/c^2$ away, through exact
Schwarzschild rays, with the Galaxy's centre $9^\circ$ below the hole. (a) Light:
the model Milky Way of Fig.~\ref{fig:milky-way}, with stars added for
orientation.
(b) The primordial graviton background, Eq.~\eqref{eq:graviton-temperature},
warmed to $0.929\,\mathrm{K}$ by the depth of the potential and hotter toward
our direction of motion; the colour shows its departure from the mean, folded
around the shadow by the bending. The two skies differ, but the rays that carry
them are the same: dashed, in both panels, is the Einstein ring, $20^\circ$ in
radius, where the sky straight behind the hole is seen. The Galaxy's bulge,
which reaches up to that line, is drawn out around it into the bright ring of
(a). Inside the ring each side of the sky appears on the opposite side of the
hole: the band of the Milky Way below the hole appears again as the arc above
it in (a), and the background's dipole turns over in (b).}\label{fig:black-hole}
\end{figure*}

If it exists, it carries more energy than any other background in the
gravitational sky: $7\times10^{-7}$ of the critical density for $H_0 = 67\,\mathrm{km\,s^{-1}\,Mpc^{-1}}$, against about
$10^{-8}$ for the background found by pulsar timing at nanohertz frequencies
\cite{NANOGrav2023}. At high frequencies it outshines everything else in this
paper. A black body of two polarizations sends
$N = \zeta(3)(k_BT/\hbar)^3/2\pi^3c^2$ quanta per second per square metre per
steradian: $3.6\times10^{14}$ at $0.905\,\mathrm{K}$, against at most $1.2\times10^{-5}$
for the Earth's interior and $4\times10^{5}$ for the Sun's core
(Section~\ref{sec:first-image}). Of the thermal skies it is also the easiest
to image. Its gravitons are about six millimetres long, so an aperture of a
metre resolves a third of a degree. Four of its properties follow from what is
already known.
\begin{itemize}
\item \emph{It has a dipole from our motion.} We move at $370\,\mathrm{km\,s^{-1}}$
relative to the frame in which the microwave background is isotropic
\cite{Planck2018I}. If the graviton background is isotropic in the same frame,
our motion makes it hotter by $v/c = 1.2\times10^{-3}$ of its temperature in
the direction in which we move, exactly as for the microwave background.
\item \emph{On large scales it shares the microwave background's spots.} On scales larger
than the horizon at the time the microwave background was released, the
Boltzmann equation of any massless species reduces to
$\dot\Theta = -\dot\Phi$ ($\Theta$ the fractional change of temperature, $\Phi$ that of lengths, $g_{ij} = a^2(1 + 2\Phi)\delta_{ij}$), the same for gravitons streaming freely as for
photons held in the plasma. With the same adiabatic start, the two arrive at
that time with the same temperature perturbation, and from then on travel
together through the same potentials. To this approximation the graviton sky
shares the large spots of the microwave sky, from a surface only $2\%$
farther away; the same was found for the gravitons that inflation makes
\cite{AlbaMaldacena2016}. How closely, scale by scale, has been computed for
the gravitational-wave background with the same adiabatic start
\cite{Bartolo2019,Ricciardone2021}, and a thermal background is that case.
The two skies are almost perfectly correlated on large scales, and the
correlation dies away above a multipole of about a hundred, because the two
surfaces lie at different distances and waves shorter than their separation
print different patterns on them. Below that scale the graviton sky has no
acoustic peaks, its gravitons never having moved with the plasma, and none of
the diffusion that blurs the microwave sky below a few arcminutes, since they
never scattered; it gains instead from the decay of the potentials of waves
that entered the horizon early \cite{Schulze2023}.
\item \emph{Lensing leaves its uniform part unchanged.} Bending conserves
surface brightness, so a uniform background stays uniform however its rays are
bent; only its departures from uniformity, the dipole of our motion and the
spots, are moved about.
\item \emph{Only black holes cast shadows on it.} Nothing else absorbs
appreciably across a broad band (Section~\ref{sec:no-lens}). In primordial gravitons the sky is a
uniform glow at $0.905\,\mathrm{K}$, warmer in the direction of our motion,
with a black disc wherever a black hole stands.
\end{itemize}
Figure~\ref{fig:black-hole} shows one such view, along exact rays of the
Schwarzschild metric \cite{Darwin1959,Synge1966,Luminet1979}. The camera is at
rest $40\,GM/c^2$ from a black hole that lies just above the Galaxy's centre.
In light, the Milky Way bends around the hole into a ring, with a second image
above it. In primordial gravitons the background is uniform except for the
dipole of our motion, so all that shows is the shadow, of angular radius
$\arcsin[\sqrt{27}\,(GM/c^2 r)\sqrt{1-2GM/c^2 r}] = 7.3^\circ$, and the
dipole folded around it. The whole sky is $2.6\%$ warmer than far from the
hole, $T_g/\sqrt{1-2GM/c^2 r}$, so the camera's thermometer also reads how deep
it sits in the hole's potential.

A black hole is dark against this background only because it is colder. Its
Hawking temperature, $\hbar c^3/8\pi GMk_B$, equals $0.905\,\mathrm{K}$ for a
mass of $1.356\times10^{23}\,\mathrm{kg}$, nearly twice the mass of the Moon. A
heavier hole casts a shadow; a lighter one glows against the sky
(Fig.~\ref{fig:graviton-sky}(b)); and one of
just this mass, in balance with the graviton background (though not with the
warmer microwave one), returns in every mode exactly what it receives, and
against a uniform sky at that temperature it cannot be seen in gravitons at all
(it still lenses the sky's spots and anything behind it). Spin changes this. A
spinning hole amplifies the waves that turn with it, by up to $138\%$ for the
most favoured mode of a hole spinning near its limit
\cite{TeukolskyPress1974}, so at wavelengths comparable to its size it would
return more of the background than it receives on that side, and appear
brighter than the sky there rather than dark.

Mode by mode the bookkeeping is exact. A wave of angular degree $\ell$ and
frequency $\omega$ that reaches the hole is absorbed with probability
$\Gamma_\ell(\omega)$ and otherwise scattered back, and the hole emits in the
same proportion, so what the camera receives from it in that mode differs
from the sky's occupation $n_{\mathrm{bg}}$ by $\Gamma_\ell\,(n_H - n_{\mathrm{bg}})$,
with $n_H$ the occupation at the hole's temperature. For a spinning hole
$n_H$ is taken at $\omega - m\Omega_H$, $\Omega_H$ the angular velocity of its
horizon, and in the modes that turn with it but more slowly than it, $\omega <
m\Omega_H$, both factors are negative: whatever the temperatures, those modes
come out brighter than the sky. The factors follow from Teukolsky's equation
\cite{TeukolskyPress1974,Page1976b}. The mode $\ell = m = 2$ is amplified by at
most $0.27\%$ for a hole of spin $a = 0.7\,GM/c^2$, by $6.4\%$ at $0.9$,
$56\%$ at $0.99$ and $91\%$ at $0.998$, and by $138\%$ in the limit of the
greatest spin. At the frequency of its greatest amplification, $GM\omega/c^3 = 0.92$, a hole of ten
times the equilibrium mass with $a = 0.998\,GM/c^2$ returns that mode ten
times as bright as the sky, the sky's gravitons being few at that frequency
and the hole's own emission being added to them; with $a = 0.7\,GM/c^2$ it is
brighter by under one per cent. For a hole that does not spin the $\Gamma_\ell$
follow from the Regge--Wheeler equation; they rise from Page's limit for long
waves, $\Gamma_2 \to (256/225)(GM\omega/c^3)^6$ \cite{Page1976}, to one
for short ones. The shadow is then
less deep than the black disc of the geometric cross-section $27\pi G^2M^2/c^4$
suggests, because the sky's gravitons are not short compared with the hole:
against the $0.905\,\mathrm{K}$ background, a hole ten times the equilibrium
mass is, in energy, $93\%$ as dark as that disc, three times, $54\%$, and twice, $29\%$;
only above about a hundred times, $10^{25}\,\mathrm{kg}$, is it black.

\paragraph{A freely falling camera.} A camera at rest near a hole must hover, and the
thrust that holds it grows without limit as it nears the horizon; a camera
falling freely from far away needs none. Falling straight in, it reads the same tide as one at rest
at the same radius, $\mathcal W = (GM/r^3)\,\mathrm{diag}(1,1,-2)$, with no
magnetic part, because a boost along the line to the hole leaves a field of
type D unchanged, and nothing in a single reading marks the horizon. Its view of the sky does
change. Passing the hovering camera inward at $v = (2GM/r)^{1/2}$, it sees the
shadow shrunk by aberration: at $40\,GM/c^2$, $5.8^\circ$ instead of
$7.3^\circ$; at the photon sphere, $35.3^\circ$ instead of a whole hemisphere;
and at the horizon, where the hovering camera would see the shadow fill almost
the whole sky, $\cos\alpha = 23/31$, $42.1^\circ$, less than $13\%$ of it. The
rest of the sky, the primordial glow with it, crowds toward the edge of the
shadow, bluer there and redder behind.

\paragraph{Through a room at nearly the speed of light.} Fly a pixel through a
still room at speed $\beta c$. The reading is the room's, carried by a boost:
its invariants do not change and its eigenvalues stay real, so the pixel
can tell that the scene is still; but the magnetic part grows to match the electric,
$|\tB|/|\tE| \to 1$, and the four principal null directions, which mark
directions of travel, all
crowd toward the direction behind it, within angles of it that shrink as $1/\gamma$
(flying along the axis of the tide's middle eigenvalue, onto one cone of
half-angle $\arccos\beta$ about it; a field of type D flown along its own axis
is the exception, and does not change). Every piece of furniture then looks, to
one pixel, like a wave coming from in front, a gravitational shock of the kind
Aichelburg and Sexl found for a mass moving at the speed of light
\cite{AichelburgSexl1971}, and only the unchanged invariants say otherwise.

\paragraph{Counting coincidences.} Pixels that only count can still tell
skies apart, by how their counts arrive together, as Hanbury Brown and Twiss
measured stars. Gravitons from one mode of a coherent source, such as a cloud
of light bosons about a spinning hole, arrive independently, $g^{(2)} = 1$,
where $g^{(2)}$ is the rate of coincident counts over that of independent
arrivals;
from a thermal sky, such as the $0.905\,\mathrm{K}$ glow, they bunch,
$g^{(2)} = 2$ for counts within one mode and one coherence time. Inflation leaves neither: it makes gravitons in pairs of
opposite momentum, a two-mode squeezed state
\cite{GrishchukSidorov1990}, in which each direction alone looks thermal while
counts in opposite directions coincide with $g^{(2)}_{12} = 2 + 1/\bar n$ for
$\bar n$ gravitons per mode, more than any two classical fields of thermal statistics allow. Two
counting pixels looking in opposite directions would tell a sky born hot from
one born in inflation; intensity interferometry of primordial gravitons has
been proposed for the purpose \cite{KannoSoda2019}.

\paragraph{A cosmic string.} Space around a straight
cosmic string is flat: a wedge of angle $8\pi G\mu/c^2$ is missing around it,
$\mu$ its mass per length, and outside its core every pixel reads zero
\cite{Vilenkin1981}. A string a metre from the camera is invisible to the near
field however heavy it is. It shows only against what lies behind it: the
missing wedge makes double images of sources beyond it, and a string moving
across the line of sight at speed $v$ cuts a background into two halves whose
temperatures differ by up to $8\pi G\mu\gamma v/c^3$ \cite{KaiserStebbins1984};
against the primordial glow, a string with $G\mu/c^2 = 10^{-6}$ moving at half
the speed of light makes a step of $1.5\times10^{-5}$ of its temperature.

\begin{figure}
\centering
\includegraphics[width=\columnwidth]{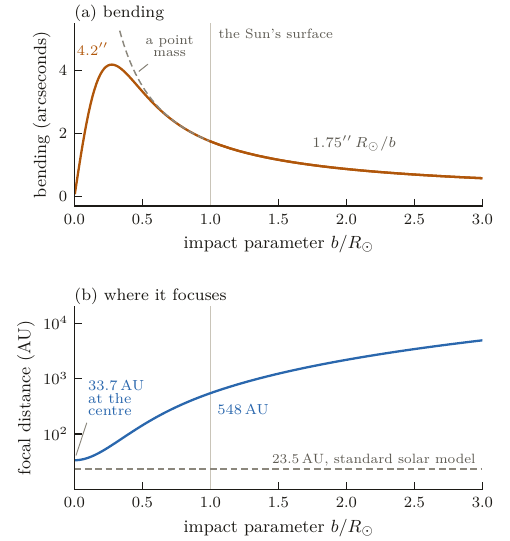}
\caption{The transparent Sun as a lens for gravitational waves, in
Eddington's standard model. (a) Bending against the impact parameter:
inside the Sun it rises to $4.2''$ and falls to zero at the centre; the dashed
curve is what a point mass would give. (b) The distance behind the Sun at
which the rays at each impact parameter cross the axis: $33.7\,\mathrm{AU}$
through the centre, $548\,\mathrm{AU}$ at the surface. The dashed line marks
the $23.5\,\mathrm{AU}$ found for the standard solar model.}\label{fig:sun-lens}
\end{figure}

\paragraph{The transparent Sun as a lens.} Gravitational waves pass through
the Sun and, where geometric optics holds, are bent by the mass inside the
cylinder of their impact parameter, $\alpha(b) = 4GM_{\mathrm{cyl}}(b)/c^2 b$.
The bending is thereby a measurement of the Sun's interior, as Cyranski and
Lubkin proposed \cite{CyranskiLubkin1974}: the delay of a wave that crosses
the Sun changes with impact parameter at the rate
$-4GM_{\mathrm{cyl}}(b)/c^3b$, and for the steady waves of a turning neutron
star that the Sun eclipses this has been worked out, with the diffraction
\cite{MarchantEtAl2020,TakahashiMorisakiSuyama2023,JungKim2023}.
For Eddington's standard model of the Sun the bending peaks at $4.2''$ for
rays passing $0.27$ of a radius from the centre, more than twice the
$1.75''$ of rays that graze it (Fig.~\ref{fig:sun-lens}). Rays through the
centre come to a focus first, $f_0 = c^2/4\pi G\Sigma(0) = 33.7\,\mathrm{AU}$ behind
the Sun, where $\Sigma$ is the column density; Patla and Nemiroff found
$23.5\,\mathrm{AU}$ for the denser core of the standard solar model
\cite{PatlaNemiroff2008}. From farther away, out to $548\,\mathrm{AU}$, a compact source directly behind
the Sun appears as a ring inside the solar disc, at the impact parameter
whose focus lies at the camera. A uniform background, such as the primordial
one, is not changed.

Geometric optics needs more than a wavelength shorter than the Sun. A lens of
mass $M$ delays a wave by about $4GM/c^3$, twenty microseconds for the Sun, and
it focuses only if that delay spans a radian or more of the wave's phase, that
is above $c^3/8\pi GM = 8\,\mathrm{kHz}$ for the Sun, whatever its size. Below,
diffraction erases the focus: even a point of the Sun's mass raises the
intensity on its axis only by the factor $\pi w/(1 - e^{-\pi w})$, with $w =
8\pi GMf/c^3$, which is $1.02$ at $100\,\mathrm{Hz}$. The transparent Sun
brings to a focus only thermal and primordial gravitons, not the waves of
orbiting or merging bodies, whose intensity it changes by a few per cent.

Wave optics joins the two regimes. For a source directly behind the Sun the
amplitude on the axis, a distance $d$ behind it, is the Fresnel integral over
the plane of the Sun of $e^{ik[b^2/2d - \Phi(b)]}$, where $\Phi$, with $\Phi' = \alpha$, is
minus the extra path through its field. Outside the disc $\Phi$ is a point mass's,
and that part of the integral is an incomplete gamma function; inside it is
smooth. On Earth's orbit the Sun never raises
the intensity by more than the $6\%$ of the central ray's geometric focusing,
$(1 - d/f_0)^{-2}$ with $f_0$ the central focus, which it reaches only above
about $10\,\mathrm{kHz}$; at $1\,\mathrm{kHz}$ it gives $88\%$ of that, and at
$100\,\mathrm{Hz}$ $27\%$. Beyond the central focus a ring of rays from inside
the Sun converges on the axis, and the gain there grows in proportion to the
frequency: at $50\,\mathrm{AU}$ it is $3.4$ at $10\,\mathrm{kHz}$, $44$ at
$100\,\mathrm{kHz}$ and $480$ at $1\,\mathrm{MHz}$, from $0.86$ to $1.23$
times that of a point of the Sun's mass, $\pi w$, and equal to it at
$548\,\mathrm{AU}$, where the converging rays graze the limb. At the
frequencies of thermal gravitons, near $10^{13}\,\mathrm{Hz}$, the same
proportion gives some $5\times10^{9}$.

\paragraph{Scattering, earthquakes and tails.} A scene cannot be illuminated
with gravitational waves. To light a scene and see what it reflects, matter would have to scatter
gravitational waves, and the cross-section per unit solid angle of a body of mass $m$, at large angles, is of order
$(Gm/c^2)^2$ \cite{Peters1976}, $3\times10^{-51}\,\mathrm{m^2\,sr^{-1}}$ for a person: every
picture in this paper is made by what the scene itself emits, how it pulls, or,
in the near field, how it yields to a pull (Section~\ref{sec:near-field}).
An earthquake shows in two parts of the field. Compressional waves change
the density of the rock they cross, and with it $\tE$; that is the prompt
signal already recorded \cite{Vallee2017}. Shear waves in a uniform medium do
not change its density, but they move mass, and so appear in $\tB$, through
Eq.~\eqref{eq:current-column}. In curved space a burst does not arrive all at once.
Huygens's principle fails: waves scatter off the curvature they cross and
arrive followed by a tail inside the light cone \cite{DeWitt1960}, an echo whose
size records the mass between the source and the camera; for a binary it shifts
the phase of the wave by an amount set by the system's total mass
\cite{BlanchetDamour1992}.
 \section{The exterior field and the interior}\label{sec:hair}

The limits of the near field were met one at a time in
Section~\ref{sec:near-field}: an ambiguity, a blur, a count of bits, a tie
broken by heat. They are one subject, and its natural name is hair:
what the field outside a body fixes of its interior. This
section and the three that follow put them together, in the form that
quantum mechanics gives them, and compare a black hole with an ordinary body.

\paragraph{The field at one time.} Outside a body, with no waves coming in from elsewhere,
the field at one time is built from the moments
$Q_h = \int\rho\,h\,\dd V$ of its mass against the functions $h$ that are
harmonic in it, and from the like moments of its flow. A density that has none
of these moments, $\nabla^2\psi/4\pi G$, has no effect on a camera
outside, Eq.~\eqref{eq:split}. This generalizes Newton's shell theorem.
In general relativity still less is fixed at one time. To first
order the constraints fix only the matter's total energy, momentum and angular
momentum and its centre of mass, and the fields of its higher moments can be
cancelled, on that one slice, by a free field added to them
\cite{DonnellyGiddings2017}; in the full theory vacuum data inside a large
enough ball can be joined, across a shell, to a slice of the field of a black
hole, spinning and in general moving, outside it \cite{CorvinoSchoen2006}. The statements of this paper suppose that no such field
has been added (Section~\ref{sec:one-pixel}).

\begin{figure*}
\centering
\includegraphics[width=\textwidth]{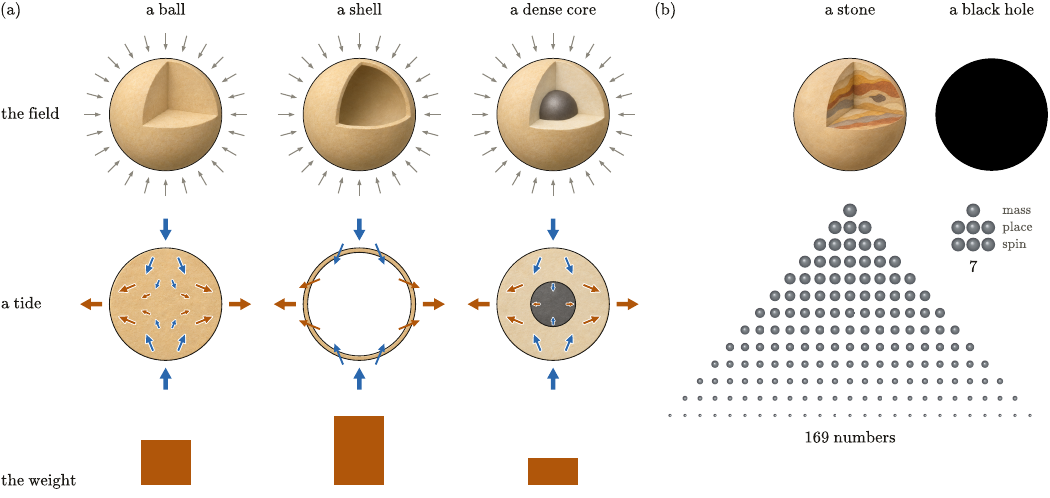}
\caption{What the exterior field determines. (a) Three bodies of one size and one mass: a
uniform ball, a shell whose skin is eight per cent of its radius thick, and a
ball of light rock whose core, of $0.4$ of its radius, holds half the mass.
The field: outside, the pull of the three is the same at any one time (grey
arrows). A tide: an
impulsive tide of potential proportional to $x^2 - y^2$ gives each part an
impulse along
$(x, -y)$ and in proportion to its distance from the $z$ axis, outward near one
axis (orange) and inward near the other (blue), drawn on sections of the
three. The weight: the energy each gains, Eq.~\eqref{eq:push}, is proportional to
its $\int\rho\,r^2\,\dd V$, which is $0.60$, $0.92$ and $0.37\,MR^2$ (bars).
(b) The numbers that the field outside carries, a bead for each. A stone read
at $\SNR = 10^6$ from three of its radii shows the $169$ moments of degree
twelve and below, the $2\ell + 1$ of each degree in a row, each bead's area in
proportion to the bits it holds, about $1200$ in all,
Eq.~\eqref{eq:hair-bits}; a black hole at rest shows seven. The cutaway bodies and
the stone's layers are pictures made with an image model.}\label{fig:hair}
\end{figure*}

\paragraph{The number of bits.} Read on a sphere of radius $R_c$ about a
body of radius $R$, the multipole of degree $\ell$ is weaker than the monopole
by $(R/R_c)^\ell$, and there are $2\ell + 1$ of each. If the monopole is read at
the signal-to-noise ratio $\SNR$, the argument that gave
Eq.~\eqref{eq:capacity} gives, for the whole body at one time,
\begin{equation}\label{eq:hair-bits}
\begin{gathered}
H \approx \frac{1}{\ln 2}\left[\frac{L^3}{3\Lambda^2} + \frac{L^2}{2\Lambda}\right],\\
L = \ln\SNR, \qquad \Lambda = \ln\frac{R_c}{R}
\end{gathered}
\end{equation}
bits, whose leading term is that of Eq.~\eqref{eq:capacity} for a camera close
to the surface, and is the $\varepsilon$-entropy of the harmonic functions
between the two spheres, the number of bits that fix one of them to the
accuracy $\varepsilon = 1/\SNR$ \cite{KolmogorovTikhomirov1959,SkibaZahariuta2000}. From a distance of three of its radii, a camera with $\SNR = 10^6$ reads
$1200$ bits of a body, and at the ceiling of
Section~\ref{sec:near-field}, $10^{70}$, it reads $1.7\times10^6$: two hundred
kilobytes, for a person watched for the age of the universe. A black hole has
less. All the moments of its field are fixed by its mass and its spin
\cite{Hansen1974}, which with its place make seven numbers in the frame in
which it is at rest (its velocity adds three, as any body's does): at most
$7\log_2\SNR$ bits, $140$ at $10^6$ and $1600$ at $10^{70}$, whatever its
size. A neutron star is nearly as bald, its moment of inertia, its quadrupole
and its yielding to a tide being tied to one another, to about one per cent,
whatever it is made of \cite{YagiYunes2013}. Having no hair is the end of a scale on which every body
lies, and the scale is short. Between a person and a black hole there is a
factor of about eight and a half in what gravity can tell at $\SNR = 10^6$, and of a thousand at
that ceiling (Fig.~\ref{fig:hair}(b)).

\section{Newton's theorem at second order}\label{sec:second-order}

The ambiguity of Section~\ref{sec:hair} is that of Newton's shell theorem, and
the theorem holds to first order only. The pull of a body on a mass outside it
is of first order in that mass, and holds the harmonic moments; what the body
does in reply, and so what the mass gains or loses, is of second order. The
readings of this section are of second order: a variance of the field, a
response to a second mass, or an energy exchanged with one. They have no null
space.

\paragraph{The field at two times.} A second reading, a moment later, does not
repeat the first, because the moments change. For matter whose forces do not depend on
velocity, with $Q_h = \sum_a m_a h(\mathbf x_a)$ and the rate of change
$\dot Q_g = \tfrac12\sum_a(\mathbf p_a\cdot\nabla g + \nabla g\cdot\mathbf p_a)$
of another, where $\mathbf p_a$ are the momenta, the two do not commute:
\begin{equation}\label{eq:hair-commutator}
[\,Q_h,\,\dot Q_g\,] = i\hbar\int\rho\,\nabla h\cdot\nabla g\,\dd V ,
\end{equation}
and the Poisson bracket of classical mechanics has the same form. The
right-hand side appears elsewhere. In classical thermal
equilibrium $\langle\dot Q_h\dot Q_g\rangle$ is $k_BT$ times it,
Eq.~\eqref{eq:thermal-moment}. It is the whole weight of the response to an
applied tide,
Eq.~\eqref{eq:sum-rule}. And far above every frequency at which
the body can respond, the moment $Q_h$ follows a tide that acts on $Q_g$ as
\begin{equation}\label{eq:dust}
\chi_{hg}(\omega) \to -\frac{1}{\omega^2}\int\rho\,\nabla h\cdot\nabla g\,\dd V ,
\end{equation}
which is the response of dust: driven faster than its bonds can act, every body
responds as a cloud of free mass, as every atom responds to an X-ray as a cloud
of free electrons.

The right-hand side is not a harmonic moment. For $h$
and $g$ harmonic it is the moment of the density against
$\nabla h\cdot\nabla g$, and such products are enough to build any function.
Take $h_\pm = e^{\boldsymbol\zeta_\pm\cdot\mathbf x}$ with
$\boldsymbol\zeta_\pm = \tfrac12(i\boldsymbol\xi \pm \boldsymbol\eta)$, where
$\boldsymbol\eta$ is perpendicular to $\boldsymbol\xi$ and as long. Both are
harmonic, since $\boldsymbol\zeta_\pm\cdot\boldsymbol\zeta_\pm = 0$, and
\begin{equation}\label{eq:calderon}
\int\rho\,\nabla h_+\cdot\nabla h_-\,\dd V
= -\tfrac12\,|\boldsymbol\xi|^2\int\rho\,e^{i\boldsymbol\xi\cdot\mathbf x}\,\dd V :
\end{equation}
the data at two times, given a known push (an applied tide, or heat at a known
temperature), are the Fourier transform of the density. This is
Calder\'on's argument \cite{Calderon1980}, made for the problem of finding the
conductivity inside a body from currents and voltages at its surface. The
present problem is that one in its linearized form, with density in place of conductivity, and
here, in Newton's theory, the linear form is exact. The null space of
Eq.~\eqref{eq:split} is therefore a property of a reading at one time, not of
gravity. The
nugget, its flush and its skin (Fig.~\ref{fig:same-outside}) have the same
exterior field at any instant, and are told apart as soon as they are warm or
a tide is applied.

\begin{figure}
\centering
\includegraphics[width=\columnwidth]{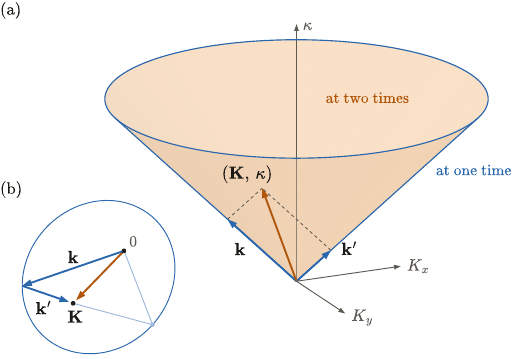}
\caption{The two readings as one transform. (a) The space of the scene's
transform, Eq.~\eqref{eq:scene-transform}: $\mathbf K$ across a flat camera,
and the rate of decay with depth, $\kappa$. A reading at one time holds the
transform on the cone $\kappa = K$ (blue outline); readings at two times hold
it inside (orange). The harmonic functions $h_{\mathbf k}$ and
$h_{\mathbf k'}$ are two points of the cone, drawn here on its outline, and
the second reading made with them holds the transform at their sum,
$(\mathbf k + \mathbf k',\,|\mathbf k| + |\mathbf k'|)$, which lies inside.
(b) The plane of $\mathbf K$ seen from above. The same point
$(\mathbf K, \kappa)$ is reached by every pair with $\mathbf k$ on the ellipse
$|\mathbf k| + |\mathbf K - \mathbf k| = \kappa$, whose foci are $0$ and
$\mathbf K$: the pair of (a), and one other (pale).}\label{fig:two-readings}
\end{figure}

\paragraph{The two readings as one transform.} For a flat camera the relation
between the two readings can be written out. Let the camera lie in the plane
$z = 0$ and the scene beneath it, at depths $z > 0$. The harmonic functions
that decay into the scene are
$h_{\mathbf k} = e^{i\mathbf k\cdot\mathbf a - |\mathbf k|z}$, with $\mathbf a$
the position across the camera and $\mathbf k$ a wave vector in its plane.
Write the transform of the scene, Fourier across and Laplace in depth, as
\begin{equation}\label{eq:scene-transform}
\tilde\rho(\mathbf K, \kappa) = \int\rho(\mathbf a, z)\,
e^{i\mathbf K\cdot\mathbf a - \kappa z}\,\dd^2a\,\dd z .
\end{equation}
The moment of $h_{\mathbf k}$, and the right-hand side of
Eq.~\eqref{eq:hair-commutator} for two such functions, are then
\begin{equation}\label{eq:cone}
\begin{gathered}
Q(\mathbf k) = \tilde\rho(\mathbf k, |\mathbf k|),\\
\int\rho\,\nabla h_{\mathbf k}\cdot\nabla h_{\mathbf k'}\,\dd V
= \tfrac12\,(\kappa^2 - K^2)\,\tilde\rho(\mathbf K, \kappa),
\end{gathered}
\end{equation}
with $\mathbf K = \mathbf k + \mathbf k'$, $K = |\mathbf K|$ and
$\kappa = |\mathbf k| + |\mathbf k'| \ge K$. A reading at one time holds the
transform on the cone $\kappa = K$. Readings at two times hold it inside the
cone (Fig.~\ref{fig:two-readings}(a)), multiplied by half of $\kappa^2 - K^2$; $\kappa^2 - K^2$ is the Laplacian in these
variables and vanishes on the cone. A density of the null space,
$\nabla^2\psi/4\pi G$, has the transform $(\kappa^2 - K^2)\,\tilde\psi/4\pi G$:
nothing on the cone, and inside it exactly what the second reading holds. Each
point inside the cone is reached by every pair $(\mathbf k, \mathbf k')$ on an
ellipse with foci at $0$ and $\mathbf K$ (Fig.~\ref{fig:two-readings}(b)), and
all of them agree when the
forces within the scene do not depend on velocity. Each relation is known
apart from the other. The first is the formula of potential-field geophysics
\cite{Parker1973}. That a source whose transform is a multiple of
$\kappa^2 - K^2$ is local, and leaves the multipoles and the distant field as
they were, is known in the same variables for the stress tensors of compact
bodies \cite{GoldbergerRothstein2006a,BianchiEtAl2025}. The second is the
relation of optical tomography in a half space, with a source and a detector
on the surface in the place of the two tides
\cite{MarkelSchotland2001,ArridgeSchotland2009}, where the many pairs that
reach one point are averaged to steady the inversion. That problem has no
reading without a source, and so no cone.

\paragraph{Stability.} Each of $h_\pm$ grows to $e^{|\boldsymbol\xi|R/2}$ across
a body of radius $R$, and the camera must build them from multipoles that reach
it weakened by $(R/R_c)^\ell$ at each degree, so detail of size
$2\pi/|\boldsymbol\xi|$ costs exponentially in sensitivity, as in
Eq.~\eqref{eq:evanescent}. This is a known property of Calder\'on's
problem, whose stability, for conductivities bounded beforehand, is logarithmic
and cannot be better \cite{Alessandrini1988,Mandache2001}. Readings at two
times remove the ambiguity and keep the blur.

\paragraph{An impulsive tide and a weighing.} The second reading can be of a single
number. Let a tide act on the body impulsively: masses outside make, for
an instant, the potential $-\epsilon\,g(\mathbf x)\,\delta(t)$, with $g$
harmonic in the body, and each part of it, of mass $m$, receives the impulse
$\epsilon m\nabla g$ where it stands. For matter whose forces do not depend on velocity the energy
gained is
\begin{equation}\label{eq:push}
\Delta E = \epsilon\,\dot Q_g + \frac{\epsilon^2}{2}\int\rho\,|\nabla g|^2\,\dd V ,
\end{equation}
exactly in Newton's mechanics; it is the sum rule of Eq.~\eqref{eq:sum-rule}
in time instead of frequency, and it holds of the operators of quantum
mechanics, where the impulse is $e^{i\epsilon Q_g/\hbar}$. Energy has weight:
the mass that the monopole of the body's field reports rises by $\Delta E/c^2$, and
an isolated body keeps the gain until it is read. Impulses of both signs,
given to two copies of the body prepared alike, and two weighings give $\int\rho\,|\nabla g|^2\,\dd V$ and,
separately, $\dot Q_g$. The first, with the impulses taken in pairs, is the left-hand
side of Eq.~\eqref{eq:calderon}: sixteen weighings for each Fourier component of the
density. The second then gives the motion. For a body of $N$ parts the
gradients of harmonic functions at their $N$ places can be chosen at will, so
that, once the places are known from the density, enough impulses give every
momentum (Appendix~\ref{app:proofs}). A ball and
a shell of the same weight and the same exterior field gain energy from the
same quadrupolar impulsive tide in the ratio three to five
(Fig.~\ref{fig:hair}(a), where the shell has some
thickness). Only the weight has been read, the one
number that Gauss's law carries to any distance.

The measurement is far beyond reach. An impulse that changes velocities by
$\Delta v$ raises the weight by about $\tfrac12(\Delta v/c)^2$ of itself, five
parts in $10^{41}$ for $\Delta v = 3\times10^{-12}\,\mathrm{m\,s^{-1}}$, which the
pull of a tonne a metre from the edge of a body a metre across gives that edge in fifty
microseconds, far less time than any such mass could be brought up and taken
away in; fine detail costs
exponentially in sensitivity, as before; the impulse must be over before the body can respond,
which requires that the body's own motions be slow compared with light; and
Eq.~\eqref{eq:push} is the first order in $1/c^2$, not the whole theory.

\paragraph{A mass that passes.} Neither the weighing nor the contrived instant
is needed. Held for an instant at a point $\mathbf y$ outside the body, a
mass $\mu$ is the impulsive tide of profile
$1/|\mathbf x - \mathbf y|$, and by Eq.~\eqref{eq:push} a body at rest gains
in proportion to $\int\rho\,|\mathbf x - \mathbf y|^{-4}\,\dd V$. The kernel
of the field, $1/|\mathbf x - \mathbf y|$, is harmonic; that of the energy is
not, and its values at points outside the body fix the density
(Appendix~\ref{app:proofs}).

\begin{figure}
\centering
\includegraphics[width=\columnwidth]{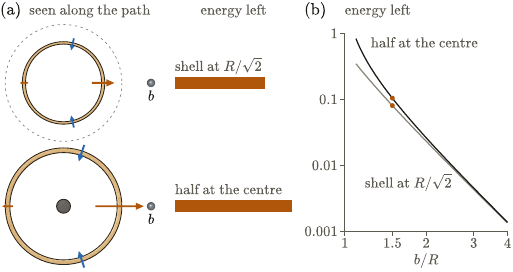}
\caption{A mass that passes. (a) Two bodies with the same field outside,
a thin shell of mass $M$ and radius $R/\sqrt2$ (above) and a point of mass
$M/2$ at the centre of a shell of radius $R$ that holds the other half
(below), seen along the path of a mass that crosses the page at $b = 1.5R$
(the bead).
Arrows: the impulses that parts of each shell receive, less that of the body
as a whole, outward (orange) or inward (blue), at the four places where they
lie along the radius; the mass at the centre receives none. Bars: the internal
energy left in each, $0.080$ and $0.104\,MC^2/2R^2$. (b) That energy against
the distance of the pass, in the same units. The two gain alike from every quadrupolar tide
(Fig.~\ref{fig:ladder}) and are told apart by one pass. The cutaway bodies are pictures made with an image model, and the skins, the mass at the
centre and the bead are drawn with some size.}\label{fig:passing}
\end{figure}

Let the mass now fly past the body on a straight line at the speed $V$, fast
enough that the parts of the body do not move meanwhile, and let $\mathbf b$
be the point where its path crosses the plane through the body at right angles
to it. A part of the body that lies over the point $\mathbf s$ of that plane
receives the velocity $C(\mathbf b - \mathbf s)/|\mathbf b - \mathbf s|^2$,
with $C = 2G\mu/V$, wherever it lies along the path: the impulsive tide of
profile $-\ln|\mathbf s - \mathbf b|$, which is harmonic in a body that the
path misses. By Eq.~\eqref{eq:push} the body gains
\begin{equation}\label{eq:pass}
\Delta E(\mathbf b) = \frac{C^2}{2}\int
\frac{\Sigma(\mathbf s)}{|\mathbf b - \mathbf s|^2}\,\dd^2s ,
\end{equation}
with $\Sigma$ its mass per area, projected along the path. This is the heating
of a star cluster by a passing mass, in the impulse approximation of stellar
dynamics \cite{Spitzer1958,BanikVanDenBosch2021}. What the body gains the passing mass has lost,
and it leaves slower by $\Delta E/\mu V$: nothing is weighed, and the speed of
light does not enter. The losses on the paths that miss the body give every
moment of $\Sigma$, and paths in the directions of one great circle give the
density (Appendix~\ref{app:proofs}). The deflection of the passing mass is of
first order and holds only the moments of $\Sigma$ against the powers of
$x + iy$: it is the shell theorem in the plane. For a round body the integral
of Eq.~\eqref{eq:pass} is
$M/b^2 + \tfrac23\int\rho\,r^2\,\dd V/b^4 + \tfrac{8}{15}\int\rho\,r^4\,\dd V/b^6$
and so on, of which the first term is the recoil of the whole body. A thin shell
of mass $M$ and radius $R/\sqrt2$, and a point of mass $M/2$ at the centre of
a shell of radius $R$ that holds the other half, are alike in the first two
terms. They differ by
$30\%$ in the internal energy that one pass at $b = 1.5R$ leaves in them, and
by $MC^2R^4/15b^6$ far away (Fig.~\ref{fig:passing}). The loss is as far beyond reach as the weighing:
a tonne that passes a metre from the edge of a steel ball a metre across at
$44\,\mathrm{km\,s^{-1}}$ gives that edge the impulse of the last paragraph,
and leaves with its speed lower by five parts in $10^{33}$, of which the part
that depends on the ball's interior is $2\times10^{-34}$.

The pair $h_\pm$ of Eq.~\eqref{eq:calderon} varies in two directions only. Each
is the profile of a wave with flat fronts that travels along the third, and in
general relativity such a wave, arriving all at once with any profile $H$ that
is harmonic across its front, is an exact solution; the field of a particle
without mass is one \cite{AichelburgSexl1971}. A particle of energy $E$ and
momentum $\mathbf p$ that crosses it keeps $E - cp_z$ ($c$ times the $q$ of
Appendix~\ref{app:proofs}), with $z$ the direction of the wave, and its momentum across that direction changes by
$(E - cp_z)\nabla H/2c$ \cite{Balasin1997,Steinbauer1998}, so that it
gains the energy
\begin{equation}\label{eq:shock}
\Delta E = \tfrac12\,c\,\mathbf p_\perp\cdot\nabla H
+ \tfrac18\,(E - cp_z)\,|\nabla H|^2
\end{equation}
at any speed, light included. This is Eq.~\eqref{eq:push} without the
restriction to slow matter. Summed over a body, the first term has either
sign, so one wave can take energy from what it crosses. The part that is even
in the wave cannot for particles of positive energy. For a stress tensor we assume non-negative averaged null energy along each ray. With $E_\pm$ the energy of the body after the wave and
after its reverse, and $E_0$ its energy with no wave,
\begin{equation}\label{eq:shock-even}
E_+ + E_- - 2E_0 = \tfrac14\int|\nabla H|^2\,\mathcal N\,\dd^2x_\perp \ge 0 ,
\end{equation}
where $\mathcal N(\mathbf x_\perp)$ is the energy, less $c$ times the momentum along
the wave, that crosses the front at $\mathbf x_\perp$: the integral of
$T_{\mu\nu}k^\mu k^\nu$ along the null ray through that point, with $k^\mu$
the wave's direction, which is also the generator of the displacement that
the wave gives to whatever crosses it
\cite{CasiniTesteTorroba2017,CordovaShao2018}. For the rest mass the mean
square of $\nabla H$ is replaced by its variance over the body, which cannot
be negative either (Appendix~\ref{app:proofs}). Pairs of such waves therefore read the Fourier
transform, at $\boldsymbol\xi$, of $\mathcal N$: a projection along the wave's path, as
in X-ray tomography, and waves from all directions give the integrals of the
stress tensor along every ray of light. For a compact source in space-time this is a light ray transform
\cite{KrishnanSenapatiVashisth2020}. Section~\ref{sec:null-camera} treats
a body confined in space for arbitrarily long times. A stress tensor of
the form $(\partial_\mu\partial_\nu - \eta_{\mu\nu}\Box)\phi$ integrates to zero
along every ray of light; for a
body at rest it adds $\nabla^2\phi$ to the density of energy, with stresses to
match. Small stresses bound the ambiguity to the accuracy of the slow-matter approximation. They still permit a small change.
The particle without mass is the passing mass of Eq.~\eqref{eq:pass} at the
speed of light. Its wave has the profile
$H = -(8Gp/c^3)\ln|\mathbf x_\perp - \mathbf b|$, with $p$ its momentum, which
is harmonic across the front wherever its path misses the body, and a body
whose parts are at rest gains
\begin{equation}\label{eq:massless-pass}
\Delta E(\mathbf b) = \frac{8G^2p^2}{c^6}\int
\frac{\mathcal N(\mathbf s)}{|\mathbf b - \mathbf s|^2}\,\dd^2s .
\end{equation}
For slow matter $\mathcal N = \Sigma c^2$, and this is Eq.~\eqref{eq:pass}
with $C = 4Gp/c^2$, twice Newton's value, as for the bending of light. A
particle sent in from infinity and received there thus reads the same
transform of the energy that crosses each point of its front.
For a wave of finite duration Eq.~\eqref{eq:shock} holds when the matter
moves little across the front while the wave passes.

\paragraph{The bits of a second reading.} Read at the points outside a sphere
of radius $R_c$, the energies left by a mass held for an instant hold every
moment $\int\rho\,r^{\ell+2j}Y_\ell\,\dd V$: $(n+1)(n+2)/2$ of them of total
degree $n = \ell + 2j$, where the field at one time has $2n + 1$. The count of
Eq.~\eqref{eq:hair-bits} then grows as the fourth power of $\ln\SNR$ in place
of the cube, a volume's worth of the body against a surface's worth, each
logarithmic. From three radii, with one mass held at a time and after the cost of telling apart
radial powers that fall off from nearly the same radius, a body gives
$1300$ bits at a signal-to-noise ratio of $10^6$ and $9.6\times10^6$ at
$10^{70}$, against the $1200$ and $1.7\times10^6$ of the first
reading. Held on a single sphere, one mass at a time gives only as many as the
first reading; masses held in pairs give every moment. The ratio meant is that of the second
reading's own leading term, which for a passing mass is smaller than that of
the first by $2G\mu/bV^2$.

\begin{figure*}
\centering
\includegraphics[width=\textwidth]{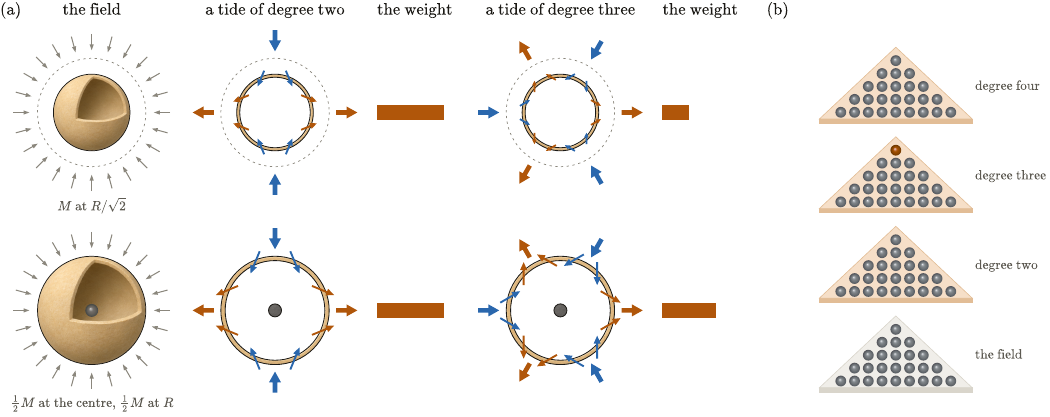}
\caption{What a tide of a given degree reaches. (a) Two bodies with the same
field outside the radius $R$ (dotted): a thin shell of mass $M$ and radius
$R/\sqrt2$ (above), and a point of mass $M/2$ at the centre of a shell of
radius $R$ that holds the other half (below). Grey arrows: the pull outside
$R$, the same for both. The impulses of a tide of profile $(x^2 - y^2)/2$ and
of one of profile $(x^3 - 3xy^2)/3$, outward (orange) or inward (blue), are
drawn on sections of the two; the bars are the energies gained,
$\tfrac12\epsilon^2$ times $MR^2/3$ for both under the first, and
$\tfrac{2}{15}\,MR^4$ and $\tfrac{4}{15}\,MR^4$ under the second. (b) The
moments that are reached, a bead for each as in Fig.~\ref{fig:hair}(b), the
$2\ell + 1$ of each degree $\ell$ in a row. The field at one time holds the
lowest floor, $\int\rho\,r^\ell Y_\ell\,\dd V$; tides of degree two add the
next, with $r^{\ell+2}$, and each further degree one floor more,
Eq.~\eqref{eq:ladder}. The orange bead, $\int\rho\,r^4\,\dd V$, is the first at
which the two bodies differ. The cutaway bodies are pictures made with an image model, and the skins and
the mass at the centre are drawn with some size.}\label{fig:ladder}
\end{figure*}

\paragraph{What a tide of a given degree reaches.} A tide made by masses
outside a body is, within it, a sum of harmonic polynomials: of degree two if the
masses are far away, with terms of higher degree as they come near. How much
of the interior is reached depends on that degree. Let the applied profile $g$
be any harmonic polynomial of degree at most $m$, and the moment read, $Q_h$,
any at all. The functions $\nabla h\cdot\nabla g$, against which the density
is then known, span together with the harmonic polynomials exactly the
polynomials $P$ that satisfy
\begin{equation}\label{eq:ladder}
\nabla^{2m}P = 0 .
\end{equation}
In each angular sector these are the radial moments
$\int\rho\,r^{\ell+2j}\,Y_\ell\,\dd V$, with $Y_\ell$ a surface harmonic of
degree $\ell$ and $j < m$, of which a reading at one
time has only $j = 0$. A quadrupolar tide adds one radial moment to every
sector, an octupolar tide the next (Fig.~\ref{fig:ladder}(b)). To leading order in the strength of the tide, no tide of degree $m$ reaches
further, whatever is read, because for harmonic $h$ and $g$
\begin{equation}\label{eq:ladder-identity}
\nabla^{2m}(\nabla h\cdot\nabla g) = 2^m\,
(\partial_{i_1}\!\cdots\partial_{i_{m+1}}h)\,
(\partial_{i_1}\!\cdots\partial_{i_{m+1}}g) ,
\end{equation}
which vanishes when either has degree $m$ or less; that everything allowed by
Eq.~\eqref{eq:ladder} is reached is shown in Appendix~\ref{app:proofs}. The
same structure is known in the problem of finding a conductivity from
currents and voltages at a surface. Linearized about a uniform ball, it is
a triangular system, in which currents of degree up to $m$ give exactly the
first $m$ radial orders of the conductivity in every angular sector
\cite{GardeHirvensalo2025}, as they do in a disc \cite{GardeHyvonen2024}.
Here it is a statement of what an observer with limited tides cannot tell
apart. Two
densities that differ by $\nabla^{2m}\psi$, with $\psi$ and its derivatives to
order $2m - 1$ vanishing on the body's surface, therefore have the same exterior
field and the same response to every tide of degree up to $m$, and in general
differ under a tide of degree $m + 1$; in the variables
of Eq.~\eqref{eq:cone} the difference of their transforms vanishes at the cone
as $(\kappa^2 - K^2)^m$, and that of their second readings as
$(\kappa^2 - K^2)^{m+1}$. The simplest such pair (Fig.~\ref{fig:ladder}(a)) is
a thin shell of mass $M$ and radius $R/\sqrt2$, and a point of mass $M/2$ at the centre of a shell of
radius $R$ that holds the other half. The two have the same exterior field
and the same $\int\rho\,r^2\,\dd V$. An impulsive tide of profile
$(x^2 - y^2)/2$ gives each the energy $\tfrac12\epsilon^2\,MR^2/3$ of
Eq.~\eqref{eq:push}, and every other quadrupolar tide treats them alike
to leading order, whichever moment is read. A tide of profile $(x^3 - 3xy^2)/3$ gives the first
$\tfrac12\epsilon^2\,(2/15)\,MR^4$ and the second twice as much.

\begin{figure}
\centering
\includegraphics[width=\columnwidth]{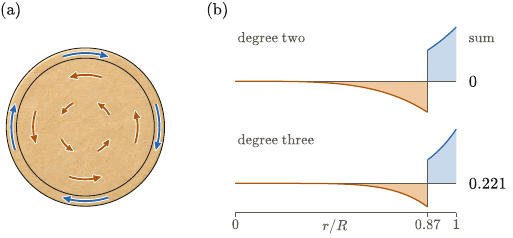}
\caption{A flow that the exterior field does not show, and what two tides
read of it. (a) A uniform sphere in section through its equator, seen along
the axis about which it turns: the inner ball, out to $2^{-1/5}$ of the
radius, turns one way (orange) and the rest the other (blue), at the same
rate, so that the sphere has no angular momentum and no magnetic field
outside. Each arrow is the path of a part in one interval of time. (b) The
share of each radius in the bracket of Eq.~\eqref{eq:flow-bracket}, for the
pairs of profiles $h + ig = (x + iy)^n/n$ with $n = 2$ and $3$, each drawn to
its own greatest value. The inner ball counts with one sign and the rest with
the other, in proportion to $r^{2n}$. For degree two the two areas are equal,
as they are in the angular momentum, and the sum is zero. For degree three the
outer part counts for more, and the sum is $0.221\,M\Omega R^4$,
Eq.~\eqref{eq:hidden-spin}. The stone of the section is a
picture made with an image model.}\label{fig:hidden-flow}
\end{figure}

\paragraph{The flow.} The same measurements, carried one order further in the
time between the tide and the reading, give the motion inside the body. The
rates of change of two moments have the bracket
\begin{equation}\label{eq:flow-bracket}
\{\dot Q_h, \dot Q_g\} = \int\mathbf J\cdot\bigl[(\nabla\nabla h)\,\nabla g
- (\nabla\nabla g)\,\nabla h\bigr]\,\dd V ,
\end{equation}
with $\mathbf J$ the density of momentum and $\nabla\nabla h$ the matrix of
second derivatives. It is the part of the response that changes sign when the
profile applied and the moment read are exchanged: to second order in a short
time $\tau$, the change of $Q_h$ per unit of a weak impulse of profile $g$, less the
change of $Q_g$ per unit of one of profile $h$, is $\tau^2\{\dot Q_h, \dot Q_g\}$.
For the pair $h_\pm$ of Eq.~\eqref{eq:calderon} the bracket is
$-\tfrac12|\boldsymbol\xi|^2\,\boldsymbol\eta\cdot\tilde{\mathbf J}(\boldsymbol\xi)$,
with $\tilde{\mathbf J}$ the Fourier transform of the flow. Turning
$\boldsymbol\eta$ about $\boldsymbol\xi$ gives both components across
$\boldsymbol\xi$, and the rate of change of the density gives the third. The
flows that have no magnetic field outside (Section~\ref{sec:near-field}) are
therefore read from outside as the density is. The sphere of that section
whose inner part turns one way and its outer part the other, with no angular
momentum and no magnetic field outside it, is an example
(Fig.~\ref{fig:hidden-flow}). For quadrupolar
profiles the bracket is proportional to the angular momentum, and vanishes.
For the octupolar pair $h + ig = (x + iy)^3/3$ it is
\begin{equation}\label{eq:hidden-spin}
\{\dot Q_h, \dot Q_g\} = \tfrac{32}{35}\bigl(1 - 2^{-2/5}\bigr)\,M\Omega R^4
= 0.221\,M\Omega R^4 ,
\end{equation}
with $\Omega$ the rate of the inner ball, anticlockwise about $z$, and it changes sign with the sense of the
turning. In a trapped gas the same bracket, divided by the sum of
Eq.~\eqref{eq:sum-rule}, is the splitting of the quadrupole modes by a vortex
\cite{ZambelliStringari1998}.

\paragraph{The algebra of the moments and the energy.} The result can be stated
algebraically. A
quantity whose Poisson bracket with every harmonic moment vanishes does not
depend on the momenta, and if its bracket with the energy vanishes too it is a
constant (Appendix~\ref{app:proofs}). In this sense the moments and the weight, all of them
measured outside, generate all that can be determined of the body; the moments
alone leave every function of position undetermined. The moments are
themselves generators. In general relativity the mass moments are the charges
of the transformations $(f/c)\,\partial_t + ct\,\nabla f\cdot\nabla$
with $f$ harmonic, which are the translation in time for $f = 1$
and the boosts for $f$ linear \cite{CompereOliveriSeraj2018}; those of
higher degree do not close under the bracket of vector fields, and their
algebra was left open. For matter it follows from the brackets of the energy
density \cite{Dirac1962,Schwinger1963}. To order $1/c^2$, and exactly for free particles, the moments of the
energy density do not commute among themselves (the moments that the field
reports at this order also weigh the stresses),
\begin{equation}\label{eq:moment-bracket}
\{Q_h, Q_g\} = \frac{1}{c^2}\int\mathbf J\cdot(g\,\nabla h - h\,\nabla g)\,\dd V .
\end{equation}
For two dipoles this is $-L_z/c^2$, the bracket of the mass dipoles
\cite{Pryce1948}. For the quadrupoles $x^2 - y^2$ and $2xy$ it is
$-(2/c^2)\int(x^2 + y^2)\,\ell_z\,\dd V$, with $\ell_z$ the density of angular
momentum about the $z$ axis: a moment of the flow that the exterior field does
not hold, and one that does not vanish for the sphere of
Eq.~\eqref{eq:hidden-spin}. In general relativity, where the
energy is itself a term at the boundary, the corresponding statement was made by Marolf
\cite{Marolf2009,Marolf2014}, who noted that it does not by itself let a classical
observer determine the interior from the boundary:
$L_z$ is the bracket of
$L_x$ and $L_y$, yet the values of those two do not determine $L_z$; Jacobson
and Nguyen trace the failure of the argument for classical fields to a lack of
analyticity in time \cite{JacobsonNguyen2019}. This holds
for an observer who only measures the field. An observer who can apply a tide
measures brackets, since the bracket of two quantities is the response of the
first to an impulse generated by
the second, and Eq.~\eqref{eq:push} is such a response taken twice. If the body
is warm no tide need be applied: its thermal motion supplies the impulses, and in the
classical tremor, $\langle\dot Q_h\dot Q_g\rangle = k_BT\int\rho\,\nabla h\cdot\nabla g\,\dd V$,
the temperature stands where $\hbar$ stands in
Eq.~\eqref{eq:hair-commutator}. In quantum mechanics the zero-point motion
supplies them at any temperature, which is why the correlations of
a quantum state contain its commutators, and a cold classical body's do not.

\section{A black hole under a tide}\label{sec:hole}

\begin{figure}
\centering
\includegraphics[width=\columnwidth]{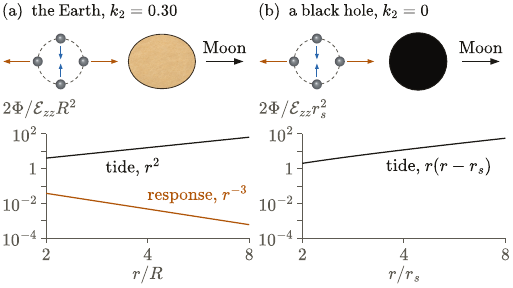}
\caption{A steady tide on the Earth and on a black hole. (a) The Earth bulges
along the line to the Moon; the bulge is much exaggerated. Beside it, four
free beads show the tide: a stretch along the line (orange) and a squeeze
across it (blue), half as strong. Below, the potential along that line, with
$z$ along it, in units of $\tfrac12\tE_{zz}R^2$: the tide, $(r/R)^2$, and the
Earth's response to it, $k_2(R/r)^3$ with $k_2 = 0.30$ \cite{PetitLuzum2010}. (b) A black hole that
does not turn, in the same tide. The static perturbation that is regular at
its horizon is $r(r - r_s)$ in the same units, $r$ being Schwarzschild's
radial coordinate: it is the tide far away, and it has no part that falls as
$r^{-3}$. The sizes of the bulge, the beads and the arrows are schematic, and
the stone is a picture made with an image model.}\label{fig:hole-tide}
\end{figure}

\paragraph{The response of a black hole to a tide.} We first consider the response of a stationary vacuum black hole in four-dimensional general relativity.
Its Love numbers are zero \cite{BinningtonPoisson2009,DamourNagar2009}, with
spin as without \cite{CharalambousDubovskyIvanov2021}: a steady tide raises no
moment on a hole that does not turn (Fig.~\ref{fig:hole-tide}), and on one that turns it raises one by
friction only, since a tide that is not symmetric about the axis of spin is
not steady to the turning horizon. In
a tide that changes slowly a hole of mass $M$ and Schwarzschild radius $r_s$,
not turning, absorbs energy at the rate \cite{Poisson2004}
\begin{equation}\label{eq:horizon-friction}
\begin{gathered}
\frac{\dd E}{\dd t} = \nu\,\bigl(\dot{\tE}_{ij}\dot{\tE}_{ij}
+ \dot{\tB}_{ij}\dot{\tB}_{ij}\bigr),\\
\nu = \frac{16}{45}\,\frac{G^5M^6}{c^{13}} = \frac{M r_s^5}{90\,c^3} ,
\end{gathered}
\end{equation}
so that its quadrupole $Q_{ij}$, defined by the energy $Q_{ij}\tE_{ij}$ in a
tide (half of Newton's $\int\rho\,(x_ix_j - \tfrac13r^2\delta_{ij})\,\dd V$),
responds with $\mathrm{Im}\,\chi = \nu\omega$ and no elastic part
\cite{GoldbergerRothstein2006}. This is the
absorption of long gravitons, seen in the near field: through that coupling
and its magnetic counterpart, which the horizon answers with the same friction,
the limit of Section~\ref{sec:vistas} for the absorption of a quadrupole wave is
$(16/5)\,G\nu\,\omega^6/c^5$ \cite{GoldbergerRothstein2020}.

\paragraph{The fluctuations of a black hole's quadrupole.} For a hole formed by
collapse and left alone, that quadrupole also fluctuates, at frequencies far below
$c/r_s$, with a flat spectrum \cite{GoldbergerRothstein2020}:
\begin{equation}\label{eq:hole-noise}
\begin{gathered}
\langle Q_{ij}(t)\,Q_{kl}(0)\rangle
= \Pi_{ijkl}\int S_Q\,e^{-i\omega t}\,\frac{\dd\omega}{2\pi},\\
S_Q = \frac{\hbar\,r_s^5}{360\pi G} ,
\end{gathered}
\end{equation}
with $\Pi_{ijkl} = \tfrac12(\delta_{ik}\delta_{jl} + \delta_{il}\delta_{jk})
- \tfrac13\delta_{ij}\delta_{kl}$. The spectrum was found by matching to Hawking's radiation, for which at
these frequencies the chance of emitting a quantum and the chance of absorbing
one are both the classical absorption times $k_BT/\hbar\omega$. Inserting
Eqs.~\eqref{eq:horizon-friction} and~\eqref{eq:hole-noise} into the thermometer
of Eq.~\eqref{eq:thermometer} gives
\begin{equation}\label{eq:hole-thermometer}
T = \frac{S_Q}{2k_B\,\nu} = \frac{\hbar c^3}{8\pi G M k_B} ,
\end{equation}
the Hawking temperature. The result is not independent, the noise
having been fixed by matching to radiation at that temperature; what it confirms
is that the friction, found from the growth of the horizon, and the absorption,
found from the scattering of waves, are the same number. A hole's near field
therefore obeys the rule of every warm body, noise equal to
friction at its own temperature, so that a camera beside it reads that
temperature from the field that does not radiate, without absorbing any quantum of
the radiation. The signal is far beyond reach, like most in this
paper: for a hole as warm as the graviton sky, $0.905\,\mathrm{K}$, it is
$4\times10^{-32}\,\mathrm{s^{-2}}$ in a second, a metre away, where the hole's
steady tide is $2\times10^{13}\,\mathrm{s^{-2}}$. This low-frequency coefficient is fixed once the mass is known. A stone's tremor carries $\int\rho\,\nabla h\cdot\nabla g\,\dd V$ for
every pair of harmonic functions, and so the whole of its interior; a hole's
carries $M$ again (Table~\ref{tab:hair}).

\begin{figure}
\centering
\includegraphics[width=\columnwidth]{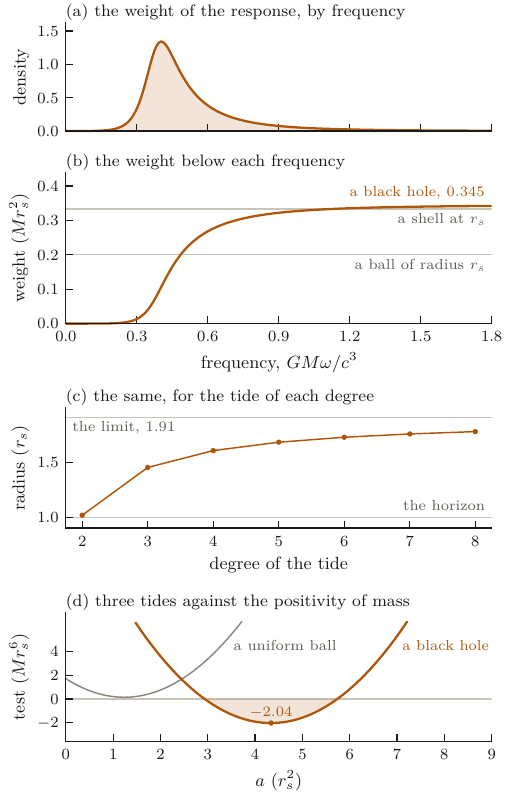}
\caption{The response of a Schwarzschild hole, one spherical degree at a time. The weights are those of the single-channel diagnostic. A physical front uses the sum in Section~\ref{sec:front-camera}. (a) The integrand
of Eq.~\eqref{eq:hole-sum-rule}, $(5/32\pi)\,\Gamma_2/x^4$ with
$x = GM\omega/c^3$, in units of $Mr_s^2$. It is greatest at $x = 0.40$. (b) Its
sum below each frequency, which tends to $0.345\,Mr_s^2$. The lines are the
sums of two round bodies of the hole's mass,
$\tfrac13\int\rho\,r^2\,\dd V$ for the $Q_{ij}$ of Eq.~\eqref{eq:horizon-friction}: a thin shell of radius $r_s$ and a uniform
ball of that radius. (c) The same sum for the tide of each degree, as the
radius of the shell of the hole's mass that has it. The radii tend to
$(3\sqrt3/e)\,r_s$, and the first three belong to no distribution of positive
mass. (d) The reason: $\int\rho\,r^2(r^2 - a)^2\,\dd V$, which no positive mass
can make negative, computed from the sums for $\ell = 2$, $3$ and $4$, for the
hole (orange) and for a uniform ball that has the hole's first sum
(grey).}\label{fig:hole-response}
\end{figure}

\paragraph{The weight of a black hole's response.} For ordinary matter the sum
of Eq.~\eqref{eq:sum-rule} is the inertia that a tide has to move: for a round
body under a quadrupolar tide, with $Q_{ij}$ normalized as in
Eq.~\eqref{eq:horizon-friction}, $\tfrac13\int\rho\,r^2\,\dd V$. For a Schwarzschild hole define a comparison using one
spherical degree. At any frequency define the dissipative part of
$\chi$ by the fraction $\Gamma_2$ of a quadrupole wave that the hole
absorbs, $\mathrm{Im}\,\chi = 5c^5\Gamma_2/16G\omega^5$, of which
Eq.~\eqref{eq:horizon-friction} is the limit at low frequency. With $\Gamma_2$
found from the Regge--Wheeler equation, and $x = GM\omega/c^3$,
\begin{equation}\label{eq:hole-sum-rule}
\begin{aligned}
\frac{2}{\pi}\int_0^\infty\omega\,\mathrm{Im}\,\chi\,\dd\omega
&= \frac{5}{32\pi}\,Mr_s^2\int_0^\infty\frac{\Gamma_2}{x^4}\,\dd x\\
&= 0.345\,Mr_s^2 .
\end{aligned}
\end{equation}
Three quarters of the sum comes from $0.3 < x < 0.6$, where the reduced
wavelength $c/\omega$ lies between $1.7$ and $0.8\,r_s$: there the hole is not
small against the wave, and $\chi$ is the response that this absorption
defines, not a multipole moment of a small body.
A round body of the hole's mass has this same sum at a
root-mean-square radius of $1.02\,r_s$ (Fig.~\ref{fig:hole-response}(b)).
The equality is between two integrals. It does not place the absorbing matter
of a hole on such a shell.
The same sum can be taken for the tide of every degree. For a round body each
tide of degree $\ell$ gives a fixed multiple of $\int\rho\,r^{2\ell-2}\,\dd V$,
Eq.~\eqref{eq:thermal-multipole}, and the sequence fixes the density at every
radius. For the hole, written as the radius of the shell of its own mass that
has the same sum, they are $1.02$, $1.46$, $1.61$, $1.69$ and $1.73\,r_s$ for
$\ell = 2$ to $6$, and tend to $(3\sqrt3/e)\,r_s = 1.91\,r_s$ (Fig.~\ref{fig:hole-response}(c)). No positive mass measure has all these moments in this calibration. For any distribution of positive mass
$\int\rho\,r^2(r^2 - a)^2\,\dd V$ cannot be negative, and with the hole's sums
for $\ell = 2$, $3$ and $4$, taken from the unrounded radii, it is $-2.04\,Mr_s^6$ at $a = 4.34\,r_s^2$ (Fig.~\ref{fig:hole-response}(d)). Each individual tide has a positive spectral measure for passive
absorption, since $\Gamma_\ell\ge0$ \cite{KehagiasRiotto2026}.
The contradiction arises on interpreting numbers from different degrees
as moments of one common positive density. A second test using the
weights of a physical front is given in Section~\ref{sec:front-camera}.
There we also show why the failure cannot by itself identify a horizon.
The same absorption, put into the dispersion relation that holds for matter,
$\chi(0) = (2/\pi)\int\mathrm{Im}\,\chi\,\dd\omega/\omega$, would give a body
of radius $r_s$ the Love number $k_2 = 1.35$ in the convention of Section~\ref{sec:near-field}, and the hole's is zero. That the
relation cannot hold for a hole without a subtraction is known
\cite{Porto2016,KehagiasRiotto2026}, and in general relativity a compact star
needs one too \cite{McLoughlinSolon2026}. If one subtraction suffices, a term local
in time of $-1.35$ cancels the dispersive part of its static response; the part
from waves near the hole's size, which the $1.35$ includes, cannot be
told from such local terms \cite{GoldbergerLiRothstein2021}.

\begin{table*}
\centering
\begin{tabular}{p{0.2\textwidth}p{0.4\textwidth}p{0.34\textwidth}}
 & A stone, a planet, a star & A black hole \\ \hline
The field at one time & the harmonic moments of its mass and its flow & at rest, mass, place and spin: seven numbers \\
Bits, at $\SNR$ & $[L^3/3\Lambda^2 + L^2/2\Lambda]/\ln 2$ & $7\log_2\SNR$ \\
A steady tide & its Love numbers & nothing, if it does not turn \\
A changing tide & when fast, $-\omega^{-2}\int\rho\,\nabla h\cdot\nabla g\,\dd V$: the density & when slow, friction, $\nu$ \\
Tides of degree up to $m$ & the moments $\int\rho\,r^{\ell+2j}Y_\ell\,\dd V$ with $j < m$ & nothing more \\
The sums, tide by tide & multiples of $\int\rho\,r^{2\ell-2}\,\dd V$: the density of a round body & the moments of no distribution of positive mass \\
A mass that passes & its own loss of energy, $\tfrac12C^2\int\Sigma\,|\mathbf b - \mathbf s|^{-2}\,\dd^2s$: the density & what the hole absorbs, set by its mass and spin \\
Two tides, in either order & $\{\dot Q_h, \dot Q_g\}$: the flow & nothing more \\
Its tremor & $\langle\dot Q_h\dot Q_g\rangle = k_BT\int\rho\,\nabla h\cdot\nabla g\,\dd V$: the density, at a known temperature & $S_Q = 2k_BT\nu$ at low frequencies: the temperature \\
Its weight, after a tide & after an impulsive one, $\tfrac12\epsilon^2\int\rho\,|\nabla g|^2\,\dd V$ more: the density & after a slow one, $\nu\int(\dot{\tE}_{ij}\dot{\tE}_{ij} + \dot{\tB}_{ij}\dot{\tB}_{ij})\,\dd t$ more: its mass \\
\end{tabular}
\caption{What the field outside a body determines of its interior, for ordinary matter
and for an isolated, uncharged Kerr exterior, using the indicated calibrations. The nonrotating hole is used for the spectral sums. $L = \ln\SNR$ and $\Lambda = \ln(R_c/R)$ are those of
Eq.~\eqref{eq:hair-bits}; $h$ and $g$ are harmonic functions; $\nu$ is the
horizon's friction, Eq.~\eqref{eq:horizon-friction}; in the last line the
stone's entry is Eq.~\eqref{eq:push}, and the hole's holds for a tide that
changes little in the time $r_s/c$.}\label{tab:hair}
\end{table*}

\section{What remains of holography}\label{sec:holography}

\paragraph{Black holes and the classical limit.} For slow matter, then,
these active readings determine the leading mass density, with a resolution that sharpens as the
logarithm of the sensitivity, so that the cells resolved grow as its cube. The statement is one about operations. For a
given class of bodies, and given tides, moments and times, either two
interiors are told apart or every allowed measurement gives the same result
for both, and Eqs.~\eqref{eq:split} and~\eqref{eq:ladder} say which. For a settled uncharged Kerr hole, a position in the asymptotic
frame, a mass and a spin vector give seven parameters at rest. Once the
state of the incoming radiation is specified, the classical linear response
in this family is fixed. For instance, for a Schwarzschild hole the work
of a slow tide is
$\nu\int(\dot{\tE}_{ij}\dot{\tE}_{ij} + \dot{\tB}_{ij}\dot{\tB}_{ij})\,\dd t$,
which gives its mass again. Whether the exterior field holds more is the question of the fate of
what falls in. It has been argued that in quantum gravity it does:
that everything massless particles will carry out to infinity can be learnt
there before they arrive, from correlations of the energy with the waves
\cite{LaddhaEtAl2021}; that observers at the boundary of an asymptotically
anti-de Sitter space can find the state within by simple operations there and
a measurement of the energy \cite{ChowdhuryPapadoulakiRaju2021}, or at the
boundary of a ball of finite radius in flat space \cite{GaddamH2024}; that the
state of a single particle can be reconstructed from the metric at spatial
infinity, through its momentum and its centre of energy \cite{Donnelly2018};
and that
quantum corrections to the field outside an ordinary body depend on its
density profile where the classical field does not \cite{CalmetEtAl2022}.
The first two are said by their authors to have no classical counterpart, and
for a reading at one time they have none, by Newton's shell theorem. From three radii the harmonic moments
number about $170$ at $\SNR = 10^6$ and $2.2\times10^4$ at $10^{70}$, against the
$270$ and $2.5\times10^5$ cells of the body that masses held in pairs resolve: a
gain of $1.6$ and of $12$, set by the logarithm of the sensitivity.
An impulsive tide followed by a weighing is what remains of the first two
without $\hbar$:
an operation made from
outside and then a reading of the energy. Its differences from the quantum
results show what in them is quantum. It needs time, for the tide to reach the
body and the change of mass to be read, where
they need next to none. It gives a density and a motion, not a state. It is not
peculiar to gravity, since the work done by any applied force can be measured, and
charges obey the analogue of Eq.~\eqref{eq:push} with the square of the charge
over the mass in place of the mass; what is peculiar to gravity is that no part
of a body can be shielded from the tide, that the quantity read is the mass itself, and that the
result remains in the field outside. For a Schwarzschild hole the temperature in
Eq.~\eqref{eq:hole-thermometer} is proportional to $\hbar$, and the
specified fluctuation spectrum was calibrated from Hawking radiation.
This calculation puts no bound on the order in $\hbar$ of information
in an arbitrary exterior observable. Nor does a test restricted to the
Kerr family settle what a measurement can learn if the exterior itself
is unknown.

\paragraph{What gravity cannot decohere.} The null space has a meaning in
quantum mechanics. Put a body into a superposition of two arrangements of its
mass that have the same field outside: a ball and a shell, the nugget and its
skin, or two stages of any motion that keeps a body round. At any one time the
field outside is the same in both branches, if they have the same energy. It holds no record of which, and
nothing outside that touches the body through its field alone can learn which
from a reading at one time; if the superposition is made by a motion that leaves the field
outside unchanged throughout, as a round motion does, no graviton is emitted in
making it. To the outside the branches differ only in readings at two times, in their
tremor and in their response to a tide, Eq.~\eqref{eq:dust}. Yet they differ at
once in the measure by which Di\'osi
and Penrose proposed that gravity itself ends superpositions
\cite{Diosi1987,Penrose1996}, the gravitational self-energy of the difference
of the two densities:
\begin{equation}\label{eq:dp-energy}
E_G = \frac{1}{8\pi G}\int|\mathbf g_1 - \mathbf g_2|^2\,\dd V = \frac{GM^2}{10R}
\end{equation}
for a ball and a shell of mass $M$ and radius $R$, whose fields
$\mathbf g_{1,2}$ differ only inside (the numerical factor in front of $E_G$ is
a matter of convention). For the mass and size of a glass bead a micrometre in
radius, of density $2200\,\mathrm{kg\,m^{-3}}$, $\hbar/E_G$ is a fifth of a second; a real bead cannot move its mass to
its surface, and if it only breathes, by a part $\delta/R$ of its radius,
$E_G = \tfrac{9}{10}(\delta/R)^2GM^2/R$ and the time is longer by
$R^2/9\delta^2$. Such a pair would separate two ways in which gravity might end
a superposition. The ordinary way, by carrying away a record of it
\cite{Belenchia2018,DanielsonSatishchandranWald2022}, is closed (save for
tides from outside, which the branches answer differently, Eq.~\eqref{eq:dust},
at second order in the coupling), and a collapse
of Di\'osi's and Penrose's kind is not (in its simplest form, with no free
length, it has since been excluded by experiment \cite{DonadiEtAl2021}). A spherical
disturbance with no change of mass has been noted, for dark matter, to be the
kind most robust against decoherence by gravity \cite{AllaliHertzberg2020}.
 \section{A wave as a camera}\label{sec:front-camera}

Hold a ring of particles at rest and let them go just before a wave
arrives. A plane impulse of one polarization sets the particles moving
out along one diameter and in along the other. Halfway between the two
diameters the impulse is along the ring. Its magnitude is the same all
the way round. Double the radius and the speed given by a weak wave
doubles. So a wave whose tide stretches in one direction and squeezes in
another can weigh a moment of a perfectly round body.

There are two ways to work out what the camera will see. We can give the wave
a shape and compute the work it does. Or we can resolve the same wave
into the spherical waves sent and received by a camera far away. The
first calculation tells us what the camera weighs. The second lets us
make the measurement even on a black hole \cite{NeoFront}.

\paragraph{What crosses the wave.} Take $u=ct-z$, $v=ct+z$ and
$\mathbf s=(x,y)$. An impulse travelling along $z$ has the metric
\begin{equation}\label{gcfront:metric}
\dd s^2=-\dd u\,\dd v+\dd\mathbf s^2+
 H(\mathbf s)\,\delta(u)\,\dd u^2 .
\end{equation}
The profile $H$ has units of length and is harmonic across the front in
vacuum. Match the inertial frames on its two sides by a freely falling
observer on the axis, where we set $H$ and its gradient to zero.
Send $H$ and $-H$ through two identical preparations of the body.
Write $E_+$ and $E_-$ for their energies afterwards and $E_0$ for the
energy of either before. We count the motion of the body as a whole.
A measurement of the heat left in it alone would give a different answer.

Equation~\eqref{eq:shock-even} was easy to see for particles. It holds
even where the pressure is as large as the energy density.
To see why, neglect the body's gravity and follow the matter
through the front in continuous coordinates. They agree with the
inertial ones before the wave. Just after it the inertial coordinates
are given by~\cite{NeoFront}
\begin{equation}\label{gcfront:match}
\begin{aligned}
 \hat u&=u,\qquad \hat{\mathbf s}=\mathbf s+\tfrac12 u\nabla H,\\
 \hat v&=v+H+\tfrac14 u|\nabla H|^2 .
\end{aligned}
\end{equation}
Substitution into the flat metric gives a continuous metric whose first
derivatives have a step. For minimally coupled matter with bounded
stress, integrate $\nabla_\mu T^\mu{}_\nu=0$ across the step. Only the
derivative across it can give a finite term in the limit. Thus
$T^u{}_\nu=-2T_{v\nu}$ agrees on the two sides at $u=0$.

In inertial coordinates the energy crossing the front is
$\int(T_{vu}+T_{vv})\,\dd v\,\dd^2s$. For a localized body with nothing
escaping along the front this accounts for all its energy. On the far
side the measure is unchanged and $T_{\hat v\hat v}=T_{vv}$. Transforming
the remaining component gives
\begin{equation}\label{gcfront:jump}
 T_{\hat v\hat u}=T_{vu}-\tfrac12\partial_iH\,T_{vi}
                   +\tfrac14|\nabla H|^2T_{vv} ,
\end{equation}
where $i$ runs over $x,y$. Averaging the two trials removes the middle
term. We have, exactly in the strength of the impulse,
\begin{equation}\label{gcfront:work}
\begin{aligned}
 W[H]&=\tfrac12(E_++E_-)-E_0\\
     &=\tfrac18\int|\nabla H|^2\,\mathcal N(\mathbf s)\,\dd^2s ,\\
 \mathcal N(\mathbf s)&=2\int T_{vv}(0,v,\mathbf s)\,\dd v .
\end{aligned}
\end{equation}
Here $\mathcal N$ is the energy less $c$ times the forward momentum
crossing unit area. Along each ray it is the integral of
$T_{\mu\nu}k^\mu k^\nu$ with $k=\partial_{ct}+\partial_z$ and affine
parameter $v/2$. Slow matter presents its column density times $c^2$.
Even in a body at rest, pressure along the ray can contribute as well.

\paragraph{Which moments can be weighed?} Put $s=|\mathbf s|$. Take the
two familiar polarizations of a plane wave, $x^2-y^2$ and $2xy$, and
extend them to the real and imaginary parts of $(x+iy)^\ell$.
For $H_\ell=a_\ell\,\mathrm{Re}\,(x+iy)^\ell$ we have
$|\nabla H_\ell|^2=a_\ell^2\ell^2s^{2\ell-2}$, and the same holds
for the imaginary part. Hence
\begin{equation}\label{gcfront:moments}
 W[H_\ell]=\frac{a_\ell^2\ell^2}{8}N_{\ell-1},\qquad
 N_k=\int s^{2k}\mathcal N(\mathbf s)\,\dd^2s .
\end{equation}
The first wave has $\ell=2$. A linear $H$ would change the frame
without any curvature. The missing $N_0$ is known independently for an
isolated body at rest. It is $Mc^2$.

Combining two waves of different degrees gives the angle around the
ring as well. For two profiles $H$ and $F$,
\begin{equation}\label{gcfront:pair}
\begin{aligned}
 &4\bigl(W[H+F]-W[H]-W[F]\bigr)\\
 &\qquad=\int \nabla H\cdot\nabla F\,\mathcal N\,\dd^2s .
\end{aligned}
\end{equation}
To count the moments, choose a length $b$ and write $w=(x+iy)/b$.
Take $H=b\,\mathrm{Re}\,(w^{p+1})/(p+1)$ and the same profile for $F$
with $q$ in place of $p$. The two components of $\nabla H$ are the real
part of $w^p$ and the negative of its imaginary part. Their scalar
product with $\nabla F$ reads the real part of $w^p\bar w^q$. Taking
the imaginary part in $H$ instead reads the imaginary part of the
product.

Every harmonic polynomial on the plane is a sum of such profiles up to
a constant and a linear term. Thus for degrees through $m$, all with
zero gradient on the same axis, the even readings weigh precisely
the real and imaginary parts of $w^p\bar w^q$ with
$1\le p,q\le m-1$, and their linear combinations. There are
$(m-1)^2$ independent real numbers, since interchanging $p$ and $q$
conjugates the product. With all degrees the camera weighs every
polynomial against $s^2\mathcal N$. On a bounded image these integrals
determine that measure, since polynomials
approximate every continuous function there. Only a point mass on the
axis could be missed by the factor $s^2$, and $N_0$ fixes it. This is a
statement about exact data. It gives no assurance of resolving small
features in a noisy picture.

\paragraph{A check with three waves.} Suppose the averaged null energy
is non-negative along each ray, $\mathcal N\ge0$. In the picture made
with the first wave the weight of a patch is $s^2\mathcal N\,\dd^2s$.
The next two waves give the first and second moments of $s^2$ in this
very picture. Its variance cannot be negative. Indeed, for any $d$,
\begin{equation}\label{gcfront:variance}
\begin{aligned}
 0&\le\int s^2(s^2-d)^2\mathcal N\,\dd^2s\\
  &=N_3-2dN_2+d^2N_1 .
\end{aligned}
\end{equation}
Taking $d=N_2/N_1$ gives $N_2^2\le N_1N_3$ when $N_1>0$.
No symmetry of the body entered the argument. No mass measurement is
needed. All three weights come from waves with curvature.

\paragraph{What to send from far away.} The ideal impulse extends over
a plane and its curvature contains every frequency. A finite source
cannot send it whole. For a static spherical target in linear
response we can build up the answer one frequency and one spherical
wave at a time. Send a weak packet and measure the fraction of its
energy absorbed, accounting for the waves scattered in all directions.
Write $\Gamma_L(\omega)$ for this fraction at angular frequency
$\omega$ and spherical degree $L$, averaged over the two parities.
Assume the parities scatter independently and that no work goes into
a mode at zero frequency. For test matter we count energy transferred
to the body, taking the limit of negligible self-gravity before waiting
for a mode to radiate its energy back as gravitational waves. A narrow
line can be counted by its integrated strength. For a compact star with
appreciable radiation damping one would have to say when to read the
energy. For a nonspherical body one must also retain the interference
between channels. In any target, energy left in free modes such as
translation or rotation must be included separately if present.

The tide in Eq.~\eqref{gcfront:metric} fixes the second time derivative
of the transverse strain, $\ddot h_{ij}=c^2\partial_i\partial_jH\,\delta(u)$.
At fixed $z$ the Fourier transform of $\delta(u)$ has magnitude $1/c$.
The incident energy flux is $c^3\dot h_{ij}\dot h_{ij}/(32\pi G)$.
First keep to a finite band away from zero. Integrating over time and
combining the two signs of the frequency gives the energy per unit
area per unit positive angular frequency,
\begin{equation}\label{gcfront:incident}
 \frac{c^5\sum_{ij}|\partial_i\partial_j H_\ell|^2}{32\pi^2G\omega^2}
 =\frac{c^5 a_\ell^2\ell^2(\ell-1)^2}{16\pi^2G\omega^2}s^{2\ell-4}.
\end{equation}
For the plane front $H_2$ multiply this by the absorption cross section
$\sigma$ and integrate. Widen the band in the \emph{absorbed} energy
where the integral converges. The incident energy itself would diverge
at zero frequency. Since $W[H_2]=a_2^2N_1/2$, we obtain
\begin{equation}\label{gcfront:plane}
\begin{aligned}
 \sigma(\omega)&=\frac{\pi c^2}{\omega^2}
      \sum_{L\ge2}(2L+1)\Gamma_L(\omega),\\
 N_1&=\frac{c^5}{2\pi^2G}\int_0^\infty
       \sigma(\omega)\,\frac{\dd\omega}{\omega^2}.
\end{aligned}
\end{equation}

The curvature of a front of degree $\ell$ has $\ell-2$ powers of
$x+iy$ left after two derivatives. A small tilt of a plane wave
supplies one power at a time. To see this, write
$\mathbf m=\hat{\mathbf x}+i\hat{\mathbf y}$ and combine the two tilts
into a derivative along $\mathbf n(\alpha)=\hat{\mathbf z}+\alpha\mathbf m$
at $\alpha=0$. This is a convenient way of taking derivatives with respect to
two real angles. Since $\mathbf m\cdot\mathbf m=0$, the direction
still has unit square and the polarization $m_i m_j$ stays transverse.
Each derivative of $\exp(i\omega\mathbf n(\alpha)\cdot\mathbf x/c)$ brings
down $i(\omega/c)(x+iy)$.

In spherical waves this combination of tilts raises the azimuthal
number by one. Starting at $2$, each step from $j$ to $j+1$ gives a
squared angular momentum matrix element $L(L+1)-j(j+1)$. The opposite
helicity gives the same weights. Dividing out the factor $\omega/c$
per step gives a factor $(c/\omega)^2$ in energy. In place of
the area in Eq.~\eqref{gcfront:plane} one now needs the area weighted
by $s^{2\ell-4}$. For $k=\ell-1$ its absorbed part is
$\pi(c/\omega)^{2k}\sum_{L\ge k+1} w_{kL}\Gamma_L$.
With Eqs.~\eqref{gcfront:moments} and~\eqref{gcfront:incident} this
gives~\cite{NeoFront}
\begin{equation}\label{gcfront:waves}
\begin{aligned}
 w_{kL}&=(2L+1)\prod_{j=2}^{k}[L(L+1)-j(j+1)],\\
 N_k&=\frac{k^2c^{2k+5}}{2\pi G}\int_0^\infty
 \frac{\dd\omega}{\omega^{2k+2}}
 \sum_{L\ge k+1}w_{kL}\Gamma_L(\omega).
\end{aligned}
\end{equation}
At $k=1$ the product is empty and we recover Eq.~\eqref{gcfront:plane}.
For test matter these are the moments in Eq.~\eqref{gcfront:moments}.
For a hole we use $N_k$ to denote the work to second order in the
wave amplitude, divided by the same factor $a_\ell^2\ell^2/8$. We can
compute them entirely outside the hole by the deficit in the returning
flux.

\paragraph{Two readings of a black hole.} For a round body of slow
matter, $N_1/c^2$ is the moment of inertia about the axis of the wave,
$I=\tfrac23\int\rho r^2\,\dd V$. The sum $S_2$ for a quadrupolar tide
in Eq.~\eqref{eq:hole-sum-rule} has the long wavelength calibration
$I/2$. One might then expect the two measurements to agree on a black
hole once the factor of two is allowed for.

But the sum uses a wave of spherical degree two. A front of degree two
is a plane wave at each frequency and contains \emph{every}
spherical degree from two up. For Schwarzschild the transmission is the
same for the two parities \cite{Page1976,NeoFront}. Here
$S_2=0.345\,Mr_s^2$, where $r_s=2GM/c^2$. Keeping just $L=2$ in
Eq.~\eqref{gcfront:waves} and using
$\mathrm{Im}\,\chi=5c^5\Gamma_2/(16G\omega^5)$ in $S_2$ gives
\begin{equation}\label{gcfront:share}
 N_1\big|_{L=2}=\frac{5c^7}{2\pi G}\int_0^\infty
       \Gamma_2(\omega)\,\frac{\dd\omega}{\omega^4}
       =4c^2S_2 .
\end{equation}
Half comes from each parity. Together they give $1.38\,Mc^2r_s^2$,
just under half the reading of the plane wave. The rest comes from
$L\ge3$.

The first three readings from the Schwarzschild transmission
probabilities, for $k=1,2,3$ in order, are~\cite{NeoFront}
\begin{equation}\label{gcfront:readings}
 \frac{N_k}{Mc^2r_s^{2k}}=2.8431,\quad20.022,\quad131.44 .
\end{equation}
They give $N_2^2/(N_1N_3)=1.0727$. No drawing with non-negative
$\mathcal N$ fits all three. There is no need to assign a radial
density, positive or negative, to the hole to draw this conclusion.

The accuracy required is worth spelling out. If intervals
$[N_k^-,N_k^+]$ cover the three positive readings, it suffices that
$(N_2^-)^2>N_1^+N_3^+$. Intervals of $1.5\%$ on either side of the
values above would do. They must include the unmeasured frequencies
and spherical degrees. Even the terms beyond $L=50$ contribute about
$10\%$ of $N_3$ for the hole \cite{NeoFront}. With only a finite band
of a passive response we have lower bounds on each reading. Their
ratio can err in either direction.

\begin{figure*}
\centering
\includegraphics[width=\textwidth]{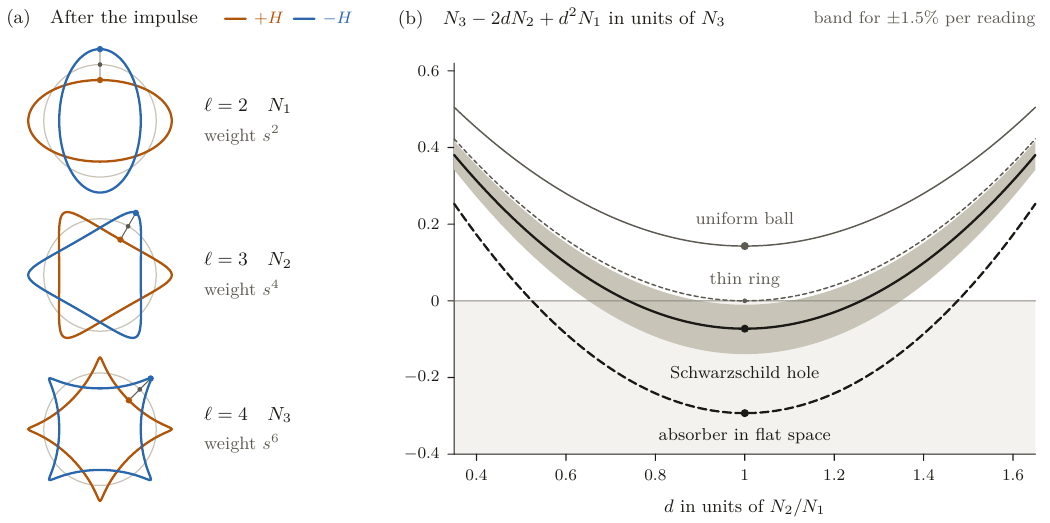}
\caption{A ring under three waves. (a) Free particles initially at rest
on the grey circle, seen at fixed $u$ after the impulse $H_\ell$
(orange) or its reverse (blue). The dots follow one particle in the
two trials. The displacement is $0.275$ of the initial radius, chosen
for visibility. On each ring all particles move the same distance,
though in different directions. (b) For test matter with
$\mathcal N\ge0$, Eq.~\eqref{gcfront:variance} integrates a square.
It stays positive for a uniform ball and just touches zero for a thin
ring seen end on. A Schwarzschild hole and the absorbing boundary in
flat space both enter the shaded region~\cite{NeoFront}. The darker
band shows how far the hole's curve could move if each complete
reading varied by up to $1.5\%$, with both axes rescaled in each trial.
The tolerance is illustrative.}
\label{gcfront:figure}
\end{figure*}

\paragraph{Could this tell us there is a horizon?} Put a spherical
boundary in flat space and let it absorb a normally incident wave
completely. More precisely, at its radius $R$ impose
$\partial_r\psi=-i(\omega/c)\psi$ on each radial wave function of
either parity, with time dependence $e^{-i\omega t}$. The same three
readings now give $N_2^2/(N_1N_3)=1.2930$ \cite{NeoFront}. This is a
prescribed boundary condition, with no account of the matter that
would have to sustain it.

What the camera has ruled out in each case is a particular account of
the response. No localized, minimally coupled test body with bounded
stress and non-negative averaged null energy could have answered all
three waves that way. This statement concerns complete impulse work,
including any zero-frequency contribution. Both the hole and the
absorbing sphere fail the test (Fig.~\ref{gcfront:figure}). Its failure alone cannot establish the presence of a horizon.
Even when a body passes the test and we have the whole picture,
there remains the question of how much of its energy and its stress
we can tell apart.
 \section{What the energy along a ray leaves out}\label{sec:null-camera}

\paragraph{At a point and along a line.}
The density in Section~\ref{sec:second-order} was the density of
slow matter. In relativity the stresses weigh too. Write $x^0=ct$
and take $k=(1,\mathbf n)$, with $|\mathbf n|=1$.
At one event the null energy density in direction $\mathbf n$ is
\begin{equation}\label{gcnull:local}
 T_{\mu\nu}k^\mu k^\nu
 = T_{00}+2n_iT_{0i}+n_i n_j T_{ij}.
\end{equation}
Suppose we knew it at that event in every direction. Its mean on the
sphere gives $T_{00}+T_{ii}/3$, its dipole the three $T_{0i}$,
and its quadrupole the five components of the spatial stress with
its trace removed. That makes nine of the ten numbers. A multiple of
the metric $\eta_{\mu\nu}$ drops out. If we had these nine numbers
at every event for a conserved source of finite extent, we would have
all ten. Two such sources could differ only by $f\eta_{\mu\nu}$.
Conservation gives $\partial_\nu f=0$, and $f$ vanishes outside.

The weighing of Section~\ref{sec:front-camera} gives a different
measurement. Label a ray by the place $\mathbf y$ where it crosses
$x^0=0$. Write $\lambda=x^0$ along it. The ideal data, once
the moments on each front have been recovered, are
\begin{equation}\label{gcnull:line}
 \mathcal N(\mathbf y,\mathbf n)
 =\int_{-\infty}^{\infty}
 T_{\mu\nu}(\lambda,\mathbf y+\lambda\mathbf n)k^\mu k^\nu\,\dd \lambda .
\end{equation}
The two components of $\mathbf y$ across the wave pick out a ray
in the front. The front reaches the origin at
$t=-\mathbf n\cdot\mathbf y/c$.
We assume the same preparation for each trial. For a finite measure
on a front we include its total, so even a point mass on the axis
is counted. Photographing the tide in empty space gives no such
set of integrals by itself.

\paragraph{What two bodies can differ by.}
Take the difference $S_{\mu\nu}$ of two symmetric stress tensors
in flat space-time, in units of energy density. Suppose
$\partial^\mu S_{\mu\nu}=0$ and $S$ is a tempered distribution
supported in $\mathbb R\times K$ for some compact set $K$ in space.
The two bodies give the same data in Eq.~\eqref{gcnull:line}
if and only if
\begin{equation}\label{gcnull:improvement}
 S_{\mu\nu}=(\partial_\mu\partial_\nu-\eta_{\mu\nu}\Box)\Omega ,
 \qquad \Box=\nabla^2-\partial_0^2 ,
\end{equation}
where the scalar distribution $\Omega$ vanishes outside the spatial
convex hull of $K$.
Such a change of a stress tensor is called an \emph{improvement}.
It conserves energy and momentum identically. Along the ray its
contribution to Eq.~\eqref{gcnull:local} is $\dd^2\Omega/\dd \lambda^2$,
which integrates to zero. The term odd in the impulse also agrees
for the two sources. In the coordinates of Eq.~\eqref{gcfront:jump},
$S_{vi}=\partial_v\partial_i\Omega$ integrates to zero in $v$.

The companion paper~\cite{NeoNull} proves the converse for a finite
sum of frequencies, including a static body, and for time dependence
integrable in a norm of spatial distributions of fixed order. We give
a proof here allowing any tempered distribution in space-time with
the stated support. This includes bounded sources with no period.
For distributions, Eq.~\eqref{gcnull:line} is read after averaging
against test functions of the line labels. The more general statement
is about the integrals. To obtain them by sending a wave through
matter still requires the assumptions of Section~\ref{sec:front-camera}.

\paragraph{Why there is just one function.}
Use the Fourier phase $\exp[i(\nu x^0-\mathbf q\cdot\mathbf x)]$
and put $p=(\nu,\mathbf q)$, so that $p^2=|\mathbf q|^2-\nu^2$.
For a source of compact support in time as well as space, taking
the Fourier transform of Eq.~\eqref{gcnull:line} in $\mathbf y$
gives, for zero difference of readings,
\begin{equation}\label{gcnull:slice}
 \widehat S_{\mu\nu}(p)k^\mu k^\nu=0,\qquad
 \nu=\mathbf q\cdot\mathbf n .
\end{equation}
Indeed, the change of variable is just
$\mathbf y=\mathbf x-\lambda\mathbf n$.

For a body that lasts indefinitely, first cut off $S$ smoothly
at large $|x^0|$. Its integrals converge as tempered distributions
when the cutoff is removed. On the source,
$|\mathbf y|\ge |x^0|-\sup_K|\mathbf x|$, so a rapidly decreasing
test function of $\mathbf y$ still decreases rapidly in $x^0$,
even after differentiation in direction. In the region $p^2>0$
we can use $(\mathbf q,\nu,\alpha)$ as coordinates on
$(\mathbf q,\mathbf n)$, where $\alpha$ is the azimuth of
$\mathbf n$ about $\mathbf q$. The polar cosine is
$\nu/|\mathbf q|$, strictly between $-1$ and $1$.
In these local coordinates the Fourier transform on the left of
Eq.~\eqref{gcnull:slice} is a distribution of the four independent
variables $p$ multiplied by smooth functions of $p,\alpha$.
The slice formula for the cutoff tensors therefore passes to the
limit there, giving Eq.~\eqref{gcnull:slice} when the readings
agree. Conservation is required only of the limit.

For a spacelike $p$ the space perpendicular to $p$ has one
time and two space directions. Its light rays have tangents
proportional to $(1,\cos\theta,\sin\theta)$ in an orthonormal
frame in that space. On inserting this vector in
Eq.~\eqref{gcnull:slice} the constant, the sine and cosine of
$\theta$, and those of $2\theta$ all have zero coefficients.
The two spatial diagonal entries of the restriction of $\widehat S$
must therefore be equal and opposite to the time entry, and all
three off-diagonal entries vanish. This argument works in smooth
local frames with distributional coefficients. Conservation sets
every component along $p$ to zero. Of the six entries left by
conservation, five are measured and one is free.

It follows that for
$F_{\mu\nu}=S_{\mu\nu}-\eta_{\mu\nu}S^\rho{}_\rho/3$
only the component of $\widehat F$ along $p_\mu p_\nu$
can remain. Thus
\begin{equation}\label{gcnull:curl}
 p_\rho\widehat F_{\mu\nu}-p_\mu\widehat F_{\rho\nu}=0 .
\end{equation}
No ray samples a timelike $p$. To cross this gap, average
Eq.~\eqref{gcnull:curl} against any smooth test function supported
in $|\nu|\le B$. The result is the spatial Fourier transform
of a distribution supported in $K$, hence entire in $\mathbf q$.
It vanishes for $|\mathbf q|>B$, so it vanishes everywhere.
This is the continuation used for the scalar light ray transform
\cite{Stefanov2017}. Since the test function was arbitrary,
Eq.~\eqref{gcnull:curl} holds at all frequencies.

In position space the equation says that the columns of $F$
are gradients. To exhibit the common potential, integrate twice
along just one spatial axis,
\begin{equation}\label{gcnull:primitive}
 \Omega=\int_{-\infty}^{x^1}(x^1-r)
 F_{11}(x^0,r,x^2,x^3)\,\dd r .
\end{equation}
By Eq.~\eqref{gcnull:curl} and symmetry,
$\partial_\mu\partial_\nu F_{11}=\partial_1^2F_{\mu\nu}$.
Thus $\partial_\mu\partial_\nu\Omega-F_{\mu\nu}$ has zero
second derivative in $x^1$ and vanishes to the left of $K$.
It vanishes everywhere. Taking the trace now gives
Eq.~\eqref{gcnull:improvement}. Outside the convex hull of $K$
the Hessian of $\Omega$ is zero. This region is connected, and
the affine function there vanishes on the left, as required.

An open patch of directions suffices if all the intercepts are
known. For the related result on tensors of compact space-time
support see Ref.~\cite{KrishnanSenapatiVashisth2020}. A trigonometric
polynomial is fixed by any open arc. Take $\mathbf q$ perpendicular
to a direction inside the patch and large enough that for every
$|\nu|\le B$ the circle $\mathbf q\cdot\mathbf n=\nu$ meets
the patch in an arc. This persists on an open set of $\mathbf q$,
enough for the continuation. The price is accuracy. For instance,
take only spatial stresses
$S_{ij}=(\partial_i\partial_j-\delta_{ij}\nabla^2)f(\mathbf x)
\cos(\nu x^0)$ with a fixed smooth bump $f$. They are conserved
and have fixed peak size. Repeated integrations by parts along each
line make the readings smaller than any power of $1/|\nu|$ as
$|\nu|$ grows. Even before the costs of recovering the moments
are counted, uniqueness says little about resolution.

\paragraph{One weight that would settle it.}
The ambiguity survives a first moment \emph{along} the ray. For the
difference of Eq.~\eqref{gcnull:improvement}, integrations by parts
give
\begin{equation}\label{gcnull:second}
\begin{aligned}
 \int \lambda\, S_{\mu\nu}k^\mu k^\nu\,\dd \lambda &=0 ,\\
 \int \lambda^2 S_{\mu\nu}k^\mu k^\nu\,\dd \lambda
 &=2\int\Omega\,\dd \lambda .
\end{aligned}
\end{equation}
Knowing the second moment as well as Eq.~\eqref{gcnull:line}
on every ray would therefore settle the question. If the right hand
side vanished, the scalar version of Eq.~\eqref{gcnull:slice}
and the same continuation would give $\Omega=0$. The choice of
origin on each ray drops out of this comparison. The moments in
Eq.~\eqref{gcfront:moments} are taken \emph{across} the rays.
Increasing the degree of the tide does not supply this extra weight.
We have no prescription here for making that measurement.
For smooth tensors of compact space-time support,
Bhattacharyya, Mondal and Sahoo~\cite{GCMomentum} recover a rank-two
tensor up to a metric multiple from second moments about all origins.
Here conservation lets us use one origin per ray together with the
unweighted data, even for a source that persists in time.

\paragraph{What a pixel could add.}
For a static body Eq.~\eqref{gcnull:improvement} reads
\begin{equation}\label{gcnull:static}
\begin{aligned}
 S_{00}&=\nabla^2\Omega,\qquad S_{0i}=0 ,\\
 S_{ij}&=\partial_i\partial_j\Omega-\delta_{ij}\nabla^2\Omega .
\end{aligned}
\end{equation}
Thus the rays fix the momentum density and the scalar
$e=T_{00}+T_{ii}/2$ point by point.
They also fix the trace-free part of the stress in the plane
perpendicular to each nonzero spatial Fourier vector. When pressure is small
compared with the energy density, $e/c^2$ gives the mass density
to the accuracy of the Newtonian approximation. Even very small
stresses allow a small ambiguity.

Now include the body's field to first order in $G$, with no
independent gravitational wave added. In Einstein gravity a pixel
inside the matter, at rest in the chosen frame, reads
\begin{equation}\label{gcnull:pixel}
 \mathrm{tr}\,\tE=c^2 R_{00}
 =\frac{4\pi G}{c^2}(T_{00}+T_{ii}).
\end{equation}
Together the two readings give the energy density itself,
\begin{equation}\label{gcnull:energy}
 T_{00}=2e-\frac{c^2}{4\pi G}\,\mathrm{tr}\,\tE .
\end{equation}
With this reading throughout the matter the ambiguity is gone.
A spatially compact $\Omega$ with $\nabla^2\Omega=0$
vanishes. This is precisely the reading our pixels \emph{outside}
the body lack.

Indeed the change of metric produced by Eq.~\eqref{gcnull:static}
is, in one gauge,
\begin{equation}\label{gcnull:metric}
 \Delta g_{\mu\nu}=-\frac{\Omega}{\Omega_0}\,\eta_{\mu\nu},
 \qquad \Omega_0=\frac{c^4}{8\pi G}.
\end{equation}
Substitution gives the linearized Einstein tensor
$S_{\mu\nu}/\Omega_0$. The exterior pixels see the very same
$\tE$ and $\tB$. Within the body, Eq.~\eqref{eq:tidal} gives
\begin{equation}\label{gcnull:tide}
 \Delta\tE_{ij}=-\frac{4\pi G}{c^2}\,\partial_i\partial_j\Omega .
\end{equation}

\paragraph{Two hollow balls.}
Take a spherical wall $a<r<b$. Start with a uniform positive
energy density there and no stress. Give the second wall a radial
pressure $P(r)$ vanishing at both faces. Conservation requires a
pressure $P+rP'/2$ in each tangential direction. To leave the ray
readings unchanged we must alter the energy density too, by
\begin{equation}\label{gcnull:compensate}
 S_{00}=-\tfrac12(3P+rP')
        =-\frac{1}{2r^2}(r^3P)' .
\end{equation}
Its integral over the wall is zero. To check \emph{every} ray,
extend $P$ by zero and set
\begin{equation}\label{gcnull:shell}
 \Omega(r)=\tfrac12\int_r^\infty r'P(r')\,\dd r' .
\end{equation}
The radial stress in Eq.~\eqref{gcnull:static} is
$-2\Omega'/r=P$, and the other entries follow by differentiation.
For sufficiently small pressure amplitude both energy densities
exceed the magnitudes of all the principal pressures. These are
conserved test sources. We have prescribed their stresses without
specifying a material to sustain them.

\begin{figure*}
\centering
\includegraphics[width=\textwidth]{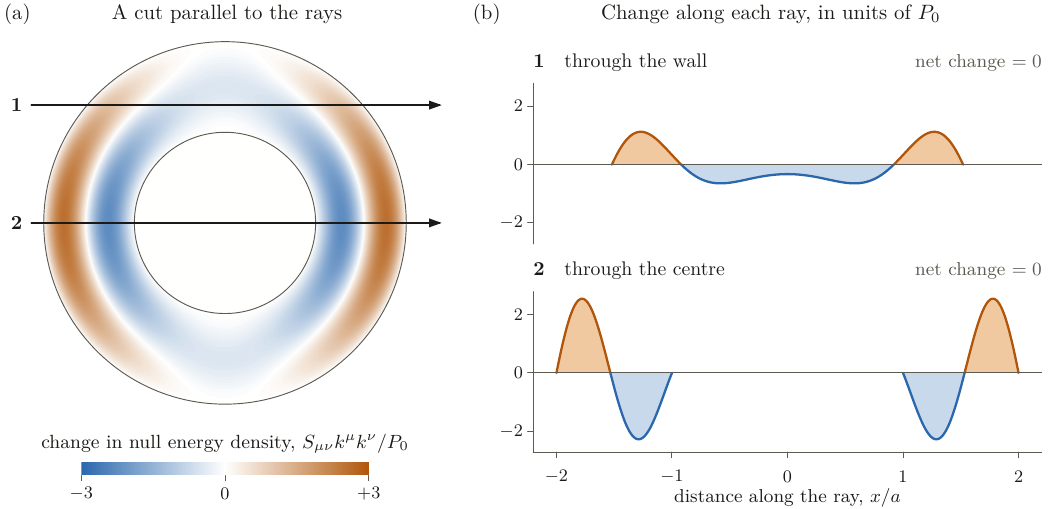}
\caption{Two hollow balls that give the same answer to every impulse.
The wall extends from $a$ to $2a$. The second ball has radial pressure
$P=P_0\sin^2[\pi(r-a)/a]$ in the wall and the change of energy density
in Eq.~\eqref{gcnull:compensate}. (a) The change in local null energy
density for rays travelling to the right, on a section through the centre.
(b) The same quantity along ray 1, which misses the centre by $1.3a$,
and ray 2, a diameter. The orange and blue areas are equal on each ray.
Indeed the change is $-\tfrac12\,\partial_x[xP(r)]$ along a ray at
fixed transverse position, so its integral vanishes on every complete
ray. The arrows mark directions and paths.}
\label{gcnull:figure}
\end{figure*}

Take $P=P_0\sin^2[\pi(r-a)/(b-a)]$ in the wall.
Figure~\ref{gcnull:figure} shows how the changes cancel on two rays.
For $P_0>0$ the missing second moment along a diameter,
Eq.~\eqref{gcnull:second}, differs by
$4\int_0^b\Omega(r)\,\dd r=2\int_a^b r^2P(r)\,\dd r>0$.
At a pixel in the wall the change of either tangential tide is
$2\pi GP/c^2$. In the hollow centre $\Omega$ is constant,
$P_0(b^2-a^2)/8$, so even a pixel there sees no change of tide.
But compare the rate of a clock at the centre with one at infinity.
By Eq.~\eqref{gcnull:metric} the change is
\begin{equation}\label{gcnull:clock}
 \Delta\left(\frac{\dd\tau_{\mathrm{centre}}}{\dd t_\infty}\right)
 =-\frac{\pi GP_0}{2c^4}(b^2-a^2) .
\end{equation}
A clock can reveal what the weighing after every impulse and the
tidal field on both sides of the wall have missed.

The two steps in this comparison have different ranges of validity.
We let the wave act on test matter in flat space-time. We then found
the weak field of each undisturbed source. A calculation in which
that field itself affects the passing wave would be another experiment.
In particular this argument gives no way of assigning a stress tensor
behind a horizon from the energy a black hole absorbs.
 \section{How long must the camera watch?}\label{sec:work-camera}

There is a drawback to asking how much we can learn about the horizon
of a Schwarzschild hole by disturbing it. If we are given the solution
and the mass we already know the area. Let us instead give the camera
a family of possible exteriors, with matter allowed between the horizon
and the observer, and ask for the largest area consistent with what it
has seen. Appendix~\ref{app:gcrecord} extends the construction to
finite records and includes the effect of a curvature bound.

The operation of Section~\ref{sec:second-order} survives the change.
Disturb the field from outside and read the energy before and after.
We change the geometry and the source. We work in four-dimensional
asymptotically anti-de Sitter space, with a static, isotropic planar
horizon. The plane is infinite and every area or energy is quoted
per unit coordinate area on the boundary. A planar solution has
different asymptotic conditions from the holes in Section~\ref{sec:hole}.
We use units in which the speed of light and the anti-de Sitter length
are one.

\paragraph{The two clocks.}
Use $R$ for the areal radius and $z$ for the time light takes to
travel radially in from the boundary, measured on the boundary clock.
With $u=1/R$ the metric reads
\begin{equation}\label{gcwork:metric}
\begin{aligned}
 \dd s^2&=-e^{-2\chi}F\,\dd t^2+\frac{\dd R^2}{F}
                 +R^2(\dd X^2+\dd Y_{\rm b}^2)\\
 &=\frac{a(-\dd t^2+\dd z^2)+\dd X^2+\dd Y_{\rm b}^2}{u^2},\\
 a&=e^{-2\chi}F/R^2,\qquad \dd z=-e^\chi\dd R/F .
\end{aligned}
\end{equation}
Here $\chi$ denotes the lapse exponent, unrelated to the susceptibility
in Eq.~\eqref{eq:hole-sum-rule}. We require a good areal radius,
a simple horizon at $R_h$, $F>0$ outside it and a regular lapse.
At $z=0$ take $u=z+O(z^3)$, $\chi\to0$ and
$a=1-mu^3+o(u^3)$ with differentiated falloff. The positive number
$m$ is the mass parameter, taken as given. Relating it to a
boundary energy requires a stress prescription. We assume smooth
boundary expansions and $u_{zz}/u$ smooth on every finite
interval including $z=0$. The boundary clock
has been normalized to give $a(0)=1$. A clock at rest in the
interior runs at $\sqrt a/u$ in these units.

Give the boundary a shear, replacing $\dd Y_{\rm b}$ by
$\dd Y_{\rm b}+h\,\dd X$. Start in the undisturbed exterior.
The rate $q(t)=h_t(t,0)$ is smooth, zero outside $[-T,T]$,
and of integral one after taking out a small amplitude.
We also use limits of these rates in the work norm $\sqrt{W}$,
including continuous piecewise smooth pulses with corners. The final
plane is flat again in sheared coordinates. Assume no static cost for
this change and a single homogeneous shear mode with the quadratic
action
\begin{equation}\label{gcwork:action}
 \frac{\mathcal C}{2}\int u^{-2}(h_t^2-h_z^2)\,\dd t\,\dd z .
\end{equation}
This is the tensor action for Einstein gravity with a radial neutral
scalar, with $\mathcal C=1/(16\pi G_4)$. Matter with a shear modulus,
extra modes and corrections to the gravitational action need separate
checks. For $u=z$ the retarded wave is
$h=h_0(t-z)+zq(t-z)$, where $h_0$ is the imposed strain.
The work $W$ per squared amplitude is then
$\mathcal C\int \dot q^2\,\dd t$. We can calibrate the camera in
vacuum.

\paragraph{The least work.}
Write $W_*(T)$ for the infimum over the rates just described. We claim
that a sequence of weighings determines the integrated inverse area
to a depth set by the time allowed,
\begin{equation}\label{gcwork:depth}
 I(T)=\frac{\mathcal C}{2 W_*(T)}
     =\int_0^T u(z)^2\,\dd z .
\end{equation}
Thus the derivative with respect to \emph{half} the duration reads
the inverse area at that depth. The observer does not need an
instrument there. Inverse spectral problems have a related
construction by boundary control~\cite{GCMikhaylov}. Recovering a
metric from a frequency response has also been studied with shear
and with probe fields~\cite{GCYan,GCFan}. For the area we can do
without a full inversion.

To prove Eq.~\eqref{gcwork:depth}, at the end of the trial the work is
the energy
\begin{equation}\label{gcwork:final}
 W[q]=\frac{\mathcal C}{2}\int_0^\infty
              \frac{h_t^2+h_z^2}{u^2}(T,z)\,\dd z .
\end{equation}
Indeed the energy to the right of a cut at $z=\epsilon$ changes
at rate $-\mathcal C h_t h_z/u^2$ there. As the cut approaches the
boundary, $h=h_0-z^2\dot q/2+O(z^3)$. The divergent work is an
endpoint term proportional to $q^2/\epsilon$, zero at both ends.
This prescription removes local reversible work.

For an even rate, $h(t,z)+h(-t,z)-1$ is a wave with its boundary value
fixed at zero. At the end it has the same derivatives as $h$, and
halfway through it has zero velocity. Conservation gives
\begin{equation}\label{gcwork:middle}
 W[q]=2\mathcal C\int_0^T\frac{h_z(0,z)^2}{u(z)^2}\,\dd z .
\end{equation}
There is no contribution beyond $T$ at the midpoint by finite
propagation. An odd part of the rate adds energy independently.
For its solution take the difference of the wave and its time reverse.
At the midpoint this gives zero displacement and only a velocity,
orthogonal in the energy to the first wave. The odd rate contributes
nothing to the net strain and can be dropped.

Halfway through, the strain has to go from $1/2$ at $z=0$ to zero at
$z=T$. Cauchy's inequality gives
\begin{equation}\label{gcwork:cauchy}
 W[q]\ge\frac{\mathcal C}{2\int_0^T u^2\,\dd z},
\end{equation}
with equality for $-h_z(0,z)$ proportional to $u^2$.
Can the observer make that profile? Set $p=-h_z/u$. Then
\begin{equation}\label{gcwork:wave}
 p_{tt}-p_{zz}+(u_{zz}/u)p=0,\qquad p(t,0)=\dot q(t).
\end{equation}
For a smooth bounded potential on the interval, the front gives
$\dot q(-z)$ at the midpoint, and the scattered wave adds
$\int_z^T K(z,s)\dot q(-s)\,\dd s$ with a bounded kernel.
For example, putting $U=u_{zz}/u$, substitution of the direct delta
pulse and its tail gives
$K_{ss}-K_{zz}+UK=0$, $K(0,s)=0$,
$K(z,z)=-\int_0^z U(w)\,\dd w/2$. In characteristic coordinates the successive
integrals on a finite triangle converge, bounded term by term by
$(LT/2)(LT^2)^j/(j!)^2$ for $|U|\le L$.
The map from the boundary derivative to $p(0,z)$ is the identity
plus an upper triangular integral. Its inverse converges by the
factorial from ordering the integrations. For any smooth $b$ supported
strictly inside $(0,T)$, the even rate
$q(t)=\int_{|t|}^T b(s)\,\dd s$ has $\dot q(-z)=b(z)$ for $0<z<T$.
These $b$ are dense in square mean. The net strain
$2\int_0^T u(z)p(0,z)\,\dd z$ is continuous in that norm.
We can therefore approach the desired profile and rescale the rates
to restore unit strain. This proves the infimum. A convenient
procedure for a finite set of controls is to weigh each one and
each pairwise sum. This gives all entries of the matrix of their
work and hence its minimum subject to the linear constraint.

\paragraph{What is the area bound?}
The static planar Penrose inequality bounds $R_h^2$ by $m^{2/3}$
under null convergence~\cite{GCXiao}. We can improve the bound at
each duration. Introduce two quantities calculated from the work
curve,
\begin{equation}\label{gcwork:coords}
 x=1-e^{-3m I},\qquad Y=m u^3=m(I')^{3/2} .
\end{equation}
Here $I'$ is the derivative in $T$. The boundary lies at $x=0$ and
the horizon at $x=1$. Put
\begin{equation}\label{gcwork:P}
 P=\tfrac12 R^4 e^\chi a_R=-\frac{(\log a)_z}{2u^2}.
\end{equation}
The two independent contractions of the Ricci tensor with null
directions are
\begin{equation}
\begin{aligned}
 R^R{}_R-R^t{}_t&=-2F\chi_R/R,\\
 R^X{}_X-R^t{}_t&=e^\chi P_R/R^2 .
\end{aligned}
\end{equation}
Suppose both are non-negative. As we travel inwards $\chi$
can only increase and $P$ can only decrease from $3m/2$.
Writing $Y'$ for the derivative in $x$ gives
\begin{equation}\label{gcwork:convex}
 Y'=\frac{e^\chi a}{1-x},\qquad
 \frac{\dd\log Y'}{\dd I}=\frac{\dd\chi}{\dd I}+3m-2P\ge0 .
\end{equation}
Thus $Y$ is convex, starting at zero with slope one.
The two kinds of focusing both bend the graph the same way.

Use dimensionless half-duration $\tau=m^{1/3}T$. Its value at a
given $x$, and its value $S$ for a Schwarzschild planar hole of
the same mass parameter, are respectively
\begin{equation}\label{gcwork:comparison}
\begin{aligned}
 \tau_Y(x)&=\int_0^x\frac{\dd t}{3(1-t)Y(t)^{2/3}},\\
 S(x)&=\int_0^{x^{1/3}}\frac{\dd v}{1-v^3}.
\end{aligned}
\end{equation}
For the reference hole $Y=x$. For the unknown hole the slope
$\dd\tau/\dd S=(x/Y)^{2/3}$ decreases from one to
$\mathcal R=R_h^2/m^{2/3}$. Thus any two optimized work values at
$T_1<T_2$ give
\begin{equation}\label{gcwork:chord}
 \mathcal R\le\frac{\tau_2-\tau_1}{S_2-S_1}
 \le\frac{\tau_2}{S_2}\le\frac{\tau_1}{S_1}\le1 .
\end{equation}
Even one trial gives an upper bound. Using the work of any allowed
rate in place of $W_*$ lowers $x$ and hence raises $\tau/S(x)$.
This substitution is unsafe in the difference of two readings.

\paragraph{The largest remaining area.}
One can do better still with the same data. For strict inequalities
between the chord, the first slope from the origin and one, fit
\begin{equation}\label{gcwork:corner}
 Z(x)=x+b\max(0,x-c),\qquad 0<c<x_1,\quad b>0
\end{equation}
by requiring $\tau_Z(x_i)=\tau_i$ in Eq.~\eqref{gcwork:comparison}.
Here $c$ denotes the position of the bend. Start with $c=0$ and
$b=(S_1/\tau_1)^{3/2}-1$. As $b$ increases, adjust $c$ to keep
the first time fixed. The second time decreases continuously
to the first. Indeed, for $c>0$ differentiation of the two time
intervals gives rows proportional to
$(-\langle x-c\rangle,b)$, with positive weights
$Z^{-5/3}/(1-x)$ on $(c,x_1)$ and $(x_1,x_2)$.
The second mean exceeds the first, giving strict decrease.
Since $S(c)\le\tau_1$, the bend stays away from $x_1$ in the limit.
There is one fit.

Now $Y-Z\ge0$ up to the bend and $Y-Z$ is convex beyond it.
Agreement of the first time forces a negative difference somewhere
before $x_1$, unless the profiles already agree up to $x_1$.
The second time then forces a positive difference before $x_2$.
The secant from the negative value to the positive one slopes up,
and by convexity the graph must continue upwards. In the case of
initial agreement, convexity already gives $Y\ge Z$ afterwards.
Thus $Y(1)\ge Z(1)$, or
\begin{equation}\label{gcwork:sharp}
 \mathcal R\le [1+b(1-c)]^{-2/3}.
\end{equation}

\begin{figure*}
\centering
\includegraphics[width=\textwidth]{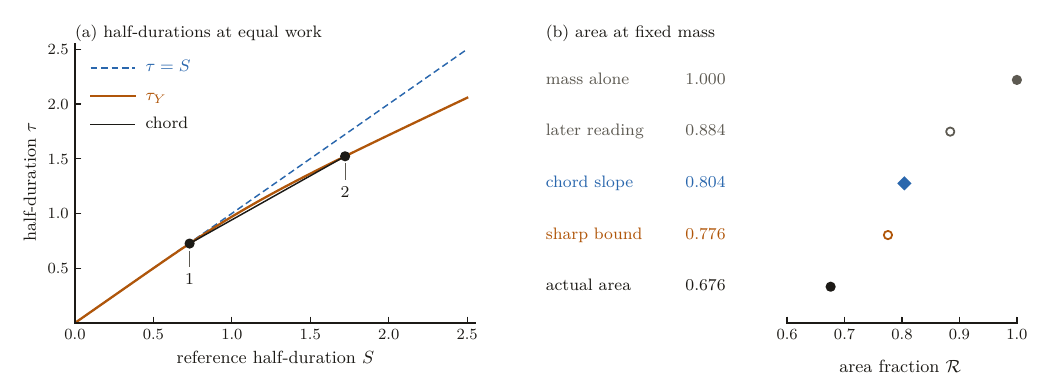}
\caption{The horizon area allowed by two work readings, for
$Y=x+0.8x^3$. (a) Each point compares the half-times needed to
deposit equal minimum energy in this exterior and in the reference
one. The two points are at $x=0.30$ and $0.93$. The slope of the
line through them is an upper bound. (b) The sharp bound uses
where the two points lie as well as the slope. The numbers are area
fractions. The open circles mark limiting ceilings for smooth profiles.
The diamond gives the chord estimate and the dark dot the true area.}\label{fig:gcwork}
\end{figure*}

This limit is sharp in the class of geometries considered.
For example, round the bend by a narrow smooth positive bump in
$Y''/x$, adding a small positive constant to that ratio throughout.
The two parameter derivatives just calculated are independent.
The rounded duration map and its first derivatives converge to
the original ones by integration, so both parameters can be
adjusted to keep both readings exact. For each such smooth $Y$
with $Y(0)=0$, $Y'(0)=1$, put
\begin{equation}
\begin{aligned}
 R&=(m/Y)^{1/3},\qquad a=1-x,\qquad e^\chi=Y',\\
 F&=R^2(1-x)Y'^2,\qquad \phi_x=\sqrt{4Y''/(3Y)},\\
 V&=-6(1-x)Y'^2-6YY'+6(1-x)YY'' .
\end{aligned}
\end{equation}
These satisfy Einstein's equations with scalar Lagrangian
$-(\nabla\phi)^2/2-V$ inside the same overall coefficient as the
Ricci scalar. Indeed $P=3m/2$, $\chi_R=-R\phi_R^2/4$ and the time
equation gives the displayed potential. Since $\phi$ increases
strictly it defines $V$ as a function of the field. Taking $\phi(0)=0$
gives $\phi=O(R^{-3})$ and $V=-6+O(\phi^3)$ at the boundary.
The potential changes between these examples. The radial mode in
Section~\ref{sec:camera-stability} makes them unstable. We take
the amplitude to zero at each fixed duration and use a fresh
stationary preparation for each trial.

In Fig.~\ref{fig:gcwork}, rounding to three decimal places, the
mass-only bound is one, the later time
alone gives $0.884$, the chord $0.804$ and the two-time bound
$0.776$. The actual fraction is $0.676$. The data leave considerable
freedom in the other direction. A positive bump added to $Y''/x$
beyond the last measurement changes neither time and can make
the horizon arbitrarily small. It changes the temperature as well.
An independent thermometer would be a new measurement.

\paragraph{What is being counted?}
In Einstein gravity the entropy per unit area of the boundary plane
is $R_h^2/(4G_4)$ in units with $\hbar=k_B=1$. With this additional
identification the same observations give an entropy bound.
The camera calculation determined a restriction on geometry.
It did not enumerate the states. Neither the work formula nor the
focusing assumption is guaranteed for a quantum theory with extra
propagating fields or corrections to the action.
 \section{What will the next pulse cost?}\label{sec:camera-record}

In the last experiment we compared the largest possible horizon
with the one used to make the example. An observer would rarely
have the answer to compare with. Let us keep several trials out
of the calculation and try to predict them.

\paragraph{The third pulse.}
Use just the two optimized measurements satisfying the strict
conditions of Section~\ref{sec:work-camera}. Compute the corner
$Z$ of Eq.~\eqref{gcwork:corner}. For a new half-duration $T$,
invert $\tau_Z(x)=m^{1/3}T$ and put
\begin{equation}\label{gcrecord:prediction}
 W_Z(T)=\frac{3m\mathcal C}{-2\log(1-x)} .
\end{equation}
The predictions are
\begin{equation}\label{gcrecord:sides}
\begin{aligned}
 W[q]\ge W_*(T)&\ge W_Z(T) && (T_1<T<T_2),\\
 W_*(T)&\le W_Z(T) && (T<T_1\text{ or }T>T_2).
\end{aligned}
\end{equation}
The opposite signs have a simple origin. For a smooth competitor
$Y$, the difference $Y-Z$ is nonnegative to the bend. From there
on it is convex. It has to take both signs in each of the two
intervals to fit the two times. Its negative region is therefore
one interval containing $x_1$. The derivative of $\tau_Y-\tau_Z$
has the opposite sign. The difference itself starts at zero,
is nonpositive up to $x_1$, positive between the two observations,
and negative after $x_2$. To return to the work, invert the
increasing time function and use that work decreases with $x$.
This gives Eq.~\eqref{gcrecord:sides}.

For the example in Fig.~\ref{fig:gcwork}, the two half-times are
$0.72495$ and $1.52225$ with $m=1$. We set $T=1$. The lower limit on the cost of any allowed pulse is
approximately $1.59895\mathcal C$. A parabolic rate proportional to $1-t^2$
on $[-1,1]$ costs about $1.69143\mathcal C$ in a separate wave
calculation. The actual minimum is $1.69087\mathcal C$. At $T=2$
the predicted upper limit on the minimum is about $0.33607\mathcal C$,
and the minimum is $0.31910\mathcal C$. A very short push padded
with zeros can cost much more than this upper limit. These are
synthetic tests. Use the unrounded limits to test an inequality.
Appendix~\ref{app:checks} describes the numerical checks.

\begin{figure*}
\centering
\includegraphics[width=\textwidth]{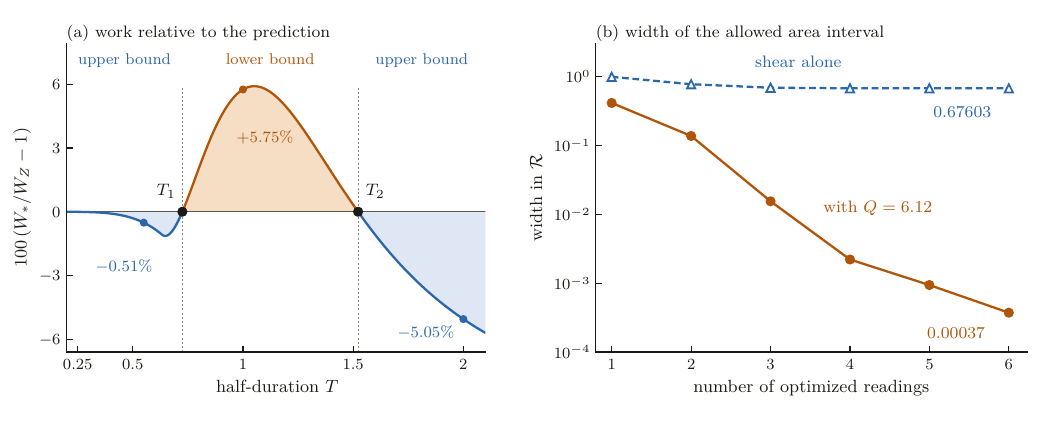}
\caption{A test without knowing the answer. (a) Fractional difference
$W_*/W_Z-1$ in percent for the example of Fig.~\ref{fig:gcwork}.
The dots on the axis are the two readings. Between them $W_Z$ is a
lower bound on $W_*$, and outside them it is an upper bound. Only in the middle can an
arbitrary trial falsify the prediction by costing too little.
(b) Width of the allowed range of horizon area fractions for the
successive readings specified below, on a logarithmic scale. With
shear alone there is no positive lower limit. The second curve also
uses the horizon curvature bound $Q=6.12$ in the neutral scalar model.
The readings in both panels are synthetic.}\label{fig:gcrecord}
\end{figure*}

\paragraph{A longer record.}
The same pattern continues. Write $x_0=0$ and let
$x_1<\cdots<x_n$ be the work coordinates from $n$ optima.
We first ask for data realizable by $Y''=x h(x)$ with $h$ smooth
and positive on $[0,1]$, $Y(0)=0$ and $Y'(0)=1$. For such data
there is one fit of the form
\begin{equation}\label{gcrecord:spline}
 Z_n(x)=(1+a)x+\sum_i b_i\max(0,x-d_i),
\end{equation}
with $b_i>0$ and $x_{\max(0,i-2)}<d_i<x_i$. At even $n$ use $a=0$
and $i=1,3,\ldots,n-1$. At odd $n$ use $a>0$ and $i=2,4,\ldots,n-1$.
The change of slope at zero then stands for a thin layer near the
boundary. The fit has one free parameter per measurement. Put
$Z_0=x$. The test for membership in this class is to require,
at each new point,
\begin{equation}\label{gcrecord:next}
 \tau_{j-1}<\tau_j<\tau_{Z_{j-1}}(x_j),
 \qquad \tau_0=0 .
\end{equation}
Fit again after each success. The sharp area ceiling is
$Z_n(1)^{-2/3}$. The upper bound on minimum work after the
last measurement changes sides each time we cross a measured
duration going backwards. Every lower bound on the minimum
applies to an arbitrary trial.

To understand the count, $Y-Z_n$ has to change sign in each
interval of integration. After every bend a strictly convex graph
can cross a straight line at most twice. Before the first bend
there can be at most one positive crossing for odd $n$ and none
for even $n$. All the crossings are needed. The last one is
upwards. The ceiling and the predictions also apply as weak
inequalities to merely convex competitors matching those data.
The existence and uniqueness proof, and a construction matching
all the readings exactly as the limit is approached, are given in
Appendix~\ref{app:gcrecord}. Related alternating bounds occur for higher
convex interpolation and for moments of log-concave functions
\cite{GCPinkus,GCENT}. Here it is the integrals of an inverse
power over successive intervals that have to agree.

\paragraph{What supplies the other side?}
Add readings at $x=0.95,0.97,0.98,0.988$ to the original two.
The upper limit falls from $0.77557$ to $0.67603$, close to the
simulated $0.67580$. The observer still has no guarantee that this
is close. A layer beyond the last point can reduce the area by
any factor.

To see exactly what would suffice, supply an additional upper
bound $Q$ on the negative of the Ricci scalar at the horizon
divided by twelve. We restrict here to the regular neutral
scalar models of Section~\ref{sec:work-camera}, allowing the
potential to vary and keeping a strict record of $n\ge1$ readings.
In AdS units the trace of Einstein's equation
at the horizon gives
\begin{equation}\label{gcrecord:trace}
 -\mathrm{Scal}_h/12=-V_h/6=H Y'(1),\qquad H=Y(1).
\end{equation}
Try $H>Z_n(1)$ and use the fit for $n+1$ measurements, with the
last time replaced by the value $Z_{n+1}(1)=H$ at $x_{n+1}=1$.
No integral to infinite time is required.
Write $M(H)$ for its final slope. The last crossing now ends at
the endpoint, forcing the actual slope to exceed $M(H)$. The
function $HM(H)$ increases from $Z_n(1)Z_n'(1)$ to infinity.
An admissible $Q$ must exceed the starting value. Solve
$H_+M(H_+)=Q$. The sharp interval is
\begin{equation}\label{gcrecord:interval}
 H_+^{-2/3}<\mathcal R<Z_n(1)^{-2/3}.
\end{equation}
The same interval results if the curvature is given exactly at
$Q$. A narrow layer near the horizon can add a prescribed slope
at arbitrarily small cost in height (Appendix~\ref{app:gcrecord}). For example,
supplying $Q=6.12$ in the simulation gives endpoints $0.67566$
and $0.67603$ after six readings, rounded for display. This
extra information was put in by hand. In
Section~\ref{sec:camera-limits} we ask when a bound can instead
come from the assumed law of matter.
 \section{A test in imaginary time}\label{sec:camera-thermal}

A calculation of a quantum system in thermal equilibrium often
returns correlations in imaginary time. This time is periodic,
with period $1/\Theta$ at temperature $\Theta$. We can use the
numbers on the periodic circle directly. The camera need never
reconstruct a real-time movie from them.

\paragraph{Which three numbers?}
At zero spatial momentum let $G_j$ be the cosine coefficients of
the connected shear correlation, with the normalization
\begin{equation}\label{gcthermal:G}
\begin{aligned}
 G_j&=\int_0^{1/\Theta}\dd t_E\cos(j\kappa t_E)\int\dd^2{\bf x}\\
    &\qquad{}\times\langle T_{XY}(t_E,{\bf x})T_{XY}(0,{\bf0})\rangle_c ,
 \qquad\kappa=2\pi\Theta .
\end{aligned}
\end{equation}
Here $Y$ in the subscript denotes the second boundary coordinate.
For the gravity comparison take thermal equilibrium with
$\kappa=e^{-\chi_h}F_R(R_h)/2$ and use the shear action of
Eq.~\eqref{gcwork:action}. With
positive integers $i<j$ put $\ell=i\kappa$, $k=j\kappa$ and form
\begin{equation}\label{gcthermal:obs}
 \mathcal E_{ij}=\frac{1}{\mathcal C}
 \left(\frac{G_0-G_i}{\ell^2}-\frac{G_0-G_j}{k^2}\right).
\end{equation}
We combine the terms under a common regulator. A constant and a
term proportional to frequency squared drop out. These account
for local contact terms in the example below. Higher local powers
would need to be specified. For $i=1,j=2$ the weight multiplying
the correlation in $3G_0-4G_1+G_2$ is $8\sin^4(\pi\Theta t_E)$.
It vanishes to fourth order at coincidence.

\paragraph{A comparison without a movie.}
Use the integrated depth $I$ of Eq.~\eqref{gcwork:depth} as the
radial coordinate. Set $A=u^{-4}$. A mode of positive Euclidean
frequency $v$ has profile
\begin{equation}\label{gcthermal:string}
 h_{v,II}=v^2 A h_v,\qquad h_v(0)=1,\quad h_v(\infty)=0.
\end{equation}
The regular static solution is constant. Write $D_v=-h_{v,I}$.
Varying the on-shell Euclidean action gives the nonlocal part
$-\mathcal C D_v$ of the correlation at a boundary cutoff. Thus
the model predicts
\begin{equation}\label{gcthermal:flux}
 \mathcal E_A(\ell,k)=\lim_{I\to0}
 \left(\frac{D_\ell}{\ell^2}-\frac{D_k}{k^2}\right)
\end{equation}
for Eq.~\eqref{gcthermal:obs}. A separate static variance can
increase $G_0$ through transitions between equal energies. Then
the lower bound below still applies to the observation. The upper
one requires removing this variance first.

Write $\mathcal E_{\rm S}$ for the calculation on the planar
Schwarzschild metric with the same $m$. Evaluate it at the
indicated positive frequencies even if they are off its thermal
grid. The area fraction $\mathcal R=R_h^2/m^{2/3}$ satisfies
\begin{equation}\label{gcthermal:bounds}
 \mathcal R^2\mathcal E_{\rm S}(\mathcal R\ell,\mathcal R k)
 \le\mathcal E_A(\ell,k)\le\mathcal E_{\rm S}(\ell,k).
\end{equation}
Indeed, convexity in Eq.~\eqref{gcwork:convex} places $Y$ between
$x$ and $xY(1)$. Consequently
$\mathcal R^2 A_{\rm S}\le A\le A_{\rm S}$ with
$A_{\rm S}=(m/x)^{4/3}$. For a second coefficient $B$ with
solutions $g_v$, integrate the two Wronskians to get
\begin{equation}\label{gcthermal:wronskian}
 \mathcal E_A-\mathcal E_B=
 \int_0^\infty(A-B)(h_\ell g_\ell-h_k g_k)\,\dd I .
\end{equation}
The subtracted integrand is $O(I^{-2/3})$ at zero.
The second factor is positive by comparison of the decaying
solutions. This gives the ordering. Scaling $A$ by $\mathcal R^2$
rescales frequencies by $\mathcal R$ in the mode equation.

\begin{figure*}
\centering
\includegraphics[width=\textwidth]{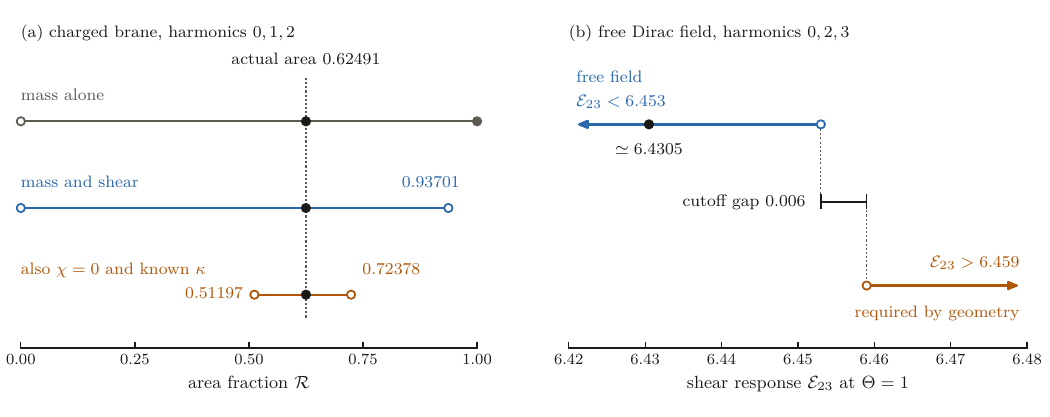}
\caption{Two uses of three thermal shear coefficients.
(a) In a charged example the dark points show the same simulated
area fraction in each row. The second row adds harmonics $0,1,2$.
The last row also uses a constant lapse exponent and the surface
gravity. Here there is no separate static variance. Open circles
denote excluded endpoints. Values are rounded for display.
(b) The free Dirac field at unit temperature. The arrows point
into the allowed ranges of $\mathcal E_{23}$ from two separate
bounds, each rounded outwards. The gap is between the cutoffs.
The dark point comes from numerical integration. The proof of
separation uses inequalities alone (Appendix~\ref{app:gcthermal}).}\label{fig:gcthermal}
\end{figure*}

\paragraph{What if we know the entropy?}
Even without a mass measurement we have $A\ge R_h^4$. The
constant comparison has $h_v=\exp(-vR_h^2 I)$ and gives
$\mathcal E_A\ge R_h^2(1/\ell-1/k)$. If the entropy density
is $s=4\pi\mathcal C R_h^2$, then
\begin{equation}\label{gcthermal:s}
 \Theta s\le 3G_0-4G_1+G_2 .
\end{equation}
We have used the area law as an assumption here. We can test it
jointly with the shear law if a second calculation gives us $s$.
For a real-time version, convolve the rates $v e^{-vt}$ for
$t\ge0$, zero before, for $v=\kappa,2\kappa$. The work of this
unit-integral pulse obeys $\Theta s\le6W$ by the same comparison.
The proof and finite-duration truncation are in Appendix~\ref{app:gcthermal}.

\paragraph{How much does the test miss?}
Take the charged solution with $m=1$, $\chi=0$ and
$a=1-u^3+0.4u^4$. Its outer horizon has $\mathcal R=0.62491$
and $\kappa=0.78091$ to five places. The response
$\mathcal E_A(\kappa,2\kappa)\simeq1.127372$ lowers the ceiling
from one to about $0.93701$. If we require $\chi=0$ and fix
$\kappa$, the range shrinks again. In that class $a$ as a
function of $u^3$ is convex with both endpoint slopes known
once we propose an area. Comparing with its chord and the larger
of its two endpoint tangents yields Fig.~\ref{fig:gcthermal}(a).
Smooth geometries with area fractions $0.53$ and $0.70$ reproduce
the same mass, temperature and one response combination.
The supporting matter may differ.

\begin{figure*}
\centering
\includegraphics[width=\textwidth]{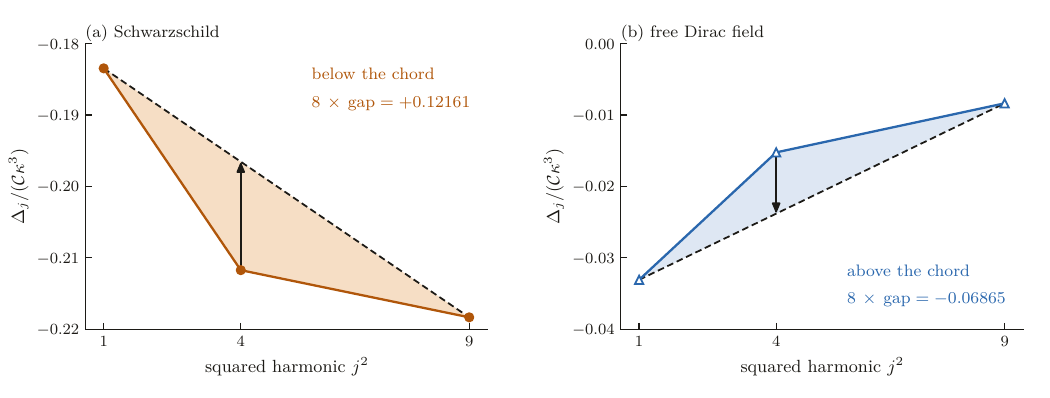}
\caption{Which side of the line? Take three thermal shear readings
and subtract their vacuum values. The horizontal spacing matters.
The dashed chord joins the outer points at squared harmonics
$1$ and $9$. The arrow at $4$ runs from the observed point to
the chord. The signed gap times eight is
$\mathfrak B/(\mathcal C\kappa^3)$. Both vertical axes cover
an interval of length $0.04$. The absolute heights depend on
local terms. The sign distinguishes these two examples without
using the entropy law.}\label{fig:gcsign}
\end{figure*}

\paragraph{A close call.}
Now start at the other end, with a known quantum theory. Compare
a free massless two-component Dirac field in two space dimensions
with the proposed black hole at zero chemical potential. The
near agreement of normalized thermal quantities is familiar
\cite{GCKR,GCHS}. At $\Theta=1$ the pressure is
$P_{\rm th}=3\zeta(3)/(4\pi)$. The vacuum shear coefficient is
$\mathcal C=1/256$. The identifications $P_{\rm th}=\mathcal C m$
and $s=3P_{\rm th}=4\pi\mathcal C R_h^2$ give
\begin{equation}\label{gcthermal:ratio}
 \mathcal R=\left(\frac{81\zeta(3)}{\pi^4}\right)^{1/3}
 \simeq0.99985461 .
\end{equation}
It passes the mass bound. Its shear response can be calculated
from the two bands. To the collisionless response~\cite{GCLink}
we must add the static occupation variance, using the multiplicity
of a single two-component field throughout.
At harmonics $0,2,3$ this gives $\mathcal E_{23}\simeq6.43050$.
The lower comparison at the proposed area requires a value above
$6.459$ by a rational error bound.

We can remove the static value entirely. At this temperature
\begin{equation}\label{gcthermal:dynamic}
 \mathcal E_{12}-\frac{27}{5}\mathcal E_{23}
 =\frac{-5G_1+8G_2-3G_3}{20\pi^2\mathcal C}.
\end{equation}
Use the upper comparison for the first pair and the lower for
the second before adding any static variance. The result has to
be below $-27.642$. Direct integration with bounds puts the free
field above $-27.637$. Thus even three nonzero
frequencies distinguish the proposals. This rules out the joint
pressure, entropy and shear assumptions for that field. It leaves
open descriptions with different bulk dynamics.

\paragraph{Can we leave out the entropy?}
For each of the first three positive harmonics also measure the
vacuum response at the same frequency. The comparison assumes
the pure AdS vacuum shear law $G_{\rm vac}(v)=\mathcal C v^3$
for $v>0$, up to a constant and a term proportional to $v^2$.
Away from the thermal grid we use the continuation specified by the
decaying mode of Eq.~\eqref{gcthermal:string}.
Call the differences $\Delta_j=G_j-G_{\rm vac}(j\kappa)$.
Plot them at $1,4,9$, the \emph{squares} of the harmonic numbers.
For the class of metrics in Eq.~\eqref{gcwork:metric} with
$\chi=0$ and the same focusing and shear assumptions, the middle
point must lie strictly below the line joining the other two,
\begin{equation}\label{gcthermal:sign}
 \mathfrak B=5\Delta_1-8\Delta_2+3\Delta_3>0.
\end{equation}
The left side is eight times the vertical gap. Any extra constant
and any term proportional to $j^2$ change the two ends of the
line and move the middle point by just the right amount to keep
the gap fixed. This test uses neither pressure nor area.

To see the reason, set $\psi=h_v/u$ in
Eq.~\eqref{gcthermal:string}. Then
\begin{equation}\label{gcthermal:potential}
 \psi_{zz}=(v^2+V)\psi,\qquad
 V=2(u_z/u)^2-u_{zz}/u .
\end{equation}
For $\chi=0$, convexity of $u_z$ as a function of $u^3$
places $V$ below the vacuum value $2/z^2$.
In fact the tangent line $b-py$ at $y=u^3$ gives
\begin{equation}
\begin{aligned}
 z&\le\int_0^u\frac{\dd t}{b-pt^3}
 <\frac{u}{\sqrt{(b-pu^3)(b+pu^3/2)}},\\
 u^2V&=(b-pu^3)(2b+pu^3).
\end{aligned}
\end{equation}
The strict inequality follows by differentiating the upper
expression at fixed $b,p$. Pairing the mode with its vacuum
counterpart $\psi_0=(1+vz)e^{-vz}/z$ gives, up to local terms,
\begin{equation}\label{gcthermal:positive}
 \frac{\Delta(v)}{\mathcal C}+\frac{3m}{4}
 =\int_0^\infty(2/z^2-V)\psi\psi_0\,\dd z .
\end{equation}
The two factors $\psi,\psi_0$ are positive, decreasing and convex
in $v^2$. For example, subtract the mode equations at two
frequencies and apply the maximum principle. Repeat on their
first divided differences to get convexity.
The integrand gives strict convexity of the result. For a free
Dirac field at unit temperature, subtracting the vacuum occupation
at each momentum $q$ gives, up to the same contact terms,
\begin{equation}\label{gcthermal:dirac}
 \frac{\Delta(v)}{\mathcal C}=-\frac{128}{\pi}
 \int_0^\infty\frac{q^4\,\dd q}{(e^q+1)(4q^2+v^2)},\quad v>0 .
\end{equation}
The integrand including the minus sign is strictly concave in $v^2$
for $q>0$. This proves the reversed sign in Fig.~\ref{fig:gcsign}
without having to resolve a small numerical difference.

\paragraph{Back to the camera.}
There is a way of making the test with two finite pushes.
For $j=1,2,3$, start with the exponential rate
$j\kappa e^{-j\kappa t}$ for $t\ge0$, zero before.
Cut it off at $12/(j\kappa)$ and divide by $1-e^{-12}$
to restore its integral to one. Convolve rates 1 and 2 for the
first push, then 2 and 3 for the second. Their full durations
are $18/\kappa$ and $10/\kappa$. Write $W^L_{12},W^L_{23}$ for
the two works. The $\chi=0$ class requires
\begin{equation}\label{gcthermal:finite}
 \frac{W^L_{23}-W^L_{12}/\rho}{\mathcal C\kappa^3}>
 \frac{44}{15},\qquad
 \rho=\left(\frac{1+e^{-12}}{1-e^{-12}}\right)^4 .
\end{equation}
For uncut factors the difference in works in excess of the
vacuum difference is exactly $2\mathfrak B/15$. Cutting the
factors multiplies each work by a number between one and $\rho$
by the triangle inequality on translated pulses.
Even with this allowance the free Dirac calculation gives about
$2.92429$ against a required value above $2.93333$. Neither
pulse requires searching for the optimum.

\paragraph{A limit on the test.}
The condition on the lapse matters. With $m=1$, $a=1-x$ and
$e^\chi=Y'$, take
\begin{equation}
 Y=x+\frac{(1+\epsilon)^2x^3}{(x+\epsilon)^2}.
\end{equation}
At $\epsilon=0.01$ this smooth scalar geometry gives a normalized
contrast about $-2.507$. Both null inequalities still hold.
For variable lapse with $\chi=o(u^3)$ at the boundary, a different test
uses the high-frequency limit. Remove the quadratic contact
and retain just $\mathfrak S(v)=\Delta(v)-\Delta(\infty)$.
If $s_1$ denotes $\mathfrak S/\mathcal C$ at unit mass for the
Schwarzschild solution, then
\begin{equation}
 \frac{\mathfrak S(v)}{\mathcal C}
 \ge m\,s_1(v/m^{1/3})>0 .
\end{equation}
The right side increases with mass. Setting it equal to the
reading gives the supremum of the mass parameter when matter
can vary and only this difference and the temperature are retained (Appendix~\ref{app:gcthermal}). The subtraction
requires extra information beyond three finite harmonics.

\paragraph{Turning up the interaction.}
Consider the massless quartic $O(N)$ vector model at leading
order for large $N$, with $\mathcal C=1/512$ per real component. Take this
limit before sending the harmonic numbers to infinity.
Its thermal mass in temperature units increases from zero
to $2\log[(1+\sqrt5)/2]$ with the coupling~\cite{GCRom}.
Call this ratio $\mu$. In the same units, form the difference
between the thermal weight and its vacuum value,
\begin{equation}
 L_\mu(E)=\max(0,E^2-\mu^2)^2\coth(E/2)-E^4 .
\end{equation}
Let $\mathfrak B_n$ use the same coefficients as
Eq.~\eqref{gcthermal:sign} at harmonics $n,2n,3n$. Combining
the three denominators before integration gives, at unit
temperature with $v=2\pi n$,
\begin{equation}\label{gcthermal:vector}
 \frac{\mathfrak B_n}{\mathcal C}=\frac{64}{\pi}
 \int_0^\infty \frac{120v^4 L_\mu(E)\,\dd E}
 {\prod_{j=1}^3(4E^2+j^2v^2)} .
\end{equation}
The kernel multiplying $L_\mu$ is positive.
As $\mu$ increases, the weight falls. It is positive at zero mass and negative at the
strong-coupling endpoint for every $E>0$. Thus the test changes
sign once per triple. For $n=1$, $\mathfrak B_1/(\mathcal C\kappa^3)$
falls from about $+0.080$ to $-0.303$, crossing zero at
$\mu\simeq0.43068$. This gives no evidence of a phase transition.
At any nonzero coupling, sufficiently high triples fail the
$\chi=0$ test even if the first triple passes.

\paragraph{A stronger test with stability.}
Suppose the only matter consists of the neutral radial scalars
of Section~\ref{sec:camera-stability}, with the vacuum and
boundary conditions stated there. As we show there, linear
stability leaves only the planar Schwarzschild geometry. Its
surface gravity is $3m^{1/3}/2$, so the normalized contrast
in Fig.~\ref{fig:gcsign}(a) is independent of the mass. Rational
bounds give
\begin{equation}
 0.120<\frac{\mathfrak B}{\mathcal C\kappa^3}<0.124 .
\end{equation}
The vector family reaches its largest value at the free scalar
end. Even an upper estimate there is below $0.102$.
Thus the first three harmonics exclude this stable description
for the entire leading large-$N$ family, including the part that
passes the sign test. The conclusion is about the proposed
gravitational description. It makes no claim of an instability
in the quantum field theory.
 \section{The camera turned on the wave}\label{sec:wave-camera}

The area measurement assumed Eq.~\eqref{gcwork:action}. A first
warning about trying to infer such a law from travel times alone is
already in that equation. Changing $u(z)$ changes the weight of a wave
and the work done in producing it, while the front still runs at
$|\dd z/\dd t|=1$. The information in a set of propagation directions
is different from the information in the work.

There is a second way to get at this distinction. Consider a small
patch of a membrane, with time and two spatial coordinates, and let
the eight fields $\phi^i$ be its transverse displacements in eleven
space-time dimensions. We use a local law involving first derivatives
only, and hold the field values fixed. Put $p_{\mu i}=\partial_\mu\phi^i$.
These are the slopes and velocities of the patch. A reading will mean
the whole cone of propagation directions of small waves at one
prepared $p$, with the axes and the units of the fields calibrated.
One reading may take many launches. There is no assumption here that
a real material or a microscopic theory has such a membrane sector.

\paragraph{What all the polarizations must share.}
Let $L(p)$ be the Lagrangian density. In the equation with the
highest derivatives, a wave of covector $k$ and polarization $v$
sees the matrix $P_p(k)$ given by
\begin{equation}\label{gccone:symbol}
 v^\top P_p(k)v=
 \frac{\dd^2}{\dd s^2}L(p+s k v^\top)\bigg|_{s=0}.
\end{equation}
This follows by varying the field equation once and retaining its
two derivatives of the disturbance. Suppose every polarization
can propagate on the same Lorentzian cone for that $p$, with a
definite time kinetic term~\cite{GCBarcelo}. In axes making this
the round unit-speed cone, each entry is a quadratic vanishing
on $(1,\mathbf n)$ for all unit $\mathbf n$. Comparing opposite
directions kills the time-space coefficients. The spatial quadratic
must be constant on the unit circle. Thus
\begin{equation}\label{gccone:one}
 P_p(k)=-(k^\top g(p)^{-1} k)M(p),\qquad M(p)>0 ,
\end{equation}
up to a choice of sign for $L$. The cone gives $g$ only up to scale.
Merely finding a repeated root of the determinant would give less
information if some of the polarizations were missing.

\paragraph{A law and a way of trying to refute it.}
One law with this property is the area action of a membrane. With
$\eta=\mathrm{diag}(-1,1,1)$ and a constant $\gamma$, it is
\begin{equation}\label{gccone:dbi}
 L=\frac{1-\sqrt{-\det g}}{\gamma},\qquad
 g=\eta+\gamma pp^\top .
\end{equation}
At $\gamma=0$ take the continuous limit. For a direct check,
differentiate the determinant along $k v^\top$, using
$\dd\log|\det g|=\mathrm{tr}(g^{-1}\dd g)$.
The two terms containing $(k^\top g^{-1}p v)^2$ cancel, leaving
Eq.~\eqref{gccone:one} with
\begin{equation}
 M=\sqrt{-\det g}\,(1-\gamma p^\top g^{-1}p).
\end{equation}
It is positive near zero slope. The common speed of the
polarizations on a moving homogeneous background is familiar
from the theory of several scalar fields~\cite{GCLanglois}.

With all spatial rows zero and the time row $v^\top$, this same law
predicts
\begin{equation}\label{gccone:prediction}
\begin{aligned}
 c_{\rm wave}^2&=1-\gamma |v|^2,\\
 L&=\tfrac12 |v|^2+f|v|^4+4f^2|v|^6+O(|v|^8),
 \qquad f=\gamma/8 .
\end{aligned}
\end{equation}
Thus a single fourth-order energy calibration, converted to a
Lagrangian coefficient, predicts both a speed and a sixth-order
coefficient. A Hamiltonian at fixed velocity has coefficients
$3f$ and $20f^2$ instead, by $E=v\cdot\partial_v L-L$.
A disagreement in a regime in which this local density describes
the experiment would falsify the model. Fields free to move
beside the measured one, or terms with more derivatives, can
alter a scattering experiment and must be accounted for separately.

Appendix~\ref{app:gccone} proves the converse for twice
continuously differentiable first-gradient densities satisfying
Eq.~\eqref{gccone:one} throughout a connected open set containing zero. With invariance under
the connected proper Lorentz group and a normalized quadratic
term at the origin, the answer is
Eq.~\eqref{gccone:dbi} up to a constant and the three-row minors.
Each minor is affine on $p+s k v^\top$, so no such wave can detect
it. The difficult step of that result is compatibility between
gradients, since all the matrices in Eq.~\eqref{gccone:symbol}
must be second derivatives of the same function. We give here a
measurement result which can also be used by taking the following
family as a hypothesis, independently of the converse.

\paragraph{How many settings?}
Take the more general cone obtained by allowing linear mixing of
the coordinates of the sheet and the fields. With axes putting
the initial cone at $\eta$, the pullback of a constant quadratic
form to a graph of slope $p$ has the form
\begin{equation}\label{gccone:graph}
 g(p)=\eta+p Z^\top+Zp^\top+p W p^\top .
\end{equation}
Indeed the blocks of that form are $\eta,Z,Z^\top,W$. The unknowns
are a $3$ by $8$ matrix $Z$ and a symmetric $8$ by $8$ matrix $W$.
Allow an open set on which $W-Z^\top\eta^{-1}Z$ is positive
definite. This gives sixty unknowns. The experiment recovers the
cone law. A common multiplier of the action and terms invisible
in Eq.~\eqref{gccone:symbol} are still free.

Given a representative $g_i$ of the cone at $p_i$, impose
\begin{equation}\label{gccone:reading}
 (g_i)_{00}g(p_i)_{ab}-(g_i)_{ab}g(p_i)_{00}=0
\end{equation}
for $ab=01,02,11,12,22$. We stay near zero so that
$(g_i)_{00}\ne0$. These are five linear equations in the sixty
numbers. Fewer than twelve settings leave a nonzero kernel, and
sufficiently small changes in that kernel preserve definiteness
and the signs of the representative scales.

Here is an explicit set of twelve. Set $p_i=hP_i$, $i=0,\ldots,11$,
and use rows $a=0,1,2$ and columns $j=0,\ldots,7$. Put
\begin{equation}\label{gccone:tilts}
 (P_i)_{aj}=\left(\frac{1+24i+8a+j}{1009}\right),
\end{equation}
where the parentheses denote the Legendre symbol, $+1$ for a nonzero
square modulo the prime $1009$ and $-1$ otherwise here.
Solve for $hZ$ and $h^2W$. In the limit $h\to0$ put $g_i=\eta$
in the coefficients of Eq.~\eqref{gccone:reading}, keeping the
$P_i$ fixed. Stack the five rows in the order above for each
successive $i$, ordering the unknowns by rows of $hZ$ and then
lexicographically in the upper triangle of $h^2W$.
Elimination gives the determinant $815$ modulo $1009$.
The matrix is therefore invertible for sufficiently small nonzero
$h$ in each fixed regular model. One can check its rank from the
actual data. Making $h$ small costs accuracy, especially in the
term divided by $h^2$.

Compare the same experiment with all changes confined to the time
row of $p$. The unchanged spatial block fixes the scale. The two
mixed entries then read the spatial rows of $Z$ applied to $v$.
Only $g_{00}$ sees the remaining eight linear and thirty-six
quadratic coefficients. Hence forty-four settings are necessary.
They suffice. Use the positive and negative of each coordinate
vector times $h$, then the sum of each pair of positive vectors.
Differences give the linear coefficients and polarization gives
the quadratic ones. The reduction from forty-four settings to
twelve comes from tilting as well as moving the sheet.

These counts assume Eq.~\eqref{gccone:graph} from the start.
Extra gradients test its predictions. No finite collection can
establish the hypothesis at every slope or show that the microscopic
dynamics provides a single isolated set of waves.
 \section{When can the camera stop?}\label{sec:camera-limits}

Return to the planar experiment of Section~\ref{sec:work-camera}.
Equation~\eqref{gcwork:depth} determines the horizon area density
$R_h^2$ uniquely from the complete record, since
\begin{equation}\label{gclimits:average}
 \lim_{T\to\infty}\frac{I(T)}{T}=R_h^{-2}.
\end{equation}
Give the observer a particularly good instrument. At any positive
rational half-duration $T$ it returns $I(T)$ to any requested
absolute error. Take the calibration and $m$ as given computable
numbers. The error
must include any uncertainty from restricting the optimization
to finitely many rates. A minimum over a chosen list of
trials, however well measured, gives only a lower bound on $I(T)$.

Suppose first we know $C,\sigma>0$ and a travel time $z_0$ beyond
which $|u(z)^2-R_h^{-2}|\le C e^{-\sigma z}$. For $T-w\ge z_0$ and
$w>0$, two readings with errors at most $\epsilon$ give
\begin{equation}\label{gclimits:tail}
 \left|\frac{I_{\rm obs}(T)-I_{\rm obs}(T-w)}{w}
               -R_h^{-2}\right|
 \le C e^{-\sigma(T-w)}+\frac{2\epsilon}{w}.
\end{equation}
This follows by averaging over the last interval. Subtraction
removes the initial travel through the whole exterior. Once the
lower endpoint for the inverse area is positive, invert the
interval. Any required accuracy can be reached this way.

A smooth simple horizon gives some such constants. With surface
gravity $\kappa=e^{-\chi_h}F_R(R_h)/2$,
$\dd R/\dd z=-2\kappa(R-R_h)+O((R-R_h)^2)$. For any one such
exterior with computable finite readings, loose rational bounds
exist and could be built into a program to compute its area. Which
bounds can an observer actually use?

\paragraph{A stopping rule from curvature.}
We can also get a stopping rule without knowing when the
exponential regime begins. Keep the null convergence conditions of
Section~\ref{sec:work-camera}. In the static orthonormal frame take
$k=e_{\hat t}+e_{\hat R}$ and put $N=R_{\mu\nu}k^\mu k^\nu$.
Suppose we are given bounds
\begin{equation}\label{gclimits:inputs}
 N\le K\quad(x\ge 1/2),\qquad
 \alpha=\frac{2P}{3m}\ge \beta>0 .
\end{equation}
Here $P$ is given by Eq.~\eqref{gcwork:P}. The second bound is on
the whole exterior. Both bounds are additional information. In
Einstein gravity with a static radial scalar as sole matter, $\alpha=1$ and we take $\beta=1$.

Put $H=Y(1)$, so that the area fraction is $H^{-2/3}$.
At any $1/2\le x<1$ the remaining possible increase satisfies
\begin{equation}\label{gclimits:budget}
 0\le H-Y(x)\le\frac{(1-x)Y'(x)}{\beta}
                 +\frac{K(1-x)^\beta}{6\beta^2Y(x)} .
\end{equation}
Indeed $a'/a=-\alpha/(1-x)$, so $a\le(1-x)^\beta$.
Using $R'/R=-Y'/(3Y)$ in the radial curvature and differentiating
Eq.~\eqref{gcwork:convex} gives
\begin{equation}\label{gclimits:curvature}
 Y''=\frac{aN}{6Y(1-x)^2}+\frac{1-\alpha}{1-x}Y'.
\end{equation}
Thus the derivative of $(1-x)^{1-\beta}Y'$ is at most
$K/[6Y(1-x)]$. Integrate from $x$ to $t$, replacing $Y$ in the
denominator by its smaller value at $x$. The increase is bounded
by $K\log[(1-x)/(1-t)]/[6Y(x)]$. Integrating the resulting
bound on $Y'(t)$ up to one gives Eq.~\eqref{gclimits:budget}.

We need no derivatives of measured data. Set $x_n=1-2^{-n}$,
$J_n=Y(x_n)$ and choose half-times $T_n$ by
$m I(T_n)=n\log(2)/3$. With $\tau_n=m^{1/3}T_n$ form
\begin{equation}\label{gclimits:bins}
 B_n=\left[\frac{3(\tau_{n+1}-\tau_n)}{\log 2}\right]^{-3/2}.
\end{equation}
Since $\dd\tau/\dd(m I)=Y^{-2/3}$, we have
$J_n\le B_n\le J_{n+1}$. Convexity bounds $(1-x_n)Y'(x_n)$
by $2(J_{n+1}-J_n)$. Inserting this in
Eq.~\eqref{gclimits:budget} and using $\beta\le1$ gives
\begin{equation}\label{gclimits:four}
\begin{aligned}
 B_{n+1}\le H&\le B_{n-1}+\frac{2}{\beta}(B_{n+1}-B_{n-1})\\
 &\quad+\frac{K\,2^{-n\beta}}{6\beta^2B_{n-1}},\qquad n\ge2 .
\end{aligned}
\end{equation}
Both ends converge to $H$. Four successive target times enter each
bound. Finding each time can take many queries. Search for two
nearby rational times whose readings strictly bracket the target
even after allowing for errors. Trying finer times and precisions
in parallel succeeds by continuity, strict increase and
unboundedness of $I$. Carry intervals through the formula, refining
them until the numerical error also goes to zero, for example below
$2^{-n}$ in each endpoint. The camera can stop as soon as the
resulting area interval is narrow enough.

\paragraph{What is the matter allowed to do?}
For a scalar there is a shorter argument if we know a lower
bound on the potential at the horizon. The construction in
Section~\ref{sec:work-camera} gives $V_h=-6HY'(1)$. If
$V_h\ge-V_*$, convexity alone gives
\begin{equation}\label{gclimits:potential}
 0\le H(H-B_n)\le 2^{-n}HY'(1)\le 2^{-n}V_*/6 .
\end{equation}
Thus two matched times suffice for each interval. This applies,
for example, to an interaction with a known global lower bound.
It also tells us what to look for in any example meant to
defeat a stopping rule.

\paragraph{A change arbitrarily far down.}
Could a camera infer when to stop from its readings alone? Even
the following family of smooth Einstein--scalar exteriors defeats
a common rule. Fix $m=1$ and start with
$Y_0(x)=x+x^3$. For an integer $s\ge1$ put
\begin{equation}\label{gclimits:delay}
\begin{aligned}
 x_s^*&=1-e^{-3s},\qquad t=\frac{x-x_s^*}{1-x_s^*},\\
 Y_s(x)&=Y_0(x)+2g(t),\\
 g(t)&=\begin{cases}e^{2(1-1/t)}&t>0,\\0&t\le0.\end{cases}
\end{aligned}
\end{equation}
The extra term starts with all derivatives zero and
$g''(t)=4(1-t)g(t)/t^4\ge0$ up to $t=1$.
Both $Y_0$ and $Y_s$ therefore have $Y''/x$ smooth and strictly
positive through both endpoints. Their horizon areas are
$2^{-2/3}$ and $4^{-2/3}$ respectively.

Use the scalar construction of Section~\ref{sec:work-camera}.
Since $\phi_x>0$ through the endpoints, the scalar potential
along each solution is smooth as a function of $\phi$ and can
be extended smoothly beyond that interval. It agrees with the
original one up to the change, in particular near the boundary
vacuum. Beyond the change we allow it to vary. At the horizon
$R'(1)=-R_hY'(1)/(3H)$ is finite and nonzero for every member
and $F_R(R_h)=3R_h H Y'(1)>0$. In the incoming coordinate
$v=t_{\rm b}-z$, with $t_{\rm b}$ the boundary time, the radial
metric becomes
$-e^{-2\chi}F\,\dd v^2+2e^{-\chi}\dd v\,\dd R$.
It and the scalar extend smoothly across the horizon. The
profiles give ordinary classical solutions, with no thin source
at the change. Section~\ref{sec:camera-stability} examines
the stability of these solutions.

\begin{figure*}
\centering
\includegraphics[width=\textwidth]{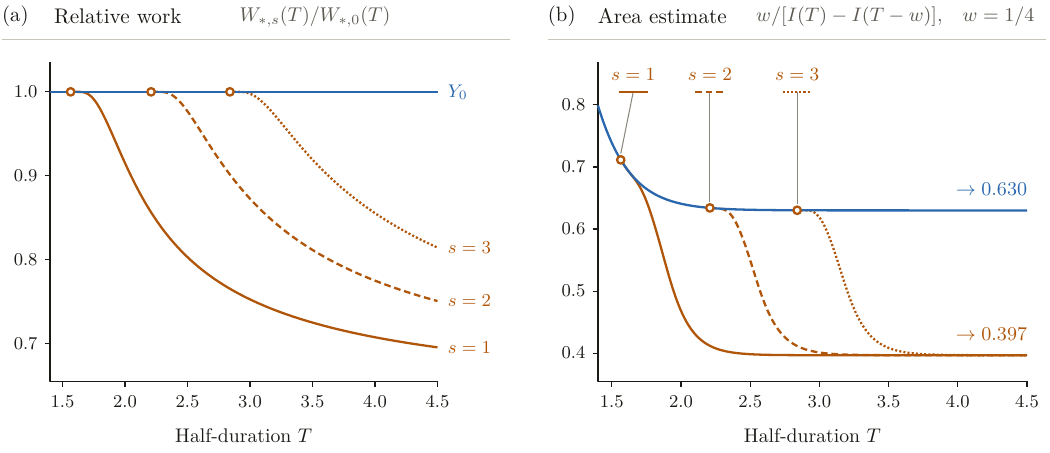}
\caption{When two skies part company. At $m=1$ compare $Y_0=x+x^3$
(blue) with the three delayed profiles $Y_s$ of
Eq.~\eqref{gclimits:delay} (orange).
(a) Optimized work relative to $Y_0$ at the same half-duration.
Each profile agrees exactly with $Y_0$ through its open circle,
where $I=s$. (b) Two readings of $I=\mathcal C/(2W_*)$ separated
by $w=1/4$ in half-duration give the estimate
$w/[I(T)-I(T-w)]$, the reciprocal of the mean slope of $I$.
It approaches the horizon area density from above. The arrows
give the limits $2^{-2/3}$ and $4^{-2/3}$. Increasing $s$ delays
the separation without changing either limit.}
\label{gclimits:figure}
\end{figure*}

At the change $I=s$. Before it $u^2=Y_0^{2/3}\le2^{2/3}$, so
the inward light travel time is at least $s/2^{2/3}$. There is
exact agreement of the two work curves up to that time
(Fig.~\ref{gclimits:figure}). Even in
this family the surface gravity $\kappa=3/(2R_h^2)$ is bounded
away from zero. What fails is the common curvature bound. At
$t=1/2$ in Eq.~\eqref{gclimits:delay}, $g''=32e^{-2}$ and
$N=6Y_s(1-x)Y_s''\ge96e^{3s-2}$.

The horizon value $V_h=-96(1+e^{3s})$ also escapes every
common lower bound. This happens over a bounded field range.
The original field traverses $\sqrt{8}\,\mathrm{arsinh}(1)$.
The added contribution to its length is at most $\sqrt{32/3}$
by $\sqrt{a+b}\le\sqrt a+\sqrt b$, $Y_s\ge 1/2$ in the layer,
and Cauchy's inequality with $\int_0^1 g''(t)\,\dd t=2$.
Thus $\phi_h<6$ for all the examples. They cannot share a
single smooth potential on this interval.

\paragraph{What can a calculation decide?}
A real number is computable if an algorithm produces an
approximation within $2^{-j}$ for every requested integer $j>0$.
Ask for one algorithm that works on the whole family, given a
program for the finite readings with that accuracy. Its input
contains no endpoint data, full scalar potential or temperature.

Take any program started on blank input. Use $Y_s$ if the
program first halts at step $s$ (counting from one), and $Y_0$
if it never halts.
Here is a program for the readings, constructed without deciding
which case holds. For a requested $T$ run the given program for
$\lceil 2T\rceil$ steps. A later halt cannot affect $I(T)$.
Use the selected finite profile in Eq.~\eqref{gcwork:comparison}
and invert the increasing time function. This calculation can be
carried out to any precision. Indeed $u^2\le4^{2/3}$, so
$x(T)\le1-\exp(-3\cdot4^{2/3}T)<1$. The substitution $x=v^3$
in the integral removes the singularity at zero. On this compact
interval one can bound all derivatives needed for quadrature.
Near the change these reduce to powers of $1/t$ times $e^{-2/t}$
on its positive side. The same construction supplies the metric
and its derivatives on any finite interior interval in $z$.

Even a program for individual trials can be given. For a smooth
rate supplied with effective uniform approximations through two
derivatives, simulate $\lceil 4T\rceil$ steps to cover the full
wave domain $0\le z\le2T$. There the potential of
Eq.~\eqref{gcwork:wave} is
$3u(1-x)[(1-x)Y''-Y']$.
The kernel iteration there has a computable factorial remainder.
Apply it to $\dot q$ and $\ddot q$ to recover $p$ and $p_t$ of that
equation. At the end of the trial $h_z=-up$ and
$h_t=-\int_0^z u(z') p_t(T,z')\,\dd z'$. In particular $h_t=O(z^2)$ at the boundary with an effective
bound. The energy integral in Eq.~\eqref{gcwork:final} can then
be evaluated to any accuracy.

If the area algorithm existed, absolute accuracy $1/16$ would
distinguish the two values and decide halting. This is impossible
by the diagonal argument~\cite{GCTuring}. A decider for blank input
could test whether a given program halts on its own code by
first writing a program that supplies that input. Now write a
program which, given a code, loops if this test predicts a halt
and halts otherwise. Give it its own code.

At every finite duration there are two skies still in agreement.
The entire record fixes the answer uniquely. The observer lacks
a common rule for stopping. Each individual area in this example is
computable. The choice of how to specify the matter puts the
halting problem into the family. The field equations do not
choose that family. A thermometer giving $\kappa/(2\pi)$ would
already separate its two cases. We have found a limit on one
camera experiment, with no implication that mass or energy is
intrinsically undecidable.
 \section{Can the body wait that long?}\label{sec:camera-stability}

Can the late changes of Section~\ref{sec:camera-limits} occur
with one fixed matter law? If so, can the body remain stable
long enough to see them?

\begin{figure*}
\centering
\includegraphics[width=\textwidth]{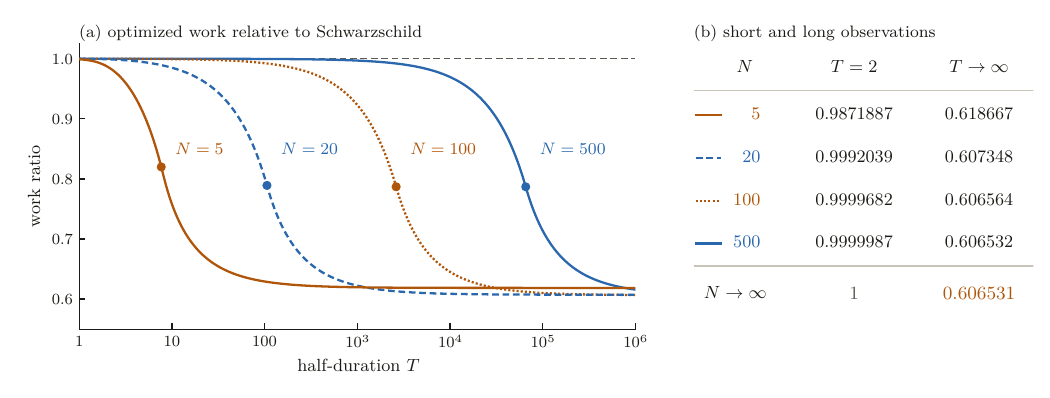}
\caption{Watching longer with the same law of matter.
(a) Least work in the scalar solutions divided by that in the
Schwarzschild planar hole, at equal half-duration $T$. The dots
mark $\sigma=N^2$. The work already differs before the dot.
(b) At $T=2$ the ratio for $N=100$ is within four parts in
a hundred thousand of one. Waiting indefinitely first gives the
ratio of areas. All values are calculated in the infinitesimal
shear experiment. The scalar solutions are radially unstable.}
\label{fig:gc-limits-fixed}
\end{figure*}

\paragraph{Two readings very nearly alike.}
Use
$m=1$, two neutral scalar fields with ordinary kinetic terms,
and $\sigma=3 I=-\log(1-x)$ in place of radius. Let the fields
move along a straight ray in their two-dimensional field space,
a distance $\phi$ from the vacuum. A dot in this paragraph
denotes differentiation in $\sigma$. The radial equations give
\begin{equation}\label{gcstable:ray}
 \ddot Y+\dot Y=\tfrac34Y\dot\phi^2,\qquad
 V_\phi=9 e^\sigma Y^2\ddot\phi .
\end{equation}
Take $N\ge5$ and $p=1/N$. Set $\dot\phi=p$ until
$\sigma=N^2$. The solution on this interval is
\begin{equation}\label{gcstable:free}
\begin{aligned}
 D&=\sqrt{1+3p^2},\qquad \rho=(D-1)/2 ,\\
 Y&=e^{\rho\sigma}(1-e^{-D\sigma})/D,\qquad V=-6 .
\end{aligned}
\end{equation}
The field has now reached $\phi=N$. With $t=\sigma-N^2$
continue the speed as $p e^{-t b(t)}$, where $b(t)$ goes
smoothly from zero to one on $[0,1]$ and stays one thereafter.
For Fig.~\ref{fig:gc-limits-fixed} take
$b(t)=f(t)/[f(t)+f(1-t)]$, with $f(t)=e^{-1/t}$ for $t>0$
and zero otherwise.

Solve the linear equation for $Y$, then read off the potential
$V_N(\phi)$ from Eq.~\eqref{gcstable:ray}. The field is strictly
increasing. The integration constant was fixed in
Eq.~\eqref{gcstable:free}. Indeed the constraint gives
$V=6e^\sigma(Y\ddot Y-\dot Y^2)$. This starts at $-6$ and
its derivative is $V_\phi\dot\phi$ by Eq.~\eqref{gcstable:ray}.
After $t=1$ we have constant
$\phi_x=p e^{N^2}$, $Y_{\phi\phi}=3Y/4$ and
$V_N'=-9p e^{N^2}Y^2$. These equations also continue the solution
smoothly beyond the simple horizon at $x=1$.

How can different $N$ belong to one theory? For fields
$(\xi,\zeta)$ write $\phi^2=\xi^2+\zeta^2$ and use the interaction
\begin{equation}\label{gcstable:interaction}
\begin{aligned}
 v&=\phi^2/\zeta^2,\qquad N(v)=4+v-\frac{\sin(2\pi v)}{2\pi},\\
 V(\xi,\zeta)&=V_{N(v)}(\phi) .
\end{aligned}
\end{equation}
The expression extends by $-6$ on the axis $\zeta=0$.
Indeed for $v$ large enough in any bounded region the interaction
is still constant. At every positive integer $v$ the derivative of
$N(v)$ vanishes. Thus on each such ray the force transverse to
the ray vanishes too. The one action has solutions for every
integer $N\ge5$, as well as the unperturbed Schwarzschild
solution. It allows very large negative potentials far from
the vacuum.

For every fixed finite watching time
Eq.~\eqref{gcstable:free} approaches Schwarzschild as
$N\to\infty$. The convergence is effective. On a fixed interval
the formula and its derivatives are smooth in $p$ through zero,
with $Y/\sigma$ regular at the origin. But at $\sigma=N^2$
we have $Y\to e^{3/4}$. The remaining change tends to zero.
Indeed $Y+\dot Y$ has logarithmic derivative
$3Y\dot\phi^2/[4(Y+\dot Y)]$, bounded above by $3\dot\phi^2/4$.
The integral of this upper bound past $N^2$ is $O(p^2)$ and
$\dot Y(N^2)=O(p^2)$. Thus $R_h^2\to e^{-1/2}$, about $0.607$,
while the Schwarzschild value is one.

Use $p=0$ if a program never halts and $p=1/(4+j)$ if it first
halts at step $j$. The number $p$ can be calculated to any
accuracy by running the program for a finite number of steps.
A late halt leaves arbitrarily small $p$. For each finite
reading one can check enough steps that every later choice stays
within Eq.~\eqref{gcstable:free} for that reading. For instance
the preceding bound on $\dot\phi$ gives $H<3$, which bounds
$\dd\sigma/\dd T=3Y^{2/3}$. The same numerical inversion as
before gives the reading to requested accuracy. The area is
separated from one by a fixed amount for all these choices
with $p>0$, since $Y(N^2)>e^{3/8}$ by
Eq.~\eqref{gcstable:free}. Thus the obstruction to a uniform
stopping rule survives in one fixed matter theory. For any finite set of observing times and positive error tolerances,
a sufficiently late halt gives readings within those tolerances of
Schwarzschild. The earlier construction gave exact agreement
on an initial interval.

\paragraph{What one pulse can rule out.}
In this neutral model an energy measurement tells us something
about a different disturbance. Suppose any one shear pulse
at fixed net strain gives a strict improvement on the mass
bound by Eq.~\eqref{gcwork:chord} and the single-trial argument
there. This excludes $Y=x$. There must be a nonconstant scalar.
Every such profile in the following class is unstable to a
homogeneous radial disturbance.

Take ordinary Einstein gravity with the scalars as sole matter,
a smooth massless vacuum, fast falloff $O(R^{-3})$ with derivatives
and fixed, vanishing boundary sources. There are known examples
of growing modes in ordered scalar phases~\cite{GCBuchel}.
Here is a test independent of the shape of the potential.
Write $\Phi$ for the vector of scalars. Define
\begin{equation}
 \ell=e^{-\chi},\quad P_0=R^2\ell F,\quad W_0=R^2/(\ell F) .
\end{equation}
At fixed areal radius let $\psi=\delta\Phi$. The linearized radial
constraints give
\begin{equation}\label{gcstable:constraints}
\begin{aligned}
 \partial_R(\delta\ell/\ell)&=\tfrac12 R\Phi_R\cdot\psi_R,\\
 \delta F&=-\tfrac12 RF\Phi_R\cdot\psi+C/(R\ell).
\end{aligned}
\end{equation}
The second equation follows by varying
$(R\ell F)_R=-R^2\ell V/2$ and using the static scalar equation
$(P_0\Phi_R)_R=R^2\ell\nabla V$. The mixed Einstein equation makes
$C$ constant in time. Substitution into the wave equation gives
\begin{equation}\label{gcstable:wave}
\begin{aligned}
 W_0\psi_{tt}+L\psi&=C\,\partial_R(R\Phi_R),\\
 L\psi&=-\partial_R(P_0\psi_R)+R^2\ell(\nabla^2 V)\psi\\
 &\quad+\tfrac12\partial_R(R P_0\Phi_R\Phi_R^\top)\psi .
\end{aligned}
\end{equation}
The last derivative acts on the matrix only. Omitting the
gravitational perturbation would lose this term.

Scale $R$ to $R/b$ in the background profiles and multiply
$F$ by $b^2$. This gives another solution. Differentiating at
one gives $q=-R\Phi_R$ and $\delta F=2F-RF_R$, hence
$C=-3m$ from Eq.~\eqref{gcstable:constraints} at the original
horizon. So $Lq=3m q_R$. A growing mode must have $C=0$.
To get a test function for that problem put
$\psi_*=\sqrt a\,q$. With $P_0(\sqrt a)_R=3m\sqrt a/2$ the two
terms in $q_R$ cancel exactly, leaving
\begin{equation}\label{gcstable:trial}
 L\psi_*=-\frac{9m^2}{4R^4}W_0\psi_* .
\end{equation}
The test function vanishes as the square root of the distance
in $R$ to the horizon and has the fast falloff at infinity. It
has finite norm and negative quadratic energy.

In $z$ the variable $R\psi$ has ordinary square norm. Its wave
potential tends to zero exponentially at the horizon and has
leading term $2/z^2$ at the boundary. Thus the continuous spectrum
starts at zero and a negative test implies a discrete negative
eigenvalue. A mode of eigenvalue $-\Omega^2$ grows as
$e^{\Omega t}$ and decays as $e^{-\Omega z}$ at the horizon,
the regular branch in incoming time $t-z$. See Appendix~\ref{app:gcradial}
for the horizon constraints and domain.

The largest growth rate is bounded from below by the same curve
that measured the area. In fact $W_0|\psi_*|^2|\dd R|=
4m^{1/3}Y^{-1/3}\dd\mu$ with $\dd\mu=Y''\dd x/Y'^2$. The
variational bound is
\begin{equation}\label{gcstable:rate}
 \Omega^2\ge\frac{9m^{2/3}}4
 \frac{\int_0^1 Y\,\dd\mu}{\int_0^1 Y^{-1/3}\,\dd\mu}.
\end{equation}
The quotient averages the increasing function $Y^{4/3}$. We
may stop both integrals at any earlier point with positive
denominator and retain a lower bound. For the solutions of
Fig.~\ref{fig:gc-limits-fixed}, stopping at
$\sigma=4\log N$ already gives a lower bound on $\Omega$
approaching $3/2$. To see this, the weight below $x=1-p$
is $O(p)$ by Eq.~\eqref{gcstable:free}. At $x=1-p^4$,
$Y'\sim3/(4p^2)$. Since $\dd\mu=\dd(1-1/Y')$, the mass between
these points tends to one while $Y\to1$ there. The time to see
an appreciable difference in work grows as $N^2$. Small errors
in preparing the radial fields can grow long before then.

\paragraph{Which part of an entropy calculation follows?}
Only the scalar-free geometry can represent a stable, regular,
homogeneous thermal state in this neutral sector. We still have
to assume that a quantum theory realizes this phase.

To see the numerical consequence, restore the AdS length $L$
and use it as unit of length. Put $g=G_4/L^2$ in natural units.
Suppose the boundary stress has the Einstein normalization and
the temperature $\Theta$ is fixed by regularity of the Euclidean
time circle~\cite{GCBK,GCWitten}. Then
\begin{equation}\label{gcstable:pressure}
 \Theta=\frac{3m^{1/3}}{4\pi},\quad
 P_{\rm th}=\frac{m}{16\pi g},\quad
 \frac{P_{\rm th}}{\Theta^3}=\frac{4\pi^2}{27g}.
\end{equation}
For the homogeneous plane,
$\partial_\Theta P_{\rm th}=4\pi\lim_{T\to\infty}2T W_*(T)$.
The work limit is the shear viscosity, as expected
from the Einstein result~\cite{GCKSS}.

An ordinary positive thermal trace has a useful consequence.
Assume extensivity and the same leading pressure on a hot
unit two-sphere as on the plane, so with $\beta=1/\Theta$
\begin{equation}
 \log Z(\beta)\sim A/\beta^2,\qquad
 A=4\pi\,P_{\rm th}/\Theta^3 .
\end{equation}
Use the high-energy limit at fixed theory before comparing the
leading coefficient in the classical gravity regime. For a related count on a spatial torus,
see Ref.~\cite{GCShag}. For the cumulative number of
states $\mathcal D(E)$ the upper estimate
$\log\mathcal D(E)\le\beta E+\log Z(\beta)$ is optimized to
leading order at $\beta=(2A/E)^{1/3}$. For the reverse bound,
the fraction of Gibbs weight outside a fixed fractional window
around $E_\beta=2A/\beta^3$ is exponentially small. Indeed at
the upper edge $(1+\epsilon)E_\beta$ compare with
$Z((1-\delta)\beta)$. The coefficient of $A/\beta^2$ in the
logarithmic probability bound is
$(1-\delta)^{-2}-1-2\delta(1+\epsilon)<0$ for small enough
$\delta>0$. The lower edge uses the opposite signs. Set the
upper edge at $E$. Counting just this window gives a lower
bound $(1-o(1))Z(\beta)\exp[\beta(1-\epsilon)E_\beta]$.
Letting $\epsilon$ decrease to zero gives
\begin{equation}\label{gcstable:count}
 \log\mathcal D(E)\sim\tfrac32(2A)^{1/3}E^{2/3}.
\end{equation}
Only now take the leading classical value of $A$ from
Eq.~\eqref{gcstable:pressure}. The coefficient of $E^{2/3}$
becomes $\pi\,2^{2/3}g^{-1/3}$. For the large neutral spherical solution with $y=R_h/L\gg1$
and $E\simeq y^3/(2g)$ this gives $\pi y^2/g$, the leading
quarter-area result. This uses the classical
equation of state. An independent count would have to derive
$P_{\rm th}/\Theta^3$ from the ordinary microscopic trace.
Vacuum shear calibrates $g=G_4/L^2$. Predicting Newton's constant
requires a separate scale and a relation to gravity in our world.
 \section{Conclusion}\label{sec:conclusion}

Nearly all of the results of this paper follow from the spin of gravity and
the two small numbers of Section~\ref{sec:regimes}. Gravity has spin two, so a reading at a single
point holds ten numbers, among them four principal null directions and the
velocity of a rest frame. Matter is slow, so
everything near us is near field: seen at once, where it is now, through any
wall, and never sharply. Matter is tenuous, so it scarcely bends, reflects or stops
a wave: warm matter glows all the way through, too faintly for anything made
of matter to detect, and every image is a computation.

Each channel has scenes that it cannot tell apart, and they can be stated as
exactly as what it sees: the harmonic part of the density and
nothing more; the swirl of a flow round an axis and not its rolls; the shear of a stress and
not its pressure; in a count of gravitons, friction times a power of the temperature and not either
alone; in the second moments of a reading, the sky's harmonics of degree four and below and none above. The ambiguities
are removed across channels: by spin, by heat, by an applied tide, by a second
pixel. The most important of them, which hides the interior of a body from its
exterior field, is Newton's shell theorem, and it holds only to first
order in whatever feels the field. In the thermal and impulse experiments of
Section~\ref{sec:second-order}, an ideal record of slow matter can
give the leading density, and the order of two applied tides also
reveals flow. The work done is itself part of the exterior field.
Relativistic matter illustrates the limit of this conclusion. All the
weighings by plane fronts can agree for two conserved sources whose
central clocks run at different rates
(Section~\ref{sec:null-camera}).

At fixed exterior parameters the Kerr solutions offer no independent
interior density to vary. For Schwarzschild no single non-negative
image of test matter accounts for all three impulse readings.
An absorbing sphere in flat space also fails this test
(Section~\ref{sec:front-camera}). What a more general observer
could recover about formation remains open.

When we allow the exterior itself to vary, there is a different
question. A boundary shear of finite duration measures an integral
to a finite depth in a planar anti-de Sitter example. Null convergence
then bounds the area beyond the reach of the measurement. Two
minimum-work readings satisfying the strict conditions sharpen
the mass bound while leaving a range of possible areas (Section~\ref{sec:work-camera}).
The inference uses the law of the wave. A camera that measures
directions can put a proposed law to independent tests
(Section~\ref{sec:wave-camera}). Even a unique answer from the
whole record can leave the observer without a rule for stopping.
In the planar example, a bound on the scalar potential at the
horizon supplies one (Section~\ref{sec:camera-limits}).
There is a physical qualification. In the neutral scalar model the
same strict energy inequality that rules out a range of areas
predicts that a small disturbance in another channel will grow.
If the body is required to be a stable equilibrium, the ambiguity
we constructed there disappears (Section~\ref{sec:camera-stability}).

The field of light at a point is a vector, and that of a gravitational wave
the square of one. From that
difference a pixel reads its own velocity through an unknown room, detects
whether anything in the room is moving, and separates four waves
where a sensor of light separates two. The blur of a near-field image does not
limit the precision of a measurement. A near-field picture holds few bits, tens to hundreds
at signal-to-noise ratios between a thousand and a million, for each patch of the scene as wide as it is far, and a scene that is simple,
or merely positive, spends them all on a few numbers: the readings that could
never draw a face place a mass to within a millimetre.

The camera of this paper cannot be built, but parts of it exist.
Gradiometers already map what is buried \cite{Stray2022}, a satellite has
flown one around the Earth \cite{RummelYiStummer2011}, and every gravitational-wave observatory models the
pull of its surroundings in order to remove it \cite{Harms2019}. That pull is
the near-field signal described here.
 \section{Open problems}\label{sec:status}

Several questions remain. For the slow matter and measurements assumed
here, heat or applied tides can fix the leading density in principle,
with resolution set by the same logarithm as in the static field (Section~\ref{sec:second-order}); how much of a real
body, the Earth for one, a finite record at finite sensitivity over a finite
band actually recovers has not been worked out. The pair of arrangements that
gravity cannot tell apart at one time, Eq.~\eqref{eq:dp-energy}, is a test of gravitational
collapse that is described here and not designed. The reading of a body by
an impulsive tide and a weighing, Eq.~\eqref{eq:push}, is exact in Newton's theory with
the weight of energy added, and for an impulsive plane wave it is
Eq.~\eqref{eq:shock}. A particle without mass that passes,
Eq.~\eqref{eq:massless-pass}, is the simplest wave sent in from infinity; the
statement for a general wave, with the mass read at infinity for the weight,
requires a scattering calculation. Section~\ref{sec:front-camera}
gives a partial answer for a spherical target with specified
channels. A general time-dependent gravitating source would require
control of both interference and the radiation returning to infinity. The brackets of the
moments are given here to the first order in $1/c^2$,
Eq.~\eqref{eq:moment-bracket}; whether the moments of the full theory close
on a known algebra is open \cite{CompereOliveriSeraj2018}. The ceiling on
sensitivity of Section~\ref{sec:near-field} is a heuristic estimate; a bound
needs the coupling, the resources and the task to be stated exactly. And the
friction of real materials at the frequencies of heat, on which every thermal
count in this paper rests, deserves a microscopic calculation for at least one
crystal, phonon by phonon, of the kind already made for absorption by crystal
detectors \cite{KahnSchutteEngelTrickle2024}, and for the deep Earth at its
temperatures and pressures.

The new experiments also leave a practical choice of measurement
open. Is there a way to supply the weight along the ray in
Eq.~\eqref{gcnull:second} from outside, without changing the source
one is trying to measure? In a charged theory admitting stable nonconstant
profiles, what replaces the restriction from
Section~\ref{sec:camera-stability}? How closely could those
states approach Eq.~\eqref{gcwork:sharp}? How many trials and what accuracy would be needed
for the intervals in Section~\ref{sec:camera-limits} with a finite
frequency range? Can one obtain the boundary work and a thermal count
in the same quantum theory, without putting in the area law to make
the comparison? Each question requires a specified dynamics as well
as an observer.
 \section*{Use of AI}\label{sec:ai-use}

The first version of this work was carried out with Claude (Anthropic; the models Claude Opus 5.5
and Claude Fable 5.2), used throughout as a research assistant. Under the
author's direction it drafted and revised the text, carried out and checked
derivations, searched the literature and checked the references against their
sources, and wrote the reference implementation and its tests, the code that
draws the figures, and the interactive version of the scenes. The pictured objects in Figs.~\ref{fig:blur},
\ref{fig:near-field-geometry}, \ref{fig:line-integral}, \ref{fig:hair},
\ref{fig:passing}, \ref{fig:ladder}, \ref{fig:hidden-flow}
and~\ref{fig:hole-tide} (the person, door, furnace and camera, and the stone
of the blocks and of the bodies) were drawn with an image model,
OpenAI's GPT Image 2.6 Sunburst, and are marked as illustrations or pictures in their
captions; every mark that carries a number is drawn by code from the computed
results.

For this revision OpenAI Codex assisted with the research,
derivations, writing, numerical tests, plotting code and prototypes
of the shear experiments. A sketch from OpenAI's image generator
helped with layout. The new plots were drawn by code from the
equations and numerical calculations. The work on impulsive fronts
and null energies is also described in Refs.~\cite{NeoFront,NeoNull}.
 \appendix
\section{Details of the numerical examples}\label{app:benchmarks}

The main text quotes the results of several numerical examples; their details
are collected here.

\paragraph{Separation with noise.} The wave and rotor are those of
Section~\ref{sec:one-pixel}. With $\tE$ and $\tB$ at one pixel the near field
pays the same $\sqrt2$ as the wave in the two components it shares with the
wave, and nothing in the other three. An array that reads only $\tE$ fits the
rotor as a point quadrupole of unknown moment and position; for a pixel and six
neighbours at distance $b$ along three axes and $b \ll r$, the factor on the
wave's error lies between about $0.2\,r/b$ and $0.6\,r/b$, depending on the
directions of the wave and of the rotor's axis, and the array overtakes the magnetic part beyond $b = 0.29\,r$.
In return the wave costs the rotor's moment and position factors of $1.5$ and
$1.3$ from $\tE$ alone, and $1.07$ and $1.04$ with $\tB$ too. Modelling the
rotor as a point leaves a false wave of $0.005$ of the true one, from its next
multipole, which matters only above $\rho \approx 270$, with $\rho$ the
signal-to-noise ratio of one reading; ignored altogether, the
rotor is read as $70$ times the wave by the array.

\paragraph{Depth with noise.} For a person $3\,\mathrm{m}$ away and neighbours
$0.5\,\mathrm{m}$ out, the Cram\'er--Rao bound of the full model on
$\sigma_r/r$ is between $0.90/\rho$ and $1.08/\rho$, depending on direction,
against $1.16/\rho$ from the closed form of Eq.~\eqref{eq:depth-bound}
(Fig.~\ref{fig:separation-noise}(b)): wider
stencils gain from the curvature of the field across them. For a person walking
at $1.4\,\mathrm{m\,s^{-1}}$ the magnetic bound is $\sigma_r/r =
1.2\times10^{8}/\rho$. Bodies on one line: a rod of length $L$ pointing at the
camera appears as a point $L^2/3r$ nearer than its centre; the spread $s$ of the
depths enters the second derivatives as a share $s^2/r^2$, which the seven
pixels read to $1/\rho_H$, with $\rho_H$ between $8.1$ and $10.5$ times
$\rho\,(b/r)^2$ depending on direction, so that two equal masses, $s =
\Delta/2$, are told from one when $\Delta > 2r/\rho_H^{1/2}$, between $0.62$
and $0.70$ times $(r^2/b)/\rho^{1/2}$.

\paragraph{The worked inversion.} The array of the worked case of
Section~\ref{sec:near-field} is a square a metre across, of $11\times11$ pixels $10\,\mathrm{cm}$
apart, centred on the camera and facing the safes; the noise $\sigma$ on each component
is set by $\SNR = 2Gm/z^2\sigma b$ for $m = 324\,\mathrm{kg}$, $z =
3.5\,\mathrm{m}$ and spacing $b$ (so that $N_0 = \sigma^2b^2$). The image is the Gaussian posterior on point
masses at the nodes of a grid $25\,\mathrm{cm}$ apart, $5\,\mathrm{m}\times
2.5\,\mathrm{m}$, in the plane of the safes, each with prior standard deviation
equal to the gold's mass; it is computed through the singular values of the
design matrix, which stays exact at any noise. A safe's mass is the sum over the
cells of its footprint, $0.9\,\mathrm{m}$ wide. Gold $0.2\,\mathrm{m}$ farther
back and $14\%$ heavier, so as to raise the same tide at the array's centre, is told
apart at $\SNR \approx 10^3$, chiefly by the turn of the line to it, $1.3^\circ$, which every pixel sees.
The posterior uncertainty is $\pm 730\,\mathrm{kg}$ at $\SNR = 10^3$ and $\pm
490\,\mathrm{kg}$ at $10^6$ for the metre-wide array, and $\pm 350\,\mathrm{kg}$
at $10^6$ for one six metres across; these belong to the array and the noise,
not to the data. Tilting changes nothing in principle, since each pixel reads
the whole tensor wherever it points: turned through $70^\circ$, the metre-wide
array tells the two safes apart $9\%$ better, and the six-metre one, whose near
edge then comes within $0.28\,\mathrm{m}$ of the left safe, thirty times better. The
positive reconstruction is non-negative least squares on the same grid, with no
prior, over three thousand draws of the noise: $315 \pm 20\,\mathrm{kg}$ in the
right-hand safe at $\SNR = 10^3$, and $327.6 \pm 0.7\,\mathrm{kg}$ at $10^4$.

\paragraph{The trembling lattice.} The ball and the shell of
Fig.~\ref{fig:tremor} are the sites of a simple cubic lattice of unit spacing
within a radius of six spacings, less the one at the centre, the shell keeping
only those beyond four, each
site joined to its six nearest neighbours by springs of unit stiffness and to
its twelve next-nearest by springs half as stiff, which makes a stable elastic
solid. The masses are equal within each body and add to the same total in
both. The normal modes give the response of every moment directly: a mode of
frequency $\omega_n$ moves $Q_h$ by $c_n$ per unit of its mass-weighted
amplitude, and in equilibrium $\langle\dot Q_h^2\rangle = k_BT\sum_n c_n^2$ and
$\langle\delta Q_h^2\rangle = k_BT\sum_n c_n^2/\omega_n^2$. The first sum equals
$k_BT\int\rho\,|\nabla h|^2\,\dd V$ to rounding error for any stiffnesses, as
Eq.~\eqref{eq:thermal-moment} requires; for $h = x$ all of it lies in the free
translation, the Brownian motion of Eq.~\eqref{eq:thermal-multipole} with
$\ell = 1$. The steel ball's numbers use Rayleigh's method with the
displacement $\mathbf{u} = (q/R)(-x/2, -y/2, z)$, which has no divergence, so
that it changes the density nowhere and moves mass only at the surface: effective mass $3M/10$, stiffness $3\mu V/R^2$, a
quadrupole $\tfrac15 MRq\,\mathrm{diag}(-1,-1,2)$ and so a tide
$36GMRq/5r^5$ on its axis. Rayleigh's method overestimates the frequency;
these are estimates, not the exact modes of a steel sphere.

For a quantum system the jitter is no longer $k_BT\chi_0$, with
$\chi_0 = \chi_h(0)$ the static compliance. With $\chi_0$ and the sum $A$ of Eq.~\eqref{eq:sum-rule} both
finite, the measure $(2/\pi\chi_0)\,\mathrm{Im}\,\chi(\omega)\,\dd\omega/\omega$
has unit weight and mean square frequency $A/\chi_0$, and the quantum
fluctuation--dissipation theorem gives the jitter as its average of
$\tfrac12\hbar\chi_0\,\omega\coth(\hbar\omega/2k_BT)$. Since
$\sqrt{x}\coth(s\sqrt{x})$ is concave in $x$ for any $s > 0$,
\begin{equation}\label{eq:jitter-bounds}
k_BT\chi_0 \le \langle\delta Q_h^2\rangle \le
\frac{\hbar}{2}\sqrt{A\chi_0}\,\coth\!\Big(\frac{\hbar}{2k_BT}\sqrt{\frac{A}{\chi_0}}\Big),
\end{equation}
with the upper bound reached by a single undamped mode. The shell drive of
Eq.~\eqref{eq:thermometer} has no monopole or dipole.

\section{Where each result is checked}\label{app:checks}

The examples in Table~\ref{tab:checks} use the reference implementation, a
Python package (\texttt{reference/gravcam} in the repository of this paper,
\url{https://github.com/NeoVand/gravitational-camera}).
Table~\ref{tab:checks} says where. An interactive version of the scenes also
exists; its images are drawn by separate code and are tested against the
reference implementation.
A check of this kind shows that a formula agrees with an independent
calculation of the same model, for instance with the curvature of a metric
taken by finite differences; it does not show that the model is the right one.
Where the text says that a result is exact, it rests on an argument, and the
number quoted beside it is the accuracy of the check.

\begin{table*}
\centering
\begin{tabular}{p{0.29\linewidth}p{0.08\linewidth}p{0.25\linewidth}p{0.30\linewidth}}
Result & Section & Module & Tests \\ \hline
The tidal field of a scene and its trace inside matter & \ref{sec:pixel} & \texttt{tidal} & \texttt{test\_tidal} \\
The magnetic part of moving and spinning bodies; the current column & \ref{sec:near-field} & \texttt{gravitomagnetic}, \texttt{currents} & \texttt{test\_gravitomagnetic}, \texttt{test\_currents} \\
Same outside, different inside; the Earth from outside; silent flows; the shear zeros of a buried pair & \ref{sec:near-field} & \texttt{nullspace} & \texttt{test\_nullspace}, \texttt{test\_silent\_flows} \\
The thermal tremor, the sum rule, the thermometer, the jitter bounds & \ref{sec:near-field}, \ref{app:benchmarks} & \texttt{response} & \texttt{test\_response} \\
The resolution law and Table~\ref{tab:resolution} & \ref{sec:near-field} & \texttt{resolution} & \texttt{test\_resolution} \\
The information in a near-field image & \ref{sec:near-field} & \texttt{capacity} & \texttt{test\_capacity} \\
The worked inversion, with and without positivity & \ref{sec:near-field}, \ref{app:benchmarks} & \texttt{inversion} & \texttt{test\_inversion} \\
A rotor's waves, their power and polarization; a source larger than its wave & \ref{sec:waves} & \texttt{waves}, \texttt{wavezone} & \texttt{test\_waves}, \texttt{test\_wavezone} \\
Absorption, emission and the graviton budgets & \ref{sec:thermal}, \ref{sec:first-image} & \texttt{emission} & \texttt{test\_emission} \\
The friction and glow of materials, Table~\ref{tab:materials}; the bound on the glow & \ref{sec:thermal} & \texttt{materials}, \texttt{glowbounds} & \texttt{test\_materials}, \texttt{test\_glow\_skies} \\
The bound on optics; surface and volume glow; a black hole as a lens & \ref{sec:thermal}, \ref{sec:no-lens} & \texttt{optics}, \texttt{lens} & \texttt{test\_optics}, \texttt{test\_lens} \\
One pixel: the square, the types, the principal null directions, the pixel's own velocity, the separation of waves, the sky's numbers, ranging & \ref{sec:one-pixel} & \texttt{pixel}, \texttt{onepixel}, \texttt{identify} & \texttt{test\_pixel}, \texttt{test\_one\_pixel}, \texttt{test\_identify}, \texttt{test\_single\_pixel\_bandlimit} \\
The absence of aberration; other theories of gravity & \ref{sec:one-pixel} & \texttt{present}, \texttt{beyond} & \texttt{test\_present}, \texttt{test\_beyond} \\
Separation and depth with noise & \ref{sec:one-pixel}, \ref{app:benchmarks} & \texttt{separation\_noise} & \texttt{test\_separation\_noise} \\
The thermal Earth and its inversion & \ref{sec:first-image} & \texttt{abel} & \texttt{test\_abel} \\
A pair of black holes; memory; the Sun as a lens & \ref{sec:vistas} & \texttt{binary}, \texttt{memory}, \texttt{sunlens}, \texttt{sunwave} & \texttt{test\_binary}, \texttt{test\_memory\_sunlens}, \texttt{test\_sunwave} \\
The Milky Way, the primordial background, a black hole and its modes & \ref{sec:vistas} & \texttt{galaxy}, \texttt{primordial}, \texttt{schwarzschild}, \texttt{bhmodes}, \texttt{kerrmodes}, \texttt{skies} & \texttt{test\_vistas}, \texttt{test\_bhmodes}, \texttt{test\_glow\_skies}, \texttt{test\_kerrmodes} \\
Hair: the field at two times, the count of bits, a black hole's friction and tremor, an impulsive tide and a weighing, what gravity cannot decohere & \ref{sec:hair}--\ref{sec:holography} & \texttt{hair}, \texttt{bhmodes} & \texttt{test\_hair} \\
The two readings as one transform; the reach of a tide of given degree; the flow; the brackets of the moments; an impulsive wave & \ref{sec:second-order}, \ref{app:proofs} & \texttt{readings}, \texttt{spins} & \texttt{test\_readings}, \texttt{test\_spins} \\
The weight of a black hole's response, tide by tide & \ref{sec:hole} & \texttt{holeresponse}, \texttt{bhmodes} & \texttt{test\_holeresponse} \\
A mass that passes; the bits of a second reading; the two bodies of Fig.~\ref{fig:ladder} & \ref{sec:second-order} & \texttt{passing} & \texttt{test\_passing} \\
The geometry of the near field; the zeros of the shear above a layer; one spin of a reading & \ref{sec:near-field}, \ref{sec:one-pixel} & \texttt{hyperbolic}, \texttt{shearzeros}, \texttt{spins} & \texttt{test\_hyperbolic}, \texttt{test\_shearzeros}, \texttt{test\_spins} \\
The interactive version's images against the reference & \ref{sec:first-image} & \texttt{export\_fixtures} & \texttt{test\_fixtures}, and its own tests \\
\end{tabular}
\caption{Checks for the original experiments. Modules are files of
\texttt{reference/gravcam}, tests are files of \texttt{reference/tests}; the
name of each test says what it checks. The repository is archived in
Ref.~\cite{Mohsenvand2026Archive}.}\label{tab:checks}
\end{table*}

\paragraph{Checks on the added experiments.}
The three absorption readings are from Ref.~\cite{NeoFront}.
For Fig.~\ref{gcnull:figure}, integrating the displayed derivative
separately over the two signs gives the same magnitude on each ray.
For the later sections we supply Python programs with this article.
In particular, \texttt{forecast.py} compares direct wave evolution
with the inverse calculation. It discretizes the triangular kernel in
Eq.~\eqref{gcwork:wave} along its characteristics. From the works
of basis rates and their pairwise sums one obtains the matrix of
the work form. Minimizing it at fixed net strain gives a finite
resolution estimate. Differences between successive meshes test
convergence, without certifying the continuum error.
The example of Section~\ref{sec:camera-record} uses the continuum
clock integrals for the prediction.

The calculations in \texttt{thermal.py}, \texttt{dirac.py} and
\texttt{vector\_bounds.py} distinguish rational bounds from numerical
quadrature. The code in \texttt{tilts.py} performs the elimination
in Section~\ref{sec:wave-camera} over the finite field and the integers.
The two orders of limits in Fig.~\ref{fig:gc-limits-fixed}
are checked using \texttt{rays.py}.

\section{Six short proofs}\label{app:proofs}

Two statements of Section~\ref{sec:one-pixel} and four of
Section~\ref{sec:second-order} are exact, and their proofs are short enough to give in
full.

\paragraph{The principal null directions of a moving body.} In the body's rest frame its field is
static, $\mathcal W = (GM/R_*^3)(1 - 3\,\hat n_0\hat n_0^{T})$, with $\hat n_0$
the direction of the body from the pixel and $R_*$ its distance. For a null
$\mathbf m$, Eq.~\eqref{eq:stars} is then $(\mathbf m\cdot\hat n_0)^2 = 0$: the
principal null directions are the two directions $\pm\hat n_0$ along the line through the body, each
counted twice. Let the pixel move through that frame with velocity
$c\boldsymbol\beta$, and write $\gamma = (1 - \beta^2)^{-1/2}$,
$a = \boldsymbol\beta\cdot\hat n_0$ and
$\hat n_0 = (a/\beta)\hat\beta + \mathbf n_\perp$. A ray that runs along $\hat k$
in the body's frame runs, for the pixel, along
$[\hat k_\perp + \gamma(\hat k_\parallel - \boldsymbol\beta)]/\gamma(1 -
\boldsymbol\beta\cdot\hat k)$, the aberration of light, with the parts of
$\hat k$ along and across $\boldsymbol\beta$. The two pairs are
therefore at
\begin{equation}\label{eq:proof-stars}
\hat p_\pm = \frac{\pm\mathbf n_\perp + \gamma(\pm a/\beta - \beta)\,\hat\beta}{\gamma(1 \mp a)} ,
\end{equation}
and their half sum and half difference are
\begin{equation}\label{eq:proof-midpoint}
\begin{gathered}
\tfrac12(\hat p_+ + \hat p_-) = \frac{a^2 - \beta^2}{\beta(1 - a^2)}\,\hat\beta
+ \frac{a}{\gamma(1 - a^2)}\,\mathbf n_\perp ,\\
\tfrac12(\hat p_+ - \hat p_-) = \frac{(a/\gamma\beta)\,\hat\beta + \mathbf n_\perp}{\gamma(1 - a^2)} .
\end{gathered}
\end{equation}
For the pixel the body moves with velocity $\mathbf v = -c\boldsymbol\beta$.
Transforming its worldline to the pixel's frame, at the instant of the reading
it is at $\mathbf r = R_*[(a/\gamma\beta)\,\hat\beta + \mathbf n_\perp]$, at the
distance $r = R_*(1 - a^2)^{1/2}$. The half difference is therefore
$\hat n/\gamma(1 - a^2)^{1/2}$, with $\hat n = \mathbf r/r$: it lies along the
line to where the body is now. Removing from $\mathbf v/c$ its part along
$\hat n$ leaves exactly the half sum, which is Eq.~\eqref{eq:star-velocity}; and
since $\hat p_\pm$ are unit vectors, the half difference has the length
$(1 - v_\perp^2/c^2)^{1/2}$. The same $\mathbf r$ gives
$R_*^2 = \gamma^2(r^2 - |\mathbf v\times\mathbf r|^2/c^2)$, the distance used in
Eq.~\eqref{eq:moving-state}.

\paragraph{The count of waves.} In the coordinate $z$ of Eq.~\eqref{eq:stars}
the $2s + 1$ independent components of a reading of $N$ waves are, up to a fixed
linear map, the moments $y_j = \sum_a c_a z_a^j$, $j = 0, \dots, 2s$. Let
$p(z) = \prod_a (z - z_a) = \sum_{k=0}^{N} p_k z^k$, with $p_N = 1$. Then
\begin{equation}\label{eq:proof-prony}
\begin{gathered}
\sum_{k=0}^{N} p_k\,y_{j+k} = \sum_a c_a z_a^j\,p(z_a) = 0,\\
j = 0, \dots, 2s - N,
\end{gathered}
\end{equation}
in every snapshot, whatever the amplitudes: $L(2s - N + 1)$ linear equations for
the $N$ unknown coefficients of $p$. They fix $p$, and with it the directions,
when $L(2s - N + 1) \ge N$ and the stacked matrix of the $y_{j+k}$ has rank $N$;
the amplitudes then follow from a linear system. The first condition is
Eq.~\eqref{eq:wave-count}. No method does better, because $N$ waves have $N$
directions and $LN$ amplitudes, $N(L + 1)$ complex unknowns, against the
$L(2s + 1)$ complex numbers recorded. The second condition is what
``generically'' means there.

\paragraph{The moments and the weight.} Let a body be $N$ masses $m_a$ at
different places $\mathbf x_a$, with momenta $\mathbf p_a$ and the energy
$H = \sum_a p_a^2/2m_a + V(\mathbf x_1, \dots, \mathbf x_N)$. First, the
gradients of harmonic functions at the $N$ places take every value in
$\mathbb R^{3N}$. If they did not, there would be vectors $\mathbf w_a$, not
all zero, with $\sum_a\mathbf w_a\cdot\nabla g(\mathbf x_a) = 0$ for every $g$
harmonic in the body. Take $g = 1/|\mathbf x - \mathbf y|$ with $\mathbf y$
outside it. The sum is then the potential at $\mathbf y$ of dipoles
$\mathbf w_a$ set at the $\mathbf x_a$. It would vanish everywhere outside,
and so, being harmonic wherever there is no dipole, everywhere else; but the
potential of a dipole is unbounded at its place unless the dipole is zero. So
every $\mathbf w_a = 0$. Now let a function $F$ of the places and momenta have
a vanishing Poisson bracket with every harmonic moment,
$\{F, Q_h\} = -\sum_a m_a\nabla h(\mathbf x_a)\cdot\partial F/\partial\mathbf p_a = 0$.
By the first step every $\partial F/\partial\mathbf p_a$ vanishes, and $F$
depends on the places alone. If its bracket with the energy vanishes too,
$\{F, H\} = \sum_a(\mathbf p_a/m_a)\cdot\partial F/\partial\mathbf x_a = 0$
for all momenta, then $F$ is a constant. The same first step gives the momenta
from the impulses of Eq.~\eqref{eq:push}: its odd part is
$\sum_a\mathbf p_a\cdot\nabla g(\mathbf x_a)$, and $3N$ suitable $g$ make of
these a system of full rank for the $\mathbf p_a$.

\paragraph{The reach of a tide of given degree.} Let $h$ and $g$ be harmonic
polynomials. Every derivative of a harmonic function is harmonic, so
$\nabla^2(\nabla h\cdot\nabla g) = 2\,\partial_i\partial_jh\,\partial_i\partial_jg$,
a sum of products of the same kind, and $m$ such steps give
Eq.~\eqref{eq:ladder-identity}. If $g$ has degree $m$ or less its derivatives
of order $m + 1$ vanish, and so does $\nabla^{2m}(\nabla h\cdot\nabla g)$:
nothing outside Eq.~\eqref{eq:ladder} is reached. For the converse it is
enough to use complex combinations. Let $\mathbf a$ and $\mathbf b$ be complex
vectors with $\mathbf a\cdot\mathbf a = \mathbf b\cdot\mathbf b = 0$, so that
every power of $\mathbf a\cdot\mathbf x$ and of $\mathbf b\cdot\mathbf x$ is
harmonic. Then
\begin{equation}\label{eq:proof-ladder}
\begin{aligned}
&\nabla(\mathbf a\cdot\mathbf x)^p\cdot\nabla(\mathbf b\cdot\mathbf x)^q\\
&\quad= pq\,(\mathbf a\cdot\mathbf b)\,(\mathbf a\cdot\mathbf x)^{p-1}(\mathbf b\cdot\mathbf x)^{q-1},\\
&\nabla^2\bigl[(\mathbf a\cdot\mathbf x)^p(\mathbf b\cdot\mathbf x)^q\bigr]\\
&\quad= 2pq\,(\mathbf a\cdot\mathbf b)\,(\mathbf a\cdot\mathbf x)^{p-1}(\mathbf b\cdot\mathbf x)^{q-1}.
\end{aligned}
\end{equation}
Take $q = j + 1$ and $p = \ell + j + 1$, with $j < m$. The product of the
gradients is a multiple of
$(\mathbf a\cdot\mathbf x)^{\ell+j}(\mathbf b\cdot\mathbf x)^{j}$, and $j$
Laplacians take it to a multiple of
$(\mathbf a\cdot\mathbf b)^{j+1}(\mathbf a\cdot\mathbf x)^\ell$ that is not zero
when $\mathbf a\cdot\mathbf b$ is not. The polynomials
$(\mathbf a\cdot\mathbf x)^\ell$ span the harmonic polynomials of degree $\ell$. So
for every harmonic $H$ of degree $\ell$ and every $j < m$ there is a combination
$S$ of products $\nabla h\cdot\nabla g$, with $g$ of degree $j + 1$, for which
$\nabla^{2j}S = H$. Now let $P$ be a homogeneous polynomial with
$\nabla^{2(j+1)}P = 0$. Then $\nabla^{2j}P$ is harmonic, there is such an $S$
with the same $\nabla^{2j}$, and $P - S$ satisfies $\nabla^{2j}(P - S) = 0$.
Repeating the step lowers $j$ to zero and leaves a harmonic polynomial, which
a reading at one time holds.

\paragraph{What the passes of a mass determine.} Write the points $\mathbf s$
and $\mathbf b$ of the plane across the path as complex numbers $z$ and $b$.
For $|b| > |z|$,
$1/|b - z|^2 = \sum_{p,q\ge0}z^p\bar z^q/b^{p+1}\bar b^{q+1}$, so that the
integral of Eq.~\eqref{eq:pass} is $\sum_{p,q}m_{pq}/b^{p+1}\bar b^{q+1}$ with
$m_{pq} = \int z^p\bar z^q\,\Sigma\,\dd^2z$. The term $(p, q)$ varies as
$|b|^{-(p+q+2)}e^{i(q-p)\varphi}$, with $\varphi$ the angle of $b$, and no two
terms share both the power and the angular frequency. Its values on an annulus
of impact points around the body therefore give every $m_{pq}$: all the
polynomial moments of $\Sigma$, which fix a distribution of bounded support;
the integral is a constant times the logarithm of the exponential transform of
$\Sigma$ scaled to at most one, whose
values outside the support are known to determine it
\cite{GustafssonPutinar2017}.
The Fourier transform of $\Sigma$ for a path along $\hat n$ is that of $\rho$ on
the plane $\mathbf k\cdot\hat n = 0$, and every $\mathbf k$ is perpendicular to
some $\hat n$ of a given great circle. The momentum given to the body is
$C\sum_q m_{0q}/\bar b^{q+1}$, which holds only the moments against the powers
of $\bar z$, the harmonic ones. For a mass held at the point $\mathbf y$, at
the angle $\vartheta$ from $\mathbf x$,
$|\mathbf x - \mathbf y|^{-4} = \sum_n C^{(2)}_n(\cos\vartheta)\,|\mathbf x|^n/|\mathbf y|^{n+4}$,
and the Gegenbauer polynomial $C^{(2)}_n$ is a sum, with positive
coefficients, of every Legendre polynomial of its parity up to the degree $n$;
the values at points outside the body therefore give every moment
$\int\rho\,r^{\ell+2j}Y_\ell\,\dd V$.

\paragraph{The energy given by an impulsive wave.} The wave is the metric
$\dd s^2 = -\dd u\,\dd v + H(\mathbf x_\perp)\,\delta(u)\,\dd u^2 + \dd\mathbf x_\perp^2$,
with $u = ct - z$ and $v = ct + z$, a solution of Einstein's equations in
vacuum when $H$ is harmonic across the front. It does not contain $v$, so a
free particle keeps $q = E/c - p_z$, the $E - cp_z$ of
Section~\ref{sec:second-order} divided by $c$, and $u$ advances uniformly along its
path. Across the front the geodesic obeys
$\ddot{\mathbf x}_\perp = \tfrac12\nabla H\,\delta(u)\,\dot u^2$, which gives
the particle the momentum $\tfrac12q\nabla H$ at $u = 0$. Its energy follows
from $(E/c - p_z)(E/c + p_z) = m^2c^2 + p_\perp^2$, in which the first factor
is unchanged:
\begin{equation}\label{eq:proof-shock}
\Delta E = \frac{c}{2q}\Bigl(\bigl|\mathbf p_\perp + \tfrac12q\nabla H\bigr|^2
- p_\perp^2\Bigr) ,
\end{equation}
which is Eq.~\eqref{eq:shock}. Reversing $H$ reverses its first term and
keeps its second, and the sum over the particles of a body is
Eq.~\eqref{eq:shock-even}, with
$\mathcal N = c\sum_a q_a\,\delta^2(\mathbf x_\perp - \mathbf x_a)$. For the rest mass
$\mathcal M$ of the body let $Q = \sum_a q_a$, and let $\mathrm{Var}$ be the
variance over its particles with the weights $q_a/Q$. Then
\begin{equation}\label{eq:proof-mass}
\begin{aligned}
\mathcal M^2c^2 &= Q\sum_a\bigl(E_a/c + p_{za}\bigr)
- \Bigl|\sum_a\mathbf p_{\perp a}\Bigr|^2\\
&= Q\sum_a\frac{m_a^2c^2}{q_a}
+ Q^2\,\mathrm{Var}\bigl(\mathbf p_\perp/q\bigr) ,
\end{aligned}
\end{equation}
and the wave adds $\tfrac12\nabla H$ to $\mathbf p_\perp/q$ at each particle.
Hence
$\mathcal M_+^2 + \mathcal M_-^2 - 2\mathcal M_0^2 = Q^2\,\mathrm{Var}(\nabla H)/2c^2$,
which is not negative, and vanishes for a uniform $\nabla H$, which moves a
body without heating it. One wave alone can lower the mass. Two equal masses
flying apart with $p = \tfrac34mc$, across the direction of the wave, have the
rest mass $2.5\,m$ together, and the wave whose $\nabla H$ at each is
$-2\mathbf p_\perp/q$ stops their motion apart and leaves $2\,m$, moving
together along $-z$ at $0.22\,c$.

 \section{Fitting a finite work record}\label{app:gcrecord}

At fixed $m$ and $\mathcal C$ the optima give points $(x_j,\tau_j)$ on
the clock curve of Eq.~\eqref{gcwork:comparison}. Use the notation
of Section~\ref{sec:camera-record}. A strict record is one made by
a profile with $Y(0)=0$, $Y'(0)=1$ and $Y''(x)=x h(x)$ for smooth
$h>0$ on $[0,1]$. We prove the test in Eq.~\eqref{gcrecord:next}
and the area bounds. The data we fit are the increments
\begin{equation}
 D_j(Y)=\int_{x_{j-1}}^{x_j}\frac{\dd t}{3(1-t)Y(t)^{2/3}}
       =\tau_j-\tau_{j-1}.
\end{equation}
Write $J_j=(x_{j-1},x_j)$ and call the bends of
Eq.~\eqref{gcrecord:spline} knots.

\paragraph{Where the curves cross.}
Suppose a fit exists and compare it with any strictly convex
$Y$ giving the same data. The difference $Y-Z_n$ must take
both signs in every $J_j$, since it cannot vanish throughout
an interval and the integrand decreases with $Y$. On each
straight piece of $Z_n$ after a knot there are at most two
zeros. Before the first knot there are none at positive $x$
for even $n$ and at most one for odd $n$, since $Y(x)/x$
increases strictly from one. Thus all $n$ possible zeros are
needed. None can be at a knot, where it would count twice.
The piece starting at $d_i$ has its two zeros in $J_i,J_{i+1}$.
In particular $d_i$ precedes the zero in $J_i$ and follows
the preceding zero if there is one.

The last crossing is upwards. Hence $Y(1)>Z_n(1)$, and
$\tau_Y-\tau_{Z_n}$ is negative after $x_n$. Its derivative
has the sign opposite to $Y-Z_n$. Between successive nodes
the time difference starts and ends at zero with just one
turn. Its sign alternates from interval to interval. Inverting
both clocks and using Eq.~\eqref{gcrecord:prediction} gives
\begin{equation}
 (-1)^{n-j}\big[W_*(T)-W_{Z_n}(T)\big]<0
 \quad(T_j<T<T_{j+1}),
\end{equation}
where $T_0=0$ and $T_{n+1}=\infty$.

\paragraph{Why two fits cannot differ.}
Subtract two candidate splines. The difference is a linear
combination of $n$ ramps $(t-u_j)_+=\max(0,t-u_j)$.
Use the two knots for each index $i$ in increasing order,
inserting an unused knot with zero coefficient in the same
allowed interval if the two coincide. For odd $n$ start
with $u_1=0$. Then $u_j<x_j$ and $u_{j+2}>x_{j-1}$ whenever
defined. Equality of the increments means that integrating
this combination on each $J_i$ gives zero with a positive
weight, the divided difference of $-Y^{-2/3}$ between the two
profiles divided by $3(1-t)$. At zero the only ramp that can
contribute is $t$, leaving an integrable $O(t^{-2/3})$.

For $t_i\in J_i$ the determinant of $[(t_i-u_j)_+]$ is
nonnegative. Write each entry as the integral of the product
of the indicators of $s<t_i$ and $u_j<s$. Expanding and
ordering the integration variables gives the integral of the
product of the two step determinants. Each is zero or one,
and both are one when
\begin{equation}
 \max(t_{j-1},u_j)<s_j<\min(t_j,u_{j+1}),
\end{equation}
with $t_0=0$, $u_{n+1}=\infty$. There is an open set of
choices in the intervals $J_i$ with $u_i<t_i$ and, where
defined, $t_i<u_{i+2}$. For these choices all the displayed
intervals have positive length. Integrating the determinant
row by row with the positive weight therefore gives a strictly
positive determinant. All coefficients of the difference vanish.

\paragraph{Adjusting the knots.}
Varying $d_i$ and $b_i$ supplies a step and a ramp starting
at $d_i$, since $b_i>0$. By a change of basis we can vary
the affine function independently on each piece after a knot.
For odd $n$ we can also vary the coefficient of $t$ on the
initial piece. In this basis use the columns $1,t$ restricted
to each successive piece, preceded in the odd case by the
initial column. For ordered points the evaluation determinant
vanishes unless each pair receives two points and the initial column,
if present, receives one. In that case it is a product of positive
point differences and the possible initial value. These
placements have positive volume. For the pair $i,i+1$ take
$t_i$ after $d_i$ and $t_{i+1}$ before the next knot, which
lies beyond $x_i$ if present. Integrating the rows with weight
$2Z_n^{-5/3}/[9(1-t)]$ gives the Jacobian of the negative
increments. It is nonsingular.

\paragraph{Existence and sharpness.}
First smooth an allowed spline. Start at slope one and replace
each interior jump by a smooth nonnegative bump in $Y''$ of
the same mass, centered at its knot. Put the mass $a$, if
present, in $(\epsilon,2\epsilon)$. Shrink all widths to zero
and add $\epsilon^2 x^3$ to the profile. This makes $Y''/x$
smooth and strictly positive. The increments and their first
parameter derivatives converge locally uniformly to those of
the spline. Near zero the initial ramp and its weight derivative
are bounded by a constant times $t$. Elsewhere the derivatives
are bounded and converge off the shrinking layers. Write $D_\epsilon$
for the smoothed increment map, $D$ for the target vector
and $A$ for the Jacobian of the unsmoothed increments with
respect to the spline parameters $p$ at the fit.
For small $\epsilon$ the iteration
$p\mapsto p-A^{-1}(D_\epsilon(p)-D)$ contracts a small closed
ball about the fit into itself. All readings can
be restored exactly with parameter changes tending to zero.
The profiles converge uniformly, so the area and the work at
every fixed positive duration approach the fitted values.
Section~\ref{sec:work-camera} realizes these smooth profiles
by varying the scalar potential.

Join one such smooth realization to the desired strict profile
by linear interpolation. Along this path the set admitting a
fit is nonempty and open by the Jacobian. It is closed as well.
A diverging slope increment would send the spline to infinity
at every $t\in J_n$, since all knots are below $x_{n-1}$.
By dominated convergence $D_n$ would tend to zero, impossible
on this path. Take a convergent subsequence of the parameters.
Its limiting spline fits by continuity. Loss of a weight,
merging knots or moving a knot to zero reduces the maximum
zero count. The crossing locations proved above force all
the strict knot inequalities. Thus the fit reaches the desired
record.

Since a strict profile lies above $x$, the first time is less
than $S(x_1)$. The last crossing for each nonempty prefix
then proves necessity of Eq.~\eqref{gcrecord:next}.
Conversely, suppose these tests pass. Smooth the fitted prefix
at fixed data closely enough that its time at $x_j$ exceeds
$\tau_j$. For an empty prefix use $Y=x+\epsilon^2 x^3$.
Add to $Y''/x$ a multiple of a smooth function zero through
$x_{j-1}$ and positive thereafter. The next increment decreases
continuously to zero, so the new datum can be matched. This
proves sufficiency by induction. For a merely convex competitor
matching a strict record add $\epsilon x^3$ to the competitor
and refit its perturbed increments using the local inverse.
Passing to the limit gives the weak area and work inequalities.

\paragraph{Fixing the endpoint.}
Put $H_0=Z_n(1)$ and $S_0=Z_n'(1)$. A nonconstant regular
neutral scalar profile has no affine interval in $Y$.
Indeed $Y''=3Y|\phi_x|^2/4$ would force a constant field there,
and uniqueness of the interior field equations extends that
solution. A constant field is excluded by the strict data.
Thus $H=Y(1)>H_0$. Every such height can be realized by
smoothing $Z_n$ at fixed readings and then increasing $Y''$
beyond $x_n$.

Fit $Z_{n+1}$ using $x_{n+1}=1$ and the value $H$ in place
of the last time. The preceding proofs apply with $t_{n+1}=1$
fixed and no integration of the last row. The final pair uses
a point in $J_n$ after the last knot and the endpoint. In the
continuation argument all weights are bounded by the height
and the fact that every knot lies below $x_n$. The last affine
piece contains the final interior crossing and the zero at one.
Strict convexity makes $Y-Z_{n+1}$ negative between them, so
$Y'(1)>M(H)=Z_{n+1}'(1)$.
Smoothing and retuning now preserve the height as well as the
readings, with terminal slopes converging to $M(H)$.

At fixed increments, $M'(H)$ is the ratio of two Jacobian
determinants, replacing the last evaluation row by a slope
row in the numerator. In the local basis each nonzero
determinant in the integral changes its last factor from
$1-t_n$ to one. All other placements give zero in both determinants.
The ratio is therefore a positive weighted
average of $1/(1-t_n)$, giving
\begin{equation}
 \frac{1}{1-x_{n-1}}<M'(H)<\frac{1}{1-x_n}.
\end{equation}
The upward crossing against $Z_n$ gives $M(H)\ge S_0$ by
smooth approximation. Conversely smoothing $Z_n$ at fixed
readings gives heights tending to $H_0$ from above and
slopes tending to $S_0$. Each slope exceeds $M$ at its height.
Hence $M(H)$ increases from $S_0$.

For any desired slope $S_1>M(H)$ first realize $H-\delta>H_0$
with slope $s_0<M(H)$ by smoothing its endpoint fit. Add to
$Y''$ a symmetric bump of mass $S_1-s_0$ centered at
$1-\delta/(S_1-s_0)$. For
$\delta<(1-x_n)(S_1-M(H))$ its support can lie in $(x_n,1)$.
This raises the height by exactly $\delta$ without changing
any reading. Thus $HM(H)$ increases continuously from $H_0 S_0$
to infinity and the slope $Q/H$ is attainable exactly when
$HM(H)<Q$. Equation~\eqref{gcrecord:trace} now gives
Eq.~\eqref{gcrecord:interval} for either an upper bound or
an exact value of the curvature datum.
 \section{Checks on the thermal shear tests}\label{app:gcthermal}

\paragraph{From two frequencies to one pulse.}
The pulse in Section~\ref{sec:camera-thermal} has rate
$q(t)=c(e^{-\ell t}-e^{-kt})$ for $t\ge0$, zero before,
where $c=\ell k/(k-\ell)$. Reversing a rate leaves its work
unchanged by the even and odd decomposition leading to
Eq.~\eqref{gcwork:middle}. Run the reversed pulse up to $t=0$.
Its retarded solution is
\begin{equation}
 h=c\left(e^{\ell t}h_\ell/\ell-e^{kt}h_k/k\right),
\end{equation}
since the growing exponentials obey Eq.~\eqref{gcthermal:string}
in depth. One can first switch on the rate smoothly over a unit
interval ending at $-L$. At $-L$ the missing tails give a sum of
two translated disturbances with amplitudes $O(e^{-\ell L})$.
Their energy is finite since the boundary rates now agree.
The boundary displacement difference stays constant thereafter,
so this error energy is conserved and tends to zero.

In Eq.~\eqref{gcwork:final} change variables to $I$ and expand
the squares. The cross integral for frequencies $v,w$ is
\begin{equation}
\begin{aligned}
 J_{vw}&=\int_\epsilon^\infty
 \left(Ah_vh_w+\frac{D_v D_w}{vw}\right)\dd I\\
 &=\left.\frac{D_v h_w/v+D_w h_v/w}{v+w}\right|_\epsilon .
\end{aligned}
\end{equation}
This follows by differentiation. The final energy is
$\mathcal C c^2(J_{\ell\ell}-2J_{\ell k}+J_{kk})/2$ in the
limit. Since $A=O(I^{-4/3})$, integrating the mode equation
from infinity gives $D_v=O(I^{-1/3})$, then $1-h_v=O(I^{2/3})$.
Replacing $h_v$ by one on the last line therefore costs
$O(\epsilon^{1/3})$. The divergent terms cancel, giving
\begin{equation}\label{gcapp:filter}
 W_{ij}=\frac{\mathcal C\ell^2k^2}{2(k^2-\ell^2)}
             \mathcal E_A(\ell,k) .
\end{equation}
Here $\ell=i\kappa$, $k=j\kappa$. The constant-area comparison
at $i=1,j=2$ gives $6W_{12}\ge\Theta s$ under the area law.
Combining the pairs $(1,2)$ and $(2,3)$ cancels the static term,
\begin{equation}
 W_{23}-W_{12}=\tfrac{44}{15}\mathcal C\kappa^3
                   +\tfrac{2}{15}\mathfrak B .
\end{equation}
The first term comes from the vacuum response.

Truncating and normalizing one exponential at $L_v$ acts on
the convolution by $(1-rT_{L_v})/(1-r)$, with $T_L$ a delay
and $r=e^{-vL_v}$. A delay preserves the work norm. The reverse
triangle inequality bounds the norm ratio below by one and the
triangle inequality bounds it above by $(1+r)/(1-r)$. Use both
factors with $vL_v=12$ and square to get
$W_{ij}\le W^L_{ij}\le\rho W_{ij}$. This proves
Eq.~\eqref{gcthermal:finite}.

\paragraph{The interval at fixed temperature.}
In Fig.~\ref{fig:gcthermal}(a) take $m=1$ and $\chi=0$.
Write $y=u^3$, $g(y)=u_z=a$, $H=\mathcal R^{-3/2}$ and
$\beta=2\kappa\mathcal R/3$. Then $\dd y/\dd I=3g$ and
$g_y=-2P/3$ increases from $-1$ to $-\beta$. Consequently
\begin{equation}
 \max\{1-y,\beta(H-y)\}\le g(y)\le 1-y/H .
\end{equation}
For $H>1$ one needs $\beta H<1$, hence
$(2\kappa/3)^2<\mathcal R<1$. The larger speed gives
larger $y$ at fixed $I$, hence smaller $A$ and smaller response
by Eq.~\eqref{gcthermal:wronskian}. Both comparison speeds
decrease as $\mathcal R$ increases, strictly on part of their
domains. Thus the two limiting responses increase. Neither
extremizing speed is smooth with the required endpoint slopes.

To approach them, sample the lower speed on an equally spaced
grid of $N+1$ points and use these values as the coefficients
in the degree-$N$ Bernstein basis on $[0,H]$. For the second
polygon replace the segments between the first and last interior
points by a straight line. The polynomials are decreasing and
convex by the signs of the first and second differences. Both
have the exact endpoint slopes for large $N$ and converge to
the two respective bounds. The cutoff estimates above and
$h_v\le e^{-v R_h^2 I}$ give continuity of the response by the
Wronskian. Mixing the polygons therefore fills the open interval.
For the charged reading with no extra static variance, numerical
inversion gives endpoints near $0.511970$ and $0.723783$.
At $N=128$, tangent-polygon weights about $0.93147$ and $0.10071$
give the examples at $\mathcal R=0.53$ and $0.70$.

\paragraph{Changing the lapse.}
Here is why the high-frequency subtraction can still bound
the mass. First take $\chi=0$. Then
$u=z-mz^4/4+O(z^5)$ and $h_v=1-v^2 z^2/2+h_3 z^3+O(z^4)$.
The boundary Wronskian $\psi_z\psi_0-\psi\psi_{0,z}$ tends to
$3h_3-v^3+3m/4$ and vanishes at the horizon. This gives
Eq.~\eqref{gcthermal:positive} since $3\mathcal C h_3$ is the
finite dynamical response. The positive integral goes to zero
as $v\to\infty$, dominated by $(2/z^2-V)/(uz)$, integrable
at both ends since $2/z^2-V=O(z^2)$ at zero. For $v=0$
the regular mode has $h_3=0$. As $v\downarrow0$,
\begin{equation}
 1-h_v(I)=v^2\int_0^\infty\min(I,J)A(J)h_v(J)\,\dd J=O_I(v)
\end{equation}
by the exponential bound. The static Wronskian and dominated
convergence therefore give $s_1(0^+)=3/4$. Thus $s_1$ in
Section~\ref{sec:camera-thermal} decreases from $3/4$ to zero.

When $\chi=o(u^3)$, $u_z=1-mu^3+o(u^3)$ gives
$I=u^3/3+mu^6/6+o(u^6)$. Consequently $0\le A_{\rm S}-A
=o(I^{-1/3})$ near zero. The Wronskian at just one frequency
now converges and gives
\begin{equation}
 \frac{\mathfrak S(v)/\mathcal C-m s_1(v/m^{1/3})}{v^2}
   =\int_0^\infty(A_{\rm S}-A)h_{v,\rm S}h_v\,\dd I .
\end{equation}
Indeed the reference term follows by scaling, and the integral
times $v^2$ vanishes at high frequency. To see the latter,
put $t=(3I)^{1/3}$. Since $A_{\rm S}\ge t^{-4}$, comparison
gives $h_{v,\rm S}\le(1+vt)e^{-vt}$. Rescale $t$ by $1/v$
and use $h_v\le1$. The reference term increases from zero to
infinity with mass.

For sharpness choose any smaller mass than the ceiling and
fix $0<\mathcal R<1$ small enough that
$\beta=2\kappa\mathcal R/(3m^{1/3})<1$. Use $\sigma=3mI$.
Let $\alpha=2P/(3m)$ decrease smoothly from one to $\beta$
on $[L,L+1]$, constant on either side. Set
\begin{equation}
\begin{aligned}
 a&=\exp\left(-\int_0^\sigma\alpha(\sigma')\,\dd\sigma'\right),
 &H_b&=\int_0^\infty a\,\dd\sigma,\\
 e^\chi&=1+\frac{(H-H_b)b}{\int_0^\infty ba\,\dd\sigma},
 &\frac{\dd Y}{\dd\sigma}&=a e^\chi .
\end{aligned}
\end{equation}
Here $Y(0)=0$, $H=\mathcal R^{-3/2}$ and $b$ is a smooth
nondecreasing step, zero near zero and one eventually. For large
$L$, $H_b\to1$ so both focusing inequalities hold.
The height is $H$ and the tail $H-Y=e^{\chi_h}a/\beta$
gives a simple horizon with the required $\kappa$.
As $L\to\infty$ a step sent to infinity yields the reference
on every fixed depth interval. Its excess response tends to zero
by the exponential bound. A step shrunk towards zero instead
gives $Y\to Hx$ at every positive depth. Since
$h_v\ge h_{v,\rm S}$, the integral only decreases
when we replace the product by $h_{v,\rm S}^2$. Its limiting
integrand diverges as $(1-\mathcal R^2)A_{\rm S}$ near zero,
so Fatou's lemma gives unbounded readings. At finite $L$
both steps vanish in a common boundary neighborhood.
Interpolating the steps attains the prescribed reading by continuity.
This construction assumes the shear law and allows the matter
to vary.

The same early and late steps give $A\to\mathcal R^2 A_{\rm S}$
and $A\to A_{\rm S}$, respectively, at each positive depth.
The modes converge by comparison and the integrated mode equation.
In Eq.~\eqref{gcthermal:wronskian} the integrand is uniformly
$O(I^{-2/3})$ near zero by comparison with the reference modes,
and the tail decays exponentially. Interpolation therefore fills
the strict interval in Eq.~\eqref{gcthermal:bounds} for fixed
$m,\kappa,\mathcal R$ with $0<\mathcal R<1$ and $\beta<1$.
Equality on the left would require $Y=xY(1)$, incompatible with
$Y'(0)=1$. Equality on the right would require $Y=x$, incompatible
with the prescribed height.

\paragraph{A single Dirac field.}
At unit temperature take Hamiltonian
$\boldsymbol\sigma\cdot{\bf q}$ and $f(q)=(e^q+1)^{-1}$.
The pressure is $\pi^{-1}\int_0^\infty q\log(1+e^{-q})\,\dd q$.
The shear vertex $(q_X\sigma_Y+q_Y\sigma_X)/2$ has angular
mean square $q^2/8$ for each diagonal and each interband
matrix element. For example the diagonal element in the upper
band is $q_Xq_Y/q$ and the square of the full matrix is
$q^2/4$ times the identity. Summing the transitions across
the gap $2q$ and the two occupation variances gives, up to
contacts, at $\nu_n=2\pi n$,
\begin{equation}
 G_n=\int_0^\infty\frac{q^3\,\dd q}{16\pi}
 \left[\frac{4q\tanh(q/2)}{4q^2+\nu_n^2}
              +2f(1-f)\delta_{n0}\right].
\end{equation}
Dividing the vacuum integrand leaves the finite part
$|\nu_n|^3/256$. Subtracting it gives
Eq.~\eqref{gcthermal:dirac} at positive frequencies.
For $\ell=4\pi$, $k=6\pi$ let
$J(y)=[(1+4y/\ell^2)(1+4y/k^2)]^{-1}$. Including the static
term gives
\begin{equation}
 \mathcal E_{23}=2\pi+\frac{5}{9\pi^3}
 \left[9\zeta(3)-2\int_0^\infty q^2 fJ(q^2)\,\dd q\right].
\end{equation}
The measure $q^2 f\,\dd q$ has mass $3\zeta(3)/2$ and mean
$q^2$ equal to $15\zeta(5)/\zeta(3)<15$. The convex decreasing
$J$ has mean above $J(15)>3/5$. Thus
$\mathcal E_{23}<2\pi+4\zeta(3)/\pi^3<6.439$, stronger than
the cutoff in Fig.~\ref{fig:gcthermal}(b).

Let $\mathcal D$ be Eq.~\eqref{gcthermal:dynamic}. Combining
the positive harmonics gives
\begin{equation}
 \mathcal D=-\frac{44\pi}{5}+192\pi\int_0^\infty
 \frac{q^4f\,\dd q}{\prod_{j=1}^3(q^2+j^2\pi^2)} .
\end{equation}
Keeping only $2\le q\le4$, with $f>1/56$ and denominator
below $26\cdot56\cdot106$, gives $\mathcal D>-27.637$.

For the real-time check, sum the same transitions for the work
in excess of the equilibrium free energy. A pair with population
difference $\delta p$, gap $\omega>0$ and integrated shear
matrix element $O_{ab}$ has weight
$\dd M=\delta p\,|O_{ab}|^2/\omega$ per unit area.
Its correlation and work contributions are respectively
$2\omega^2\dd M/(\omega^2+v^2)$ and
$|\widehat q(\omega)|^2\dd M$, now using $q$ for the rate.
Indeed the first-order transition amplitude in the instantaneous
basis has magnitude $|O_{ab}\widehat q(\omega)|/\omega$.
Diagonal shifts add half the static variance for a unit change
in strain by the second derivative of the equilibrium free energy.
Thus $\dd M/\mathcal C=\omega^2\tanh(\omega/4)\dd\omega/\pi$,
and the extra work divided by $\mathcal C$ is $72\zeta(3)/\pi$.
It cancels in the uncut difference. Each continuous contribution
is bounded by its vacuum value. In units $\mathcal C\kappa^3$
the vacuum works are $2/3,18/5$, so the uncut sum even with
both static terms is below five. Cutting the factors increases
the left side of Eq.~\eqref{gcthermal:finite} over the uncut
difference by at most $5(\rho-1)<0.00025$. But
$\mathfrak B/(\mathcal C\kappa^3)=-5\mathcal D/\kappa-22<-0.007$.
The deficit exceeds $2(0.007)/15$ before cutting, so the test
still fails.

\paragraph{Checking the gravitational cutoffs.}
For Schwarzschild put $r=m^{1/3}u$, $w=v/m^{1/3}$ and
$B_w=D_v/(m^{1/3}v^2h_v)-1/r$. Differentiating gives
\begin{equation}
 (1-r^3)B_w'=w^2(1+rB_w)^2-r,\quad B_w(1)=1/w-1 .
\end{equation}
The response is $m^{1/3}$ times the difference of the two
$B_w(0)$ values. The accompanying \texttt{thermal.py} uses
rational polynomials $p$ with the exact endpoint and $1+rp>0$.
For their residual $R=(1-r^3)p'-w^2(1+rp)^2+r$,
\begin{equation}
 |B_w(0)-p(0)|\le\sup_{0\le r<1}|R/(1-r)| .
\end{equation}
Indeed the coefficient of $B_w-p$ after subtraction is
nonnegative since $1+rB_w>0$. Propagation backwards therefore
contracts the error. The remaining denominator $1+r+r^2$
is at least one. The program bounds the polynomial after exact
division by $1-r$ using Bernstein coefficients on subintervals.

For $w=3/2,3,9/2$ write $b_1,b_2,b_3$ for these boundary
values. Outward enclosures are
\begin{equation}
\begin{aligned}
 -1.224832&<b_1<-1.224831,\\
 -2.920602&<b_2<-2.920599,\\
 -4.463694&<b_3<-4.463526 .
\end{aligned}
\end{equation}
They give the Schwarzschild contrast
$(-5b_1+32b_2-27b_3)/(3/2)-22$ between $0.120$ and $0.124$.
For the Dirac proposal $m=192\zeta(3)/\pi$, with
$\mathcal R\kappa/m^{1/3}=3/2$. Thus the required lower comparison
for $\mathcal E_{23}$ is
$108\zeta(3)(b_2-b_3)/\pi^3>6.459$.
At fixed $I$, $A_{\rm S}$ increases with $m$ since
$m/(1-e^{-3mI})$ does. For an upper comparison on the first pair
we can therefore raise the reference mass to $(4\pi/3)^3$,
giving $(4\pi/3)(b_1-b_2)<7.11$. Before any static addition this
forces $\mathcal D<7.11-(27/5)6.459<-27.642$.

\paragraph{The vector model at high harmonics.}
For one real component the two shear contractions average to
$q^4/4$. The frequency sum for a positive external harmonic
gives $\coth(E/2)/[E(4E^2+v^2)]$, with $E^2=q^2+\mu^2$
in the leading large-$N$ theory~\cite{GCRom}.
The radial measure is $E\,\dd E/(2\pi)$, giving the vacuum
coefficient $1/512$. At $\mu_c=2\log[(1+\sqrt5)/2]$ the
weight $L_{\mu_c}$ is negative even for $E\ge\mu_c$, since
\begin{equation}
 E^2(1-\sqrt{\tanh(E/2)})
 \le\frac{8e^{-2}}{1+\sqrt{\tanh(\mu_c/2)}}<\mu_c^2
\end{equation}
by maximizing $E^2e^{-E}$. The endpoint integrands bound all
intermediate ones, so the contrast is continuous.

Call the rational kernel in Eq.~\eqref{gcthermal:vector}
$K_v$, including $120v^4$ in its numerator. Partial fractions
with weights $5,-8,3$ give
$\int_0^\infty K_v\,\dd E=\pi/(2v)$ and
$\int_0^\infty E^2 K_v\,\dd E=\pi v/8$.
In $L_\mu=-2\mu^2E^2+\mu^4+R_\mu$, the remainder above
threshold is $2(E^2-\mu^2)^2/(e^E-1)$ and below it is
$-(\mu^2-E^2)^2$. Its absolute integral is bounded uniformly
for $0\le\mu\le\mu_c$. Since $v^2K_v\le10/3$,
\begin{equation}
 \mathfrak B_n/\mathcal C=-16\mu^2v+32\mu^4/v+O(v^{-2}) .
\end{equation}
Hence every fixed positive mass eventually fails the test.
For the comparison with stable neutral solutions,
\texttt{thermal.py} bounds the free scalar contrast at $n=1$
by integrating $E^4$ exactly on quarter-unit intervals up to
$48$, bounding the decreasing kernel and Bose factor at each
left endpoint. At zero use $1/(e^E-1)\le1/E$, and past $48$
use $2e^{-E}$ as an upper bound. This gives the normalized
upper limit $0.102$.
 \section{Why the scalar waves have one cone}\label{app:gccone}

We prove the converse used in Section~\ref{sec:wave-camera} for
three coordinates and eight fields. The field values are held fixed.
Suppose $L$ is $C^2$ on a connected open set of gradients containing
zero. Require Eq.~\eqref{gccone:one} at every gradient, with
$P_0(X)=-(X^\top\eta X)\mathbf 1_8$, and local invariance under
the connected proper Lorentz group acting on the row index. We
show that the only freedom beyond Eq.~\eqref{gccone:dbi} is an
additive constant and a linear combination of three-row minors.

\paragraph{The compatibility equations.}
Write $Xu$ for $Xu^\top$, a rank-one gradient variation. For a
symmetric $j$-linear form $T$ on matrices, let $\pi_j T$ record
all values $T(Xu,Xv,Z_3,\ldots,Z_j)$. Thus $P=\pi_2 D^2 L$
and $D^iP=\pi_{i+2}D^{i+2}L$. Regard $P$ as a matrix with
six rows for the quadratic coefficients in $X$ and 36 columns
for the symmetric field pairs. Denote its two-by-two minors by
$\mathcal F(P)$. The common cone requires $\mathcal F(P)=0$.

At $P=G\otimes M$, with the sign absorbed into the Lorentzian
form $G$, the kernel of $D\mathcal F(P)$ consists of variations
$\dot G\otimes M+G\otimes\dot M$. In bases where only the top
left entry of $P$ is nonzero, the differentiated minors kill all
entries off its first row and column. In particular, at a null
$X$ any such variation is proportional to $M$.

\paragraph{What the null directions imply.}
Temporarily take $L$ smooth. We need an algebraic fact for $j=4,5$.
Suppose that at every nonzero null $X$,
\begin{equation}\label{gccone:nullapp}
 T(Xu,Xv,Z_3,\ldots)=M(u,v)B_X(Z_3,\ldots).
\end{equation}
For each $w$, take a unit $u$ perpendicular to $w$ in $M$.
Interchanging the second and third arguments in
$T(Xu,Xu,Xw,\ldots)$ shows that $B_X(Xw,\ldots)=0$.
Thus a triple with the same null direction vanishes for any
field vectors. Differentiate the identity
$T(Xu,Xu,Xu,\ldots)=0$ along the cone in a direction $Y$
with $G(X,Y)=0$. We obtain $3M(u,u)B_X(Yu,\ldots)=0$.
By symmetry and multilinearity,
\begin{equation}
 B_X(Y_3 w_3,\ldots,Y_j w_j)
 = b_X(w_3,\ldots,w_j)\prod_{i=3}^j G(X,Y_i).
\end{equation}
Take every $Y_i$ equal to a second null direction $Y$ with
$G(X,Y)\ne0$. At order five there are now three copies of $Y$,
so $b_X=0$. At order four, exchanging the two pairs gives
\begin{equation}
 M(u,v)b_X(w,s)=M(w,s)b_Y(u,v).
\end{equation}
It follows that $b_X=\beta M$ with a common coefficient.
Parallel null vectors can be compared through a third direction.

If $b_X=0$ on the cone, then $\pi_j T=0$ everywhere. Indeed the
quadratic in $X$ must have the form $G(X,X)H(u,v\,|\,Z_3,\ldots)$.
Fix the arguments after the third and put $a(Y)=H(u,u\,|\,Yu,\ldots)$.
Polarizing $G(X,X)a(X)$ in its three row slots and comparing the
$(X,X,Y)$ term with $G(X,X)a(Y)$ gives
$G(X,X)a(Y)=G(X,Y)a(X)$. For each non-null $Y$ take a non-null
$X$ orthogonal to it. Thus $a=0$ by continuity. At fixed non-null
$X$ polarize the three field slots in $T(Xu,Xu,Xu,\ldots)=0$.
This gives $H(u,v\,|\,Xw,\ldots)=0$. Such $Xw$ span all the
gradients.

\paragraph{Matching the first derivatives at zero.}
Lorentz invariance gives $DP(0)=0$. Indeed for fixed field vectors
the cubic derivative of $L$ is an invariant trilinear form in the row
vectors. Its value on $(X,X,Y)$ must vanish. For timelike $X$,
rotations fixing $X$ leave only the component of $Y$ along $X$.
The diagonal value at $(X,X,X)$ would be a constant times
$(-X^\top\eta X)^{3/2}$ on the future cone. A cubic polynomial
can equal this there only if the constant vanishes, as one sees
by squaring. Polynomial continuation gives the assertion for all $X$.

Two derivatives of $\mathcal F(P)=0$ now put $D^4L(0)$ under
Eq.~\eqref{gccone:nullapp}. At zero use $G=-\eta$ and
$M=\mathbf 1_8$. The quartic term of Eq.~\eqref{gccone:dbi}
is $\gamma Q$ with
\begin{equation}
 S=p^\top\eta p,\qquad
 Q=\tfrac18\big[2\,\mathrm{tr}(S^2)-(\mathrm{tr}\,S)^2\big].
\end{equation}
On null $X$, its fourth derivative before multiplication by $\gamma$
is $2(u\cdot v)(w\cdot s)\eta(X,Y)\eta(X,Z)$ on
$(Xu,Xv,Yw,Zs)$. Choosing $\gamma=\beta/2$ therefore matches
$P,DP,D^2P$ at zero, by the order-four result.

\paragraph{Why the match persists.}
Differentiate $\mathcal F(P)=0$ three times. The terms other than
$D\mathcal F(P)D^3P$ are sums of products of first and second
derivatives of $P$. The linear map $J$ applying $D\mathcal F(P)$
to the symbol slots on the fixed space $\mathrm{im}\,\pi_5$ is
injective. A kernel element would satisfy Eq.~\eqref{gccone:nullapp}
by tangency and would vanish by the order-five result. In fixed
Euclidean bases $(J^\top J)^{-1}J^\top$ gives a smooth local left
inverse. Hence $D^3P$ is a smooth function of the matched list.
Along any smooth path this gives an ordinary differential equation
for the list, with unique solution.

In particular the symbols agree along a path from zero as long as
$g=\eta+\gamma pp^\top$ is regular. On this part of the path each
diagonal field entry $P_{ii}$, viewed as a three-by-three form,
satisfies $gP_{ii}\propto\mathbf 1_3$. At a first singular point
the product would be zero by continuity. Since $P_{ii}$ stays
invertible by the assumed cone and definite kinetic term, this
would require $g=0$, impossible since $pp^\top$ is positive
semidefinite and $\eta$ indefinite. This proves agreement throughout.

The difference of the two densities is affine on every rank-one line,
in particular separately in each entry. Interpolating on an open box
gives a polynomial. Overlapping boxes give the same polynomial.
For a homogeneous term of degree $j\ge2$ its derivative tensor has
$\pi_jT=0$. Polarizing in $X$ makes its row indices alternating,
and symmetry of the paired slots makes its field indices alternating
as well. These are precisely the minors, as in the theory of null
Lagrangians~\cite{GCNumBall,GCNumOlver}. Lorentz invariance excludes
the one- and two-row terms, since a covector and its dual two-form
have no nonzero invariant. This proves the claim for smooth $L$.

\paragraph{Why two continuous derivatives suffice.}
The equation for the function of the 24 gradient entries is
elliptic in the following sense. Write
$\Phi(H)=\mathcal F(\pi_2 H)$ and freeze $J_*=D\Phi(D^2L(p_*))$.
For every nonzero matrix covector $\xi$,
$J_*(\xi\otimes\xi)\ne0$. Otherwise on every null $X$ the matrix
$(\xi^\top X)(\xi^\top X)^\top$ would be proportional to the
invertible $M$. Its rank is at most one, forcing $\xi^\top X=0$.
The null vectors span the row space.

For $1<q<\infty$ and compactly supported smooth $f$ it follows that
\begin{equation}
 \|D^2 f\|_{L^q}\le C_q\|J_*D^2 f\|_{L^q}.
\end{equation}
Indeed with $b(\xi)=J_*(\xi\otimes\xi)$, each second derivative
is recovered by the multiplier $\xi_i\xi_j b(\xi)^\top/|b(\xi)|^2$,
smooth away from zero and homogeneous of degree zero. Use the
Mihlin theorem~\cite{GCNumRindler} and density. Absorption keeps
the estimate with constant $2C_q$ for variable coefficients within
$1/(2C_q)$ of $J_*$ in uniform operator norm.

For a coordinate difference quotient $\delta_h L$ the coefficient is
the average of $D\Phi$ along the segment between the two Hessians.
Continuity puts it in this range on a small ball for small $h$.
Apply the estimate to a cutoff times $\delta_h L$. The terms with
derivatives on the cutoff are bounded by the local $C^2$ norm.
The uniform bound gives $L\in W^{3,q}_{\rm loc}$ for every such $q$.

Suppose $L\in W^{s,q}_{\rm loc}$ for all these $q$, with $s\ge3$.
Differentiating the quadratic equation $s-2$ times gives
$A(p)D^2 v=f$, where $A=D\Phi(D^2L)$ and $v$ is any derivative
of order $s-2$ of $L$. The products in $f$ have factors of order
at most $s-1$, so $f\in W^{1,q}_{\rm loc}$ by H\"older at $2q$.
The difference equation has right side
$\delta_h f-(\delta_h A)D^2v$ and coefficient $A(p+h)$.
Both factors of the product are locally bounded in $L^{2q}$
uniformly in $h$. Applying the cutoff estimate once more gives
$L\in W^{s+1,q}_{\rm loc}$. Induction and Sobolev embedding justify
the smooth argument above.
 \section{The radial mode at the two ends}\label{app:gcradial}

\paragraph{Which disturbances enter the variational test?}
All radial norms are per unit area of the plane.
In Eq.~\eqref{gcstable:wave}
write $L=-\partial_R(P_0\partial_R)+M$ and take $C=0$.
Since $R_z=-\ell F$, the substitution $f=R\psi$ gives
\begin{equation}
\begin{aligned}
 \int_{R_h}^\infty W_0|\psi|^2\,\dd R
 &=\int_0^\infty |f|^2\,\dd z ,\\
 f_{tt}-f_{zz}+\frac{R_{zz}}{R}f+\frac{M}{W_0}f&=0 .
\end{aligned}
\end{equation}
At the boundary $R_{zz}/R=2/z^2+O(z)$ and $M/W_0=O(z)$
by the massless vacuum and fast falloff. The two leading powers
of $f$ are $z^2$ and $z^{-1}$. Only the first has finite norm
and it fixes the scalar source to zero. At the simple horizon
both potential terms are $O(e^{-2\kappa z})$.

The quadratic form is bounded below. Cutting the interval at
a finite positive $z$ with a Dirichlet condition leaves a finite
interval with compact resolvent and a half-line with a decaying
potential. On the latter the potential is a compact perturbation
relative to the free operator, by compactness on finite intervals
and uniform smallness on the tail. Rejoining changes the resolvent
by finite rank, since only the matching data at the cut vary.
The essential spectrum is therefore $[0,\infty)$.

For the trial in Eq.~\eqref{gcstable:trial}, $R\psi_*=O(z^2)$
at zero and $O(e^{-\kappa z})$ at infinity, with corresponding
derivative bounds. Cutting it off over $[\epsilon,2\epsilon]$
and $[Z,Z+1]$ costs $O(\epsilon^3)$ and $O(e^{-2\kappa Z})$
in the form, respectively. The negative test thus implies a
discrete negative eigenvalue.

The same norm explains the measure in Eq.~\eqref{gcstable:rate}.
For radial scalars $R^X{}_X=R^t{}_t$ gives $P=3m/2$, hence
$a=1-x$ and $1/Y'=\ell$ by Eq.~\eqref{gcwork:convex}.
The radial equation gives $\ell_R=R\ell|\Phi_R|^2/4$.
Moving inwards, $\dd\mu=-\dd\ell$, so the measure is positive and
\begin{equation}
 W_0|\psi_*|^2|\dd R|
 =\ell R^2|\Phi_R|^2|\dd R|=4R\,\dd\mu .
\end{equation}
Averaging $9m^2/(4R^4)$ in this measure gives the negative of
the trial Rayleigh quotient. Substituting $R=(m/Y)^{1/3}$ gives
the stated lower bound on the squared growth rate.

\paragraph{Does the growing mode cross the future horizon?}
Let $e^{\Omega t}\psi(R)$ be the mode for $-\Omega^2<0$,
with $\Omega>0$. The exponentially decaying potential gives
the square-integrable branch $\psi=O(e^{-\Omega z})$.
In incoming time $v=t-z$ write the same perturbation as
$e^{\Omega v}\eta(R)$. Put $D=e^{-2\Omega z}$. Substitution of
$\psi=e^{-\Omega z}\eta$ gives
\begin{equation}
 \partial_R(P_0 D\,\eta_R)=D(M\eta-2\Omega R\eta).
\end{equation}
With $r=R-R_h$, the factors $P_0/r$ and $D/r^{\Omega/\kappa}$
are smooth and positive at zero. Boundedness of $\eta$ forces
the integration constant at $r=0$ to vanish. Integrating to $r$
and dividing by $P_0D$ then gives bounded $\eta_R$, so $\eta$
extends continuously. Substituting $r'=rs$ in that integral
leaves the fixed weight $s^{\Omega/\kappa}$ on $[0,1]$.
Repeated differentiation now gives smoothness.

In the incoming metric the cross term is $2\ell\,\dd v\,\dd R$.
At fixed $v$ the radial Einstein equation again gives the first
of Eqs.~\eqref{gcstable:constraints}. The mixed equation reads
\begin{equation}
 -\frac{\partial_v\delta F}{R}
 =\tfrac12 F\Phi_R\cdot\partial_v\delta\Phi .
\end{equation}
After removing $e^{\Omega v}$ this gives the second constraint
with $C=0$ and $\eta$ in place of $\psi$. Fixing $\delta\ell/\ell=0$
at infinity reconstructs a smooth metric perturbation with the
boundary clock unchanged. A change of radial coordinate cannot
produce a scalar change at fixed areal radius.
  
\end{document}